\documentclass[10pt]{article}
\usepackage{authblk}

\usepackage{graphicx}
\usepackage{lipsum}
\usepackage{amsmath, amsfonts, amssymb, amsthm}
\usepackage{bbm}
\usepackage[a4paper]{geometry}
\usepackage{algorithm}
\usepackage{algpseudocode}
\usepackage{enumitem}
\usepackage[dvipsnames]{xcolor}
\usepackage{enumitem}

\usepackage[pdftex, colorlinks = true, urlcolor=blue, citecolor=blue]{hyperref}

\usepackage[style=authoryear, maxcitenames=2, mincitenames=1, maxbibnames=99, uniquelist=false,
  uniquename=false,  isbn=false,
  url=false,
  doi=false, eprint=false, ]{biblatex}
\newcommand{\RR}{\mathbb{R}}

\newcommand{\del}[1]{\left( #1 \right)}
\newcommand{\EE}[1]{\mathbb{E}\left[ #1 \right]}
\newcommand{\PP}[1]{\mathbb{P}\left( #1 \right)}
\newcommand\numberthis{\addtocounter{equation}{1}\tag{\theequation}}

\newcommand{\X}{\mathcal{X}}

\newcommand{\B}{\mathcal{B}}
\newcommand{\dx}{\, dx}

\newtheorem{theorem}{Theorem}
\newtheorem{definition}[theorem]{Definition}
\newtheorem{lemma}[theorem]{Lemma}
\newtheorem{proposition}[theorem]{Proposition}
\newtheorem{corollary}[theorem]{Corollary}
\newtheorem{assumption}[theorem]{Assumption}

\theoremstyle{remark}

\newtheorem{remark}{Remark}

\title{Beyond Optimal Scaling: Adaptive High-dimensional Sub-Cauchy Sampling via Geometry Matching}
\author[1]{Asger Waagepetersen}
\author[1]{Sanket Agrawal}
\author[2]{Gareth O.~Roberts}
\author[1]{Jun Yang}
\affil[1]{Department of Mathematical Sciences,
University of Copenhagen}
\affil[2]{Department of Statistics, University of Warwick}
\date{}

\begin{document}

\maketitle
\begin{abstract}
The sub-Cauchy projection sampler is a Markov chain Monte Carlo (MCMC) method based on a generalization of stereographic projection that maps Euclidean space onto a spherical cap of a hypersphere.
The projection parameters allow the sampler to match the high-dimensional geometry of the target distribution, accommodating heavy tails and skewness.
How to tune these parameters in a principled way, however, remains a key open problem.
We show that optimal scaling theory alone cannot resolve this problem; the optimality condition it yields is necessary for optimal tuning but does not determine the projection parameters uniquely.
We therefore go beyond optimal scaling and extend its theory to what we call geometry matching.
This yields two criteria that discriminate between parameters that optimal scaling cannot tell apart and give concrete guidance for adaptive tuning.
Building on this theory, we propose two geometrically adaptive versions of the sampler and demonstrate in numerical experiments that choosing the projection parameters adaptively substantially improves performance.
Separately, we close a gap in adaptive MCMC theory with a central limit theorem for all square-integrable test functions under a global simultaneous minorization condition.
\end{abstract}

\section{Introduction}
\label{sec:intro}
Sampling from heavy-tailed and high-dimensional distributions remains a challenging problem in Markov chain Monte Carlo (MCMC).
Popular MCMC algorithms, including gradient-based methods, move slowly between the bulk and the tails of heavy-tailed targets, leading to poor tail exploration, long excursions away from the bulk, and a lack of geometric ergodicity \parencite{jarner_hansen_2000, jarner_roberts_2007, Livingstone_2019}.
These difficulties are compounded in high dimensions, where standard Euclidean proposals can degenerate in the presence of heavy tails \parencite{kamatani2018efficient}.

To address these issues, \textcite{yang2024stereographic}  proposed the stereographic projection sampler (SPS). SPS uses stereographic projection to map the target distribution in Euclidean space onto a punctured hypersphere, and runs a random-walk-type Metropolis algorithm to generate samples from the transformed target on the sphere. These samples are then projected back onto Euclidean space to obtain samples from the original target distribution; see also \textcite{bell2026adaptivestereographicmcmc, wang2025stereographic, milinanni2026rapidmixingstereographicmcmc}. Recently, \textcite{grazzi2026subcauchysamplingescapingdark} proposed the sub-Cauchy projection sampler (SCS) using the sub-Cauchy projection, which generalizes stereographic projection by adding an observer inside the sphere. The observer divides the sphere into a  ``bright side'' and a ``dark side''. The sub-Cauchy projection maps Euclidean space onto the bright side instead of the whole sphere, allowing the projection to be adapted to the skewness and tails of the target distribution (see Figures~\ref{fig:sub-cauchy-projection}~and~\ref{figure-sub-cauchy-parameters}). 
Both SCS and SPS are uniformly ergodic for target distributions with polynomial tails \parencite{yang2024stereographic, grazzi2026subcauchysamplingescapingdark}, and the mixing time for both algorithms exhibits polynomial dimension dependence \parencite{milinanni2026rapidmixingstereographicmcmc}. 

While SCS has favorable theoretical properties, our numerical experiments show that the choice of projection parameters is crucial to the practical performance of the algorithm.
How these parameters should be chosen in practice is not well understood. \cite{grazzi2026subcauchysamplingescapingdark} use a tuning strategy based on minimizing a variational Kullback--Leibler (KL) divergence objective to find optimal projection parameters. In addition to being only heuristically motivated, a particular weakness of this approach is that it does not tune the observer latitude. Indeed, a complete theoretical analysis of the projection parameters is explicitly left as an open problem by \cite{grazzi2026subcauchysamplingescapingdark}. The goal of this work is to provide principled tuning guidelines for SCS along with an efficient adaptive MCMC framework for their implementation.

\subsection{Contributions}
A standard way to derive principled tuning rules for random-walk-type Metropolis algorithms is optimal scaling analysis \parencite[see][among others]{roberts1997weakconvergence,roberts1998optimal, roberts2001optimal, yang2020optimal, agrawal_optimal_2023}. 
\textcite{yang2024stereographic} performed such an analysis for SPS.
The projection onto the sphere couples all coordinates of the target and introduces a state-dependent Jacobian, so arguments developed for product-form targets in Euclidean space do not carry over directly.
We develop the corresponding analysis for SCS (Theorem~\ref{theorem-expected-jump-size}), where the observer position introduces additional parameters and a considerably more complicated Jacobian.
Our analysis yields an optimality criterion (Corollary~\ref{corollary-optimal-scaling-projection-parameters}) for the projection parameters that requires the transformed target to be horizontally centered and to concentrate around the equator of the sphere.
Since many parameter configurations satisfy this condition, optimal scaling alone does not determine the projection parameters uniquely.

We resolve the ambiguity left by the optimal scaling analysis through what we call \emph{geometry matching}: choosing the projection parameters so that the transformed target on the sphere matches the geometry of the uniform distribution on the bright side as closely as possible.
We show that the optimality criterion from optimal scaling analysis is equivalent to minimizing the limit of the dimension-normalized KL divergence from the transformed target to the uniform distribution on the bright side\footnote{This is different to the objective of \textcite{grazzi2026subcauchysamplingescapingdark}, which is equivalent to the KL divergence on the sphere in opposite direction, i.e., from uniform distribution on the bright side to the transformed target.} (Theorem~\ref{theorem-kl-divergence}).
Although multiple parameter choices attain the same limit, the next-order term in the asymptotic expansion of the divergence distinguishes between them (Corollary~\ref{corollary-asympotic-kl-behavior}).
An analysis of the moments of the transformed target gives a complementary view.
The parameter choice identified by the next-order term not only centers the transformed target both horizontally and vertically (at the equator), but also yields the best asymptotic match between its second moments and those of the uniform distribution (Proposition~\ref{proposition-moments-convergence}).
Thus, among the parameter choices left equivalent by optimal scaling, geometry matching selects the one that best aligns the transformed target with the geometry of the sphere in high dimensions.

These results give us two criteria for updating the projection parameters. For each criterion, we propose an adaptive version of SCS (Algorithm~\ref{algorithm-air-scs}) within the Adapting Increasingly Rarely (AIR) framework of \textcite{chimisov2018airmarkovchainmonte}.
The first variant updates the projection parameters jointly to minimize the KL divergence from the transformed target to the uniform distribution on the bright side (see Section~\ref{sec:kl_minimize}). The second pairs each parameter with a distinct moment on the sphere and updates parameters to match the asymptotic moment values obtained in Proposition~\ref{proposition-moments-convergence} (see Section~\ref{sec:moment_matching}). 
In numerical experiments, the moment-matching variant performs particularly well. Existing adaptive MCMC algorithms typically match moments in Euclidean space \parencite{haario_2001,bell2026adaptivestereographicmcmc}, but these moments may not exist for heavy-tailed targets. Moments on the sphere, in contrast, always exist because the sphere is compact, so moment matching on the sphere is well defined for any target.

Since adaptive MCMC algorithms do not, in general, produce Markov chains, their analysis requires specialized limit theorems \parencite{andrieu2006ergodicity, roberts2007couplingergodicity}.
Our algorithms satisfy a global simultaneous minorization condition (Theorem~\ref{theorem-simultaneous-global-minorization}). Under this setting, existing $V$-norm-based central limit theorems (CLTs) for adaptive MCMC cover only bounded test functions \parencite[see, e.g.,][]{chimisov2018airmarkovchainmonte,bell2026adaptivestereographicmcmc,laitinen2026invitation}. This excludes many quantities of practical interest.
For the adaptive SCS introduced in this paper, we show that a CLT holds for all square-integrable test functions (Theorem~\ref{thm:clt_bounded_density}). This comes from a general result concerning CLT for AIR MCMC which is of independent theoretical interest (see Appendix~\ref{sec:clt}). We provide general sufficient conditions that can be verified to establish a CLT for AIR MCMC for any square-integrable test function, closing the gap left by $V$-norm-based conditions. Our results include the $V$-norm-based conditions as a special case.

\subsection{Relations to the literature}

A number of methods address heavy-tailed sampling by rescaling time or transforming the state space to improve ergodicity. Time-change approaches accelerate the sampler in the tails via a state-dependent speed function, including tempered Langevin diffusions \parencite{roberts2002langevin} and the speed-up Zig-Zag process \parencite{vasdekis2023speed}; see also \textcite{bertazzi2025samplingtimechangedmarkovprocesses} for a general time-change framework. Spatial-transformation approaches instead apply a diffeomorphism to $\mathbb{R}^d$, either mapping $\mathbb{R}^d$ to itself to lighten the tails of the transformed target and obtain geometric ergodicity \parencite{Johnson_2012}, or mapping $\mathbb{R}^d$ onto a bounded space, such as a punctured hypersphere \parencite{yang2024stereographic}, a spherical cap \parencite{grazzi2026subcauchysamplingescapingdark}, or a hyperball via radial contraction \parencite{brešar2026diffeomorphicmarkovchainmonte}, to achieve uniform ergodicity. However, the advantage of the stereographic and sub-Cauchy projections extends beyond gaining uniform ergodicity through compactification, as their key strength lies in their favorable geometric properties in high dimensions \parencite{yang2024stereographic, milinanni2026rapidmixingstereographicmcmc}.\footnote{See Appendix~\ref{section-sphere-vs-ball-geometry} for a comparison of sphere and ball geometry for MCMC and a comparison of SCS and the diffeomorphic contraction sampler of \textcite{brešar2026diffeomorphicmarkovchainmonte}.} Realizing these high-dimensional benefits in practice depends critically on tuning the projection parameters so that the geometry of the sphere aligns with the target distribution. 

Optimal scaling analysis, initiated by \textcite{roberts1997weakconvergence} and surveyed in \textcite{roberts2001optimal}, provides a principled asymptotic framework for tuning MCMC algorithms and has been extended across a wide range of proposal mechanisms and target distributions \parencite[e.g.,][]{roberts1998optimal, sherlock2009optimal, beskos2013optimal,yang2020optimal}.  
Optimal scaling results have long served as the theoretical basis for adaptive MCMC algorithms in Euclidean space \parencite{haario_2001, roberts2009examples}. Building on the optimal scaling results of \textcite{yang2024stereographic}, \textcite{bell2026adaptivestereographicmcmc} proposed an adaptive SPS that tunes the projection parameters by estimating the first two Euclidean moments of the target distribution. However, a key benefit of SCS over SPS is that it can be uniformly ergodic for targets that do not even have a finite first moment. For such targets, the approach of \textcite{bell2026adaptivestereographicmcmc} cannot be applied since it relies on the existence of at least two Euclidean moments. This limitation motivated \textcite{grazzi2026subcauchysamplingescapingdark} to tune the projection parameters via variational inference. The variational objective used by \textcite{grazzi2026subcauchysamplingescapingdark} is the KL divergence from the uniform distribution on the bright side to the transformed target, whereas our theoretical analysis reveals that the correct objective is the KL divergence in the opposite direction.
Throughout the paper, we refer to these two directions as the \emph{reverse} and \emph{forward} KL divergences, respectively.

The CLT for adaptive MCMC has classically been studied under the framework of $V$-norm ergodicity. Within this framework, a function $V$ is supposed to satisfy a certain drift condition and the CLT is established for all test functions with bounded $V^{1/2}$-norm (see \textcite{chimisov2018airmarkovchainmonte}). The problem with this approach is that finding a suitable $V$ given a function of interest is not straightforward. Since the introduction of SPS and subsequent spatial-compactification methods, uniform ergodicity on unbounded state spaces is no longer rare, and adaptive versions of these samplers naturally satisfy simultaneous uniform ergodicity \parencite{bell2026adaptivestereographicmcmc,wang2025stereographic}. Under this setting, any bounded $V$ satisfies the associated drift condition but only permits the CLT to test functions that are bounded. Indeed, all the existing $V$-norm-based CLTs for adaptive MCMC cover only bounded test functions (see, e.g., \textcite[][]{chimisov2018airmarkovchainmonte,bell2026adaptivestereographicmcmc,laitinen2026invitation}; see also \textcite{hofstadler2024almost, hofstadler_error_2026} for convergence rates). On the other hand,  for non-adaptive uniformly ergodic Markov chains a central limit theorem holds for all square-integrable test functions (see, e.g., \textcite[][Chapter~17]{meyn2009markov}; \textcite[][Chapter~21]{douc2018markov}). This leaves a surprising theoretical gap in the general CLT results for adaptive MCMC. 

\subsection{Organization of the Paper}
In Section \ref{section-scs-background}, we describe SCS proposed by \textcite{grazzi2026subcauchysamplingescapingdark}. In Section \ref{section-optimal-scaling}, we perform the optimal scaling analysis, and in Section~\ref{section-translation-onto-sphere}, we introduce geometry matching. Section~\ref{section-adaptive-scs} proposes the adaptive versions of SCS and establishes their theoretical properties. Section~\ref{section-numerical-experiments} is devoted to numerical experiments where we compare choosing parameters for SCS using the reverse KL objective to choosing them adaptively. 

\section{Background}\label{section-scs-background}
In this section, we provide the necessary background on the sub-Cauchy projection and SCS. 

\subsection{The Sub-Cauchy Projection}

\begin{figure}[tbp]
    \centering \includegraphics[width=0.65\linewidth]{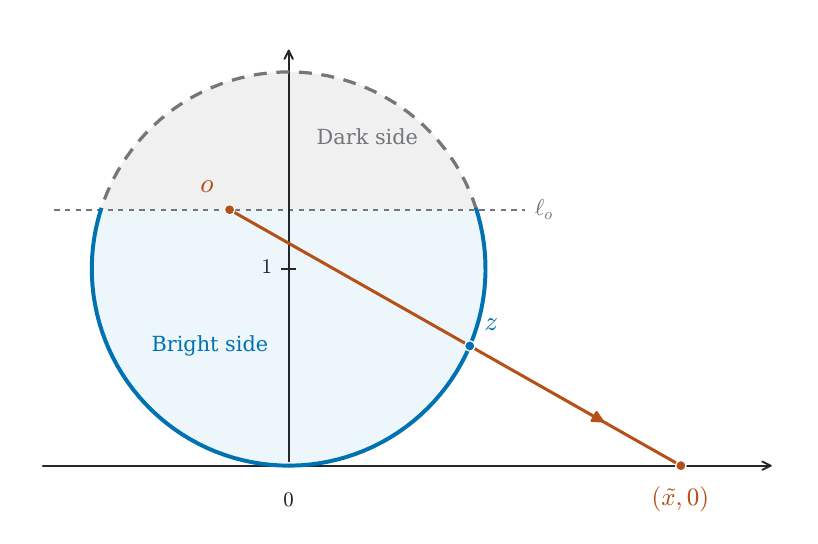}
    \caption{The sub-Cauchy projection with $d=1$.}
    \label{fig:sub-cauchy-projection}
\end{figure}

To describe SCS, we begin with a description of the sub-Cauchy projection introduced by \cite{grazzi2026subcauchysamplingescapingdark}. Let $e_{d+1}$ denote the $(d+1)$-th standard basis vector in $\RR^{d+1}$ and let
\begin{align*}
    B^{d+1} = \{z\in\RR^{d+1} : \|z-e_{d+1}\|<1 \}, \qquad S^d = \{z\in\RR^{d+1} : \|z-e_{d+1}\| = 1 \}
\end{align*}
denote, respectively, the open unit ball and the unit sphere in $\RR^{d+1}$ centered at $e_{d+1}$. For $z \in B^{d+1} \cup S^d$, we let $h_z = z_{1:d}$ and $\ell_z = z_{d+1}$ and refer to these as the horizontal component and the latitude of $z$. Pick $o \in B^{d+1}$ and set 
\[
C_{\ell_o}^{d} = \{z\in S^{d} : \ell_z<\ell_o\}. \numberthis \label{eq:bright_side}
\]
We refer to $o$ as the observer and $C_{\ell_o}^{d}$ and $S^{d} \setminus C_{\ell_o}^{d}$ as the bright and dark sides of the sphere, respectively. The sub-Cauchy projection maps a point on the bright side to $\RR^d$ by drawing a ray through the observer and the point. The point is then mapped to $\RR^d$ by taking the first $d$ coordinates of the intersection of the ray and the plane $\{x \in\RR^{d+1}: x_{d+1}=0\}$. This is illustrated in Figure~\ref{fig:sub-cauchy-projection}. Subsequently, the projected point is transformed by $L\in\RR^{d\times d}$, rescaled by $R>0$, and translated by $\mu\in\RR^d$. With regard to $\mu$ and $R$, this can equivalently be interpreted as projecting from a sphere centered at $\mu$ with radius $R$, and we therefore refer to $\mu$ as the location and $R$ as the radius. Besides, we refer to $L$ as the shape matrix, and it can, similarly, be interpreted as rotating the sphere and stretching it into an ellipsoid. The closed forms of the sub-Cauchy projection, its inverse, and its Jacobian are given below. For the derivation of the sub-Cauchy projection, see \textcite[Appendix~A.1]{grazzi2026subcauchysamplingescapingdark}. 

\begin{definition}[The Sub-Cauchy Projection]\label{def-scp}
    Let $\theta = (o,\mu,R, L) \in B^{d+1}\times \RR^d\times (0,\infty)\times \RR^{d\times d}$ where $\det(L)=1$ and $\ell_o\geq 1$. 
    The sub-Cauchy projection $\mathrm{SCP}_\theta:C_{\ell_o}^{d}\to\RR^d$ is given by
    $$
        \mathrm{SCP}_\theta(z) = RL\del{\frac{\ell_o}{\ell_o-\ell_z}h_z-\frac{\ell_z}{\ell_o-\ell_z}h_o} + \mu.
    $$
    For $x\in\RR^d$, set
    $$
        \tilde x = L^{-1}(x-\mu)/R, \qquad \delta_o = 1 - \|o-e_{d+1}\|_2^2,
    $$
    and\footnote{We use a different expression for $M$ than \textcite{grazzi2026subcauchysamplingescapingdark}. The equivalence of the $M$ expression used by \textcite{grazzi2026subcauchysamplingescapingdark} and the one used here can be verified by direct computation.} 
    \begin{equation}\label{equation-M}
        M = \frac{\delta_o}{\delta_o-\ell_o+\tilde x^\top h_o + \sqrt{(\ell_o - \tilde x^\top h_o)^2+\delta_o\|\tilde x\|_2^2}}.
    \end{equation}
    The inverse of the sub-Cauchy projection is given by
    $$
        \mathrm{SCP}_\theta^{-1}(x) = 
        \begin{pmatrix}
        M\tilde x + (1-M)h_o \\
        (1-M)\ell_o
        \end{pmatrix}.  
    $$
\end{definition}

\begin{proposition}\label{proposition-scs-jacobian}
    The Jacobian of the sub-Cauchy projection is given by
    \[
    J_\theta(z) = R^d \ell_o^d \frac{1-(z-e_{d+1})^\top (o-e_{d+1})}{(\ell_o-\ell_z)^{d+1}}. \numberthis \label{eq:jacobian}
    \]
\end{proposition}

The domain of the observer parameter $o$ can be extended to include the north pole of the sphere $(0,\dots,0,2)$. The dark side then consists only of the north pole. With this choice, the sub-Cauchy projection becomes the stereographic projection used by \textcite{yang2024stereographic}.

\begin{figure}
    \centering
    \includegraphics[width=0.7\linewidth]{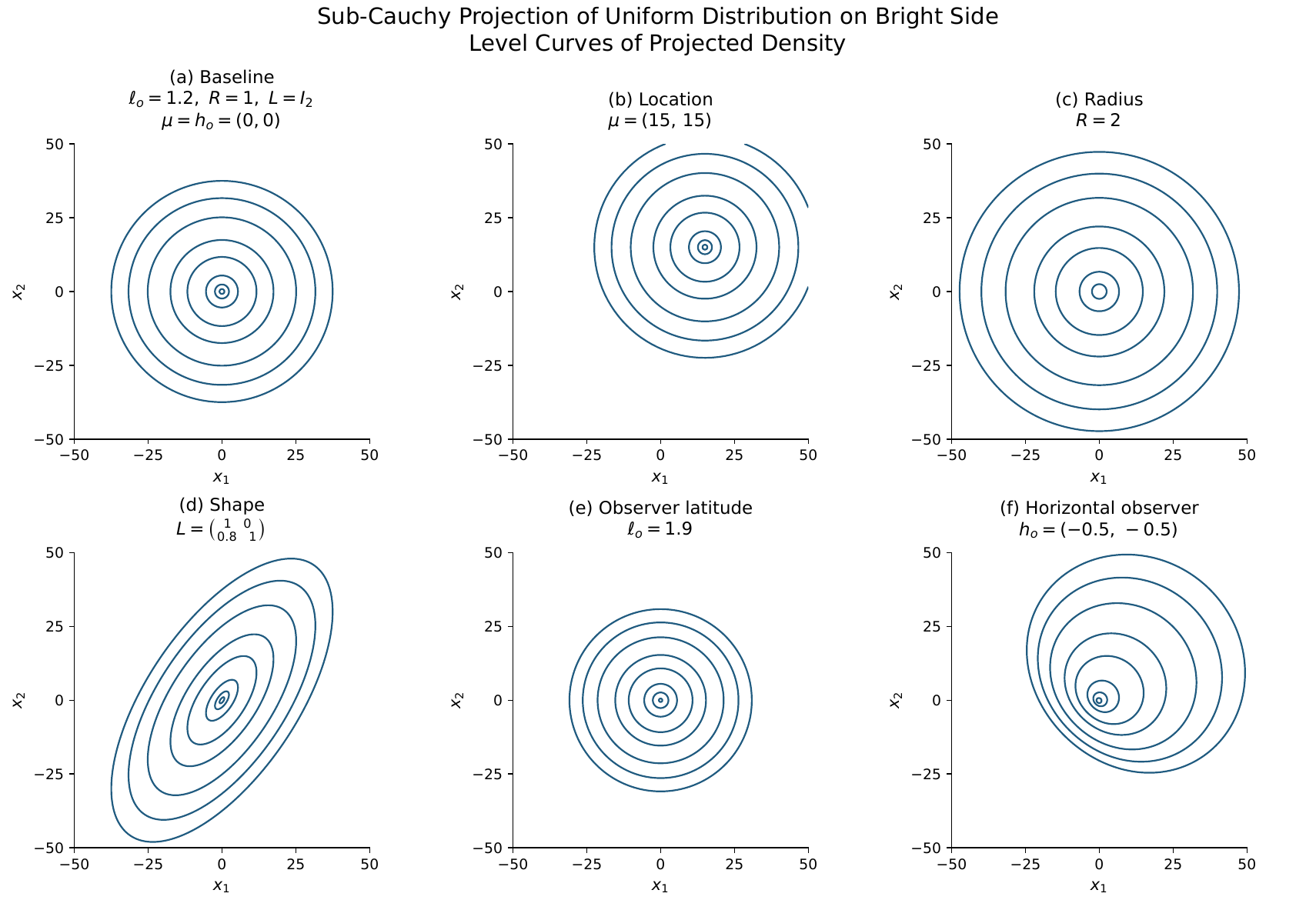}
    \caption{Illustration of the roles of the parameters of the sub-Cauchy projection. Each window shows level curves of the density resulting from the uniform distribution on $C_{\ell_o}^{2}$ being projected onto $\RR^2$. Window (a) displays a baseline while windows (b), (c), (d), (e), and (f) each vary one parameter from this baseline.}
    \label{figure-sub-cauchy-parameters}
\end{figure}

In Figure \ref{figure-sub-cauchy-parameters}, the roles of the different parameters of the projection are illustrated. The figure shows level curves of the density of the distribution arising from the uniform distribution on $C_{\ell_o}^2$ being projected onto $\RR^2$. The roles of the different parameters are:

\begin{itemize}
    \item \textbf{Location:} $\mu$ controls the location of the projected distribution. 
    \item \textbf{Radius:} $R$ controls the scale of the projected distribution. 
    \item \textbf{Shape:} matrix $L$ controls anisotropy and orientation of the projected distribution. 
    \item \textbf{Observer latitude:} $\ell_o$ controls the density in the far tails (but not the rate of tail-decay). 
    \item \textbf{Horizontal observer:} $h_o$ skews the projected distribution. 
\end{itemize}

At first glance, it is tempting to view $(\mu,R,L)$ simply as a preconditioning of the target distribution. Indeed, if $\pi$ has mean $m\in\RR^d$ and covariance matrix $\Sigma$, setting $\mu=m$ and choosing $R$ and $L$ so that $R^2LL^T=\Sigma$ yields a standardized variable $\tilde X = L^{-1}(X-\mu)/R$ with zero mean and identity covariance for $X\sim\pi$. 
However, as we show in Section~\ref{section-translation-onto-sphere}, this covariance-matching preconditioning is not optimal in general.

\subsection{The Sub-Cauchy Projection Sampler}

Given a probability density $\pi$ on $\mathbb{R}^d$ and $\theta = ((h_o, \ell_o), \mu, R, L)$, let $\pi_\theta$ denote the transformed density with respect to the surface measure on $S^d$ under the transformation $x \mapsto \text{SCP}_{\theta}^{-1}(x)$. Then,
\[
\pi_\theta(z) = 
    \pi\del{\mathrm{SCP}_\theta(z)} J_\theta(z), \quad z \in C^d_{\ell_o}, \numberthis \label{eq:sphere_target}
\]
where $J_{\theta}$ is given by \eqref{eq:jacobian} and $C^d_{\ell_o}$ is given by \eqref{eq:bright_side}. SCS is a random-walk-type Metropolis algorithm on the bright side $C^d_{\ell_o}$, whose one-step transition is described in Algorithm~\ref{algorithm-scs-on-sphere}. Given the current state $z \in C^d_{\ell_o}$, SCS initially proposes a move to $\tilde{z} \in S^d$ by taking a step in the tangent space at $z$ and projecting it back onto $S^d$. If the projected state lies on the bright side, i.e., if $\ell_{\tilde{z}} < \ell_o$, it is either accepted or rejected using the standard Metropolis--Hastings accept-reject procedure. If $\tilde{z}$ lies on the dark side, it can either be rejected directly or transported to the bright side using \textit{stepping-out}, \textit{teleportation}, or \textit{reflection} (see Algorithm~\ref{algo:escape_dark_side}). The original version of SCS in \cite{grazzi2026subcauchysamplingescapingdark} only uses the stepping-out mechanism. Algorithm~\ref{algo:escape_dark_side} introduces teleportation and reflection as alternative ways of escaping the dark side. All of the proposed transportation mechanisms preserve proposal symmetry and use the same acceptance probability formula.

\begin{algorithm}
\caption{The sub-Cauchy projection sampler transition on the sphere.}
\label{algorithm-scs-on-sphere}
\begin{algorithmic}[1]
    \Require Parameters
    $\theta=(o,\mu,R,L)$,
    step-size $h>0$, current state $z \in C^d_{\ell_o}$.
    \State Sample $\tilde U\sim\mathcal{N}(0,h^2I_{d+1})$.
    \State Compute step in tangent space
    $U=\tilde U
    -\langle\tilde U,z-e_{d+1}\rangle(z-e_{d+1})$.
    \State Set
    $\tilde z=e_{d+1}
    +\dfrac{z-e_{d+1}+U}{\|z-e_{d+1}+U\|_2}$.

    \If{$\ell_{\tilde z}<\ell_o$}
        \State Set $\hat z=\tilde z$.
    \Else
        \State Compute $\hat{z}$ using Algorithm~\ref{algo:escape_dark_side}.
    \EndIf

    \State Compute
    $\alpha(z,\hat z)
    =\dfrac{\pi_\theta(\hat z)}{\pi_\theta(z)}\wedge1$.
    \State Set $z^*=\hat z$ with probability
    $\alpha(z,\hat z)$ and $z^*=z$ with probability
    $1-\alpha(z,\hat z)$.
    \State \Return $z^*$.
\end{algorithmic}
\end{algorithm}

\begin{algorithm}
\caption{Escaping the dark side.}
\label{algo:escape_dark_side}
\begin{algorithmic}[1]
    \Require Current state on the sphere $z$, step in the tangent space $U$, proposed state in the dark side $\tilde{z}$.
        \State Define
        \[
        \begin{aligned}
         &\beta=\arctan\|U\|_2,\quad 
        \rho=\sqrt{(\ell_z-1)^2
                    +\frac{U_{d+1}^2}{\|U\|_2^2}} \\  
          &g(t)=e_{d+1}+\cos(t)(z-e_{d+1})
        +\sin(t)\frac{U}{\|U\|_2}\\
        &w_1=g\!\left(
            \arccos\frac{\ell_z-1}{\rho}
            -\arccos\frac{\ell_o-1}{\rho}
            \right),\\
        &w_2=g\!\left(
            \arccos\frac{\ell_z-1}{\rho}
            +\arccos\frac{\ell_o-1}{\rho}
            \right).
        \end{aligned}
        \]
        \State Compute $\hat z$ using one of the following four rules:
        \begin{enumerate}[label=\roman*.]
            \item \textbf{Direct rejection:}
            Set $\hat z=z$.

            \item \textbf{Stepping out:}
            Set $\hat z=g(K\beta)$, where
            \[
            K=1+\left\lfloor
            \frac{
                \arccos\frac{\ell_z-1}{\rho}
                +\arccos\frac{\ell_o-1}{\rho}
            }{\beta}
            \right\rfloor.
            \]
            \item \textbf{Teleportation:}
            Set $\hat z=
            \begin{cases}
                g(\beta+\Delta), & \ell_{z'}\geq\ell_o,\\
                z, & \ell_{z'}<\ell_o.
            \end{cases}$, where
            \[
            \Delta=\arccos
            \langle w_1-e_{d+1},w_2-e_{d+1}\rangle,
            \qquad
            z'=g(\Delta).
            \]
            \item \textbf{Reflection:}
            Set $\hat z=
            \begin{cases}
                \tilde z-2\langle\tilde z-w_1,n\rangle n,
                    & \ell_{z'}\geq\ell_o,\\
                z, & \ell_{z'}<\ell_o.
            \end{cases}$, where
            \[
            n=
            \frac{e_{d+1}-(\ell_o-1)(w_1-e_{d+1})}
                 {\sqrt{1-(\ell_o-1)^2}},
            \qquad
            z'=z-2\langle z-w_1,n\rangle n.
            \]
        \end{enumerate}
    \State \Return $\hat{z}$.
\end{algorithmic}
\end{algorithm}

\subsection{Tuning the sub-Cauchy projection sampler}

To tune the parameters of SCS, \textcite{grazzi2026subcauchysamplingescapingdark} propose a variational approach.
Fix the observer latitude $\ell_o\in[1,2)$, let $\bar\theta=(h_o,\mu,R,L)$ denote the remaining parameters of the projection, and let $\mathcal{U}(C_{\ell_o}^d)$ denote the uniform distribution on the bright side of the sphere.
They minimize the reverse KL divergence, $\mathrm{KL}\del{\mathcal{U}(C_{\ell_o}^d)\,\|\,\pi_\theta}$, with respect to $\bar\theta$, where $\pi_\theta$ is the transformed target on the sphere.
The motivation is a heuristic geometric argument: if the transformed target is close to uniform on the bright side, the acceptance probabilities of the sampler are close to one.
However, their approach has two limitations.
First, it does not tune the observer latitude, which must be fixed in advance; the authors suggest $\ell_o=1.1$ as a sensible default.
Second, the heuristic has limited theoretical backing: as is typical of variational inference, there is no guarantee that the minimum of the objective is attained, nor that this minimum yields an efficient sampler.
Our results in Section~\ref{section-translation-onto-sphere} support making the transformed target as uniform as possible, but they point to the forward KL divergence $\mathrm{KL}\del{\pi_\theta\,\|\,\mathcal{U}(C_{\ell_o}^d)}$ rather than the reverse one.

\section{Optimal Scaling for Sub-Cauchy Projection Sampler}\label{section-optimal-scaling}

In this section, we analyze the behavior of SCS in the limit $d\to\infty$ for product i.i.d.\ targets,
\begin{equation}\label{equation-product-iid}
\pi(x) = \prod_{i=1}^d f(x_i),
\end{equation}
where $f:\RR\to\RR$ is a probability density. Our initial objective is to find the tuning parameters that maximize the limiting expected squared jumping distance (ESJD) in Euclidean space under stationarity.
This is also the setup used by \textcite{yang2024stereographic} in their analysis of SPS.

\begin{remark}\label{remark-density-limitations}
Product i.i.d.\ targets are the standard setting of optimal scaling theory \parencite{roberts1997weakconvergence}, as they make a rigorous analysis feasible.
The resulting insights have nevertheless proved useful well beyond this setting.
Our analysis should be read in the same spirit: although we establish optimality only for product i.i.d.\ targets, we expect its insights to guide the tuning of SCS more broadly.
On the theoretical side, optimal scaling results have been extended to much more general classes of targets \parencite{yang2020optimal,ning2025convergence}; while analogous extensions could be pursued for SCS, we do not undertake them in this paper.
\end{remark}

\subsection{Setup}

We make the following assumptions on our class of target distributions. 

\begin{assumption}\label{assumption-optimal-scaling-density}
    The target density $\pi$ has the product form \eqref{equation-product-iid}, with the marginal density $f$ being twice continuously differentiable and satisfying
    $$
    f>0, \qquad   \sup_{t\in\RR}| (\log f)''(t)|<\infty, \qquad \int t^4 f(t) \, dt < \infty. 
    $$
\end{assumption}

For target distributions satisfying Assumption~\ref{assumption-optimal-scaling-density}, we let
$$
m = \int t f(t)\, dt, \qquad \sigma^2 = \int (t-m)^2 f(t)\, dt, \qquad \mathcal{I} = \int ((\log f)'(t))^2 f(t) \, dt
$$
denote, respectively, the mean, variance, and Fisher information of the marginal distributions. 

\begin{assumption}\label{assumption-parameters}
    The parameters $\theta=((h_o,\ell_o),\mu,R, L)$ of the sub-Cauchy projection satisfy
    $$
    \mu = c_\mu \mathbf{1}, \quad R = d^{1/2} c_L^{1/d} \lambda, \quad \ell_o\in(1,2), \quad h_o = d^{-1/2} c_{h_o} \mathbf{1}, \quad L = c_L^{-1/d}\del{I_d+\frac{c_L-1}{d}\mathbf{1}\mathbf{1}^T}
    $$
    where $\mathbf{1}$ is the d-dimensional vector with all entries equal to $1$, and $c_\mu, c_{h_o} \in \RR$, $c_L, \lambda>0$, and $\ell_o$ are fixed parameters which satisfy $(1-\ell_o)^2+c_{h_o}^2<1$.
\end{assumption}

\begin{remark}
    In Assumption~\ref{assumption-parameters}, $\mu$ and $h_o$ are chosen proportional to $\mathbf{1}$ due to the symmetry of the target distribution. The scaling of $h_o$ makes $\|o-e_{d+1}\|_2$ constant. Similarly, the matrix $I_d+\frac{c_L-1}{d}\mathbf{1}\mathbf{1}^T$ has eigenvalue $c_L$ in the $\mathbf{1}$ direction and eigenvalues $1$ in all directions orthogonal to $\mathbf{1}$. The scaling of $L$ by $c_L^{-1/d}$ ensures that $\det(L)=1$. The scaling of $R$ by $d^{1/2}$ ensures that the target distribution on the sphere does not concentrate degenerately at the dark-side boundary or the south pole of the sphere. The scaling of $R$ by $c_L^{1/d}$ supplies a convenient cancellation, but, since $c_L^{1/d}=1+O(d^{-1})$, it is asymptotically negligible. 
\end{remark}

In the setting of Assumption~\ref{assumption-parameters}, the quantity $M$ given in \eqref{equation-M} is a function of 
$x^T\mathbf{1}/d$ and $(x-m\mathbf{1})^T(x-m\mathbf{1})/d$ (see Lemma~\ref{deterministic-geometry}). As $d\to\infty$, with $X\sim\pi$, 
\begin{equation}\label{equation-concentration}
    X^T\mathbf{1}/d \to m, \qquad (X-m\mathbf{1})^T(X-m\mathbf{1})/d \to \sigma^2
\end{equation}
by the law of large numbers. We define $M_\infty$ to be the value of $M$ when 
$$
x^T\mathbf{1}/d = m, \qquad (x-m\mathbf{1})^T(x-m\mathbf{1})/d=\sigma^2
$$
and define 
\begin{equation}\label{ell_infty}
\ell_\infty = (1-M_\infty)\ell_o    
\end{equation}
to be the corresponding latitude on the sphere. Due to \eqref{equation-concentration}, we can regard these as being the ``typical'' value of $M$ and the ``typical'' latitude on the sphere in high dimension.

The final parameter of SCS, the step-size $h$, we pick proportional to $d^{-1}$, as a different scaling would lead to a degenerate acceptance probability of 0 or 1. We re-parameterize the step-size $h$ in terms of $M_\infty$ and $\lambda$ as this will turn out to be convenient in the proofs.

\begin{assumption}\label{assumption-step-size}
    The step-size $h$ satisfies $h = \frac{M_\infty}{\lambda} d^{-1}\tau$ for some $\tau>0$.
\end{assumption}

\subsection{Maximizing Expected Squared Jumping Distance}\label{section-esjd}
To derive the limiting ESJD, we establish two key results given in the following two propositions. Firstly, we show that the acceptance probability can be decoupled from the proposal jump size and that the squared proposal jump size converges to $\tau^2$. Secondly, we establish a Gaussian approximation of the log-acceptance probability. 

\begin{proposition}\label{proposition-accepted-jump-size_revised}
    Let $Z\sim\pi_\theta$ be the current state on the sphere and let $\hat Z$ be the proposed state from $Z$. Let $X = \mathrm{SCP}_\theta(Z)$ and $\hat X = \mathrm{SCP}_\theta(\hat Z)$ be the corresponding states in Euclidean space. Under Assumptions~\ref{assumption-optimal-scaling-density},~\ref{assumption-parameters},~and~\ref{assumption-step-size}, as $d\to\infty$
    $$
    \EE{\alpha(Z,\hat Z) \|\hat X - X\|_2^2} = \tau^2 \EE{\alpha(Z,\hat Z)} + o(1).
    $$
\end{proposition}

\begin{proposition}\label{proposition-acceptance-probability_revised}
    Let $Z\sim\pi_\theta$ be the current state on the sphere and let $\hat Z$ be the proposed state from $Z$. Under Assumptions~\ref{assumption-optimal-scaling-density},~\ref{assumption-parameters}~and~\ref{assumption-step-size}, if $f$ is not a Gaussian density,
    $$
    \alpha(Z,\hat Z) \stackrel{D}{\to} 1 \wedge e^{W}
    $$
    as $d\to\infty$, where $W\sim \mathcal{N}\del{-\frac{1}{2}\tau^2\del{\mathcal{I}-\frac{M_\infty^2}{\lambda^2}}, \tau^2\del{\mathcal{I}-\frac{M_\infty^2}{\lambda^2}}}$. 
\end{proposition}

\begin{remark}
   An i.i.d.\ product of Gaussian densities is spherical; since spherical distributions can have much larger acceptance probabilities, Proposition~\ref{proposition-acceptance-probability_revised} excludes Gaussian densities. 
\end{remark}

\begin{theorem}\label{theorem-expected-jump-size}
    Let $X\sim \pi$ be the current state in Euclidean space and $X^*$ the next state of SCS. Under Assumptions~\ref{assumption-optimal-scaling-density},~\ref{assumption-parameters},~and~\ref{assumption-step-size}, if $f$ is not a Gaussian density,
    \begin{equation}\label{equation-esjd}
    \EE{\| X^* - X\|_2^2} \to 2\tau^2 \Phi\del{\frac{-\tau}{2}\sqrt{\mathcal{I} - \frac{M^2_\infty}{\lambda^2}}}
    \end{equation}
    as $d\to\infty$, where $\Phi$ is the distribution function of a standard Gaussian. 
\end{theorem}

Having derived the limiting ESJD, we now need to find the parameters that maximize it. \textcite{roberts1997weakconvergence,yang2024stereographic} showed that the optimal acceptance rate is $0.234$ for the random-walk Metropolis (RWM) and SPS, respectively. we now extend this result to SCS. 

\begin{corollary}\label{corollary-optimal-scaling-step-size}
    Consider the setting of Theorem~\ref{theorem-expected-jump-size}.
    Given projection parameters $\theta=(o,\mu,R, L)$, the limiting ESJD is maximized with respect to $\tau$ at $\tau \approx 2.38 \del{\mathcal{I} - \frac{M^2_\infty}{\lambda^2}}^{-1/2}$, which is achieved with an acceptance rate approximately equal to 0.234.
\end{corollary}

With regard to the projection parameters of SCS, we see from \eqref{equation-esjd} that, for any fixed $\tau>0$, they should be chosen such that $\frac{M_\infty}{\lambda}$ is as large as possible. 

\begin{corollary}[Optimal scaling criterion]\label{corollary-optimal-scaling-projection-parameters} 
    Consider the setting of Theorem~\ref{theorem-expected-jump-size}. 
    We have $\frac{M_\infty}{\lambda} \leq \frac{1}{\sigma}$ with equality if and only if 
    \begin{equation}\label{equation-optimal-scaling-optimal-parameters}
        \lambda = \sigma\frac{\ell_o-1}{\ell_o}, \qquad c_\mu = m + \frac{\sigma}{\ell_o}c_{h_o}c_L.
    \end{equation}
    In particular, the limiting ESJD is maximized with respect to the projection parameters $\theta=(o,\mu,R,L)$ when \eqref{equation-optimal-scaling-optimal-parameters} holds. 
    
    Furthermore, with $Z\sim\pi_\theta$ and $\ell_\infty$ defined in \eqref{ell_infty}, \eqref{equation-optimal-scaling-optimal-parameters} is equivalent to
    $$
        \ell_\infty = 1,\qquad d^{1/2} \EE{h_{Z,i}} \to 0
    $$
    as $d\to\infty$, for every fixed $i\geq 1$. 
\end{corollary}

Corollary \ref{corollary-optimal-scaling-projection-parameters} gives us a criterion \eqref{equation-optimal-scaling-optimal-parameters} that the projection parameters must satisfy to maximize limiting ESJD. 
It shows that to achieve the optimal limiting ESJD, the parameters of the sub-Cauchy projection should be chosen to make the transformed target horizontally centered around 0 and vertically centered around the equator. Furthermore, for any choice of observer such that $(1-\ell_o)^2 + c_{h_o}^2<1$ and $c_{L}>0$, we can achieve this by using $\mu$ to center the target horizontally and $R$ to center it vertically. In particular, with $c_{h_o}=0$, $c_L=1$, and any $\ell_o\in(1,2)$, we can take $\mu = m\mathbf{1}$ and $R = d^{1/2}\sigma\frac{\ell_o-1}{\ell_o}$ such that $\mu$ matches the mean of the target while $R$ matches the variance. This choice is analogous to the optimal location and radius established by \textcite{yang2024stereographic} for SPS.  

\begin{remark}
The optimal scaling criterion also yields a robustness result for SCS.
With $\tau>0$ again denoting the limiting proposal jump distance in Euclidean space, with projection parameters satisfying \eqref{equation-optimal-scaling-optimal-parameters}, the limiting ESJD of SCS is $2\tau^2 \Phi\del{\frac{-\tau}{2}\sqrt{\mathcal{I} - \frac{1}{\sigma^2}}}$.
The corresponding limiting ESJD is $2\tau^2 \Phi\del{\frac{-\tau}{2}\sqrt{\mathcal{I}}}$ for Euclidean RWM \parencite{roberts1997weakconvergence} and, with optimally calibrated location and radius, $2\tau^2 \Phi\del{\frac{-\tau}{2}\sqrt{\mathcal{I} - \frac{1}{\sigma^2}}}$ for SPS \parencite{yang2024stereographic}.
For the same value of $\tau$, the added flexibility of SCS never yields a smaller limiting ESJD than SPS, provided the location and radius are properly calibrated.
Furthermore, since $\frac{M_\infty}{\lambda}>0$, SCS always achieves a larger limiting ESJD than Euclidean RWM, even with suboptimal projection parameters.
\end{remark}

\section{From Optimal Scaling to Geometry Matching}\label{section-translation-onto-sphere}

We have derived the optimal scaling criterion for choosing optimal parameters for SCS. However, it has two shortcomings. Firstly, it shows that any choice of observer and shape matrix satisfying the constraints of Assumption \ref{assumption-parameters} leads to the same limiting ESJD provided the location and radius are calibrated accordingly. Thus, it does not provide insight into how to select the observer parameter or the shape matrix. Secondly, as mentioned in Remark~\ref{remark-density-limitations}, we are interested in using the insights from the optimal scaling analysis to guide parameter selection more broadly than the setting provided by Assumption~\ref{assumption-optimal-scaling-density}. In particular, while Assumption~\ref{assumption-optimal-scaling-density} permits heavy-tailed targets such as the i.i.d.\ $t$-distribution with degrees of freedom strictly larger than 4, we may also be interested in sampling targets that do not even have a finite first moment. In this setting, we cannot use \eqref{equation-optimal-scaling-optimal-parameters} to guide parameter selection since it is stated in terms of the target mean and variance. We aim to address these shortcomings by analyzing the behavior of the target distribution on the sphere in greater detail. 

We begin by connecting the optimal scaling criterion to the KL divergence from the target distribution on the sphere to the uniform distribution on the bright side. 
Let
$$
 s=\int\del{\frac{x-m}{\sigma}}^3f(x)\,dx, \qquad k=\int\del{\frac{x-m}{\sigma}}^4f(x) \, dx
$$
denote the skewness and kurtosis of the marginals of the target distribution, and define
\begin{align*}
       V_\theta &= \frac{(\ell_o-1)^2(k-1)}{4}, \\  K_\theta &= (\ell_o-1)\del{\frac{s}{2c_L}+\frac{(k-1)c_{h_o}}{4}}, \\ H_\theta &= \frac{K_\theta^2}{V_\theta}+ \frac{1}{c_L^2}\del{1-\frac{s^2}{k-1}}.
\end{align*}
\begin{theorem}\label{theorem-kl-divergence}
    Under Assumptions~\ref{assumption-optimal-scaling-density}~and~\ref{assumption-parameters},  
    $$
    \lim_{d\to \infty}\frac{\mathrm{KL}\del{\pi_\theta \, \| \, \mathcal{U}\del{C_{\ell_o}^d}}}{d} = \mathrm{KL}\del{f \, \| \, \mathcal{N}\del{m,\sigma^2}} + \log\del{\frac{\lambda}{\sigma M_\infty}}.
    $$
    The right-hand side is minimized when \eqref{equation-optimal-scaling-optimal-parameters} holds, in which case,  
    $$
    \frac{\mathrm{KL}\del{\pi_\theta \, \| \, \mathcal{U}\del{C_{\ell_o}^d}}}{d} = \mathrm{KL}\del{f \, \| \, \mathcal{N}\del{m,\sigma^2}} + \frac{C_f}{d} + \frac{1}{2d}\del{V_\theta+H_\theta-\log(V_\theta H_\theta-K_\theta^2)}+o(d^{-1})
    $$
    where $C_f$ is a constant depending only on $f$.
\end{theorem}

The first conclusion of Theorem~\ref{theorem-kl-divergence} is that the limit of $d^{-1}\mathrm{KL}\del{\pi_\theta \, \| \, \mathcal{U}\del{C_{\ell_o}^d}}$ is minimized with parameters satisfying the optimal scaling criterion. Thus, maximizing the limiting ESJD derived in Theorem~\ref{theorem-expected-jump-size} is equivalent to minimizing the limiting dimension-normalized forward KL divergence, and the result suggests that projection parameters for SCS can be chosen by minimizing forward KL divergence.

The second conclusion of Theorem~\ref{theorem-kl-divergence} shows that although any choice of parameters satisfying \eqref{equation-optimal-scaling-optimal-parameters} leads to the same minimal limit of $d^{-1}\mathrm{KL}\del{\pi_\theta \, \| \, \mathcal{U}\del{C_{\ell_o}^d}}$, we can, nevertheless, distinguish between such parameter configurations using forward KL divergence by considering next-order terms. In particular, to get the asymptotically smallest forward KL divergence, we should pick the observer and shape matrix which minimize $\del{V_\theta+H_\theta-\log(V_\theta H_\theta-K_\theta^2)}$. Our next result, Corollary~\ref{corollary-asympotic-kl-behavior}, shows that this distinguishes between parameter choices, and, with this, Theorem~\ref{theorem-kl-divergence} provides a principled way of resolving the ambiguity left by the optimal scaling criterion. 

\begin{corollary}\label{corollary-asympotic-kl-behavior}
    If $k-1>4+s^2$, the minimizer of $V_\theta+H_\theta-\log(V_\theta H_\theta-K_\theta^2)$ is
    \begin{equation}\label{equation-optimal-observer}
        \ell_o = 1 + \frac{2}{\sqrt{k-1}}, \qquad c_{h_o} = \frac{-2s}{(k-1)c_L}, \qquad c_L = \sqrt{1-\frac{s^2}{k-1}}
    \end{equation}
    which yields $V_\theta=H_\theta=1$ and $K_\theta = 0$. 
    
    If $k-1 \leq 4+s^2$, \eqref{equation-optimal-observer} yields an inadmissible observer with $\|o-e_{d+1}\|\geq 1$. In this case, the infimum over observers with $\|o-e_{d+1}\| < 1$ is approached as 
    \begin{equation}\label{equation-optimal-observer-limit}
            \ell_o \to 1 + \frac{2}{\sqrt{4+s^2}}, \qquad c_{h_o} \to \frac{-s}{\sqrt{4+s^2}}, \qquad c_L \to \frac{2}{\sqrt{4+s^2}}. 
    \end{equation}
\end{corollary}

Given the role of the observer we saw in Figure~\ref{figure-sub-cauchy-parameters}, the connection of skewness and kurtosis of the marginals to the optimal observer in \eqref{equation-optimal-observer} is natural. When $k$ is large and the target has heavy tails, we should choose an observer that is close to the equator, and when $s$ is far from $0$ and the target is highly skewed, we should choose the horizontal component of the observer far from 0. When $k-1 \leq 4+s^2$, the observer choice in \eqref{equation-optimal-observer} has $\|o-e_{d+1}\|\geq 1$ and is inadmissible. The limits in \eqref{equation-optimal-observer-limit} correspond to \eqref{equation-optimal-observer} with $k-1$ replaced by $4+s^2$. Thus, \eqref{equation-optimal-observer-limit} can be interpreted as suggesting that the observer latitude be lowered to make more space for horizontal displacement.

The role of $c_L$ in \eqref{equation-optimal-observer} and \eqref{equation-optimal-observer-limit} is less intuitive than that of the observer. A target distribution satisfying Assumption~\ref{assumption-optimal-scaling-density} has covariance matrix $\sigma^2I_d$, and, taking Figure~\ref{figure-sub-cauchy-parameters} into account, the seemingly natural choice is to take $c_L=1$ such that $L=I_d$. To understand the parameter-dependent quantities that appear in the asymptotic expansion of the KL divergence in Theorem~\ref{theorem-kl-divergence} and why $c_L=1$ can be suboptimal, we analyze the moments of the target distribution on the sphere. We state the result in terms of $d^{1/2}(Z-e_{d+1})$ where $Z\sim\pi_\theta$. The $d^{1/2}$-scaling is natural in the sense that if a point on the $d$-dimensional unit sphere centered at the origin has all entries equal, then the entries are equal to $\pm(d+1)^{-1/2}$.

\begin{proposition}\label{proposition-moments-convergence}
    Under Assumptions~\ref{assumption-optimal-scaling-density}~and~\ref{assumption-parameters}, if \eqref{equation-optimal-scaling-optimal-parameters} is satisfied, then, with $Z\sim\pi_\theta$,
        \begin{align*}
        \EE{d^{1/2}(\ell_Z-1)} &= O(d^{-{1/2}}), \\
        \EE{d^{1/2} h_{Z,i}} &= O(d^{-1}), \\
        \mathrm{Var}(d^{1/2}(\ell_Z-1)) &= V_\theta + o(1), \\
        \mathrm{Var}(d^{1/2}h_{Z,i}) &= 1 - \frac{V_\theta}{d} + o(d^{-1}), \\
        \mathrm{Cov}(d^{1/2}(\ell_Z-1), d^{1/2}h_{Z,i}) &= \frac{K_\theta}{d^{1/2}} + o(d^{-1/2}), \\
        \mathrm{Cov}(d^{1/2}h_{Z,i}, d^{1/2}h_{Z,j}) &= \frac{H_\theta-1}{d} + o(d^{-1}),
        \end{align*}
    for any fixed $i,j \geq 1$ with $i \neq j$.
\end{proposition}

We see that picking the observer latitude according to the first formula in \eqref{equation-optimal-observer} ensures that the vertical component of the $d^{1/2}$-scaled target on the sphere has limiting variance $V_\theta=1$. Picking, for a fixed $c_L$, the horizontal observer according to the second formula in \eqref{equation-optimal-observer} sets $K_\theta=0$ and thus cancels the leading term in the expansion of the covariance between the vertical component and the horizontal component of the target on the sphere. If $c_L=1$ and $c_{h_o}=0$, then $H_\theta=1$ and the leading term in the expansion of the covariance between the horizontal components of the target on the sphere vanishes. However, when $s\neq 0$ and $c_{h_o}$ is picked according to \eqref{equation-optimal-observer} such that $K_\theta=0$, we only get $H_\theta=1$ when $c_L$ is picked according to the third formula in \eqref{equation-optimal-observer}. This provides us with an interpretation of the expressions in \eqref{equation-optimal-observer}, and it also explains why $c_L=1$ need not be the optimal choice, even if the target in Euclidean space is isotropic. When $s \neq 0$, using the observer to decorrelate the vertical and horizontal components of the target on the sphere can introduce correlations between the horizontal components. Taking $c_L \neq 1$ and thus $L\neq I_d$ allows us to correct for this correlation. 

\begin{remark}
With $Z\sim\mathcal{U}(S^d)$, $\EE{Z}=e_{d+1}$ and $\mathrm{Cov}(Z)=\frac{I_{d+1}}{d+1}$. A direct consequence of Proposition~\ref{proposition-moments-convergence} is that, if $Z\sim\pi_\theta$ and \eqref{equation-optimal-scaling-optimal-parameters} is satisfied, then 
$$
\left\|\EE{Z} - e_{d+1}\right\|_2 = O(d^{-1}).
$$
If and only if \eqref{equation-optimal-observer} is satisfied as well, then also 
$$
\left\|\mathrm{Cov}(Z) - \frac{I_{d+1}}{d+1}\right\|_\text{op}=o(d^{-1}).
$$
Thus, while all parameter choices satisfying the optimal scaling criterion match the vertical and horizontal centering of the uniform distribution on the sphere, the parameter choice \eqref{equation-optimal-observer} also provides the best asymptotic match of the second moments. 
\end{remark}

The results in this section give us two criteria that we can use to guide parameter choices for SCS. We can try to minimize $\mathrm{KL}\del{\pi_\theta \, \| \, \mathcal{U}\del{C_{\ell_o}^d}}$, or we can try to pick the parameters by matching moments on the sphere, that is, by picking parameters such that
\begin{equation}\label{equation-moments}
    \EE{\ell_Z} \approx 1, \quad
    \EE{h_{Z}} \approx 0, \quad
    \mathrm{Var}(\ell_Z) \approx \frac{1}{d}, \quad
    \mathrm{Var}(h_Z) \approx \frac{I_d}{d}, \quad
    \mathrm{Cov}(\ell_Z, h_{Z,i}) \approx 0. 
\end{equation}
Both approaches distinguish between choices of observer and shape matrix and can be used to guide parameter selection for targets that do not have finite first and second moments. Such targets lie outside the scope of our theoretical analysis, but our numerical experiments in Section~\ref{section-numerical-experiments} demonstrate that both criteria remain useful. The criteria are based on matching the transformed target on the sphere to the geometry of the sphere, and we therefore refer to using either approach to guide parameter selection as \emph{geometry matching}. The challenge with geometry matching lies in computing $\mathrm{KL}\del{\pi_\theta \, \| \, \mathcal{U}\del{C_{\ell_o}^d}}$ or the moments on the sphere. As all of these quantities are integrals with respect to $\pi_\theta$, this naturally leads us to adaptive versions of SCS, where we can use the generated samples to approximate the quantities we need to tune the algorithm.

\begin{remark}
    Theorem~\ref{theorem-kl-divergence} suggests minimizing the forward KL divergence when choosing parameters for SCS. This supports the heuristic argument used by \textcite{grazzi2026subcauchysamplingescapingdark} to justify their parameter tuning procedure that the target on the sphere should be as close to uniform as possible. However, their optimization uses the reverse KL divergence. A reason for this is that the reverse KL divergence can be approximated by drawing uniform samples on the bright side, while approximating the forward KL divergence requires samples from the target distribution, which are unavailable unless the algorithm is run adaptively as proposed in Section~\ref{section-adaptive-scs}. In our numerical experiments in Section~\ref{section-numerical-experiments}, we compare using the two directions of the KL divergence to initialize SCS using pregenerated samples to approximate the forward divergence. 
\end{remark}

\section{Adaptive Sub-Cauchy Projection Sampler}\label{section-adaptive-scs}

The idea behind an adaptive MCMC algorithm is that the algorithm should tune itself while it is running by regarding its past states as samples from the target that can be used to tune the algorithm parameters. For our adaptive algorithm, we use the adapting increasingly rarely (AIR) framework developed by \textcite{chimisov2018airmarkovchainmonte}. In this framework, the algorithm is run with fixed parameters during blocks of increasing length with parameters being updated at block boundaries. The resulting algorithm, AIR SCS, is given in Algorithm \ref{algorithm-air-scs}. 

\begin{algorithm}
\caption{AIR sub-Cauchy projection sampler.}
\label{algorithm-air-scs}
\begin{algorithmic}[1]
    \Require Initial state $x_0\in\RR^d$, initial projection parameters $\theta_0 = (o,\mu,R, L)$, initial step-size $h_0>0$, block lengths $\{n_k\}_{k=1}^{\infty}$.
    \State Initialize $N_0 = 0$, $X_0 = x_0$. 
    \For{$k=1, 2, \dots $}
        \State Set $N_k = N_{k-1} + n_{k}$. 
        \State Generate $\{Z_n\}_{n=N_{k-1}+1}^{N_k}$ using Algorithm~\ref{algorithm-scs-on-sphere} with initial state $\text{SCP}^{-1}_{\theta_{k-1}}(X_{N_{k-1}})$ and with parameters $(\theta_{k-1}$, $h_{k-1})$. 
        \State Compute Euclidean samples $\{X_{n}\}_{n = N_{k-1}+1}^{N_k} = \text{SCP}_{\theta_{k-1}}\left(\{Z_{n}\}_{n = N_{k-1}+1}^{N_k}\right)$
        \State\label{adapt-step} Update $(\theta_k, h_k)$ based on $(X_0,\dots, X_{N_k})$ and $((\theta_0, h_0), \dots,(\theta_{k-1}, h_{k-1}))$.  
    \EndFor
    \State \Return $\{X_n, (\theta_k, h_k); n \ge 0, k \ge 0\}$. 
\end{algorithmic}
\end{algorithm}

We suppose that the sequence of block lengths $\{n_k\}_{k =1}^{\infty}$ are chosen to be polynomially increasing with $k$.

\begin{assumption}
\label{assum:block_lengths}
    There exists a $\beta > 0$ and $c_1, c_2 \ge 1$ such that
    \[
        c_1k^{\beta} \le n_k \le c_2k^{\beta}\qquad \forall \ \ k \ge 1.
    \]
\end{assumption}
For the adaptation step in Algorithm \ref{algorithm-air-scs}, we consider two approaches for updating the projection parameters based on geometry matching as developed in Section~\ref{section-translation-onto-sphere}. One approach minimizes $\mathrm{KL}\del{\pi_\theta \, \| \, \mathcal{U}\del{C_{\ell_o}^d}}$, and the other matches the moments given in \eqref{equation-moments}. 
With both approaches, we also tune the step-size with the aim of achieving an acceptance rate of 23.4\%. To update the step-size at the end of the $k$-th block, we set
$$
\log(h_k) = \log(h_{k-1}) + \gamma_h(\widehat{\alpha} - 0.234),
$$
where $\gamma_h>0$ and $\widehat{\alpha}$ is the average acceptance probability during the block. The step-size thus increases when $\widehat{\alpha}>0.234$ and decreases when $\widehat{\alpha}<0.234$. This part of our adaptation strategy corresponds to the adaptive RWM algorithm of \textcite{atchade_2005}. The shape matrix $L$ is parametrized as a lower triangular matrix with positive diagonal entries for both approaches.

\subsection{KL Divergence Minimization}
\label{sec:kl_minimize}
Our first adaptation strategy aims at minimizing the forward KL divergence. With $A_\theta$ being the surface area of the bright side, we have
\begin{align*}
    \mathrm{KL}\del{\pi_\theta \, \| \, \mathcal{U}\del{C_{\ell_o}^d}} 
    &= \int_{C_{\ell_o}^d} \log(\pi_\theta(z) A_\theta) \pi_\theta(z) \, dz \\
    &= \int_{C_{\ell_o}^d} \pi_\theta(z) \log\pi(\mathrm{SCP}_\theta(z)) \, dz + \int_{C_{\ell_o}^d} \pi_\theta(z) \log J_\theta(z)  \, dz + \log(A_\theta) \\
    &= \int_{\RR^d} \pi(x) \log\pi(x) \, dx + \int_{C_{\ell_o}^d} \pi_\theta(z) \log J_\theta(z)  \, dz + \log(A_\theta).
\end{align*}
Thus, up to a constant that does not depend on $\theta$,
$$
\mathrm{KL}\del{\pi_\theta \, \| \, \mathcal{U}\del{C_{\ell_o}^d}} = \log A_\theta + \int_{C_{\ell_o}^d} \pi_\theta(z) \log J_\theta(z)  \, dz.
$$

Following the $k$-th block, in Step~\ref{adapt-step} of Algorithm~\ref{algorithm-air-scs}, we can compute 
$$
\widehat{\mathrm{KL}}_k(\theta) = \log A_\theta + \frac{1}{n_k} \sum_{i=N_{k-1}+1}^{N_k} \log J_\theta(\mathrm{SCP}_{\theta}^{-1}(X_i)), 
$$
We then update the projection parameters by taking a gradient step, for $\gamma_\mathrm{KL}>0$,
$$
\theta_k = \theta_{k-1} - \gamma_\mathrm{KL}\nabla_\theta\widehat{\mathrm{KL}}_k(\theta_{k-1}).
$$
To enforce the $\det(L)=1$ constraint, we parametrize the diagonal entries using $l_1,\dots,l_{d}$ with $\sum_{i=1}^d l_i=0$ and set $L_{ii} = e^{l_i}$. This gives us $d-1$ parameters that are optimized. The off-diagonal entries are optimized freely. To enforce $R>0$, the radius is parametrized in terms of its logarithm. The gradient is computed in terms of this parametrization. After the update, with a small fixed $\varepsilon_o>0$, we project the updated observer onto $\{o\in\RR^{d+1}: \|o - e_{d+1}\|\leq 1-\varepsilon_o, \ell_o\geq 1\}$.

\subsection{Moment Matching on the Sphere}
\label{sec:moment_matching}
The second adaptation strategy is moment matching on the sphere. At the end of the $k$-th block, we compute empirical moments on the sphere using the samples generated during the block, and, based on these, we update our projection parameters. For this strategy, we associate each of the projection parameters with one of the moment targets given in \eqref{equation-moments}. The associations are motivated by the interpretations of the roles of the parameters in Section~\ref{section-optimal-scaling} and Proposition~\ref{proposition-moments-convergence}.  

\begin{itemize}
    \item\textbf{Location:} The location parameter $\mu$ is used to center the target horizontally such that $\EE{h_{Z}}\approx 0$. With $\overline h_k$ being the empirical horizontal mean of the samples on the sphere generated in block $k$, we update the location parameter by setting, for $\gamma_\mu>0$,
    $$
    \mu_k = \mu_{k-1} + \gamma_\mu R_{k-1}L_{k-1}\overline h_k.
    $$
    \item\textbf{Radius:} The radius parameter $R$ is used to center the target vertically around the equator such that $\EE{\ell_{Z}} \approx 1$. With $\overline{\ell}_k$ being the empirical mean of the sample latitudes generated in block $k$, we update the radius parameter by setting, for $\gamma_R>0$,
    $$
    \log R_k = \log R_{k-1}+ \gamma_R\del{\overline{\ell}_k - 1}.
    $$
    \item\textbf{Observer latitude:} The observer latitude $\ell_o$ is used to achieve the vertical variance target, that is $\mathrm{Var}(\ell_Z) \approx 1/d$. With $\overline v_k$ being the empirical variance of the sample latitudes generated in block $k$, we update the observer latitude by setting, for $\gamma_{\ell_o}>0$,
    $$
    \ell_{o,k}=\ell_{o,k-1} + \gamma_{\ell_o}(1-d\overline v_k).
    $$
    \item\textbf{Horizontal observer:} The horizontal observer $h_o$ is used to decorrelate vertical and horizontal components, that is, $\mathrm{Cov}(\ell_Z, h_{Z,i}) \approx 0$. With $\overline c_k$ being the vector of empirical covariances between the vertical and horizontal components of the samples on the sphere generated in block $k$, we update the horizontal observer by setting
    $$
    h_{o,k}=h_{o,k-1} - \gamma_{h_o}d\overline c_k,
    $$
    where $\gamma_{h_o}>0$. If needed after updating both observer components, we project the observer onto $\{o\in\RR^{d+1}: \|o - e_{d+1}\|\leq 1-\varepsilon_o, \ell_o\geq 1\}$ with a fixed small $\varepsilon_o>0$. 
    \item\textbf{Shape:} The shape parameter $L$ is used to target horizontal isotropy, that is $\mathrm{Var}(h_Z) \approx I_d/d$. With $\overline S_k$ being the covariance matrix of the horizontal components of the samples on the sphere generated in block $k$, we first set
    $$
    \overline W_k = d\frac{\overline S_k}{\mathrm{trace}(\overline S_k)}, \qquad \overline C_k = \mathrm{Chol}\del{(1-\gamma_L)I_d + \gamma_L \overline W_k}, 
    $$
    where $0<\gamma_L<1$ and $\mathrm{Chol}(\cdot)$ is the lower triangular Cholesky factor.\footnote{Normalizing $\overline S_k$ to have the same trace as $I_d$ before taking the convex combination with $I_d$ has the property that the convex combination preserves the trace.} Finally, the shape matrix is updated by setting 
    $$
    L_{k} = L_{k-1}\frac{\overline C_k}{\det(\overline C_k)^{1/d}}.  
    $$
    Note that this procedure ensures $\det(L_k)=1$.
\end{itemize}

\subsection{Theoretical Properties of the Adaptive SCS}
One of the appeals of SCS is its uniform ergodicity properties for heavy-tailed targets. We show that uniform ergodicity holds uniformly over compact restrictions of the SCS parameter space. 

\begin{theorem}\label{theorem-simultaneous-global-minorization}
    Let $P_{\theta,h}$ be the Euclidean SCS transition kernel with projection parameters $\theta$ and step-size $h$. Let $d\geq 2$ and assume $\pi$ is a strictly positive and continuous density on $\RR^d$ satisfying 
    $$
    \sup_{x\in\RR^d} \pi(x) (1+\|x\|_2^2)^{(d+1)/2} < \infty.
    $$ 
    Let $0<c<C$ and let $\Theta$ be a compact restriction of the parameter space for the sub-Cauchy projection. There exists $0<\varepsilon<1$ such that for all $\theta\in\Theta$, $h\in[c,C]$, and $x\in\RR^d$, 
    \begin{equation}\label{equation-three-step}
    P_{\theta,h}^3(x,\cdot) \geq \varepsilon\pi(\cdot). 
    \end{equation}
    In particular, there exists $\tilde C>0$ such that, for any $n\geq 1$,
    $$
    \sup_{\theta \in \Theta, h\in[c,C]} \sup_{x\in\RR^d} \| P^n_{\theta,h}(x,\cdot) - \pi(\cdot)\|_{\mathrm{TV}} \leq \tilde C(1-\varepsilon)^{n/3}. 
    $$
\end{theorem}

Theorem~\ref{theorem-simultaneous-global-minorization} establishes simultaneous uniform ergodicity by showing the 3-step minorization condition \eqref{equation-three-step}. Combined with the condition known as \textit{diminishing adaptation}, simultaneous uniform ergodicity implies ergodicity for an adaptive algorithm \parencite[Theorem~1]{roberts2007couplingergodicity}. An easy modification of an adaptive algorithm suggested by \textcite{roberts2007couplingergodicity} is to pick a sequence $\rho_1,\rho_2,\dots$ in $(0,1)$ such that $\rho_k\searrow 0$. Then, at each potential adaptation time $N_k$, a Bernoulli random variable $U_k$ with $\PP{U_k=1}=\rho_k$ is drawn. If $U_k=0$, the adaptation event is skipped. With this modification, our adaptive sampler satisfies diminishing adaptation and becomes ergodic when we also constrain the parameters to a compact set, regardless of how slowly $\rho_k$ converges to $0$. 

Let $\{X_n, (\theta_k, h_k); \ n \ge 0, k \ge 0\}$ be the output of Algorithm~\ref{algorithm-air-scs}. Given a function $g \in L^2(\pi)$, we want to use this output to estimate $\pi(g) = \mathbb{E}_{\pi}g(X)$. Define the estimator
\[
    \hat{g}_{t} = \frac{1}{t} \sum_{n=1}^{t} g(X_n). \numberthis \label{eq:estimator}
\]
We are interested in the asymptotic properties of this estimator for large $t$ given an initial condition $(X_0, (\theta_0, h_0))$. 

As mentioned in Section~\ref{sec:intro}, one needs to find an appropriate Lyapunov function $V$ in order to use the existing CLT results for adaptive MCMC. Finding such a $V$ for arbitrary $g \in L^2(\pi)$ is not usually straightforward. Consequently, the existing CLT results based on $V$-norm conditions cover only bounded functions under simultaneous uniform ergodicity. In Appendix~\ref{sec:clt}, we state a CLT result for arbitrary $L^2$ functions and for general AIR Markov chains given an additional initial excursion assumption. We show that the classical $V$-norm condition implies this initial excursion assumption. We also provide general sufficient conditions on the family of Markov kernels and the function of interest for when the $V$-norm condition cannot be verified.

In Theorem~\ref{thm:clt_bounded_density}, we state an $L^2$-CLT result for the AIR SCS introduced in Algorithm~\ref{algorithm-air-scs}, i.e., we show that a CLT holds for all $g \in L^2(\pi)$ under standard conditions of the AIR framework. Indeed, Theorem~\ref{thm:clt_bounded_density} is a consequence of the general result in Appendix~\ref{sec:clt} and follows from one of the sufficient conditions in Appendix~\ref{sec:clt}.

For $g \in L^2(\pi)$ and $P_{\theta, h}$, let $\sigma^2(g, P_{\theta, h})$ denote the asymptotic variance in the Markov chain CLT corresponding to the kernel $P_{\theta, h}$. When it exists, it is given by
\[
    \sigma^2(g, P_{\theta, h}) = \pi\left((g - \pi(g))^2\right) + 2\pi\left(\sum_{s=1}^{\infty}(g - \pi(g))(P^sg - \pi(g))\right).
\]
We will make the following assumption about convergence of asymptotic variance.

\begin{assumption}
\label{assum:variance_convergence}
    Given an initial condition $(X_0, (\theta_0, h_0))$ and a $g \in L^2(\pi)$, there exists a $\sigma^2(g)$ such that 
    \[
        \frac{1}{\sum_{k=1}^K n_k} \sum_{k=1}^K n_k\sigma^2(g, P_{(\theta_{k-1}, h_{k-1})}) \overset{p}{\longrightarrow} \sigma^2(g) \qquad \text{ as } K \to \infty.
    \]
\end{assumption}

Define the filtration generated by the AIR SCS chain $\{X_n, (\theta_k, h_k); \ n \ge 0, k \ge 0\}$ by 
\[
    \mathcal{F}_0 = \sigma\{(X_0, (\theta_0,h_0))\}; \qquad \mathcal{F}_{k} = \mathcal{F}_{k-1} \vee \sigma\left(X_{N_{k-1}+1}, \dots, X_{N_k}, (\theta_k, h_k)\right), \quad k \ge 1. \numberthis \label{eq:airscs_filtration}
\]
Write $\mathcal{F}_{\infty} = \sigma(\cup_{k=0}^{\infty}\mathcal{F}_k)$. We now state the CLT for $\{X_n, (\theta_k, h_k); \ n \ge 0, k \ge 0\}$.

\begin{theorem}
\label{thm:clt_bounded_density}
    Suppose the assumptions of Theorem~\ref{theorem-simultaneous-global-minorization} and Assumption~\ref{assum:block_lengths} hold. Let $(X_0, (\theta_0, h_0))$ be an arbitrary initial condition and let $g \in L^2(\pi)$ be such that Assumption~\ref{assum:variance_convergence} holds. Suppose $\mathbb{P}_{(X_0, (\theta_0, h_0))}(\sigma^2(g) \ge 0) = 1$. Then,
    \begin{enumerate}[label=\roman*.]
        \item{Direct rejection:} a CLT holds for $\hat{g}_t$ whenever $\beta > 1$.
        \item{Stepping-out:} a CLT holds for $\hat{g}_t$ whenever $\beta > 2d-1$. If, in addition, $\inf_{\theta \in \Theta}\ell_o >1 + \sqrt{3}/2$, then a CLT holds for $\hat{g}_t$ whenever $\beta > 1$.
        \item{Teleportation:} a CLT holds for $\hat{g}_t$ whenever $\beta > 2d-1$. If, in addition, $\ell_o\in\{1\}\cup[1 + 1/\sqrt2,2)$ for all $\theta\in\Theta$, then a CLT holds for $\hat{g}_t$ whenever $\beta > 1$.
        \item{Reflection:} a CLT holds for $\hat{g}_t$ whenever $\beta > 1$.
    \end{enumerate}
    In each case when the CLT holds,
    \[
        \sqrt{t}\left(\hat{g}_t - \pi(g)\right) \longrightarrow\sqrt{\sigma^2(g)}Z \qquad \mathcal{F}_{\infty}\text{-stably},
    \]
    as $t \to \infty$, where $Z \sim N(0, 1)$ is independent of the AIR SCS chain.
\end{theorem}

\begin{remark}
    In practice, it is common to design adaptive algorithms such that the parameter values form a convergent sequence, i.e., there exists a $(\theta_{\infty}, h_{\infty})$ such that $(\theta_k, h_k) \to (\theta_{\infty}, h_{\infty})$ in probability as $k \to \infty$.
    If $P_{\theta, h}$ is continuous in $(\theta, h)$ with respect to the norm-topology on $L^2(\pi)$, then Assumption~\ref{assum:variance_convergence} holds for all $g \in L^2(\pi)$ with $\sigma^2(g) = \sigma^2(g, P_{\theta_{\infty}, h_{\infty}})$.
\end{remark}

\section{Numerical Experiments}\label{section-numerical-experiments}
In this section, we study the proposed adaptive SCS in numerical simulations. The aim is to compare choosing the projection parameters adaptively to choosing them non-adaptively. In the experiments, we apply the following methods.
\begin{itemize}
    \item \textbf{Reverse-KL-initialized:} We follow the procedure proposed by \textcite{grazzi2026subcauchysamplingescapingdark} by minimizing the reverse KL divergence. We do so with latitudes $1.1$ and $1.7$. 
    \item \textbf{Adaptive-forward-KL:} We use the adaptive method based on minimizing forward KL divergence as proposed in Section~\ref{section-adaptive-scs}.
    \item \textbf{Adaptive-moment-matching:} We use the adaptive moment matching from Section~\ref{section-adaptive-scs}.
    \item \textbf{Forward-KL-initialized:} We pick the projection parameters by minimizing the forward KL divergence. This version uses samples from the target to approximate $\mathrm{KL}\del{\pi_\theta \, \| \, \mathcal{U}\del{C_{\ell_o}^d}}$ and is included for comparison purposes only.
\end{itemize} 
For all algorithms, we adapt the step-size to target a 23.4\% acceptance rate.
Experimental details (initialization, optimizer settings, and adaptation settings) are given in Appendix~\ref{sec-implementation-details}.

To compare the methods, we compute jumping distances and the root-mean-squared error across coordinates between the true and empirical marginal distribution functions at specific quantiles. That is, for $p\in\{0.05,0.5,0.95\}$ and with $q_{p,i}$ being the $p$-quantile for the $i$th coordinate of the target distribution, we compute
$$
\text{RMSE}_p = \sqrt{\frac{1}{d}\sum_{i=1}^d (\hat F_i(q_{p,i}) - p)^2}, 
$$
where $\hat F_i$ is the empirical distribution function of the $i$th coordinate based on the generated samples. To be able to see how running the algorithm adaptively changes the performance of the algorithm as it is running, we compute both quantities in rolling windows of length 10,000 and 50,000, respectively. 

\subsection{Product of Skewed $t$-Distributions}\label{product-of-skewed-t}
The first target is an i.i.d.\ product of skewed univariate $t$-distributions \parencite{Fernández01031998},
with
$\pi(x) = \prod_{i=1}^d f(x_i)$,
where 
$$
f(x_i)=\frac{2}{(\alpha+\alpha^{-1})}
\begin{cases}
g_\nu(\alpha (x_i-m)), & x_i<m,\\
g_\nu((x_i-m)/\alpha), & x_i\ge m,
\end{cases}
$$
and $g_\nu$ is the standard $t$-density with $\text{DoF}=\nu$.
Here $\alpha>0$ controls skewness and $m\in\RR$ is the mode; we set $d=100$, $\alpha=1.5$, $m=1$, and $\nu=5$. 

\begin{figure}
    \centering\includegraphics[width=0.7\linewidth]{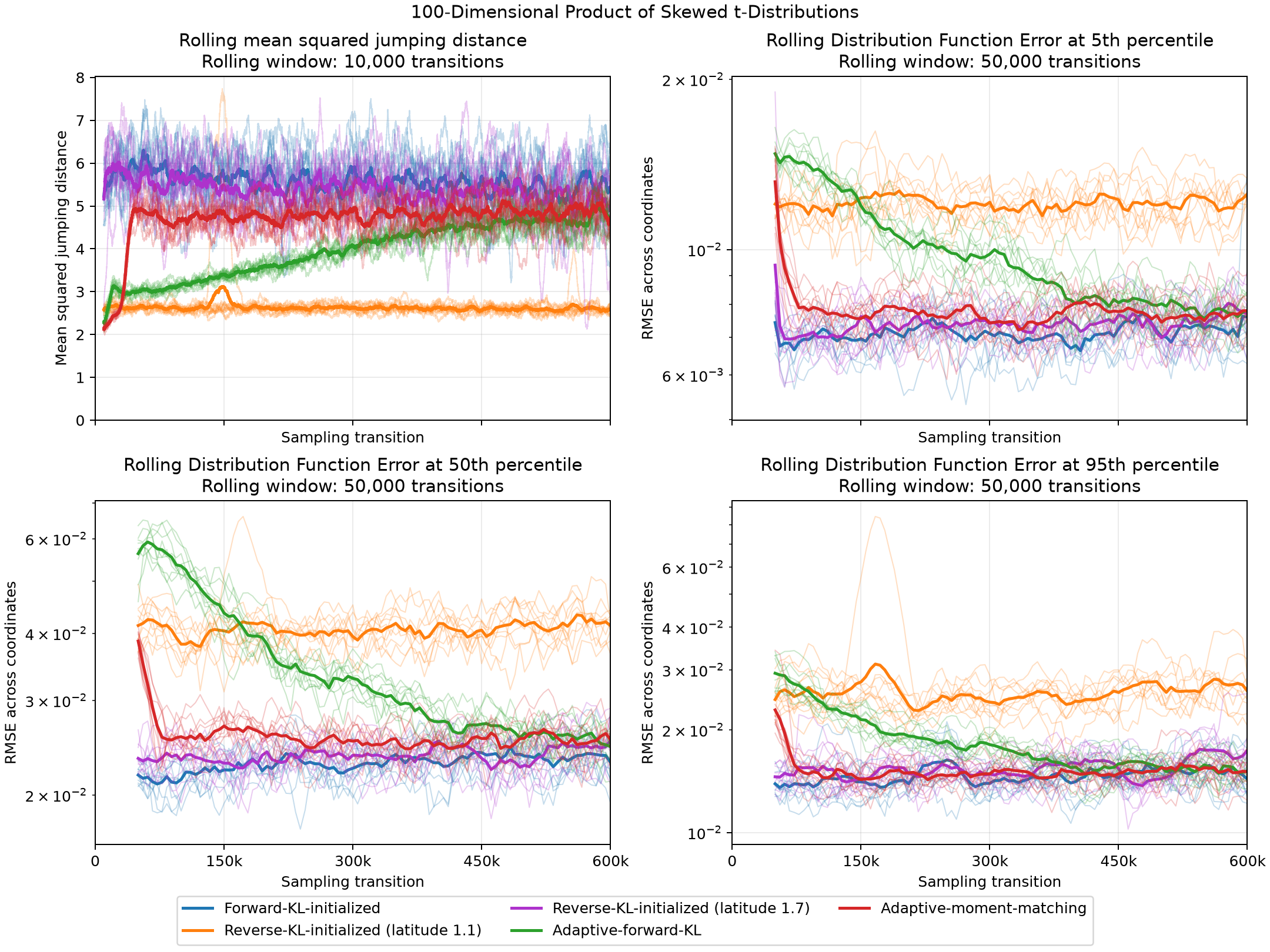}
    \caption{Rolling mean squared jumping distance and distribution function root-mean-squared error across SCS configurations on a product of skewed $t$-distributions. Bold lines show averages over 10 independent chains per method (transparent lines).}
    \label{fig:iid_t}
\end{figure}

The results of the experiment are displayed in Figure~\ref{fig:iid_t}. The forward-KL-initialized method has the largest jumping distances and smallest distribution function errors. The reverse-KL-initialized method with latitude 1.7 has almost the same performance, while the latitude 1.1 method has much smaller jumps and larger errors. Both adaptive methods can be seen to improve during the run, and both methods reach jumping distances and distribution errors that are comparable to the strongest two methods. However, the adaptive-moment-matching method seems to adapt much faster than the adaptive-forward-KL method.    

\subsection{Skewed multivariate $t$-Distribution}\label{mult-skewed-t}
Next, we consider the skewed multivariate $t$-distribution due to \textcite{Azzalini_2003}. The skewed multivariate $t$-distribution with location $\xi\in\RR^d$, scale $\Omega\in\RR^{d\times d}$, skewness $\alpha\in\RR^d$, and degrees of freedom $\nu>0$ is obtained as the distribution of $X=\xi + ZV^{-1/2}$, where $Z$ has density 
$$
2\varphi_{0,\Omega}(z)\Phi(\alpha^\top \omega^{-1} z),
$$
where $\omega = \mathrm{diag}(\Omega_{11}^{1/2},\dots,\Omega_{dd}^{1/2})$, $\varphi_{0,\Omega}$ is the density of the multivariate normal distribution with mean $0$ and covariance $\Omega$, and $V\sim\chi^2_\nu/\nu$ is independent of $Z$. This target is considered by \textcite{grazzi2026subcauchysamplingescapingdark} with $d=100$, $\xi=0$, $\Omega=I_d$, $\alpha=(100,-100,0,\dots,0)$ and $\nu\in\{1,2\}$. Our experiment uses $d=100$, $\xi=\mathbf{1}$, $\Omega_{ij}=0.8^{|i-j|}$, $\alpha=(100,-100,0,\dots,0)$ and $\nu=1$. Notice that this target does not have a finite first moment. In particular, i.i.d.\ samples from this target would not have finite ESJD. Instead of calculating jumping distances directly between samples, we therefore first transform each coordinate by its marginal distribution function and calculate jumping distances on the probability scale. 

\begin{figure}
    \centering
\includegraphics[width=0.7\linewidth]{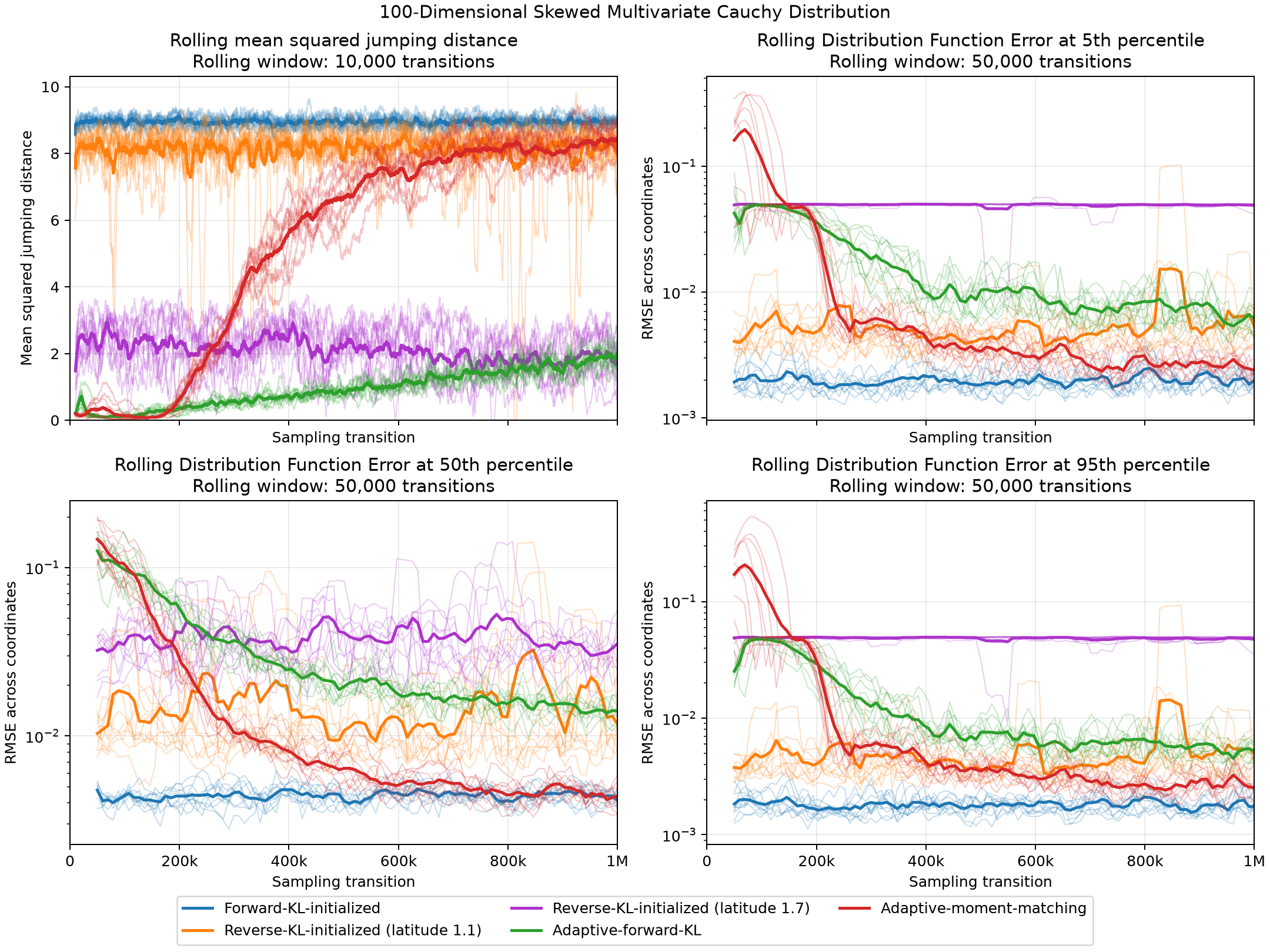}
    \caption{Rolling mean squared jumping distance and distribution function root-mean-squared error across SCS configurations on a multivariate $t$-distribution. Jumping distances are computed after applying each coordinate's marginal distribution function; bold lines show averages over individual chains (transparent).}
    \label{fig:mult-t}
\end{figure}

The results of the experiment are shown in Figure~\ref{fig:mult-t}. Again, the forward-KL-initialized method has the best performance. This time, the reverse-KL-initialized method with latitude 1.1 seems stronger than the one with latitude 1.7. It has much larger jumping distances, but we also see sharp drops in the jumping distances, indicating that the algorithm has stalled. This translates to larger distribution function errors for the reverse-KL-initialized method with latitude 1.1 than the forward-KL-initialized method, even though they have comparable jumping distances. For the adaptive methods, we see both methods improving during the run, but once more we see that the adaptive-moment-matching method adapts much faster and reaches performance close to the forward-KL-initialized method, while the adaptive-forward-KL method fails to do so.

\subsection{Bayesian Logistic Regression with Horseshoe Prior}
The final target we consider is the posterior distribution of a Bayesian logistic regression with a horseshoe prior \parencite{pmlr-v5-carvalho09a} following the experiment of \textcite{grazzi2026subcauchysamplingescapingdark}. The experiment uses a synthetic dataset with $n=50$ observations of covariates $U_i\in\RR^{20}$ and one outcome $Y_i = \mathbbm{1}_{(U_{i,2}>0)}$ and a Bayesian logistic regression model with a horseshoe prior on the regression coefficients. The covariates have one intercept column and the remaining 19 are generated as independent standard normals and then standardized to have empirical mean $0$ and empirical standard deviation $0.5$. In this experiment, we are not able to sample the target directly. For the method that uses forward KL divergence to tune the projection parameters before sampling and for the distribution function comparisons, we instead use samples generated using NUTS \parencite{Hoffman2011TheNS,carpenter2017stan} with a large computational budget. 

\begin{figure}
    \centering
\includegraphics[width=0.7\linewidth]{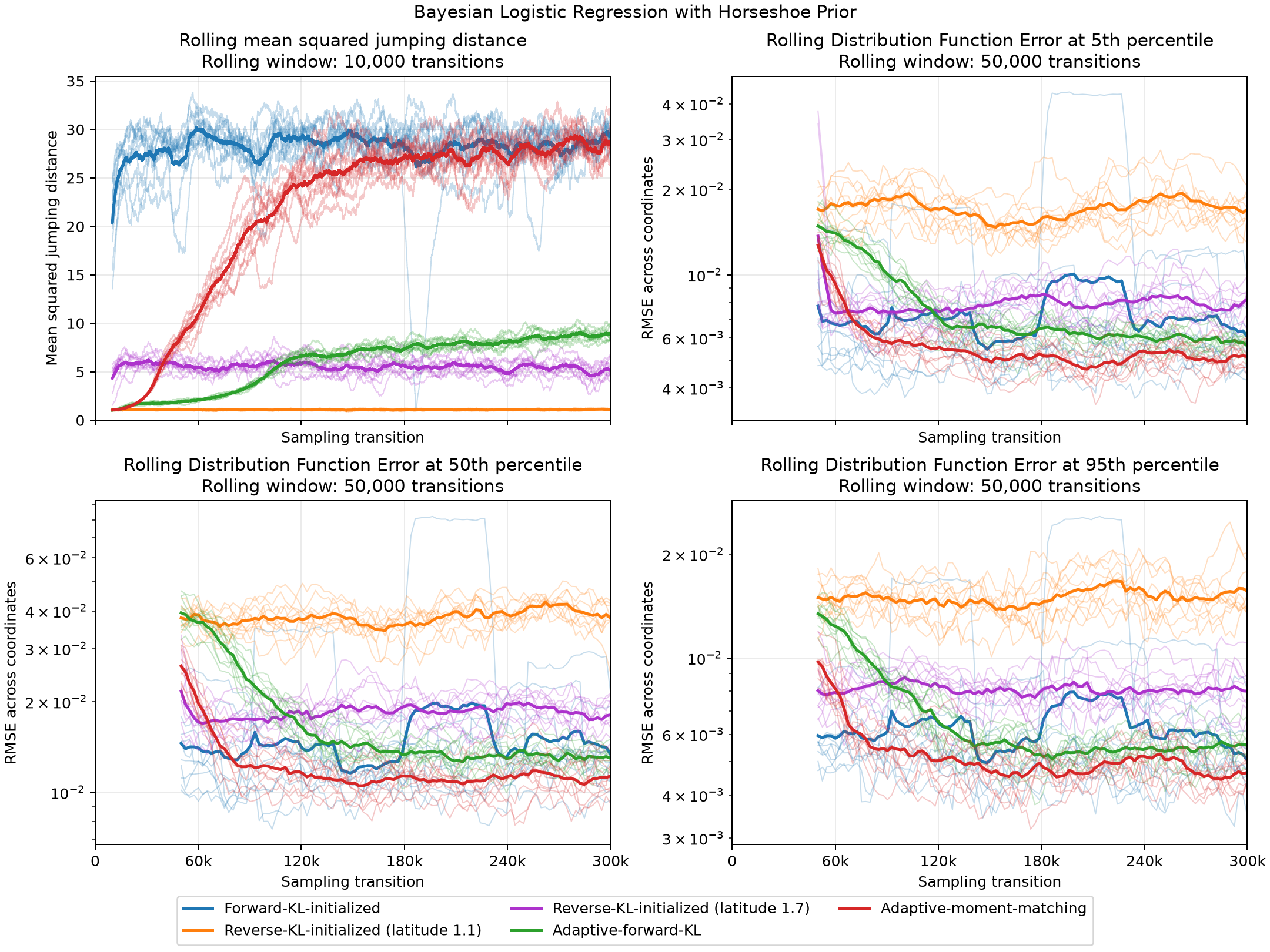}
    \caption{Rolling mean squared jumping distance and distribution function root-mean-squared error across SCS configurations on a Bayesian logistic regression posterior with a horseshoe prior. Distribution function errors are relative to NUTS estimates rather than ground truth; bold lines show averages over individual chains (transparent).}
    \label{fig:horseshoe}
\end{figure}

The results of the experiment are shown in Figure~\ref{fig:horseshoe}. On this target, we see that both reverse-KL-initialized methods perform poorly, both in terms of jumping distances and distribution function errors. In particular, the reverse-KL-initialized method with latitude 1.1 has much smaller jumping distances and larger distribution function errors. Again, we see both adaptive methods improving during the run. Adaptive-moment-matching adapts the fastest and has larger jumping distances and smaller distribution function errors. This time, we see occasional drops in ESJD for the forward-KL-initialized method. The effect of this is also seen in the occasional distribution function error spikes for the forward-KL-initialized method.

\subsection{Summary of the Numerical Experiments}
Across all three experiments, the adaptive moment-matching method adapted rapidly to the target distributions and achieved performance comparable to initialization by minimizing forward KL divergence.
The KL-divergence-based adaptive method also adapted to the target and improved sampling performance, albeit much more slowly than moment matching.

The simulation study further demonstrates that the performance of SCS with parameters chosen by minimizing reverse KL divergence prior to sampling can be sensitive to the choice of latitude, which must be fixed in advance.
Overall, the proposed adaptive methods appear superior to reverse KL divergence initialization.

Initialization by minimizing forward KL divergence cannot be applied in practice, as the optimization requires samples from the target distribution.
Nevertheless, it generally outperformed reverse KL divergence initialization, supporting our geometric arguments in Section~\ref{section-translation-onto-sphere}.

\section{Discussion}
We perform an optimal scaling analysis for SCS and establish that, to maximize limiting ESJD, the projection parameters should be chosen to center the transformed target vertically around the equator and to make it horizontally centered. This finding is analogous to the results of \textcite{yang2024stereographic} for SPS, but unlike the analysis of \textcite{yang2024stereographic}, due to the increased flexibility of the sub-Cauchy projection, our optimal scaling analysis does not yield a unique optimal parameter choice for SCS and, in particular, does not inform how the observer and shape matrix parameters should be chosen. To remedy this, we connect the optimal scaling analysis to asymptotic dimension-normalized KL divergence and the moments of the transformed target on the sphere. This gives us two objectives that can be used to guide parameter selection for SCS. The objectives state that the transformed target on the sphere should be as close to uniform as possible, and we refer to using either objective as \emph{geometry matching}. 

A surprising feature of geometry matching is the role of the shape matrix parameter. While the observer choice identified by geometry matching aligns with an intuitive understanding of its role in the sub-Cauchy projection, the same is not true for the shape matrix. For skewed product i.i.d.\ targets that are isotropic in Euclidean space, geometry matching suggests using a non-isotropic shape matrix, showing that our intuitive understanding of the target in Euclidean space need not carry over to the transformed target on the sphere. 

A challenge with running SCS adaptively explicitly mentioned by \textcite{grazzi2026subcauchysamplingescapingdark} in the motivation of their reverse KL divergence objective is that adaptive strategies that rely on estimating moments of the target distribution to guide adaptation \parencite{gilks,bell2026adaptivestereographicmcmc} may fail when these moments do not exist. Since the geometry matching objectives are based on the transformed target on the sphere, they do not suffer from this issue. 

Based on the derived objectives, we propose two adaptive versions of SCS and apply them in numerical experiments. Our experiments demonstrate, especially for the adaptive strategy based on moment matching, their potential improvements over the reverse KL divergence tuning of \textcite{grazzi2026subcauchysamplingescapingdark} which we find to be sensitive to the choice of observer latitude. Our experiments also demonstrate that geometry matching is useful beyond the setting in which it was derived. In this paper, we always use a ``neutral'' start for the projection parameters when applying the adaptive algorithms. An interesting alternative that could speed up early adaptation is to initialize the projection parameters using the reverse KL objective instead. 

We also close a gap in the literature on adaptive MCMC central limit theorems for general square-integrable test functions when the underlying transition kernels satisfy a global simultaneous minorization condition as is the case for SCS. Other recent MCMC methods based on state space compactification also satisfy global minorization conditions \parencite{yang2024stereographic, bell2026adaptivestereographicmcmc, brešar2026diffeomorphicmarkovchainmonte}, and we therefore expect the usefulness of our central limit theorem to extend beyond the setting of this paper.

\section*{Acknowledgments}
The research of AW, SA, and JY is supported by the Independent Research Fund Denmark (DFF) through the Sapere Aude Starting Grant (5251-00032B). GOR was supported by PINCODE (EP/X028119/1), EP/V009478/1 and by the UKRI grant, OCEAN, EP/Y014650/1.

\printbibliography

\clearpage
\appendix

\section{Implementation Details for the Numerical Experiments}\label{sec-implementation-details}
In this section, we describe the settings used for the numerical experiments in Section~\ref{section-numerical-experiments}. Code for replicating the experiments is available at \url{https://github.com/AsgerWP/GeometryMatching}.

\begin{itemize}
    \item\textbf{Dark-side proposals:} Handled via the stepping-out mechanism as in \cite{grazzi2026subcauchysamplingescapingdark}.
    \item\textbf{Initialization:} Projection parameters $\mu=h_o=0$, $L=I_d$, $R=d^{1/2}(\ell_o-1)/\ell_o$, and $\ell_o=1.1$ (unless otherwise specified); step-size $h=1/d$.
   \item\textbf{Optimization:} Parameters of the initialized methods are optimized with Adam using learning rate $0.001$ and gradients clipped to norm at most $10$ (except for the reverse KL method with latitude $1.7$ in the logistic horseshoe experiment, where optimization stalled at $0.001$ and $0.01$ is used instead). Each run uses 50,000 fitting samples (processed in batches of size 1024 drawn with replacement) and 10,000 validation samples. Optimization stops after 10,000 iterations or 100 consecutive iterations without improvement in validation loss, with the best iteration restored.
   \item\textbf{Adaptation:} Block lengths follow $n_k=\lceil n_0 \cdot 1.001^{k-1} \rceil$, with $n_0=250$ for moment matching and $n_0=100$ for the KL-based method and step-size-only methods. Adaptation of the projection parameters is delayed for 10,000 transitions, during which only the step-size is adapted with fixed block length $n_0$. The adaptation parameters are set to $\gamma_h=1$, $\gamma_{\text{KL}}=0.01$, $\gamma_\mu=\gamma_R=0.1$, and $\gamma_{h_o}=\gamma_{\ell_o}=\gamma_L=0.01$, with $\varepsilon_o = 10^{-6}$ for observer adaptation. The step-size is constrained to $[10^{-6}, 100]$, and gradients for the forward-KL-based method are clipped to norm at most $10$.
    \item\textbf{NUTS:} Ten chains with 4,000 warm-up iterations and 25,000 retained draws, pooled to provide samples for the logistic regression experiment.
    \item\textbf{Logistic regression experiment:} The experiment model is
    $$
    Y_i \mid U_i, \beta \sim \text{Bernoulli}\del{\frac{1}{1+\exp(-U_i^\top \beta)}}
    $$
    independently across the $n=50$ observations. The prior is, with $j=1, \dots, 20$, 
    \begin{align*}
    \beta_j\mid\lambda_j,\tau
    &\sim N(0,\tau^2\lambda_j^2), \\
    \lambda_j&\overset{\mathrm{iid}}{\sim}\text{Cauchy}^{+}(0,1),\\
    \tau&\sim\text{Cauchy}^{+}(0,1),
    \end{align*}
    where $\text{Cauchy}^{+}$ denotes the half-Cauchy distribution. The experiment follows \textcite{grazzi2026subcauchysamplingescapingdark} and samples a reparameterization of the parameters, 
    $$
    z_j=\frac{\beta_j}{\tau\lambda_j},\qquad
    \ell_j=\log\lambda_j,\qquad
    g=\log\tau.
    $$
    The experiment outcome metrics are computed in terms of the reparameterized parameters.  
\end{itemize}

\subsection{Settings for Appendix~\ref{section-sphere-vs-ball-geometry}}
The experiments in Appendix~\ref{section-sphere-vs-ball-geometry} use the same settings as those in the main text, unless specified below. 

\begin{itemize}
   \item\textbf{Optimization:} Parameters are optimized once and reused across all 20 chains, using 100,000 fitting samples (in batches of size 4096) and 20,000 validation samples drawn from the target distributions. Optimization stops after 20,000 iterations or 300 consecutive iterations without improvement in validation loss. SCS and DCS share the fitting and validation samples and batch sequence, and the two DCS methods use the same projection parameters.
  \item\textbf{Optimized parameters:} All projection parameters (including $\beta$ for DCS) are tuned, except the SCS shape matrix, which is fixed at $L=I_d$ for a fair comparison. DCS has location and radius parameters but no shape matrix; although one could in principle be added to its projection, we do not pursue this here.
    \item\textbf{Sampling initialization:} Initial states are drawn from the target distributions and shared across all three methods.
   \item\textbf{DCS initialization:} $\beta=1$, $R=\sqrt{d}$, and location and Möbius parameters set to $0$.
   \item\textbf{step-size:} Tuned for all methods to target 23.4\% acceptance using 10,000 i.i.d.\ samples from each target (shared across SCS and both DCS methods); for any candidate step-size, a proposal is generated from each sample and the resulting acceptance probabilities are averaged. Starting from $[a_0, b_0] = [10^{-6}, 10^2]$, the step-size is set to $h=a_0$ if the mean acceptance probability at $a_0$ is below 23.4\%, and to $h=b_0$ if it exceeds 23.4\% at $b_0$. Otherwise, 20 steps of geometric bisection are performed: for $k=0,\dots,19$, the mean acceptance probability is evaluated at $c_k=\sqrt{a_k b_k}$, setting $(a_{k+1},b_{k+1})=(a_k,c_k)$ if it is below 23.4\% and $(c_k,b_k)$ otherwise; the final step-size is $h=\sqrt{a_{20}b_{20}}$.
\end{itemize}

The outcome metrics are computed as follows.

\begin{itemize}
    \item\textbf{Probability-scale ESJD:} We transform each coordinate of the generated samples by its marginal distribution function. Then we calculate ESJD for the transformed samples.
    \item \textbf{Coordinate CDF RMSE:} We calculate, for each chain,
    $$
    \frac{1}{3d} \sum_{i=1}^d \sum_{p\in\{0.05,0.5,0.95\}} (\hat F_i(q_{p,i})-p)^2
    $$
    where $\hat F_i$ is the empirical CDF and $q_{p,i}$ is the $p$-quantile for the $i$th coordinate. We then average over chains and take the square root.
    \item \textbf{Norm CDF RMSE:} We calculate, for each chain,
    $$
    \frac{1}{3} \sum_{p\in\{0.05,0.5,0.95\}} (\hat F(q_p)-p)^2,
    $$
    where $\hat F$ is the empirical CDF of the sample norms and $q_p$ is the $p$-quantile of the target norm. We then average over chains and take the square root. The true quantiles are estimated using $10^6$ i.i.d.\ draws from the target distribution. 
\end{itemize}

\section{Comparison of Sphere and Ball Geometry for MCMC}\label{section-sphere-vs-ball-geometry}
Recently, \textcite{brešar2026diffeomorphicmarkovchainmonte} introduced the diffeomorphic contraction sampler. It is similar to stereographic MCMC, but uses a radial contraction to map $\RR^d$ into a unit ball instead of projecting it onto a sphere. \textcite{brešar2026diffeomorphicmarkovchainmonte} find that this improves the ergodicity properties of their algorithm. In particular, while SCS is uniformly ergodic for targets satisfying 
$$
\sup_{x\in\RR^d} \pi(x)\|x\|_2^{d+1} < \infty,
$$
the parameters of the diffeomorphic contraction sampler can, for any $\beta>0$, be chosen such that it is uniformly ergodic when
$$
\sup_{x\in\RR^d} \pi(x)\|x\|_2^{d+\beta} < \infty.
$$
Thus, the diffeomorphic contraction sampler improves the exponent in the tail-decay condition from $d+1$ to $d+\beta$ with $\beta>0$. However, one can get the same uniform ergodicity by composition of either stereographic or sub-Cauchy projection with another map. For instance, let $g:\RR^d\to\RR^d$ be defined by $g(x)=\frac{\log(1+\|x\|_2)}{\|x\|_2} x$ for $x\neq 0$ and $g(x) = 0$ for $x=0$. Then, if $\pi(x) = O(\|x\|_2^{-(d+\beta)})$ for some $\beta>0$ and $\tilde \pi$ is the pushforward of $\pi$ under $g$, 
$$
\widetilde\pi(y)
=\pi\left(\frac{e^{\|y\|_2}-1}{{\|y\|_2}}y\right)
e^{\|y\|_2}\left(\frac{e^{\|y\|_2}-1}{{\|y\|_2}}\right)^{d-1} = O(e^{-\beta\|y\|_2}).
$$
In particular, both SCS and DCS are uniformly ergodic for $\tilde\pi$. However, as mentioned in the introduction, the appeal of SPS and SCS goes beyond their ergodicity properties, as the geometry of the sphere is highly favorable for MCMC in high dimensions.

To understand the differences between spherical and ball geometry for MCMC, we can consider an RWM algorithm on the sphere and in the ball. In high dimension, the surface area of a sphere concentrates around the equator. At the equator, there are $d-1$ directions along the equator and $1$ direction toward the north pole. For this reason, a random-walk proposal will remain close to the equator when projected onto the sphere even if the step-size is large. In contrast, the volume of a hyperball concentrates near its boundary. At the boundary, there are $d-1$ directions that are tangential to the boundary and $1$ direction toward the center. For this reason, a random-walk proposal will be close to tangential to the boundary. For larger step-sizes, this will make the proposal leave the ball. 

\begin{figure}
    \centering
    \includegraphics[width=0.7\linewidth]{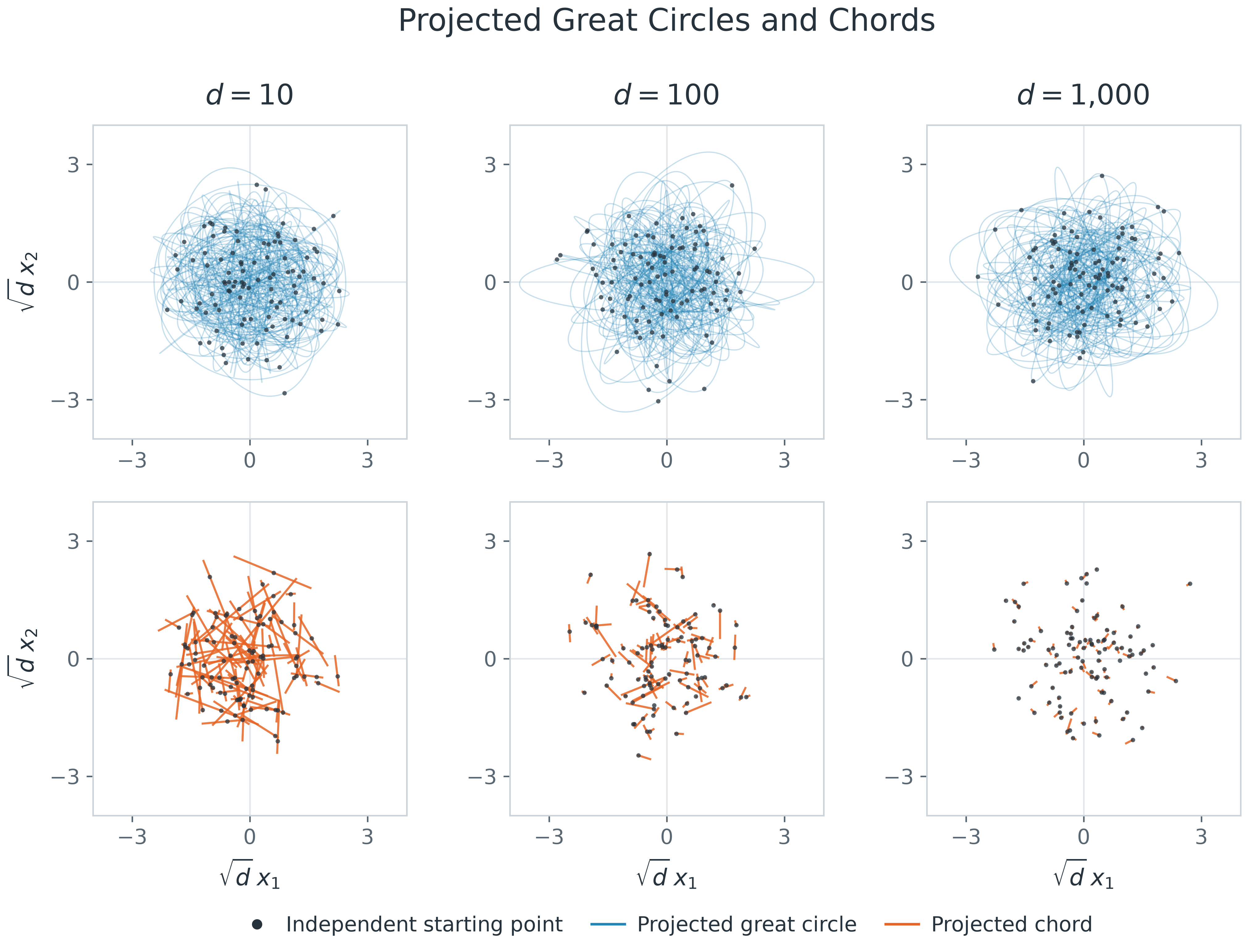}
    \caption{Projected great circles and chords in varying dimension. 100 independent uniformly distributed points are sampled on the unit sphere and in the unit ball. At each spherical point, a random direction in the tangent space defining a great circle is sampled. At each ball point, a random direction defining a chord is sampled. The plot shows the points, the great circles, and the chords projected onto the first two coordinates.}
    \label{fig:slices}
\end{figure}

The difference between the sphere and the ball extends to other MCMC than RWM. Slice sampling on the sphere can be implemented by drawing a random direction in the tangent space and performing a one-dimensional slice sampling update on the great circle determined by the current state and the direction \parencite{JMLR:v26:23-1158}.  Slice sampling in the ball can be implemented by drawing a random direction and performing a one-dimensional slice sampling update on the chord determined by the current state and the direction \parencite{chord_slice_1984}. In high dimension, from the equator, the great circle will roughly follow the equator, while, at the boundary of the ball, the chord will be nearly tangential to the boundary, making it very short. The effect of this is illustrated in Figure~\ref{fig:slices}. 

In both of the described cases, the geometric comparison of the sphere and ball suggests that, in high dimension, transforming a target distribution to make it close to uniform on the sphere is more desirable than making it close to uniform in the ball.

\subsection{Numerical Demonstration of Geometry Differences}
We also compare sampling in the ball and sampling on the sphere in a numerical experiment. We compare the diffeomorphic contraction sampler (DCS) with random-walk proposals and with ball-walk proposals to SCS. We also compare to i.i.d.\ sampling. For this, we use the skewed multivariate $t$-distribution and the product of skewed $t$-distributions from Section~\ref{section-numerical-experiments}. We consider varying degrees of freedom $\nu\in\{0.5, 1, 3, 10, 100\}$ and dimensions $d\in\{50, 100,200\}$. For the skewed multivariate $t$-distribution, we set $\Omega=I_d$. The aim of the experiment is to show the difference between ball and sphere geometry for high-dimensional MCMC when the projection parameters are chosen to make the target distribution as close to uniform as possible (measured by forward KL divergence) in the ball and on the sphere, respectively. For each target configuration, we tune the projection parameters by minimizing forward KL divergence. The step-size is tuned aiming at a 23.4\% acceptance rate. For the step-size tuning, the smallest and largest values we consider are $10^{-6}$ and $10^2$. After parameter tuning, we run 20 chains for each method for 100,000 steps. The starting positions for the chains are drawn from the target distributions and the same for all three methods. The metrics we consider are probability scale ESJD and cumulative distribution function (CDF) errors for both individual coordinates and the norm of the samples at the 5th, 50th, and 95th percentiles. Further details on experiment settings and how the metrics are calculated are given in Appendix~\ref{sec-implementation-details}. 

\begin{figure}
    \centering
    \includegraphics[width=0.7\linewidth]{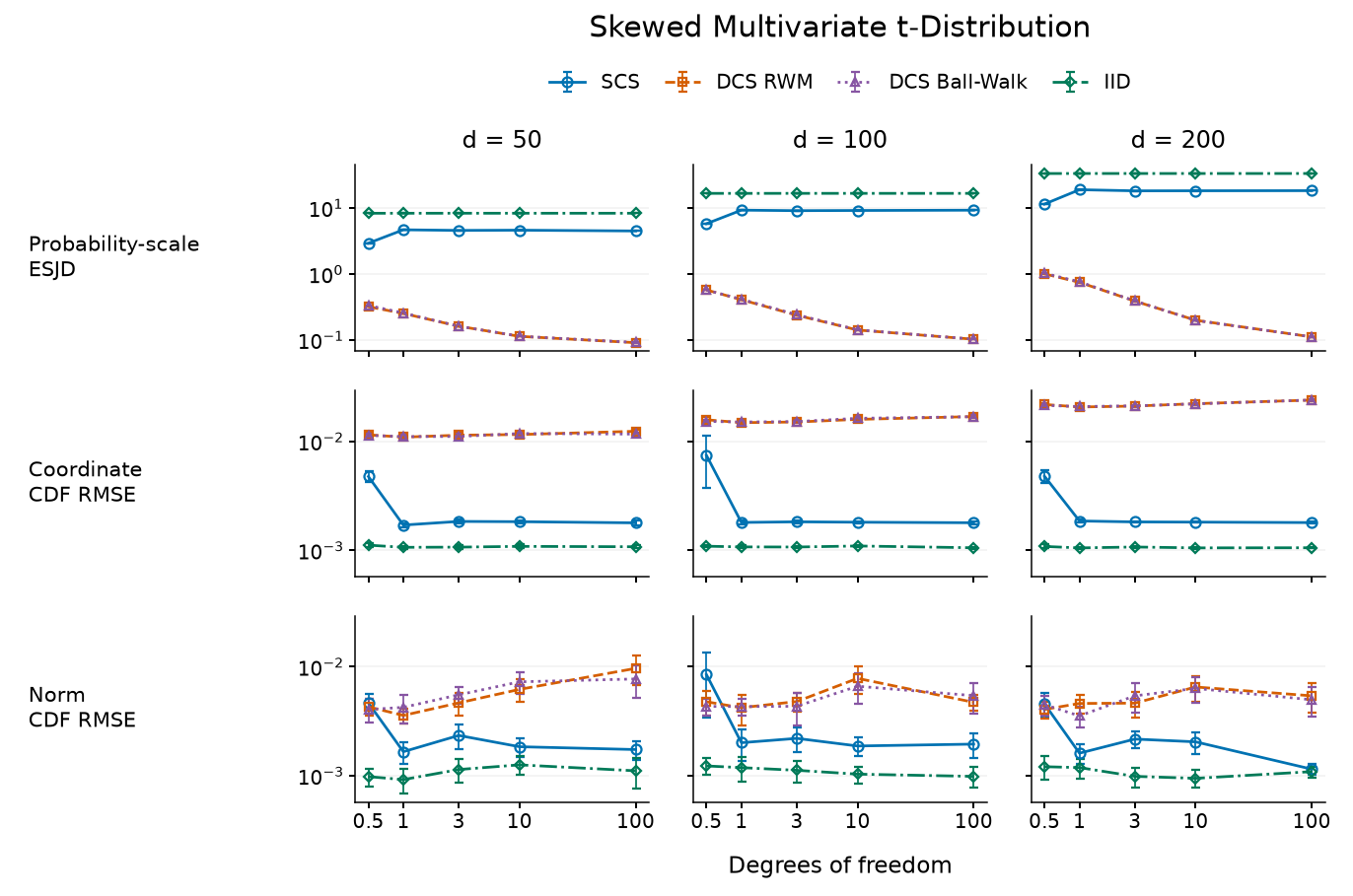}
    \caption{Probability scale mean squared jumping distance and CDF root-mean-squared error for DCS and SCS in varying dimension and with varying target degrees of freedom. Results are averaged over 20 chains. Error bars are Gaussian standard-error intervals ($\text{estimate}\pm 1.96 \text{ SE}$ with standard errors computed using the delta method for RMSE).}
    \label{fig:scs-v-dcs_mult_t}
\end{figure}

The skewed multivariate $t$-distribution is derived from a spherical distribution. This allows the sub-Cauchy projection to match the geometry of the transformed target to the sphere particularly well, leading to SCS selecting the maximum step-size of $10^2$ in all settings and, even with step-size $10^2$, having acceptance rates around 50\%. This is reflected in Figure~\ref{fig:scs-v-dcs_mult_t} where we show the results for the skewed multivariate $t$-distribution experiment. We see that SCS takes much larger probability-scale steps and has smaller CDF errors than DCS, except for the norm CDF error with $\nu=0.5$. With regard to CDF error for the individual coordinates, we can see the gap between SCS and DCS increasing with the dimension. We also note that SCS seems to have much worse performance with $\nu=0.5$ than with $\nu\geq 1$.

\begin{figure}
    \centering
    \includegraphics[width=0.7\linewidth]{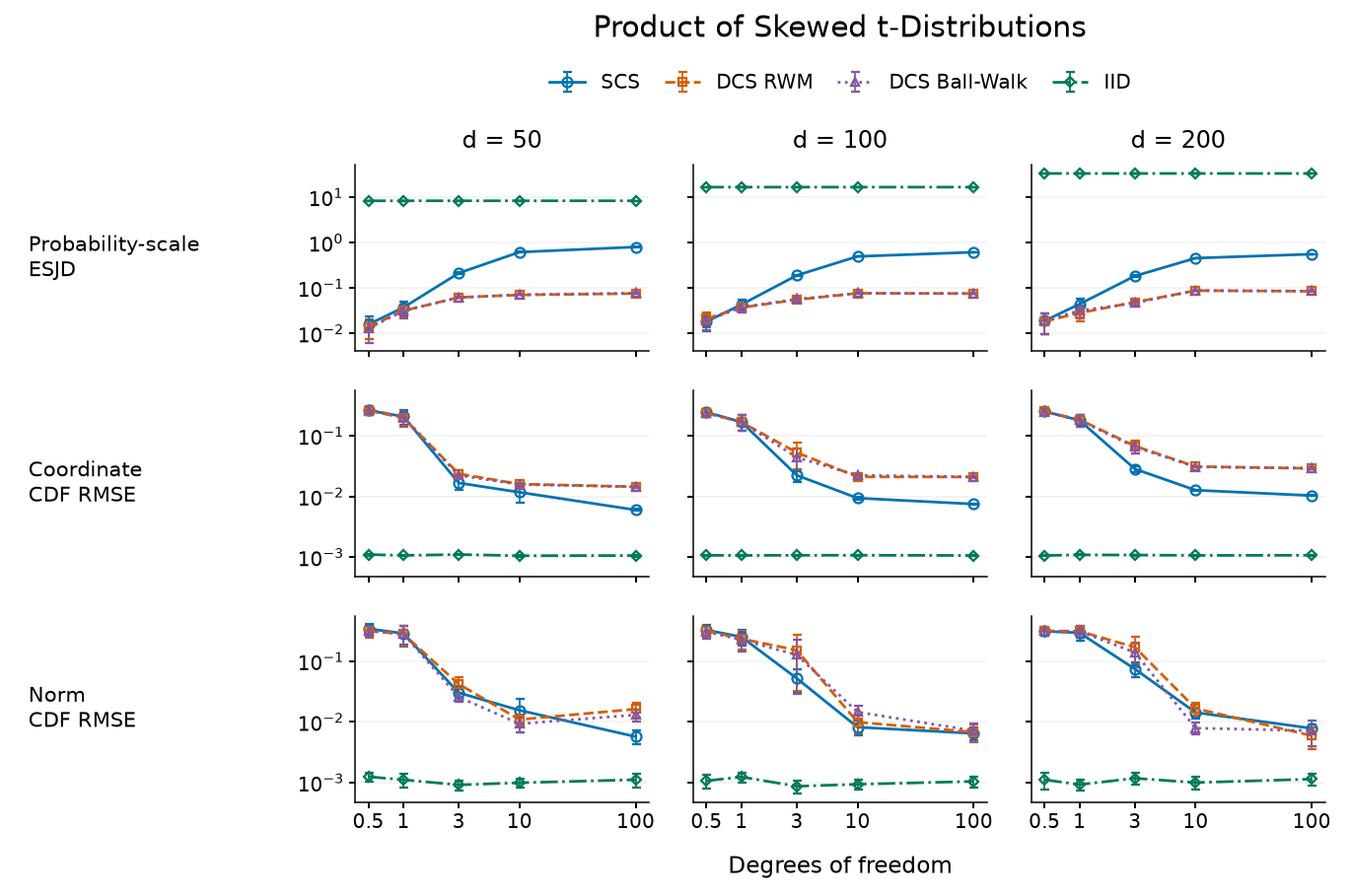}
    \caption{Probability scale mean squared jumping distance and CDF root-mean-squared error for DCS and SCS in varying dimension and with varying target degrees of freedom. Results are averaged over 20 chains. Error bars are Gaussian standard-error intervals ($\text{estimate}\pm 1.96 \text{ SE}$ with standard errors computed using the delta method for RMSE).}
    \label{fig:scs-v-dcs_prod_t}
\end{figure}

We show the results of the experiment with the product of skewed $t$-distributions in Figure~\ref{fig:scs-v-dcs_prod_t}. With $\nu\in\{3, 10, 100\}$, SCS and the DCS methods have similar norm CDF errors, but SCS has larger ESJD and smaller coordinate CDF errors. With regard to the coordinate CDF errors, we again see that the gap between SCS and the DCS methods increases with dimension. With $\nu\in\{0.5, 1\}$ all methods performed poorly with small ESJD and large distribution errors and had chains that failed to move from their starting position. Of the starting positions where at least one method failed to accept any proposals, 90\% had no accepted proposals for all three methods.

The numerical experiments in this section, particularly those with the skewed multivariate $t$-distribution, support the geometric arguments comparing sampling in the ball to sampling on the sphere. They also suggest that the differences between SCS and DCS are more pronounced when considering individual coordinates rather than radial quantities.

\section{Proofs of Main Results}\label{appendix-proofs}
\subsection{Proofs for Section \ref{section-scs-background}}

\begin{proof}[Proof of Proposition \ref{proposition-scs-jacobian}]
    With $L=I_d$, \textcite[Proposition 1]{grazzi2026subcauchysamplingescapingdark} gives the following expression for the Jacobian, for $z\in C_{\ell_o}^d$ with $x = \mathrm{SCP}_\theta(z)$,
    $$
        J_\theta(z) = R^d \frac{M\|\tilde x- h_o\|_2^2 + (\tilde x - h_o)^\top h_o + \ell_o - \ell_o^2(1-M)}{M^d\ell_o}, 
    $$
    where $\tilde x = (x-\mu)/R$. From the inverse sub-Cauchy projection, we have 
    $$
        \tilde x - h_o = \frac{h_z - h_o}{M}, \qquad 1-M = \frac{\ell_z}{\ell_o}, \qquad M = \frac{\ell_o-\ell_z}{\ell_o}. 
    $$
    Hence,
    \begin{align*}
        J_\theta(z) 
        &= R^d \frac{M^2 \|\tilde x- h_o\|_2^2 + M(\tilde x - h_o)^\top h_o + M \ell_o - M\ell_o\ell_z}{M^{d+1}\ell_o} \\
        &= R^d \frac{\|h_z- h_o\|_2^2 + (h_z - h_o)^\top h_o + (\ell_o-\ell_z) - (\ell_o-\ell_z)\ell_z}{M^{d+1}\ell_o} \\
        &= R^d \frac{(h_z - h_o)^\top h_z - (\ell_z-\ell_o) + (\ell_z-\ell_o)\ell_z}{M^{d+1}\ell_o} \\
        &= R^d \frac{(z - o)^\top (z - e_{d+1})}{M^{d+1}\ell_o}.
    \end{align*}
    Using $(z - e_{d+1})^\top (z - e_{d+1}) = 1$, we get 
    $$
        J_\theta(z) = R^d \frac{1-(z-e_{d+1})^\top (o-e_{d+1})}{M^{d+1}\ell_o} = R^d\ell_o^d \frac{1-(z-e_{d+1})^\top (o-e_{d+1})}{(\ell_o-\ell_z)^{d+1}}.
    $$

    For general $L\in\RR^{d\times d}$ with $\det(L)=1$, the formula for the Jacobian is the same due to the $\det(L)=1$ constraint. 
\end{proof}

\subsection{Proofs for Section \ref{section-optimal-scaling}}

\begin{lemma}[Deterministic Relations for the Sub-Cauchy projection]\label{deterministic-geometry}
    Recall the notation of Definition~\ref{def-scp}. Let $x\in\RR^d$, $z=\mathrm{SCP}^{-1}_\theta(x)$ and define $\bar x = \frac{1}{d}\sum_{i=1}^d x_i$. Under Assumption~\ref{assumption-parameters}, the following are true. 
\begin{enumerate}[label=(\roman*)]
        \item\label{first-claim}
        $$
        \tilde x^\top h_o=\frac{c_{h_o}}{\lambda c_L}(\bar x - c_\mu),\qquad \| \tilde x \|_2^2 = \frac{\|x-\bar x \mathbf{1}\|_2^2}{d\lambda^2} + \frac{(\bar x - c_\mu)^2}{\lambda^2 c_L^2}. 
        $$
        In particular, for any fixed $\tilde m\in\RR$, $M$ depends on $x$ only through $\bar x$ and $d^{-1}\|x-\tilde m\mathbf{1}\|_2^2$. 
        \item\label{sphere-identity}
        $$d^{-1/2}\sum_{i=1}^d h_{z,i} = \frac{M(\bar x - c_\mu)}{\lambda c_L}+(1-M)c_{h_o}$$
        and
        $$\frac{M^2}{d\lambda^2}\|x-\bar x\mathbf{1}\|_2^2 + \del{\frac{M(\bar x-c_\mu)}{\lambda c_L}+(1-M)c_{h_o}}^2+(\ell_z -1)^2=1.$$      

        \item\label{jacobian-identity}
        $$
            J_\theta(z) = \frac{R^d}{\ell_o M^{d+1}}(1-(z-e_{d+1})^\top(o-e_{d+1})). 
        $$
        Furthermore, $1-\|o-e_{d+1}\|_2 \leq 1-(z-e_{d+1})^\top(o-e_{d+1})\leq 1 + \|o-e_{d+1}\|_2$. 

        \item\label{M-bounds}
        $$
        0<M\leq 1 
        $$
        and there exists $0<C,\tilde C<\infty$, both not depending on $x$ and $d$, such that 
        $$
        1 \leq M^{-1}\leq C (1+\|\tilde x\|_2) \leq \tilde C (1+d^{-1/2}\|x-\mu\|_2). 
        $$
    \end{enumerate}
\end{lemma}
\begin{proof}
\textcolor{white}{.}

    Proof of \ref{first-claim}: 
    $(RL)^{-1}$ has eigenvalue $\frac{1}{\sqrt{d}\lambda c_L}$ in the $\mathbf{1}$ direction and is symmetric. Thus, 
    $$
    \tilde x^\top h_o = ((RL)^{-1}(x-\mu))^\top h_o = (x-\mu)^\top \frac{c_{h_o}}{\lambda d c_L} \mathbf{1} = \frac{c_{h_o}}{\lambda c_L}(\bar x - c_\mu). 
    $$
    Furthermore, $(RL)^{-1}$ has eigenvalue $\frac{1}{\sqrt{d}\lambda}$ in all directions orthogonal to $\mathbf{1}$ so
    \begin{equation}\label{eq-tilde-x-decomp}
    \tilde x = (LR)^{-1}(x-\bar x\mathbf{1} + \bar x\mathbf{1} - \mu) = \frac{1}{\sqrt{d}\lambda}(x-\bar x\mathbf{1}) + \frac{1}{\sqrt{d}\lambda c_L}(\bar x\mathbf{1} -\mu).
    \end{equation}
    Thus, since $x - \bar x\mathbf{1}$ is orthogonal to $\mathbf{1}$, 
    $$
    \| \tilde x \|_2^2 = \frac{\|x-\bar x \mathbf{1}\|_2^2}{d\lambda^2} + \frac{(\bar x - c_\mu)^2}{\lambda^2 c_L^2}.
    $$
    For the final claim, we note that $M$ depends on $x$ through $\tilde x^\top h_o$ and $\|\tilde x\|_2^2$. Since, 
    $$
    \|x-\tilde m\mathbf{1}\|_2^2 = \|x-\bar x \mathbf{1}\|_2^2 + \|\bar x\mathbf{1}-\tilde m\mathbf{1}\|_2^2
    $$
    the claim follows from the established relations.

    Proof of \ref{sphere-identity}: 
    Using $h_z = M \tilde x + (1-M) h_o$ and \eqref{eq-tilde-x-decomp} we immediately get the first equation. Using $h_z = M \tilde x + (1-M) h_o$, \eqref{eq-tilde-x-decomp}, and that $x - \bar x\mathbf{1}$ is orthogonal to $\mathbf{1}$, the second equation follows from the sphere constraint $\|z-e_{d+1}\|_2^2 = 1$.  

    Proof of \ref{jacobian-identity}: The first claim follows directly from the relation $\ell_z = (1-M)\ell_o$ and Proposition~\ref{proposition-scs-jacobian}. The second claim follows from the Cauchy-Schwarz inequality applied to $(z-e_{d+1})^\top(o-e_{d+1})$. 

    Proof of \ref{M-bounds}: Since $0 \leq \ell_z < \ell_o \leq 2$, the first claim follows from $\ell_z = (1-M)\ell_o$. From the inverse sub-Cauchy projection, we have 
    $$
    z-e_{d+1} = o-e_{d+1} + M \begin{pmatrix}
        \tilde x - h_o \\ -\ell_o 
    \end{pmatrix}.
    $$
    Using the sphere constraint, 
    $$
    1 = \left \| o-e_{d+1} + M \begin{pmatrix}
        \tilde x - h_o \\ -\ell_o
    \end{pmatrix} \right\|_2 \leq \|o-e_{d+1}\|_2 + M \sqrt{\|\tilde x - h_o\|_2^2 + \ell_o^2}. 
    $$
    In particular, using the bound $\sqrt{a^2+b^2}\leq |a|+|b|$ for $a,b\in\RR$, the triangle inequality again, and the fact that $0<M\leq 1$,
    $$
    1 \leq \frac{1}{M}
    \leq \frac{\sqrt{\|\tilde x - h_o\|_2^2 + \ell_o^2}}{1-\|o-e_{d+1} \|_2} 
    \leq \frac{ \|\tilde x\|_2 + \|h_o\|_2 + \ell_o}{1-\|o-e_{d+1} \|_2}
    =\frac{\|\tilde x\|_2 + |c_{h_o}| + \ell_o}{1-\|o-e_{d+1} \|_2}.
    $$
    Hence, there is $0<C<\infty$ such that $1 \leq M^{-1}\leq C (1+\|\tilde x\|_2)$. Finally, 
    $$
    \|\tilde x\|_2 = \|(RL)^{-1} (x-\mu) \|_2 \leq \|(RL)^{-1}\|_\text{op} \|(x-\mu)\|_2.
    $$
    Using the eigenvalues of $(RL)^{-1}$, we have $\|(RL)^{-1}\|_\text{op}\leq d^{-1/2} C'$ for some $0<C'<\infty$ from which the result follows.  
\end{proof}

\begin{lemma}\label{lemma-m-convergence}
    Recall the notation of Definition~\ref{def-scp} and the definitions of $M_\infty$ and $\ell_\infty$. Under Assumptions~\ref{assumption-optimal-scaling-density}~and~\ref{assumption-parameters}, with $X\sim\pi$ and $Z=\mathrm{SCP}_\theta^{-1}(X)$, the following are true. 
\begin{enumerate}[label=(\roman*)]
        \item\label{m-convergence} Write $M(x)$ for the quantity $M$ defined in \eqref{equation-M}. Then, as $d\to\infty$, almost surely,
        $$
        M(X) \to M_\infty,\qquad \ell_Z \to \ell_\infty,
        $$
        and $\EE{\log M(X)}\to\log M_\infty$. 
        \item\label{horizontal-limit}
        For any fixed $j\geq1$, as $d\to\infty$,
        $$
        d^{1/2}\EE{h_{Z,j}} \to \frac{M_\infty(m-c_\mu)}{\lambda c_L}+(1-M_\infty) c_{h_o}
        $$
        \item\label{limiting-sphere-identity}
        $$
        \frac{M_\infty^2\sigma^2}{\lambda^2} + \del{\frac{M_\infty(m-c_\mu)}{\lambda c_L}+(1-M_\infty)c_{h_o}}^2+(\ell_\infty-1)^2=1.
        $$
        In particular, $\frac{M_\infty}{\lambda}\leq \frac{1}{\sigma}$ and the following are equivalent
        \begin{enumerate}[label=(\alph*)]
            \item\label{a} $\frac{M_\infty}{\lambda} = \frac{1}{\sigma}$.
            \item\label{b} $\lambda = \sigma\frac{\ell_o-1}{\ell_o} $ and $ c_\mu=m+\frac{\sigma}{\ell_o}c_{h_o}c_L$
            \item\label{c} $\ell_\infty = 1$ and $d^{1/2}\EE{h_{Z,j}} \to 0$ for any fixed $j\geq 1$. 
        \end{enumerate}
    \end{enumerate}
\end{lemma}
\begin{proof}
\textcolor{white}{.}

Proof of \ref{m-convergence}: Let $\bar X = \frac{1}{d}\sum_{i=1}^d X_i$. By the strong law of large numbers $\bar X \to m$ and $d^{-1} \|X-\bar X \mathbf{1}\|_2^2\to\sigma^2$ almost surely. Then, by Lemma~\ref{deterministic-geometry}~\ref{first-claim}, $M(X) \to M_\infty$ and also $\ell_Z \to \ell_\infty$. By Lemma~\ref{deterministic-geometry}~\ref{M-bounds}, 
$$
0 \leq -\log M(X)\leq \tilde C(1+d^{-1/2}\|X-\mu\|_2).
$$
Thus, 
$$
\EE{(\log M(X) )^2}\leq 2\tilde C^2(1+d^{-1}\EE{\|X-\mu\|_2^2}) \leq 2\tilde C^2(1+\sigma^2+(m-c_\mu)^2)<\infty
$$
and $\log M(X)$ has bounded second moment uniformly in $d$. We conclude that $\log M(X)$ is uniformly integrable which then implies $\EE{\log M(X)}\to\log M_\infty$ since also $\log M(X)\to\log M_\infty$ by continuity. 

Proof of \ref{horizontal-limit}: By Lemma~\ref{deterministic-geometry}~\ref{sphere-identity}, we have 
$$
\EE{\frac{1}{d}\sum_{i=1}^d d^{1/2} h_{Z,i}} = \EE{\frac{M(X)(\bar X-c_\mu)}{\lambda c_L}+(1-M(X))c_{h_o}},
$$
By Cauchy-Schwarz, $\left|\frac{1}{d}\sum_{i=1}^d d^{1/2} h_{Z,i} \right|\leq \|h_Z\|_2\leq 1$. From \ref{m-convergence}, we have $\bar X\to m$ and $M(X)\to M_\infty$ almost surely. Hence, using exchangeability of the coordinates of $h_Z$, we get, by dominated convergence, 
$$
d^{1/2}\EE{h_{Z,j}} = \EE{\frac{1}{d}\sum_{i=1}^d d^{1/2} h_{Z,i}} \to \frac{M_\infty(m-c_\mu)}{\lambda c_L}+(1-M_\infty)c_{h_o}.
$$

Proof of \ref{limiting-sphere-identity}: Since $\bar X \to m$ and $d^{-1} \|X-\bar X \mathbf{1}\|_2^2\to\sigma^2$ almost surely, we get, by taking limits in the second identity of Lemma~\ref{deterministic-geometry}~\ref{sphere-identity},
\begin{equation}\label{eq-sphere-identity-in-lemma.}
\frac{M_\infty^2\sigma^2}{\lambda^2} + \del{\frac{M_\infty(m-c_\mu)}{\lambda c_L}+(1-M_\infty)c_{h_o}}^2+(\ell_\infty-1)^2=1.
\end{equation}
This also implies $\frac{M_\infty^2\sigma^2}{\lambda^2}\leq 1$ and thus $\frac{M_\infty}{\lambda}\leq \frac{1}{\sigma}$. By \ref{horizontal-limit}, both \ref{a} and \ref{c} are equivalent to the last two squares in \eqref{eq-sphere-identity-in-lemma.} vanishing and are thus equivalent. Thus, using $\ell_\infty=(1-M_\infty)\ell_o$, \ref{a} implies
\begin{align*}
    \frac{m-c_\mu}{\sigma c_L}+\left(1-\frac{\lambda}{\sigma}\right)c_{h_o} &= 0.\\
    \left(1 - \frac{\lambda}{\sigma}\right) \ell_o - 1 &= 0 
\end{align*}
which is equivalent to \ref{b}. Under \ref{b}, \eqref{eq-sphere-identity-in-lemma.} gives 
$$
\frac{M_\infty^2 \ell_o^2}{(\ell_o-1)^2} + \del{\del{1-M_\infty\frac{\ell_o}{\ell_o-1}}c_{h_o}}^2+((1-M_\infty)\ell_o-1)^2-1=0. 
$$
This is a quadratic equation in $M_\infty$ with positive leading coefficient. Setting $M_\infty=0$ in the LHS above gives $c_{h_o}^2+(\ell_o-1)^2 - 1 = \|o-e_{d+1}\|_2^2 - 1 < 0$. Hence, the equation has exactly one positive solution which is $M_\infty=\frac{\ell_o-1}{\ell_o}=\frac{\lambda}{\sigma}$ which implies \ref{a}. 
\end{proof}

\begin{lemma}\label{density-lemma}
    Under Assumption~\ref{assumption-optimal-scaling-density},
    \begin{align*}
        \int ((\log f)'(x))^4 f(x) \dx &< \infty, \\
        \int  |\log f(x)|  f(x) \dx &< \infty, \\
        \int (\log f)'(x) f(x) \dx &= 0, \\
        \int x (\log f)'(x) f(x) \dx &= -1, \\
        \int (\log f)''(x) f(x) \dx &= -\mathcal{I}, \\
        \mathcal{I}\sigma^2 &\geq 1,
    \end{align*}
    where the final inequality is an equality if and only if $f$ is a Gaussian density. 
\end{lemma}
\begin{proof}
    By Taylor's theorem, we have, for any $x\in\RR$, that there is $x^*_1, x^*_2$ between $0$ and $x$ such that 
    \begin{align*}
    (\log f)'(x) &= (\log f)'(0) + (\log f)''(x^*_1) x, \\ \qquad (\log f)(x) &= (\log f)(0) + (\log f)'(0)x + \frac{1}{2} (\log f)''(x^*_2) x^2. 
    \end{align*}
    Using that $(\log f)''$ is bounded by assumption, there is $0<C<\infty$ such that 
    $$
    |(\log f)'(x)|\leq C(1+|x|), \qquad |\log f(x)|\leq C(1+x^2). 
    $$
    The fourth moment assumption thus gives 
    $$
    \int ((\log f)'(x))^4 f(x) \dx<\infty, \qquad \int  |\log f(x)|  f(x) \dx < \infty.
    $$

    We have
    \begin{align*}
    &\int |f'(x)| \dx = \int |(\log f)'(x)| f(x) \dx \leq \int C(1+|x|) f(x) \dx < \infty, \\
    &\int |(x f(x))'| \dx = \int |f(x) + xf'(x)|  \dx  \leq \int f(x) + |x| C (1+|x|) f(x) \dx <\infty, \\
    &\int |f''(x)| \dx = \int |(\log f)''(x) + ((\log f)'(x))^2| f(x) \dx \leq \int \left(|(\log f)''(x)| + C^2(1+|x|)^2\right) f(x)\dx < \infty.
    \end{align*}
    The first of the above bounds implies that $f(x) = f(0) + \int_0^x f'(t) \, dt$ has limits as $x\to\pm\infty$ and, since $\int f(x) \dx <\infty$, the limits must be $0$. Since also $\int |f'(x)| \dx<\infty$ and $\int |x|f(x)\dx<\infty$, we can similarly argue that $xf(x)\to 0$ and $f'(x)\to 0$ as $x\to\pm\infty$. Using integration by parts, we thus get 
    \begin{align*}
    \int (\log f)'(x) f(x) \dx &=  \int f'(x) \dx = \left[f(x)\right]_{-\infty}^\infty = 0, \\
    \int x (\log f)'(x) f(x) \dx &= \int x f'(x) \dx = \left[x f(x) \right]_{-\infty}^\infty - \int f(x) \dx = -1, \\
    \int (\log f)''(x) f(x) \dx &= \int f''(x) \dx - \int ((\log f)'(x))^2 f(x) \dx = \left[f'(x) \right]_{-\infty}^\infty - \mathcal{I} = -\mathcal{I}.
    \end{align*}

    Remark 5.3 of \textcite{yang2024stereographic} gives $\mathcal{I}\sigma^2 \geq 1$ with equality if and only if $f$ is Gaussian. 
\end{proof}

\begin{lemma}\label{empirical-moments-convergence}
    Under Assumption~\ref{assumption-optimal-scaling-density}, let $X\sim\pi$. Define $(Y,\xi)$ by $Y_i = \frac{X_i-m}{\sigma}$ and $\xi_i = Y_i^2 - 1$ and set $\bar Y = \frac{1}{d}\sum_{i=1}^d Y_i$ and $\bar\xi = \frac{1}{d} \sum_{i=1}^d \xi_i$. Then, as $d\to\infty$,
    $$
    \sqrt{d}
    \begin{pmatrix}
        \bar Y\\\bar \xi 
    \end{pmatrix}
    \stackrel{D}{\to}\mathcal{N}\del{0, \begin{pmatrix}
        1 & s \\ s & k -1
    \end{pmatrix}},\quad 
    \begin{pmatrix}
        \bar Y\\\bar \xi 
    \end{pmatrix} \stackrel{a.s.}{\to} 0. 
    $$
    Furthermore, $d(\bar Y^2 + \bar\xi^2)$ is uniformly integrable in $d$, and, for any fixed $c\in\RR$, it holds for all $K>\sigma^2 + (m-c)^2$ that, as $d\to\infty$,
    $$
    \EE{\|X-c\mathbf{1}\|_2^2 \mathbbm{1}_{\{\|X-c\mathbf{1}\|_2^2>Kd\}}}\to 0. 
    $$
\end{lemma}
\begin{proof}
    That 
    $$
    \sqrt{d}
    \begin{pmatrix}
        \bar Y\\\bar \xi 
    \end{pmatrix}
    \stackrel{D}{\to}\mathcal{N}\del{
    \begin{pmatrix}
        0\\0
    \end{pmatrix}
    ,
    \begin{pmatrix}
        1 & s \\ s & k -1
    \end{pmatrix}},\quad 
    \begin{pmatrix}
        \bar Y\\\bar \xi 
    \end{pmatrix} \stackrel{a.s.}{\to} 0
    $$
    follows from the multivariate CLT and the strong law of large numbers by the fourth moment assumption.  
    
    By the continuous mapping theorem, we also have $d(\bar Y^2+\bar\xi^2)\stackrel{D}{\to} T_1^2 + T_2^2$ where $(T_1, T_2) \sim \mathcal{N}\del{ \begin{pmatrix}
        0\\0
    \end{pmatrix}, \begin{pmatrix}
        1 & s \\ s & k - 1
    \end{pmatrix}}$. Furthermore, $\EE{d(\bar Y^2+\bar\xi^2)}=k=\EE{T_1^2 + T_2^2}$. This implies uniform integrability of $d(\bar Y^2+\bar\xi^2)$ \parencite[Lemma 5.11]{Kallenberg2021}.

    Finally, let
    $$
    W = \frac{\|X-c\mathbf{1}\|_2^2 - d(\sigma^2+(m-c)^2)}{\sqrt{d}}. 
    $$
    We have
    $$
    \|X-c\mathbf{1}\|_2^2 = \|\sigma Y + m\mathbf{1} - c \mathbf{1}\|_2^2 = d(\sigma^2 \bar\xi + 2 \sigma \bar Y(m-c) + \sigma^2 + (m-c)^2).
    $$
    Therefore, 
    $$
    W = \sqrt{d}(\sigma^2\bar\xi + 2\sigma\bar Y(m-c)). 
    $$
    Hence, there is $0<C<\infty$ such that $W^2 \leq C d(\bar Y^2 +\bar \xi^2)$ and we see that $W^2$ is uniformly integrable in $d$. We also have that 
    $$
    \{\|X-c\mathbf{1}\|_2^2>Kd\} = \{W>(K-\sigma^2-(m-c)^2)\sqrt{d}\} = \{W>\delta\sqrt{d}\},
    $$
    where $\delta = (K-\sigma^2-(m-c)^2)>0$. Therefore, on $\{\|X-c\mathbf{1}\|_2^2>Kd\}$, 
    $$
    \|X-c\mathbf{1}\|_2^2 = \sqrt{d}W + d(\sigma^2+(m-c)^2) \leq \del{\frac{1}{\delta} + \frac{\sigma^2+(m-c)^2}{\delta^2}}W^2.
    $$
    With $\tilde C = \frac{1}{\delta} + \frac{\sigma^2+(m-c)^2}{\delta^2}$, we thus get
    $$
    \EE{\|X-c\mathbf{1}\|_2^2 \mathbbm{1}_{\{\|X-c\mathbf{1}\|_2^2>Kd\}}} \leq 
    \EE{\tilde C W^2 \mathbbm{1}_{\{W^2\geq \delta^2 d\}}} \to 0
    $$
    as $d\to\infty$ by uniform integrability of $W^2$. 
\end{proof}

\begin{lemma}[Local Proposal on the Sphere]\label{lemma-loc-prop}
    Recall the notation of Definition~\ref{def-scp}. Under Assumptions~\ref{assumption-optimal-scaling-density},~\ref{assumption-parameters}~and~\ref{assumption-step-size}, fix $\varepsilon\in(0,1)$ and, for $x\in\RR^d$, let $z=\mathrm{SCP}^{-1}_\theta(x)$. Let $$
    \tilde U \sim \mathcal{N}(0,h^2 I_{d+1}), \qquad U = \tilde U - \langle \tilde U, z- e_{d+1}\rangle (z - e_{d+1})$$ and let $\tilde Z=e_{d+1}
    +\dfrac{z-e_{d+1}+U}{\|z-e_{d+1}+U\|_2}$. Let $\hat Z = \tilde Z$ when $\ell_{\tilde Z}<\ell_o$ and $\hat Z=z$ otherwise and let $\hat X = \mathrm{SCP}_\theta(\hat Z)$. 
    
    Write $M(x)$ for the quantity $M$ defined in \eqref{equation-M}. The following hold uniformly over $x\in\RR^d$ with $M(x) \geq \varepsilon$. 
    \begin{enumerate}[label=(\roman*)]
        \item\label{proposal on bright side} Let $E=\left\{\| U \|_2 \leq \frac{\varepsilon\ell_o}{4}\right\}$. Then, $\PP{E^c}=O(d^{-2})$ and, on $E$, $\ell_o - \ell_{\tilde Z}\geq \frac{3}{4}M(x)\ell_o$. In particular, $\tilde Z = \hat Z$ on $E$. 
        \item\label{proposal expansion} 
        $$
        \hat X - x = \frac{RL}{M(x)}\del{U_{1:d} + \frac{\tilde x - h_o}{\ell_o} U_{d+1}  - \frac{dh^2}{2}\frac{(\ell_o-1)\tilde x + h_o}{\ell_o}} + r
        $$
        where $\EE{\| r \|_2^2 \mathbbm{1}_E}=O(d^{-2})$. 
        \item\label{jump-approximation}
        $$
        \EE{\left| \|\hat X - x \|_2^2 - \tau^2 \frac{M_\infty^2}{M(x)^2} \right|\mathbbm{1}_E} = O(d^{-1/2}). 
        $$
        \item\label{latitude-increment} 
        $$
        \EE{\left| \ell_{\hat Z} - \ell_z - U_{d+1} + \frac{dh^2}{2}(\ell_z-1) \right| \mathbbm{1}_E} = O(d^{-3/2}).
        $$
    \end{enumerate}
\end{lemma}
\begin{proof}
    \textcolor{white}{.}

    Proof of \ref{proposal on bright side}: Since $h^{-2} \| U \|_2^2\sim\chi^2_d$, we get, by Markov's inequality,  
    $$
    \PP{E^c} = \PP{(h^{-2} \| U \|_2^2)^2 > h^{-4} \del{\frac{\varepsilon\ell_o}{4}}^4}\leq d(d+2) h^4 \del{\frac{4}{\varepsilon\ell_o}}^4 = O(d^{-2})
    $$
    since $h \asymp d^{-1}$. Let $T = \sqrt{1 + \| U \|_2^2}$. Using $\|z-e_{d+1}+U\|_2 = \sqrt{1 + \| U \|_2^2}=T$, we see that 
    $$
    \tilde Z - z = \frac{U}{T} - (z-e_{d+1})\del{1 -\frac{1}{T}}. 
    $$
    Therefore, using $T^2 = \|U\|_2^2 + 1$ and also $\|U\|_2^2 = (T+1)(T-1)$, 
    $$
    \| \tilde Z - z\|_2^2 = \frac{\|U\|_2^2}{T^2} + 1 - 2 \frac{1}{T}+\frac{1}{T^2} = 2\del{\frac{T-1}{T}}= 2\del{\frac{1}{T(T+1)}} \|U\|_2^2.
    $$
    We see that $\| \tilde Z - z\|_2\leq\|U\|_2$ letting us conclude that, on $E$, 
    $$
    \ell_{\tilde Z} \leq \ell_z + \frac{\varepsilon\ell_o}{4}=(1-M(x))\ell_o + \frac{\varepsilon\ell_o}{4}.
    $$
    Rearranging and using $M(x)\geq \varepsilon$ gives $\ell_o - \ell_{\tilde Z}\geq \frac{3}{4}M(x)\ell_o$. That $\tilde Z = \hat Z$ on $E$ follows directly. 

    Proof of \ref{proposal expansion}: The sub-Cauchy projection can be written as 
    $$
    x = \mu + RL\del{h_o + \frac{h_z-h_o}{M(x)}}.
    $$
    Thus, on $E$, 
    \begin{align*}
    \hat X - x 
    &=RL\del{\frac{h_{\tilde Z}-h_o}{M(\hat X)} - \frac{h_z-h_o}{M(x)}} \\
    &=\frac{RL}{M(\hat X)}\del{h_{\tilde Z}-h_o - \frac{M(\hat X)}{M(x)}(h_z-h_o)} \\ 
    &=\frac{RL}{M(\hat X)}\del{h_{\tilde Z}-h_z + \del{1- \frac{M(\hat X)}{M(x)}}(h_z-h_o)} \\ 
    &=\frac{RL}{M(\hat X)}\del{h_{\tilde Z}-h_z + \del{\frac{M(x)-M(\hat X)}{M(x)}}(h_z-h_o)}.
    \end{align*}
    Using $h_z - h_o = M(x)(\tilde x - h_o)$ and $M(x)-M(\hat X)=\frac{\ell_{\tilde Z}-\ell_z}{\ell_o}$ we get
    \begin{equation}\label{euclidean-increment}
    \hat X - x = \frac{RL}{M(\hat X)}\del{h_{\tilde Z}-h_z + \frac{\tilde x - h_o}{\ell_o}(\ell_{\tilde Z} - \ell_z)}.       \end{equation}
    We now substitute $h_{\tilde Z} = \frac{h_z + U_{1:d}}{T}$ and $\ell_{\tilde Z} = \frac{T + \ell_z - 1 + U_{d+1}}{T}$ to get 
    \begin{align*}
    \hat X - x 
    &= \frac{RL}{TM(\hat X)}\del{h_z(1-T) + U_{1:d} + \frac{\tilde x - h_o}{\ell_o}(T+(1-T)\ell_z - 1 + U_{d+1})} \\ 
    &= \frac{RL}{TM(\hat X)}\del{U_{1:d} + \frac{\tilde x - h_o}{\ell_o}U_{d+1}+h_z(1-T)  - \frac{\tilde x - h_o}{\ell_o}(T-1)(\ell_z-1)} \\ 
    &= \frac{RL}{TM(\hat X)}\del{U_{1:d} + \frac{\tilde x - h_o}{\ell_o}U_{d+1} - (T-1)\del{ \frac{\tilde x - h_o}{\ell_o}(\ell_z-1)+h_z}} \\ 
    &= \frac{RL}{TM(\hat X)}\del{U_{1:d} + \frac{\tilde x - h_o}{\ell_o}U_{d+1} - (T-1) \frac{(\ell_o-1)\tilde x+h_o}{\ell_o}}, 
    \end{align*}
    where, for the last equality, we use $h_z = \frac{\ell_o-\ell_z}{\ell_o}(\tilde x - h_o) + h_o$. To establish the result, we need to bound the error incurred by replacing $TM(\hat X)$ by $M(x)$ and $T-1$ by $\frac{dh^2}{2}$. 

    By \ref{proposal on bright side}, we have $M(\hat X)\geq \frac{3}{4}M(x) \geq \frac{3}{4} \varepsilon$, so from \eqref{euclidean-increment}, we have 
    $$
    \| \hat X-x\|_2 \leq \sqrt{d} C \del{1 + \frac{\|\tilde x-h_o\|_2}{\ell_o}} \|\tilde Z-z\|_2,
    $$
    for some $0<C<\infty$ not depending on $x$ or d, where we use that $\|RL\|_{\text{op}}=O(\sqrt{d})$. Furthermore, $(\tilde x - h_o) = (h_z - h_o)M(x)^{-1}$ so, using the bound on $M(x)$, we get, by enlarging $C$ and using the bound from the proof of \ref{proposal on bright side}, $\| \hat X-x\|_2 \leq \sqrt{d}C\| \tilde Z - z \|_2\leq \sqrt{d} C \|U\|_2$. We now have, using that $\| h^{-1} U\|_2^2\sim\chi^2_d$,  
    $$
    \EE{\| \hat X-x\|_2^4 \mathbbm{1}_E}\leq C^4 d^2 h^4 \EE{\| h^{-1} U\|_2^4} = C^4 d^2 h^4 d(2+d) = O(1)
    $$
    since $h\asymp d^{-1}$. We also have 
    \begin{align*}
     \left|\frac{TM(\hat X)}{M(x)} - 1\right| &= \left|\frac{TM(\hat X)-M(x)}{M(x)}\right|\\ &\leq \varepsilon^{-1}|TM(\hat X)-M(x)| \\
    &= (\ell_o \varepsilon)^{-1}\left|T\ell_o - T - \ell_z + 1 - U_{d+1} - \ell_o + \ell_z\right| \\
    &= (\ell_o \varepsilon)^{-1}\left|(T-1)(\ell_o-1) - U_{d+1} \right|.
    \end{align*}
    Since $T-1=\frac{\|U\|_2^2}{T+1}$, by further enlarging $C$, we thus get 
    \begin{align*}
    \EE{ \left|\frac{TM(\hat X)}{M(x)} - 1\right|^4\mathbbm{1}_E} &\leq C\EE{\|U\|_2^8 + |U_{d+1}|^4} \\ &=h^4 C \EE{h^4\|h^{-1} U\|_2^8 + |h^{-1}U_{d+1}|^4}=O(d^{-4}), 
    \end{align*}
    where we again use that $h\asymp d^{-1}$ and that the fourth moment of the $\chi^2_d$-distribution is $O(d^4)$. Using Cauchy-Schwarz, we conclude, 
    $$
    \EE{\left\|\left(\frac{TM(\hat X)}{M(x)} - 1\right)(\hat X - x)\right\|_2^2 \mathbbm{1}_E} = O(d^{-2}),
    $$
    that is, with $r_1$ being the error incurred by replacing $TM(\hat X)$ by $M(x)$, $\EE{\|r_1\|_2^2\mathbbm{1}_E}=O(d^{-2})$. 

    It remains to bound the error incurred by replacing $T-1$ with $\frac{dh^2}{2}$. We have $\|U\|_2^2 = T^2 - 1 = 2(T-1) + (T-1)^2$. Therefore, 
    $$
    T-1-\frac{dh^2}{2} = \frac{\|U\|_2^2 - dh^2}{2} - \frac{(T-1)^2}{2}. 
    $$
    From the above, we have $\EE{(T-1)^4} = O(d^{-4})$. Further, 
    $$
    \EE{(\|U\|_2^2 - d h^2)^2} = h^4\EE{(h^{-2}\|U\|_2^2 - d)^2} = O(d^{-3}). 
    $$
    From the arguments above, we know that 
    $$
    \left\|\frac{RL}{M(x)} \frac{(\ell_o-1)\tilde x + h_o}{\ell_o}\right\|_2 = O(\sqrt{d}). 
    $$
    With $r_2$ being the error incurred by replacing $T-1$ with $\frac{dh^2}{2}$, we thus get $\EE{\| r_2\|_2^2\mathbbm{1}_E}=O(d^{-2})$. This yields the result. 

    Proof of \ref{jump-approximation}: By \ref{proposal expansion}, we have, on $E$, 
    $$
        \hat X - x - \frac{RL}{M(x)}U_{1:d} = \frac{RL}{M(x)} \del{\frac{\tilde x - h_o}{\ell_o}U_{d+1} - \frac{dh^2}{2}\frac{(\ell_o-1)\tilde x+h_o}{\ell_o}} + r, 
    $$
    where $\EE{\|r\|_2^2 1_E} = O(d^{-2})$. Recall that $\tilde x=M(x)^{-1} (h_z-h_o)+h_o$. Since $M(x) \geq \varepsilon$, $\|\tilde x\|$ is bounded and $\EE{\left\|\frac{dh^2}{2}\frac{(\ell_o-1)\tilde x+h_o}{\ell_o}\right\|_2^2}=O(d^{-2})$ as $h\asymp d^{-1}$. Furthermore, $\EE{\left\| \frac{\tilde x - h_o}{\ell_o} U_{d+1} \right\|_2^2}=O(d^{-2})$. Since $\|RL/M(x)\|_{\text{op}} = O(d^{1/2})$, we conclude 
    $$
    \EE{\left\|\hat X - x - \frac{RL}{M(x)}U_{1:d}\right\|_2^2 1_E} = O(d^{-1}). 
    $$
    
    From the proof of \ref{proposal expansion} and using the operator norm bound again, we know that, on $E$,  
    $\| \hat X-x\|_2^2\leq d C^2 \|U\|_2^2$ and $\left\| \frac{RL}{M(x)}U_{1:d}\right\|_2^2\leq d C^2 \|U\|_2^2$ for some $0<C<\infty$. For $a,b\in\RR^d$, the reverse triangle inequality gives 
    $$
    |\|a\|_2^2 - \|b\|_2^2| = |\|a\|_2 - \|b\|_2| (\|a\|_2 + \|b\|_2) \leq |\|a - b\|_2| (\|a\|_2 + \|b\|_2). 
    $$
    Using this, the Cauchy-Schwarz inequality and $\EE{\|U\|_2^2}=O(d^{-1})$, gives us 
    $$
    \EE{\left|\left\|\hat X - x\right\|_2^2 - \left\|\frac{RL}{M(x)}U_{1:d}\right\|_2^2\right| 1_E} = O(d^{-1/2}). 
    $$

    We now use that $\frac{RL}{M(x)}$ has eigenvalue $\frac{\lambda d^{1/2}c_L}{M(x)}$ in the $\mathbf{1}$ direction and $\frac{\lambda d^{1/2}}{M(x)}$ in all directions orthogonal to $\mathbf{1}$ to see that 
    \begin{align*}
    \left\|\frac{RL}{M(x)}U_{1:d}\right\|_2^2 
    &= \frac{\lambda^2 d}{M(x)^2}\del{\|U_{1:d} - \mathbf{1} \mathbf{1}^T U_{1:d}/d \|_2^2 + d^{-1} c_L^2\del{\mathbf{1}^T U_{1:d}}^2} \\
    &= \frac{\lambda^2 d}{M(x)^2}\del{\|U_{1:d}\|_2^2 + d^{-1} (c_L^2-1) \del{\mathbf{1}^T U_{1:d}}^2} \\
    &= \frac{\lambda^2 d}{M(x)^2}\del{\|U\|_2^2 - U_{d+1}^2 + d^{-1}(c_L^2-1) \del{\mathbf{1}^T U_{1:d}}^2}
    \end{align*}
    Now, $\EE{U_{d+1}^2} = O(h^2)=O(d^{-2})$ and $\EE{d^{-1}|c_L^2-1| \del{\mathbf{1}^T U_{1:d}}^2}=O(d^{-1} d h^2)=O(d^{-2})$. Also, by the definition of $\tau$, 
    \begin{align*}
    \EE{\left| \frac{\lambda^2 d}{M(x)^2} \|U\|_2^2 - \tau^2\frac{M_\infty^2}{M(x)^2} \right|} 
    &= \tau^2\frac{M_\infty^2}{M(x)^2} \EE{\left| d^{-1} \| h^{-1} U\|_2^2 - 1 \right|},
    \end{align*}
    and 
    $$
    \EE{\left| d^{-1} \| h^{-1} U\|_2^2 - 1 \right|} \leq d^{-1} \EE{\left( \| h^{-1} U\|_2^2 - d \right)^2}^{1/2}
    =d^{-1} (2d)^{1/2} = O(d^{-1/2}). 
    $$
    Collecting our estimates gives 
    $$
        \EE{\left| \|\hat X - x \|_2^2 - \tau^2 \frac{M_\infty^2}{M(x)^2} \right|\mathbbm{1}_E} = O(d^{-1/2}). 
    $$

    Proof of \ref{latitude-increment}: On $E$, we have
    $$
    T(\ell_{\hat Z} - 1) = \ell_z - 1 + U_{d+1},
    $$
    where $T = \sqrt{1 + \|U\|_2^2}$. Therefore, 
    $$
    \ell_{\hat Z} - \ell_z - U_{d+1} = -(T-1)(\ell_{\hat Z} -1), 
    $$
    and 
    $$
    \ell_{\hat Z} - \ell_z - U_{d+1} + \frac{dh^2}{2}(\ell_z -1)  = -\del{T-1-\frac{dh^2}{2}}(\ell_{\hat Z} -1)-\frac{dh^2}{2}(\ell_{\hat Z}-\ell_z). 
    $$
    From the proof of \ref{proposal expansion}, 
    $$
    \EE{\left|\del{T-1-\frac{dh^2}{2}}(\ell_{\hat Z} -1)\right|\mathbbm{1}_E} \leq \EE{\del{T-1-\frac{dh^2}{2}}^2}^{1/2} = O(d^{-3/2}). 
    $$
    Furthermore, on $E$, by \ref{proposal on bright side}, $(\ell_{\hat Z}-\ell_z)^2\leq\| U\|_2^2$ so 
    $$
    \EE{\left|\frac{dh^2}{2}(\ell_{\hat Z}-\ell_z)\right|\mathbbm{1}_E} \leq \frac{dh^2}{2} \EE{\| U \|_2^2}^{1/2} = O(d^{-3/2}). 
    $$
    This establishes the result. 
\end{proof}

\begin{lemma}[Log-Jacobian Approximation]\label{log-jacob-approx}
    In the setting of Lemma~\ref{lemma-loc-prop}, uniformly over $x\in\RR^d$ with $M(x)\geq \varepsilon$, 
    $$
    \EE{\left|\log\frac{J_\theta(\hat Z)}{J_\theta(z)}-\frac{d}{M(x)\ell_o}(\ell_{\hat Z}-\ell_z) \right|\mathbbm{1}_E} = O(d^{-1/2}). 
    $$
\end{lemma}
\begin{proof}
    Write $u_z = 1-(z-e_{d+1})^\top(o-e_{d+1})$. We have, by Lemma~\ref{deterministic-geometry}~\ref{jacobian-identity},
    \begin{align*}
    \log\frac{J_\theta(\hat Z)}{J_\theta(z)} &= \log\frac{u_{\hat Z}}{u_z}-(d+1)\log\frac{M(\hat X)}{M(x)} \\
    &=\log\frac{u_{\hat Z}}{u_z}-(d+1)\log\frac{\ell_o - \ell_{\hat Z}}{M(x)\ell_o} \\ 
    &=\log\frac{u_{\hat Z}}{u_z}-(d+1)\log\del{1-\frac{\ell_{\hat Z}-\ell_z}{M(x)\ell_o}}. 
    \end{align*}
    On $E$, we know from the proof of Lemma~\ref{lemma-loc-prop}~\ref{proposal on bright side} that $\left|\frac{\ell_{\hat Z}-\ell_z}{M(x)\ell_o}\right|\leq \frac{\varepsilon}{4M(x)}\leq \frac{1}{4}$. Hence, by Taylor expanding $t\mapsto -\log(1-t)$, we get, on $E$, 
    \begin{align*}
    &\left| -(d+1)\log\del{1-\frac{\ell_{\hat Z}-\ell_z}{M(x)\ell_o}} -\frac{d}{M(x)\ell_o}(\ell_{\hat Z}-\ell_z) \right| \\ &\leq \left| \frac{\ell_{\hat Z}-\ell_z}{M(x)\ell_o} \right| + (d+1) \left| -\log\del{1-\frac{\ell_{\hat Z}-\ell_z}{M(x)\ell_o}} -\frac{\ell_{\hat Z}-\ell_z}{M(x)\ell_o} \right| \\
    &\leq \left| \frac{\ell_{\hat Z}-\ell_z}{M(x)\ell_o} \right| + (d+1) C\del{\frac{\ell_{\hat Z}-\ell_z}{M(x)\ell_o}}^2
    \end{align*}
    for some $0<C<\infty$. From the proof of Lemma~\ref{lemma-loc-prop}~\ref{proposal on bright side}, we know that $\EE{|\ell_{\hat Z}-\ell_z|}\leq \EE{\|U\|_2}=O(d^{-1/2})$. From the proof of Lemma~\ref{lemma-loc-prop}~\ref{latitude-increment}, on $E$, $(\ell_{\hat Z}-\ell_z)^2 = (U_{d+1} - (T-1)(\ell_{\hat Z}-1))^2$ and $\EE{(T-1)^2}=O(d^2h^4)=O(d^{-2})$ while $\EE{U_{d+1}^2}=O(h^2)=O(d^{-2})$.

    Using the mean value theorem, we get, since $u_z,u_{\hat Z}$ are bounded away from $0$, by enlarging $C$, 
    $$
    \left|\log\frac{u_{\hat Z}}{u_z}\right| = \left|\log u_{\hat Z} - \log(u_z)\right| \leq C|u_{\hat Z} - u_z|. 
    $$
    By Cauchy-Schwarz, $|u_{\hat Z} - u_z| \leq \|\hat Z - z\|_2 \|o-e_{d+1}\|_2$ so $\EE{|u_{\hat Z} - u_z|} = O(d^{-1/2})$. Collecting our estimates now gives
    $$
    \EE{\left|\log\frac{J_\theta(\hat Z)}{J_\theta(z)}-\frac{d}{M(x)\ell_o}(\ell_{\hat Z}-\ell_z) \right|\mathbbm{1}_E} = O(d^{-1/2}). 
    $$
\end{proof}

\begin{proof}[Proof of Proposition~\ref{proposition-accepted-jump-size_revised}]
    Pick $K>\sigma^2 +(m-c_\mu)^2$. Let $B_K = \{x\in\RR^d : \| x-\mu\|_2^2 \leq Kd\}$, let $A$ denote the event that proposal is accepted and let $X^*$ denote the next state. 
    Let $D_K = \{X\notin B_K\}\cup\{\hat X\notin B_K\}$. On $D_K$, 
    \begin{align*}
    |\|\hat X - X\|_2^2 - \tau^2| &\leq
    \|\hat X - X\|_2^2 + \tau^2 \\
    &\leq \del{4 + \frac{\tau^2}{Kd}}\del{\|X-\mu\|_2^2\mathbbm{1}_{\{X\notin B_K\}} + \|\hat X-\mu\|_2^2\mathbbm{1}_{\{\hat X\notin B_K\}}}. 
    \end{align*}
    By conditioning on $(Z,\hat Z)$, we get
    \begin{align*}
    \EE{\alpha(Z,\hat Z)\|\hat X-\mu\|_2^2 \mathbbm{1}_{\{\hat X\notin B_K\}}} 
    &= \EE{\mathbbm{1}_A \|\hat X-\mu\|_2^2 \mathbbm{1}_{\{\hat X\notin B_K\}}} \\
    &= \EE{\mathbbm{1}_A \|X^*-\mu\|_2^2 \mathbbm{1}_{\{X^*\notin B_K\}}} \\
    &\leq \EE{\|X^*-\mu\|_2^2 \mathbbm{1}_{\{X^*\notin B_K\}}}.
    \end{align*}
    By stationarity and Lemma~\ref{empirical-moments-convergence}, $\EE{\|X^*-\mu\|_2^2 \mathbbm{1}_{\{X^*\notin B_K\}}}=o(1)$. Similarly,
    $$
    \EE{\alpha(Z,\hat Z)\|X-\mu\|_2^2 \mathbbm{1}_{\{X\notin B_K\}}}\leq \EE{\|X-\mu\|_2^2 \mathbbm{1}_{\{X\notin B_K\}}}=o(1). 
    $$
    We conclude
    $$
    \EE{\alpha(Z,\hat Z) \left|\|\hat X - X\|_2^2 - \tau^2 \right|} = \EE{\alpha(Z,\hat Z) |\|\hat X - X\|_2^2 - \tau^2|\mathbbm{1}_{D_K^c}} +o(1).  
    $$

    By Lemma~\ref{deterministic-geometry}~\ref{M-bounds}, we can pick $0<\varepsilon<1$ such that $M(X)\geq\varepsilon$ for all $X\in B_K$ (independently of $d$). Define $E$ as in Lemma~\ref{lemma-loc-prop}. We have, by Lemma~\ref{lemma-loc-prop}~\ref{proposal on bright side}, 
    $$
    \EE{\alpha(Z,\hat Z) |\|\hat X - X\|_2^2 - \tau^2|\mathbbm{1}_{D_K^c\cap E^c}} \leq (4Kd+\tau^2)\PP{E^c} = O(d^{-1}). 
    $$

    It remains to consider what happens on $E\cap D_K^c$. We have 
    \begin{align*}
    &\EE{\alpha(Z,\hat Z) |\|\hat X - X\|_2^2 - \tau^2|\mathbbm{1}_{D_K^c\cap E}}
    \\ &\leq 
    \EE{\alpha(Z,\hat Z) |\|\hat X - X\|_2^2 - \frac{M^2_\infty}{M(X)^2}\tau^2|\mathbbm{1}_{\{X\in B_K\} \cap  E}} + \tau^2\EE{\left|\frac{M^2_\infty}{M(X)^2}-1\right|\mathbbm{1}_{\{X\in B_K\}}}. 
    \end{align*}
    Conditioning on $X$ and using $\alpha(Z,\hat Z)\leq 1$, we obtain from Lemma~\ref{lemma-loc-prop}~\ref{jump-approximation}, 
    $$
    \EE{\alpha(Z,\hat Z) |\|\hat X - X\|_2^2 - \frac{M^2_\infty}{M(X)^2}\tau^2|\mathbbm{1}_{\{X\in B_K\} \cap  E}} = O(d^{-1/2}),
    $$
    while 
    $$
    \tau^2\EE{\left|\frac{M^2_\infty}{M(X)^2}-1\right|\mathbbm{1}_{\{X\in B_K\}}} = o(1),
    $$
    by dominated convergence since $M(X)\geq \varepsilon$ on $\{X\in B_K\}$ and $M(X)\to M_\infty$. This completes the proof. 
\end{proof}

\begin{lemma}\label{lemma-log-density-expansion}
    Recall the notation of Definition~\ref{def-scp}. Under Assumptions~\ref{assumption-optimal-scaling-density},~\ref{assumption-parameters}~and~\ref{assumption-step-size}, let $X\sim\pi$ and $Z=\mathrm{SCP}_\theta^{-1}(X)$. Define $\hat Z$ as in the statement of Lemma~\ref{lemma-loc-prop} and let $\hat X = \mathrm{SCP}_\theta(\hat Z)$. Then, in the limit $d\to\infty$, 
    $$
    \log\frac{\pi(\hat X)}{\pi(X)} = \sum_{i=1}^d (\log f)'(X_i)(\hat X_i - X_i) -\frac{\tau^2 \mathcal{I}}{2} + o_P(1). 
    $$
\end{lemma}
\begin{proof}
    We first establish
    $$
    \left\| \hat X - X - \frac{\tau}{hd^{1/2}} \tilde U_{1:d} \right\|_2 = o_P(1).  
    $$
    Pick $0<\varepsilon<M_\infty$ and define $E$ as in Lemma~\ref{lemma-loc-prop}. Since $M(X)\to M_\infty>\varepsilon$ and $\PP{E^c} \to 0$, $\PP{M(X)\geq \varepsilon, E}\to 1$ as $d\to\infty$. Thus, it suffices to argue on $E\cap\{M(X)\geq \varepsilon \}$. From the proof of Lemma~\ref{lemma-loc-prop}~\ref{jump-approximation}, 
    $$
    \left\| \hat X - X - \frac{RL}{M(X)}U_{1:d} \right\|_2 = O_P(d^{-1/2}).  
    $$
    Furthermore, 
    $ 
    \left\|U_{1:d}-\tilde U_{1:d} \right\|_2 \leq |\langle \tilde U, Z - e_{d+1} \rangle|  
    $. Since $\langle h^{-1} \tilde U, Z - e_{d+1} \rangle \sim\mathcal{N}(0, 1)$ we have $|\langle \tilde U, Z - e_{d+1} \rangle|=O_P(h)=O_P(d^{-1})$. Hence,    
    $$
    \left\|\frac{RL}{M(X)}(U_{1:d}-\tilde U_{1:d}) \right\|_2 = O_P(d^{-1/2}). 
    $$
    We also have 
    $$
    \frac{RL}{M(X)}\tilde U_{1:d} = \tau d^{-1/2} \frac{M_\infty}{M(X)} h^{-1} (\tilde U_{1:d} - (1-c_L) d^{-1} \mathbf{1}\mathbf{1}^\top \tilde U_{1:d}). 
    $$
    Since $\|h^{-1} d^{-1} \mathbf{1}\mathbf{1}^\top \tilde  U_{1:d} \|_2 = d^{-1/2} h^{-1} |\mathbf{1}^\top \tilde  U_{1:d}|=O_P(1)$ and since $\frac{M_\infty}{M(X)}=1+o_P(1)$ while $d^{-1/2}\|h^{-1} \tilde U\|=O_P(1)$, we get 
    $$
    \left\|\frac{RL}{M(X)}\tilde U_{1:d} - \tau d^{-1/2} h^{-1} \tilde U_{1:d} \right\|_2 = o_P(1). 
    $$
    We conclude,  
    $$
    \left\| \hat X - X - \frac{\tau}{hd^{1/2}} \tilde U_{1:d} \right\|_2 = o_P(1).  
    $$

    For $t_0,t_1\in\RR$, define
    $$
    r(t_0,t_1)=(\log f)(t_0+t_1) -(\log f)(t_0) - (\log f)'(t_0)(t_1). 
    $$
    Then, since $(\log f)''$ is bounded, there is $0<C<\infty$,
    $$
    |\partial_{t_1} r(t_0,t_1)| = |(\log f)'(t_0+t_1) - (\log f)'(t_0)| \leq C |t_1|. 
    $$
    By the mean value theorem, we thus get, for $t,a,b\in\RR$ with some $c$ between $a$ and $b$, 
    $$
    |r(t,a) - r(t,b)| = |\partial_{t_1} r(t,c)| |b-a| \leq C |c| |b-a| \leq C (|a|+|b|) |b-a|.  
    $$
    Hence, by the triangle inequality, Cauchy-Schwarz and using the estimate above, 
    \begin{align*}
    \left|\sum_{i=1}^d r(X_i, \hat X_i - X_i) - \sum_{i=1}^d r\del{X_i, \frac{\tau}{hd^{1/2}}\tilde U_i} \right| &\leq \sum_{i=1}^d C \del{\left|\hat X_i - X_i\right|+\left|\frac{\tau}{h d^{1/2}}\tilde U_i\right|} \left|\hat X_i - X_i-\frac{\tau}{h d^{1/2}} \tilde U_i\right| \\
    &\leq C \del{\left\|\hat X - X \right\|_2+\left\|\frac{\tau}{h d^{1/2}}\tilde U_{1:d}\right\|_2} \left\|\hat X - X-\frac{\tau}{h d^{1/2}} \tilde U_{1:d}\right\|_2 \\
    &=o_P(1). 
    \end{align*}

    By Taylor expansion, we now get
    $$
    \log\frac{\pi(\hat X)}{\pi(X)} = \sum_{i=1}^d (\log f)'(X_i)(\hat X_i - X_i) + \sum_{i=1}^d r\del{X_i, \frac{\tau}{hd^{1/2}}\tilde U_i} + o_P(1). 
    $$
    Using integral remainder terms in the Taylor expansion, we have an exact expression for the remainder terms, 
    $$
    d r\del{X_1, \frac{\tau \tilde U_1}{hd^{1/2}}} = \tau^2 h^{-2} \tilde U_1^2 \int_0^1 (1-u)(\log f)''\del{X_1 + u\frac{\tau \tilde U_1}{hd^{1/2}}}\, du. 
    $$
    We see that $\left|d r\del{X_1, \frac{\tau \tilde U_1}{hd^{1/2}}} \right| \leq C |\tau^2 h^{-2} \tilde U_1^2|$. Hence, using dominated convergence twice followed by Lemma~\ref{density-lemma}, 
    $$
    \EE{\sum_{i=1}^d r\del{X_i, \frac{\tau \tilde U_i}{hd^{1/2}}}} = \EE{d r\del{X_1, \frac{\tau \tilde U_1}{hd^{1/2}}}} \to \frac{1}{2}\tau^2\EE{(\log f)''(X_1)} = -\frac{\tau^2\mathcal{I}}{2}. 
    $$
    Furthermore, 
    \begin{align*}
    \mathrm{Var}\left(\sum_{i=1}^d r\del{X_i, \frac{\tau \tilde U_i}{hd^{1/2}}}\right) 
    &\leq d\EE{\del{r\del{X_1, \frac{\tau \tilde U_1}{hd^{1/2}}}}^2} \\ 
    & \leq d^{-1}\EE{\del{d r\del{X_1, \frac{\tau \tilde U_1}{hd^{1/2}}}}^2} \\
    & \leq  \frac{1}{d}\EE{ \frac{\tilde U_1^4\tau^4 C^2}{h^4}} \to 0.  
    \end{align*}
    This lets us conclude
    $$
    \log\frac{\pi(\hat X)}{\pi(X)} = \sum_{i=1}^d (\log f)'(X_i)(\hat X_i - X_i) - \frac{\tau^2\mathcal{I}}{2} + o_P(1). 
    $$
\end{proof}

\begin{proof}[Proof of Proposition~\ref{proposition-acceptance-probability_revised}]
    Let $\alpha_0(Z,\hat Z) = \frac{\pi(\hat X)}{\pi(X)}\frac{J_\theta(\hat Z)}{J_\theta(Z)}$. Pick $0<\varepsilon<M_\infty$ and define $E$ as in Lemma~\ref{lemma-loc-prop}. Since $M(X)\to M_\infty>\varepsilon$ and $\PP{E^c} \to 0$, $\PP{M(X)\geq \varepsilon, E}\to 1$ as $d\to\infty$. This allows us to apply Lemmas~\ref{log-jacob-approx},~\ref{lemma-log-density-expansion}~and~Lemma~\ref{lemma-loc-prop}~\ref{latitude-increment}. 
    \begin{align*}
    \log \alpha_0(Z,\hat Z) 
    &= \sum_{i=1}^d (\log f)'(X_i)(\hat X_i - X_i) -\frac{\tau^2 \mathcal{I}}{2} + \frac{d}{M(X)\ell_o}(\ell_{\hat Z}-\ell_Z)+o_P(1) \\
    &= \sum_{i=1}^d (\log f)'(X_i)(\hat X_i - X_i) -\frac{\tau^2 \mathcal{I}}{2} + \frac{d}{M(X)\ell_o}\del{U_{d+1} - \frac{dh^2}{2}(\ell_Z-1)}+o_P(1). 
    \end{align*}
    Write $S = \del{(\log f)'(X_1),\dots, (\log f)'(X_d)}$. We now use Lemma~\ref{lemma-loc-prop}~\ref{proposal expansion} to get
    \begin{align*}
    \sum_{i=1}^d \del{(\log f)'(X_i)(\hat X_i - X_i)} &= S^\top(\hat X- X) \\
    &=S^\top \frac{RL}{M(X)}\del{U_{1:d} + \frac{\tilde X - h_o}{\ell_o} U_{d+1}  - \frac{dh^2}{2}\frac{(\ell_o-1)\tilde X + h_o}{\ell_o}} + O_P(d^{-1/2}). 
    \end{align*}
    By repeated applications of the law of large numbers and using Lemma~\ref{density-lemma}, 
    $$
    S^T RL (\tilde X - h_o) h h^{-1} U_{d+1} = S^T X  h h^{-1} U_{d+1} + o_P(1) = - d U_{d+1} + o_P(1)
    $$
    and 
    $$
    -S^T RL \frac{dh^2}{2}\frac{(\ell_o-1)\tilde X + h_o}{\ell_o} = \frac{d^2h^2}{2\ell_o}(\ell_o-1) + o_P(1). 
    $$
    Substituting into the expansion of $\log \alpha_0(Z,\hat Z)$, we get 
    \begin{align*}
    \log \alpha_0(Z,\hat Z) 
    &= \frac{S^\top RL}{M(X)}U_{1:d} + \frac{d^2h^2}{2M(X)\ell_o}(\ell_o-\ell_Z) +o_P(1) - \frac{\tau^2\mathcal{I}}{2} \\
    &= \frac{S^\top RL}{M(X)}U_{1:d} + \frac{d^2h^2}{2} - \frac{\tau^2\mathcal{I}}{2} + o_P(1) \\
    &= \frac{\lambda \sqrt{d}S^\top }{M(X)}U_{1:d} + (c_L - 1) \frac{\lambda \sqrt{d} S^\top}{d M(X)} \mathbf{1}\mathbf{1}^\top U_{1:d} + \frac{M_\infty^2\tau^2}{\lambda^2 2} - \frac{\tau^2\mathcal{I}}{2} + o_P(1) \\
    &= \frac{\lambda\sqrt{d}  S^\top}{M(X)}U_{1:d} - \frac{\tau^2}{2}\del{\mathcal{I} - \frac{M_\infty^2}{\lambda^2}} + o_P(1) \\
    &= \frac{\lambda\sqrt{d} S^\top}{M_\infty}U_{1:d} - \frac{\tau^2}{2}\del{\mathcal{I} - \frac{M_\infty^2}{\lambda^2}} + o_P(1). 
    \end{align*}

    We have 
    \begin{align*}
        \mathrm{Var}\left( \frac{\lambda\sqrt{d} S^\top}{M_\infty}U_{1:d} \mid X \right) &= \frac{\lambda^2 d}{M_\infty^2} \begin{pmatrix}
        S^\top & 0
    \end{pmatrix} \mathrm{Var}(U \mid X) \begin{pmatrix}
        S \\ 0
    \end{pmatrix} \\
    &= \frac{\lambda^2 d}{M_\infty^2} \begin{pmatrix}
        S^\top & 0
    \end{pmatrix} \mathrm{Var}\left(\left(I_{d+1} - (Z-e_{d+1})(Z-e_{d+1})^\top\right)\tilde U \mid X\right) \begin{pmatrix}
        S \\ 0
    \end{pmatrix} \\
    &= \frac{\lambda^2 d h^2}{M_\infty^2} \del{\|S\|_2^2 - (S^\top h_Z)^2} \\
    &= \tau^2 \del{\frac{\|S\|_2^2}{d} - \del{\frac{S^\top h_Z}{\sqrt{d}}}^2}. 
    \end{align*}
    By the law of large numbers, $\frac{\|S\|_2^2}{d}=\mathcal{I}+o_P(1)$. Also, using \eqref{eq-tilde-x-decomp}, with $\bar X = \frac{1}{d}\sum_{i=1}^d X_i$,
    \begin{align*}
    \frac{S^\top h_Z}{\sqrt{d}} 
    &= d^{-1/2} S^\top (M(X)\tilde X+(1-M(X))h_o) \\
    &= \frac{M(X)}{d\lambda} \sum_{i=1}^d \left[S_i(X_i-\bar X) + c_L^{-1} S_i(\bar X - c_\mu)\right] + \frac{1-M(X)}{d}\sum_{i=1}^d S_i c_{h_o}. 
    \end{align*}
    Using the law of large numbers and Lemma~\ref{density-lemma}, we get
    \begin{align*}
    \frac{S^\top h_Z}{\sqrt{d}} 
    &= \frac{M(X)}{d\lambda} \sum_{i=1}^d S_i X_i + o_P(1) \\
    &= -\frac{M(X)}{\lambda} + o_P(1) \\
    &= -\frac{M_\infty}{\lambda} + o_P(1). 
    \end{align*}
    In conclusion, 
    $$
    \mathrm{Var}\left( \frac{\lambda\sqrt{d} S^\top}{M_\infty}U_{1:d} \mid X \right) = \tau^2 \left(\mathcal{I} - \frac{M_\infty^2}{\lambda^2}\right) + o_P(1). 
    $$

    Conditionally on $X$, $\frac{\lambda\sqrt{d} S^\top}{M_\infty}U_{1:d}$ is a centered Gaussian. For $t\in\RR$, $a\mapsto e^{-\frac{1}{2}t^2a}$ is bounded and continuous on $[0,\infty)$. Hence, we get, by dominated convergence,
    $$
    \EE{e^{it \frac{\lambda\sqrt{d} S^\top}{M_\infty}U_{1:d}}} = \EE{e^{-\frac{1}{2}t^2\mathrm{Var}\left( \frac{\lambda\sqrt{d} S^\top}{M_\infty}U_{1:d} \mid X \right)}} \to e^{-\frac{1}{2}t^2\tau^2 \left(\mathcal{I} - \frac{M_\infty^2}{\lambda^2}\right)}
    $$
    Hence, $\frac{\lambda\sqrt{d} S^\top}{M_\infty}U_{1:d}\stackrel{D}{\to} \mathcal{N}\del{0,\tau^2\del{\mathcal{I}-\frac{M_\infty^2}{\lambda^2}}}$. Setting $\sigma^2_\alpha = \tau^2\del{\mathcal{I}-\frac{M_\infty^2}{\lambda^2}}$, we conclude
    $$
    \log \alpha_0(Z,\hat Z)\stackrel{D}{\to} \mathcal{N}\del{-\frac{1}{2}\sigma^2_\alpha,\sigma^2_\alpha}. 
    $$
    With $W \sim \mathcal{N}\del{-\frac{1}{2}\sigma^2_\alpha,\sigma^2_\alpha}$, we thus have 
    $$
    \alpha(Z,\hat Z) \stackrel{D}{\to} 1 \wedge e^{W}. 
    $$
\end{proof}

\begin{proof}[Proof of Theorem~\ref{theorem-expected-jump-size}]
    Combining Proposition~\ref{proposition-acceptance-probability_revised} with  \textcite[Proposition 2.4]{roberts1997weakconvergence} gives the result along with Proposition~\ref{proposition-accepted-jump-size_revised}.
\end{proof}

\begin{proof}[Proof of Corollary \ref{corollary-optimal-scaling-step-size}]
    See \textcite[Corollary 1.2]{roberts1997weakconvergence}.
\end{proof}

\begin{proof}[Proof of Corollary \ref{corollary-optimal-scaling-projection-parameters}]
    The limiting ESJD is monotone in $\frac{M_\infty}{\lambda}$. Hence, the result is a direct consequence of Lemma~\ref{lemma-m-convergence}~\ref{limiting-sphere-identity}.     
\end{proof}

\subsection{Proofs for Section~\ref{section-translation-onto-sphere}}

\begin{proposition}\label{proposition-limit-kl-divergence}
    Under Assumptions~\ref{assumption-optimal-scaling-density}~and~\ref{assumption-parameters},  
    $$
    \frac{\mathrm{KL}\del{\pi_\theta \, \| \, \mathcal{U}\del{C_{\ell_o}^d}}}{d} \to \mathrm{KL}\del{f \, \| \, \mathcal{N}\del{m,\sigma^2}} + \log\del{\frac{\lambda}{\sigma M_\infty}}.
    $$
    as $d\to\infty$. Furthermore, $\log\del{\frac{\lambda}{\sigma M_\infty}}$ is minimized exactly when \eqref{equation-optimal-scaling-optimal-parameters} holds, in which case 
    $
    \log\del{\frac{\lambda}{\sigma M_\infty}}=0.
    $
\end{proposition}
\begin{proof}
    The second conclusion of the result follows directly from Lemma~\ref{lemma-m-convergence}~\ref{limiting-sphere-identity}.

    Let $\nu_d$ denote the surface measure on $S^d$. The projection of the uniform distribution on the bright side projected to Euclidean space has density, $\nu_d(C^d_{\ell_o})^{-1}J_\theta(\mathrm{SCP}^{-1}(x))^{-1}$.
Therefore, by changing to Euclidean coordinates, 
\begin{align}\label{kl-expansion-1}
\mathrm{KL}\del{\pi_\theta \, \| \, \mathcal{U}\del{C_{\ell_o}^d}} &= \int_{\RR^d} \log\del{\pi(x)\nu_d(C^d_{\ell_o})J_\theta(\mathrm{SCP}^{-1}(x))}\pi(x)\, dx \nonumber \\
&= \int_{\RR^d} \pi(x)\log\pi(x) + \pi(x)\log \nu_d(C^d_{\ell_o}) + \pi(x)\log J_\theta(\mathrm{SCP}^{-1}(x)) \, dx.
\end{align}

From Lemma~\ref{density-lemma}, we know that $\int f |\log(f)| \,dt < \infty$. With $g$ being the density the $\mathcal{N}(m, \sigma^2)$-distribution, 
\begin{align*}
\mathrm{KL}\del{f \, \| \, \mathcal{N}\del{m,\sigma^2}} =  \int f(t) \log \frac{f(t)}{g(t)} \, dt = \int f(t)\log f(t) \, dt + \frac{1}{2}\log(2\pi \sigma^2 e), 
\end{align*}
and, thus, 
\begin{equation}\label{pi-term}
    \int \pi(x) \log(\pi(x)) \, dx = d \int f(t)\log f(t) \, dt = d\del{\mathrm{KL}\del{f \, \| \, \mathcal{N}\del{m,\sigma^2}}-\frac{1}{2}\log(2\pi\sigma^2 e)}.     
\end{equation}

Now let $U$ be uniformly distributed on $S^d$. By symmetry and the sphere constraint $\|U-e_{d+1}\|_2=1$, $\EE{(\ell_U-1)^2}=\frac{1}{d+1}$. Thus, by Chebyshev's inequality,
$$
1-\frac{\nu_d(C^d_{\ell_o})}{\nu_d(S^d)} = \PP{\ell_U\geq \ell_o} \leq \frac{1}{d+1}\frac{1}{(\ell_o-1)^2},
$$
giving us $\log\nu_d(C^d_{\ell_o})=\log \nu_d(S^d)+O(d^{-1})$. The formula for the surface area of a $d$-dimensional unit sphere gives $\log \nu_d(S^d)=\log(2) + \frac{d+1}{2}\log\pi - \log\Gamma\del{\frac{d+1}{2}}$. Stirling's formula for the $\Gamma$-function gives, 
\begin{align*}
\log\Gamma\del{\frac{d+1}{2}} 
&= \frac{1}{2}\log(2\pi)+\frac{d}{2}\log\left(\frac{d+1}{2}\right)-\frac{d+1}{2}+O(d^{-1}).
\end{align*}
Hence, 
$$
\log\nu_d(C^d_{\ell_o}) = \frac{1}{2}\log(2) + \frac{d}{2}\log\del{\frac{2\pi e}{d+1}} + \frac{1}{2} +O(d^{-1}).
$$
By Taylor expansion, $\log(d+1)=\log(d)+d^{-1}+O(d^{-2})$, so 
$$
\log\nu_d(C^d_{\ell_o}) = \frac{1}{2}\log(2) + \frac{d}{2}\log\del{\frac{2\pi e}{d}}+O(d^{-1}).
$$
This gives us
\begin{equation}\label{uniform-term}
\int \pi(x) \log \nu_d (C^d_{\ell_o}) \, dx = \log \nu_d (C^d_{\ell_o}) =  \frac{1}{2}\log(2) + \frac{d}{2}\log\del{\frac{2\pi e}{d}}+O(d^{-1}). \end{equation}

For $x\in\RR^d$, write $M(x)$ for the quantity $M$ from \eqref{equation-M}. By Lemma~\ref{deterministic-geometry}~\ref{jacobian-identity}, 
$$
J_\theta(z) = \frac{R^d}{\ell_o M^{d+1}(x)}(1-(z-e_{d+1})^\top(o-e_{d+1}))
$$
and $n_z:=1-(z-e_{d+1})^\top(o-e_{d+1})$ is bounded from above and away from 0 uniformly in $d$. From Lemma~\ref{lemma-m-convergence}~\ref{m-convergence}, we also have that $\int \pi(x) \log M(x) \, dx \to \log M_\infty$. Hence,
\begin{align}\label{jacobian-term}
    \int \pi(x)\log J_\theta(\mathrm{SCP}^{-1}(x)) \, dx =&d\del{\log \lambda + \frac{1}{2}\log(d)} \notag \\ &- (d+1) \int \pi(x) \log M(x) \, dx + \int \pi(x)\log(c_Ln_z/\ell_o) \, dx,
\end{align}
and, by substituting \eqref{pi-term}, \eqref{uniform-term} and \eqref{jacobian-term} into \eqref{kl-expansion-1} while canceling and collecting terms and dividing by $d$, we get
\begin{align}\label{equation-KL-expansion}
    \frac{\mathrm{KL}\del{\pi_\theta \, \| \, \mathcal{U}\del{C_{\ell_o}^d}}}{d} &= 
    \mathrm{KL}\del{f \, \| \, \mathcal{N}\del{m,\sigma^2}}+\log\left(\frac{\lambda}{\sigma}\right) - \frac{d+1}{d} \int \pi(x) \log M(x) \, dx \notag \\ & +\frac{1}{d} \int \pi(x)\log(n_z c_L/\ell_o) \, dx + \frac{1}{2d}\log(2) +O(d^{-2}) \\
    &= \mathrm{KL}\del{f \, \| \, \mathcal{N}\del{m,\sigma^2}} + \log\frac{\lambda}{\sigma M_\infty} + o(1) \notag
\end{align}
completing the proof. 
\end{proof}

\begin{lemma}\label{latitude-lemma}
    Fix parameters for this sub-Cauchy projection satisfying Assumption~\ref{assumption-parameters} and \eqref{equation-optimal-scaling-optimal-parameters}.
    Define $G:\RR^3 \to \RR$ by 
    $$
    G(u,v,l) = (l - 1)^2 + \frac{(\ell_o-l)^2}{(\ell_o-1)^2}(1+v - u^2) + \del{\frac{\ell_o-l}{\ell_o-1}\frac{u}{c_L} + \frac{l-1}{\ell_o-1}c_{h_o}}^2 - 1. 
    $$
    There exist $\varepsilon>0,C>0$, depending only on the projection parameters, and a smooth function $g$ defined for $\|(u,v)\|_2<\varepsilon$ such that, for $\|(u,v)\|_2<\varepsilon$, $l=g(u,v)$ is the unique solution to $G(u,v,l)=0$ with $l<\ell_o$. Furthermore, 
    \begin{align*}
    g(u,v) = 1 &+ \frac{\ell_o-1}{2}v + \frac{\ell_o-1}{2}\left(c_L^{-2}-1\right)u^2 + \frac{(\ell_o-1)c_{h_o}}{2c_L}uv \\ & + \frac{(\ell_o-1)((\ell_o-1)^2+c_{h_o}^2-3)}{8}v^2 + R(u,v)
    \end{align*}    
    where
    $$
    |R(u,v)|\leq C(u^2+v^2)^{3/2}. 
    $$
\end{lemma}
\begin{proof}
    We have $G(0,0,1)=0$ and $\partial_lG(0,0,1)=\frac{-2}{\ell_o-1}\neq 0$. By the implicit function theorem, there exist $\varepsilon>0$ and a smooth function $g$, defined for $\|(u,v)\|_2<\varepsilon$, such that $g(0,0)=1$ and $G(u,v,g(u,v))=0$. For $\varepsilon$ chosen sufficiently small and for $\|(u,v)\|_2<\varepsilon$, $g(u,v)<\ell_o$, $l\mapsto G(u,v,l)$ is a quadratic function with positive leading coefficient, and $G(u,v,\ell_o)=(\ell_o-1)^2+c_{h_o}^2-1=\|o-e_{d+1}\|_2^2-1<0$. Thus, for $\|(u,v)\|_2<\varepsilon$, $l=g(u,v)$ is the unique solution of $G(u,v,l)=0$ with $l<\ell_o$. This establishes the first claim. 

    Let $F(u,v) = G(u,v,g(u,v))$. For $\|(u,v)\|_2<\varepsilon$, we have $F(u,v)=0$, and, hence,   
    \begin{align*}
    0 = \partial_u F(0,0) &= \partial_u G(0,0,1) + \partial_u g(0,0) \partial_l G(0,0,1) \\
    0 = \partial_v F(0,0) &= \partial_v G(0,0,1) + \partial_v g(0,0) \partial_l G(0,0,1).         
    \end{align*}
    Since $\partial_u G(0,0,1) = 0$ and $\partial_v G(0,0,1) = 1$, this implies $\partial_u g(0,0)=0$ and $\partial_v g(0,0) = \frac{\ell_o-1}{2}$. Furthermore, using $\partial_u g(0,0)=0$,
    \begin{align*}
    0 = \partial_{uu} F(0,0) =& \partial_{uu} G(0,0,1) + \partial_{uu}g(0,0)\partial_lG(0,0,1) \\
    0 = \partial_{vv} F(0,0) =& \partial_{vv} G(0,0,1) + \partial_{v}g(0,0)\partial_{vl}G(0,0,1) + \partial_{vv}g(0,0)\partial_lG(0,0,1) \\ &+\partial_vg(0,0)\del{\partial_{lv}G(0,0,1) + \partial_vg(0,0)\partial_{ll}G(0,0,1)} \\
    0 = \partial_{vu} F(0,0) =& \partial_{uv}G(0,0,1) + \partial_vg(0,0)\partial_{ul}G(0,0,1) + \partial_{uv}g(0,0)\partial_lG(0,0,1). 
    \end{align*}
    We have $\partial_{vv}G(0,0,1) =\partial_{uv}G(0,0,1) = 0$, $\partial_{uu}G(0,0,1)=2(c_L^{-2}-1)$, $\partial_{vl}G(0,0,1) = \frac{-2}{\ell_o-1}$, $\partial_{ll}G(0,0,1)=2+\frac{2}{(\ell_o-1)^2}(1+c_{h_o}^2)$, and $\partial_{lu}G(0,0,1) = \frac{2c_{h_o}}{(\ell_o-1)c_L}$. Substituting these and the earlier limits and solving gives
    \begin{align*}
    \partial_{uu}g(0,0)=&(c_L^{-2}-1)(\ell_o-1)\\
    \partial_{vv}g(0,0)=& \frac{\ell_o-1}{4}\del{(\ell_o-1)^2+c_{h_o}^2-3}\\
    \partial_{uv}g(0,0) =& \frac{(\ell_o-1)c_{h_o}}{2c_L}
    \end{align*}
    By decreasing $\varepsilon$, we get, by continuity, that the third derivatives of $g$ are bounded and the result follows from Taylor's theorem.   
\end{proof}

\begin{proof}[Proof of Proposition~\ref{proposition-moments-convergence}]
    Let $X\sim\pi$. Define $(Y,\xi)$ and $(\bar Y,\bar\xi)$ as in Lemma~\ref{empirical-moments-convergence}. Then $\EE{(\bar Y,\bar\xi)}=0$ and $d\mathrm{Cov}((\bar Y,\bar \xi))=\begin{pmatrix}
        1 & s \\ s & k - 1
    \end{pmatrix}$. By Lemma~\ref{empirical-moments-convergence}, we also have that $d(\bar Y^2+\bar\xi^2)$ is uniformly integrable in $d$.

    Let $\bar X=d^{-1}\sum_{i=1}^d X_i$ and $Z=\mathrm{SCP}_\theta^{-1}(X)$,
    so that $M(X)=(\ell_o-\ell_Z)/\ell_o$. Then $\bar X - c_\mu = \sigma \bar Y + m - c_\mu$. Substituting this and \eqref{equation-optimal-scaling-optimal-parameters} into the first identity of Lemma~\ref{deterministic-geometry}~\ref{sphere-identity} gives 
    \begin{equation}\label{horizontal-expansion-identity}
    d^{-1/2}\sum_{i=1}^d h_{Z,i} = \frac{\ell_o-\ell_Z}{\ell_o-1}\frac{\bar Y}{c_L} + \frac{\ell_Z-1}{\ell_o-1}c_{h_o}. 
    \end{equation}
    We also have $d^{-1}\|X-\bar X\mathbf{1}\|_2^2 = \sigma^2(1+\bar\xi -\bar Y^2)$. Substituting into the second identity of Lemma~\ref{deterministic-geometry}~\ref{sphere-identity} thus gives 
    \begin{equation}\label{sphere-equation-identity}
    0 = (\ell_Z - 1)^2 + \frac{(\ell_o-\ell_Z)^2}{(\ell_o-1)^2}(1+\bar\xi - \bar Y^2) + \del{\frac{\ell_o-\ell_Z}{\ell_o-1}\frac{\bar Y}{c_L} + \frac{\ell_Z-1}{\ell_o-1}c_{h_o}}^2 - 1=G(\bar Y,\bar\xi,\ell_Z), 
    \end{equation}
    where $G$ is defined as in Lemma~\ref{latitude-lemma}. 
    
    Define $\delta_{\ell_Z}=\ell_Z - 1 - \frac{\ell_o-1}{2}\bar\xi$. Lemma~\ref{latitude-lemma} above allows us to pick $\varepsilon,C>0$, not dependent on $d$, such that for $\|(\bar Y,\bar \xi)\|_2<\varepsilon$, 
    \begin{equation}\label{delta-ell_o-first-order-bound}
    \left|\delta_{\ell_Z}\right| \leq C(\bar Y^2 + \bar \xi^2).
    \end{equation}    
    For $\|(\bar Y,\bar \xi)\|_2 \geq \varepsilon$, we have
    $$ 
    \left|\delta_{\ell_Z}\right| \leq 1 + \frac{\ell_o-1}{2}\left| \bar\xi \right| \leq \frac{\bar Y^2 + \bar\xi^2}{\varepsilon^2} + \frac{\ell_o-1}{2\varepsilon }(\bar Y^2 + \bar\xi^2). 
    $$
    By increasing $C$, we thus get 
    $$
    \left|\delta_{\ell_Z}\right| \leq C(\bar Y^2 + \bar \xi^2)
    $$
    for any $(\bar Y,\bar \xi)$. Using $\EE{\bar\xi}=0$, this yields the first moment identity, since 
    \begin{equation}\label{vertical-mean-limit}
    |\EE{\ell_Z - 1}| = |\EE{\delta_{\ell_Z}}| \leq C\EE{\bar Y^2 + \bar\xi^2} = C\frac{k}{d}=O(d^{-1}). 
    \end{equation}

    We now extend \eqref{delta-ell_o-first-order-bound} to a bound on $\delta_{\ell_Z}^2$. When $\bar Y^2 + \bar \xi^2\leq 1$, we have
    $$
    \left|\delta_{\ell_Z}\right| \leq C(\bar Y^2 + \bar \xi^2)^{1/2},
    $$
    and, when $\bar Y^2 + \bar \xi^2> 1$, 
    $$
    \left|\delta_{\ell_Z}\right| \leq 1 + \frac{\ell_o-1}{2}\left| \bar\xi \right| \leq\del{1 + \frac{\ell_o-1}{2}}(\bar Y^2 + \bar \xi^2)^{1/2}. 
    $$
    For some $\tilde C>0$, we thus have
    $$
    \left|\delta_{\ell_Z}\right| \leq \tilde C(\bar Y^2 + \bar \xi^2)^{1/2}.
    $$
    Since, $\EE{|\delta_{\ell_Z}|}\leq C\frac{k}{d}$, we have $d^{1/2}\delta_{\ell_Z}\stackrel{P}{\to} 0$ and then also $d\delta_{\ell_Z}^2\stackrel{P}{\to} 0$. Furthermore, $\left|d \delta_{\ell_Z}^2\right| \leq d \tilde C^2 (\bar Y^2 + \bar \xi^2)$ which is uniformly integrable. Hence, as $d\to\infty$,
    \begin{equation}\label{delta_z-convergence}
    \EE{d\delta_{\ell_Z}^2}\to 0    
    \end{equation}
   
    The limit \eqref{delta_z-convergence}, gives us the limit of the vertical second moment, 
    \begin{align*}
    \EE{d(\ell_Z-1)^2} 
    &= \EE{d\del{\delta_{\ell_Z}+\frac{\ell_o-1}{2}\bar\xi}^2} \\ 
    &= \EE{d\frac{(\ell_o-1)^2}{4}\bar\xi^2}+\EE{d\delta_{\ell_Z}^2}+2\EE{d\delta_{\ell_Z}\frac{\ell_o-1}{2}\bar\xi} \\
    &= \frac{(k-1)(\ell_o-1)^2}{4} +\EE{d\delta_{\ell_Z}^2}+2\EE{d\delta_{\ell_Z}\frac{\ell_o-1}{2}\bar\xi}\to V_\theta,
    \end{align*}
    where $\EE{d\delta_{\ell_Z}\frac{\ell_o-1}{2}\bar\xi} \to 0$ is established using \eqref{delta_z-convergence} and Cauchy-Schwarz. The first of the claimed variance limits now follows from \eqref{vertical-mean-limit}.

    Next, we consider the horizontal mean. We have, by exchangeability of the $h_{Z_i}$ and the vertical mean estimate,
    $$
    \EE{d^{1/2}h_{Z_i}} = \EE{d^{-1/2}\sum_{j=1}^dh_{Z_j}} = \EE{\frac{\ell_o-\ell_Z}{\ell_o-1}\frac{\bar Y}{c_L}+\frac{\ell_Z-1}{\ell_o-1}c_{h_o}} =
    \EE{\frac{-\ell_Z}{\ell_o-1}\frac{\bar Y}{c_L}}+O(d^{-1}). 
    $$
    By Cauchy-Schwarz, and the vertical variance limit. 
    $$
    \left|\EE{\frac{-\ell_Z}{\ell_o-1}\frac{\bar Y}{c_L}}\right| = \left|\EE{\frac{1-\ell_Z}{\ell_o-1}\frac{\bar Y}{c_L}}\right| \leq \EE{\del{\frac{1-\ell_Z}{\ell_o-1}}^2}^{1/2}\EE{\del{\frac{\bar Y}{c_L}}^2}^{1/2} = O(d^{-1}). 
    $$

    For the horizontal variance limit we use the sphere constraint and exchangeability of the horizontal coordinates,
    $$
    \EE{d h_{Z_i}^2} + \EE{(\ell_Z-1)^2} = \EE{\sum_{j=1}^d h_{Z_j}^2} + \EE{(\ell_Z-1)^2} = 1.
    $$
    Combining the above with the vertical variance and the horizontal mean estimates, we get $\mathrm{Var}(d^{1/2}h_{Z_i}) = 1 - \frac{V_\theta}{d}+o(d^{-1}).$

    For the final limits, we first approximate the sum of the horizontal components by writing. 
    $$
    \sum_{i=1}^d h_{Z,i} - d^{1/2} \del{\frac{\bar Y}{c_L}+\frac{c_{h_o}}{2}\bar\xi} =  d^{1/2}\frac{1}{\ell_o-1}\del{\frac{1-\ell_Z}{c_L}\bar Y+c_{h_o}\delta_{\ell_Z}}
    $$
    The vertical second moment estimate gives $\ell_Z\stackrel{P}{\to} 1$. Since $d \bar Y^2=O_P(1)$, we get $d(1-\ell_Z)^2\bar Y^2\stackrel{P}{\to} 0$. Furthermore, $d(1-\ell_Z)^2\bar Y^2\leq d(\bar Y^2+\bar\xi^2)$ which is uniformly integrable, so $\EE{d(1-\ell_Z)^2\bar Y^2}\to 0$. We have already shown $\EE{d\delta_{\ell_Z}^2}\to 0$, and, hence, 
    $$
    \sum_{i=1}^d h_{Z,i} = d^{1/2} \del{\frac{\bar Y}{c_L}+\frac{c_{h_o}}{2}\bar\xi} + o_{L^2}(1). 
    $$
    Since $\EE{d\delta_{\ell_Z}^2}\to 0$, we also have $d^{1/2}(\ell_Z-1) = d^{1/2}\frac{\ell_o-1}{2}\bar\xi+ o_{L^2}(1)$. By exchangeability, we have
    $$
    \EE{d^{1/2}(\ell_Z-1)}\EE{\sum_{i=1}^d h_{Z,i}} = \EE{d^{1/2}(\ell_Z-1)}d\EE{h_{Z,i}} = O(d^{-1}). 
    $$
    and 
    $$
    \EE{\sum_{i=1}^d h_{Z,i}}^2 = d^2\EE{h_{Z,i}}^2 = O(d^{-1}).
    $$
    Thus, using that the remainders contribute $o(1)$ by Cauchy-Schwarz
    \begin{align*}
    \mathrm{Cov}\del{d^{1/2}(\ell_Z-1), \sum_{i=1}^d h_{Z,i}} &=\EE{d^{1/2}(\ell_Z-1) \sum_{i=1}^d h_{Z,i}} + O(d^{-1})\\ &= \EE{d^{1/2}\frac{\ell_o-1}{2}\bar\xi\del{d^{1/2} \del{\frac{\bar Y}{c_L}+\frac{c_{h_o}}{2}\bar\xi}}} + o(1) \\
    &=\frac{\ell_o-1}{2}\del{\frac{s}{c_L} + \frac{c_{h_o}(k-1)}{2}} + o(1)\\
    &=K_\theta + o(1). 
    \end{align*}
    Using exchangeability again, $\mathrm{Cov}\del{d^{1/2}(\ell_Z-1), h_{Z,i}}=\frac{K_\theta}{d}+o(d^{-1})$. 
    Similarly,
    \begin{align*}
    \mathrm{Var}\del{\sum_{i=1}^d h_{Z,i}} &=\EE{\del{d^{1/2} \del{\frac{\bar Y}{c_L}+\frac{c_{h_o}}{2}\bar\xi}}^2} + o(1). \\
    &=\frac{1}{c_L^2} + \frac{c_{h_o}^2(k-1)}{4} +\frac{sc_{h_o}}{c_L} + o(1) \\
    &=H_\theta + o(1). 
    \end{align*}
    A final application of exchangeability gives us
    \begin{align*}
    \mathrm{Var}\del{\sum_{i=1}^d h_{Z,i}} &= d\mathrm{Var}\del{h_{Z,i}} + d(d-1)\mathrm{Cov}\del{h_{Z,i},h_{Z,j}} \\
    &=1+O(d^{-1})+ d(d-1)\mathrm{Cov}\del{h_{Z,i},h_{Z,j}}. 
    \end{align*}
    We conclude,
    $$
    d\mathrm{Cov}\del{h_{Z,i},h_{Z,j}} = \frac{H_\theta - 1}{d} + o(d^{-1}),
    $$
    completing the proof. 
\end{proof}

\begin{proposition}\label{proposition-asympotic-kl-behavior}
    Under Assumptions~\ref{assumption-optimal-scaling-density}~and~\ref{assumption-parameters}, if \eqref{equation-optimal-scaling-optimal-parameters} is satisfied, then
    $$
    \frac{\mathrm{KL}\del{\pi_\theta \, \| \, \mathcal{U}\del{C_{\ell_o}^d}}}{d} = \mathrm{KL}\del{f \, \| \, \mathcal{N}\del{m,\sigma^2}} + \frac{C_f}{d} + \frac{1}{2d}\del{V_\theta+H_\theta-\log(V_\theta H_\theta-K_\theta^2)}+o(d^{-1})
    $$
    where $C_f$ is a constant depending only on $f$.
\end{proposition}
\begin{proof}
    Recall the notation from the proof of Proposition~\ref{proposition-limit-kl-divergence}. From \eqref{equation-KL-expansion}, and using that $\frac{\lambda}{\sigma M_\infty}=1$ under \eqref{equation-optimal-scaling-optimal-parameters}, we have 
    \begin{align*}
    \frac{\mathrm{KL}\del{\pi_\theta \, \| \, \mathcal{U}\del{C_{\ell_o}^d}}}{d} &= \mathrm{KL}\del{f \, \| \, \mathcal{N}\del{m,\sigma^2}}+ \log(M_\infty)  - \frac{d+1}{d} \int \pi(x) \log M(x) \, dx \notag \\ & +\frac{1}{d} \int \pi(x)\log(n_z c_L/\ell_o) \, dx + \frac{1}{2d}\log(2) +O(d^{-2}) \\
    &= \mathrm{KL}\del{f \, \| \, \mathcal{N}\del{m,\sigma^2}}-\frac{d+1}{d} \int \pi(x) \log\del{\frac{M(x)}{M_\infty}} \, dx  \\ & +\frac{1}{d} \int \pi(x)\log(n_z) \, dx + \frac{1}{d}\log\del{\frac{2^{1/2} c_L}{M_\infty \ell_o}}+O(d^{-2}).
    \end{align*}

    Let $g$ be the function from the conclusion of Lemma~\ref{latitude-lemma}. Set $r=(u^2+v^2)^{1/2}$. Then, in the limit $r\to 0$, 
    $$
    \frac{g(u,v)-1}{\ell_o-1} = \frac{v}{2} + Q(u,v) + O(r^3),
    $$
    where 
    $$
    Q(u,v) = \frac{1}{2}\left(c_L^{-2}-1\right)u^2 + \frac{c_{h_o}}{2c_L}uv  + \frac{(\ell_o-1)^2+c_{h_o}^2-3}{8}v^2. 
    $$
    Since $u,v=O(r)$, we also see that $Q(u,v) = O(r^2)$ so that $\frac{g(u,v)-1}{\ell_o-1}=O(r)$ and  
    $$
    \del{\frac{g(u,v)-1}{\ell_o-1}}^2 - \frac{v^2}{4} = \del{\frac{g(u,v)-1}{\ell_o-1} + \frac{v}{2}}\del{\frac{g(u,v)-1}{\ell_o-1} - \frac{v}{2}} = O(r^3). 
    $$
    By Taylor expansion, $\log(1-t)=-t-\frac{1}{2}t^2+O(t^{3})$ in the limit $t\to 0$. This gives us, 
    $$
    \log\del{1 - \frac{g(u,v)-1}{\ell_o-1}} = - \frac{v}{2} - Q(u,v) - \frac{v^2}{8} + O(r^3). 
    $$
    
    Now let $X\sim\pi$ and $Z = \mathrm{SCP}_\theta^{-1}(X)$ define $\bar Y$ and $\bar\xi$ as in Lemma~\ref{empirical-moments-convergence}. Then 
    $$
    \frac{M(X)}{M_\infty} = 1 - \frac{\ell_Z-1}{\ell_o-1}
    $$
    From \eqref{sphere-equation-identity}, we therefore get that there exists $\varepsilon>0$ and $0<C<\infty$ such that for $(\bar Y^2+\bar\xi^2)^{1/2}\leq\varepsilon$, 
    \begin{equation}\label{small-eps-bound}
        \left|\underbrace{\log\del{\frac{M(X)}{M_\infty}} - \del{- \frac{\bar\xi}{2} - Q(\bar Y,\bar \xi) - \frac{\bar \xi^2}{8}}}_{:=R_M}\right| \leq C(\bar Y^2+\bar\xi^2)^{3/2}. 
    \end{equation}
    From the proof of Lemma~\ref{lemma-m-convergence}~\ref{m-convergence}, we get that, for some $\tilde C>0$, 
    $$
    -\log(M(X)) \leq d^{-1/2} \tilde C \|X-\mu\|_2 + \tilde C.  
    $$
    Since $d^{-1/2}\|X-\mu\|_2 \leq d^{-1/2}\|X-\mathbf{1}m\|_2+|m-c_{\mu}|=\sigma(\bar\xi+1)^{1/2}+|m-c_{\mu}|$, we therefore see that, on $(\bar Y^2+\bar\xi^2)^{1/2}>\varepsilon$, we can enlarge $C$ such that
    \begin{equation}\label{full-bound}
    \left| R_M \right|\leq C(\bar Y^2+\bar\xi^2). 
    \end{equation}
    In fact, we can pick $C$ such that this also holds for $(\bar Y^2+\bar\xi^2)^{1/2} \leq \varepsilon$ since $(\bar Y^2+\bar\xi^2)^{3/2}\leq \varepsilon (\bar Y^2+\bar\xi^2)$ on this event. 
    
    From Lemma~\ref{empirical-moments-convergence}, we know that $(\bar Y, \bar \xi)\to 0$ almost surely, hence also $(\bar Y^2 + \bar\xi^2)^{1/2} \stackrel{P}{\to} 0$, and that $d(\bar Y^2 + \bar\xi^2)$ is uniformly integrable. Furthermore, $d(\bar Y^2 + \bar\xi^2) = O_P(1)$, so \eqref{small-eps-bound} gives $|dR_M|\stackrel{P}{\to} 0$ and \eqref{full-bound} shows that $dR_M$ is uniformly integrable. Thus, $d\EE{|R_M|}\to 0$, and, hence, 
    \begin{align*}
    d\EE{\log\frac{M(X)}{M_\infty}} &= d\EE{- \frac{\bar\xi}{2} - Q(\bar Y,\bar \xi) - \frac{\bar \xi^2}{8}} + o(1) \\
    &= -\frac{c_L^{-2}-1}{2} - \frac{c_{h_o}s}{2c_L}-\frac{(\ell_o-1)^2+c_{h_o}^2-2}{8}(k-1)+o(1) \\
    &=-\frac{1}{2}(H_\theta + V_\theta) + \frac{k+1}{4} + o(1). 
    \end{align*}
    This lets us conclude, 
    $$
    \frac{d+1}{d} \int \pi(x) \log\del{\frac{M(x)}{M_\infty}} \, dx = -\frac{1}{2d}\del{H_\theta + V_\theta}+\frac{k+1}{4d}+o(d^{-1}). 
    $$

    We have $1-n_z = (\ell_z-1)(\ell_o-1)+ d^{-1/2}c_{h_o}\sum_{i=1}^d h_{z,i}$. Since $\ell_Z\to 1$ almost surely by Lemma~\ref{lemma-m-convergence} and $\bar Y\to 0$ almost surely, we see, using \eqref{horizontal-expansion-identity}, that $1-n_Z\to 0$ almost surely. Since $n_z$ is bounded from above and away from 0 uniformly in $d$ by Lemma~\ref{deterministic-geometry}~\ref{jacobian-identity} dominated convergence gives us  
    $$
    \left|\frac{1}{d} \int \pi(x)\log(n_z) \, dx \right| = o(d^{-1}).  
    $$

    For the final term, we note that $V_\theta H_\theta - K_\theta^2= \frac{V_\theta}{c_L^2}\del{1-\frac{s^2}{k-1}}=\frac{(\ell_o-1)^2(k-1)}{4c_L^2}\del{1-\frac{s^2}{k-1}}$. 
    \begin{align*}
    -\log(V_\theta H_\theta - K_\theta^2) &= 2\log\del{\frac{2c_L}{\ell_o-1}} - \log\del{k-1-s^2} \\ &= 2\log\del{\frac{2^{1/2}c_L}{\ell_o-1}} - \log\del{k-1-s^2} + \log(2). 
    \end{align*}
    Since $\ell_o(1-M_\infty)=\ell_\infty=1$ under \eqref{equation-optimal-scaling-optimal-parameters}, we also get $M_\infty=\frac{\ell_o-1}{\ell_o}$. Thus, 
    \begin{align*}
    -\frac{1}{2}\log(V_\theta H_\theta - K_\theta^2) = \log\del{\frac{2^{1/2}c_L}{M_\infty\ell_o}} - \frac{1}{2}\log\del{k-1-s^2} + \frac{1}{2}\log(2). 
    \end{align*}

    Putting everything together, we have 
    \begin{align*}
    \frac{\mathrm{KL}\del{\pi_\theta \, \| \, \mathcal{U}\del{C_{\ell_o}^d}}}{d} 
    &= \mathrm{KL}\del{f \, \| \, \mathcal{N}\del{m,\sigma^2}} \\ &+\frac{1}{2d}\del{H_\theta + V_\theta} -\frac{1}{2d}\log(V_\theta H_\theta - K_\theta^2)+\frac{C_f}{d}+o(d^{-1}),
    \end{align*}
    where 
    $$
    C_f = -\frac{k+1}{4} + \frac{1}{2}\log\del{k-1-s^2} - \frac{1}{2}\log(2),
    $$
    which depends only on $f$. 
\end{proof}

\begin{proof}[Proof of Theorem~\ref{theorem-kl-divergence}]
    Direct consequence of Proposition~\ref{proposition-limit-kl-divergence} and Proposition~\ref{proposition-asympotic-kl-behavior}. 
\end{proof}

\begin{proof}[Proof of Corollary~\ref{corollary-asympotic-kl-behavior}]
    Begin by assuming that $r_o = \|o-e_{d+1}\|_2\in(0,1)$ is fixed. Up to constants that do not depend on the projection parameters, we see, by direct calculation, that 
    \begin{align*}
    H_\theta + V_\theta -\log(V_\theta H_\theta-K_\theta^2) =& \del{\frac{c_{h_o}}{r_o c_L}+\frac{sr_o}{2}}^2 +\frac{r_o^2-c_{h_o}^2}{r_o^2c_L^2} - \log\del{\frac{r_o^2-c_{h_o}^2}{r_o^2c_L^2}} \\  &+ \frac{r_o^2(k-1)}{4} -\frac{s^2r_o^2}{4}-\log(r_o^2). 
    \end{align*}
    Using that $1 \leq t-\log(t)$ with equality exactly when $t=1$, we see that $H_\theta + V_\theta -\log(V_\theta H_\theta-K_\theta^2)$ is minimized exactly when 
    $$
    \frac{c_{h_o}}{r_o c_L}+\frac{sr_o}{2} = 0, \qquad \frac{r_o^2-c_{h_o}^2}{r_o^2c_L^2} = 1, 
    $$
    which gives
    \begin{equation}\label{fixed-r_o-optimal}
    c_L = \frac{2}{\sqrt{4+s^2r_o^2}}, \qquad c_{h_o} = \frac{-sr_o^2}{\sqrt{4+s^2r_o^2}},\qquad \ell_o = 1 + \frac{2r_o}{\sqrt{s^2r_o^2+4}}. 
    \end{equation}
    With these choices, we then get, up to an additive constant,
    $$
    H_\theta + V_\theta -\log(V_\theta H_\theta-K_\theta^2) = \frac{r_o^2(k-1)}{4} -\frac{s^2r_o^2}{4}-\log(r_o^2). 
    $$
    
    The derivative with respect to $r_o^2$ is $\frac{k-1-s^2}{4}-\frac{1}{r_o^2}$. When $k-1-s^2>4$, we see that the optimum is attained at $r_o^2 = \frac{4}{k-1-s^2}<1$, which gives 
    $$
    \ell_o = 1 + \frac{2}{\sqrt{k-1}}, \qquad c_{h_o} = \frac{-2s}{(k-1)c_L}, \qquad c_L = \sqrt{1-\frac{s^2}{k-1}}.
    $$
    With this choice, $V_\theta=H_\theta=1$ and $K_\theta=0$.
    
    When $k-1-s^2 \leq 4$, we have, $\frac{k-1}{4}-\frac{s^2}{4}-\frac{1}{r_o^2}<\frac{k-1}{4}-\frac{s^2}{4}-1\leq 0$. Thus, the infimum is approached as the parameters approach the parameter choice given in \eqref{fixed-r_o-optimal} with $r_o=1$. That is, 
    $$
    c_L \to \frac{2}{\sqrt{4+s^2}},\qquad c_{h_o} \to \frac{-s}{\sqrt{4+s^2}}, \qquad \ell_o \to 1 + \frac{2}{\sqrt{4+s^2}}. 
    $$
\end{proof}

\subsection{Proofs for Section~\ref{section-adaptive-scs}}

\begin{lemma}\label{lemma-simultaneous-global-minorization}
    Let $0<c<C$ and let $\Theta$ be a compact restriction of the parameter space for the sub-Cauchy projection such that $\ell_o\geq 1$ for any $\theta=(o,\mu,R,L) \in \Theta$. Let $d\geq 2$ and assume $\pi$ is a strictly positive and continuous density on $\RR^d$ satisfying 
    $$
    \sup_{x\in\RR^d, \theta\in\Theta} \pi(x)J_\theta(\mathrm{SCP}_\theta^{-1}(x)) < \infty.
    $$ 
    There exists $0<\varepsilon<1$ such that for all $\theta\in\Theta$, $h\in[c,C]$, and $x\in\RR^d$, 
    \begin{equation}
        P_{\theta,h}^3(x,\cdot) \geq \varepsilon\pi(\cdot). 
    \end{equation}
\end{lemma}
\begin{proof}
    We aim to adapt \textcite[Proof of Theorem 1]{grazzi2026subcauchysamplingescapingdark}. The proof uses a three-step path $z\to z_1\to z_2\to \tilde z$ on the bright side of the sphere to establish a three-step minorization. 
    
    Recall that $\pi_{\theta}(z) = \pi(\mathrm{SCP}_{\theta}(z))J_\theta(z)$ denotes the density on the sphere with parameters $\theta$. For any $0<\delta<1$, the set
    $$
    \{(\theta, z)\in\Theta\times S^d: \ell_z \leq \ell_o-\delta\}
    $$
    is compact. Thus, by continuity, 
    $$
    \inf_{(\theta, z)\in\Theta\times S^d: \ell_z \leq \ell_o-\delta}\pi_{\theta}(z) \geq \eta_\delta
    $$
    for some $\eta_\delta>0$. Furthermore, by assumption, 
    $$
    \sup_{(\theta, z)\in\Theta\times S^d: \ell_z < \ell_o} \pi_{\theta}(z) \leq M
    $$
    for some $M<\infty.$
    
    From \textcite[Lemma A.14]{milinanni2026rapidmixingstereographicmcmc}, it follows that the density of the raw
    proposal before the $\ell_z<\ell_o$ check is, for $t=\langle z-e_{d+1},\tilde z-e_{d+1}\rangle>0$,
    \[
        q_h^0(z,\tilde z)
        =\frac{\exp\{-(t^{-2}-1)/(2h^2)\}}
        {(2\pi h^2)^{d/2}t^{d+1}},
    \]
    and for $t\leq0$, $q_h^0(z,\tilde z)=0$. In particular, by continuity and by shrinking $\eta_\delta$ if necessary, 
    $$
    \inf_{h\in[c,C]}\inf_{(z,\tilde z)\in S^d\times S^d:\langle z-e_{d+1},\tilde z-e_{d+1}\rangle\geq \delta}q_h^0(z,\tilde z)\geq \eta_\delta >0. 
    $$

    Let $\nu$ denote the surface area measure on $S^d$. For $z\in S^d$ let 
    $$
    \mathrm{HS}(z,\delta') = \{z'\in  S^d : \langle z - e_{d+1}, z' - e_{d+1}\rangle\geq \delta' \}
    $$
    such that $\mathrm{HS}(z,0)$ is the hemisphere from $z$ and $\mathrm{HS}(z,\delta')$ is the hemisphere after cutting the boundary by $\delta'$. Similarly, for $\ell_o\geq 1$, we define 
    $$
    \mathcal{C}^d_{\ell_o}(\delta')=\{z\in S^d : \ell_z < \ell_o-\delta'\}
    $$
    such that $\mathcal{C}^d_{\ell_o}(0)$ is the bright side and $\mathcal{C}^d_{\ell_o}(\delta')$ is the bright side with the boundary cut by $\delta'$. Let $C_{\ell_o}(\delta') = \inf_{z,\tilde z \in \mathcal{C}^d_{\ell_o}} 
    V(\ell_o,\delta',z,\tilde z)$ where
    $$
    V(\ell_o,\delta',z,\tilde z) = \int_{\mathrm{HS}(\tilde z,\delta')\cap\mathcal{C}^d_{\ell_o}(\delta')}\int_{\mathrm{HS}(z,\delta')\cap\mathcal{C}^d_{\ell_o}(\delta')} \mathbbm{1}_{z_1\in\mathrm{HS}(z_2,\delta')}\, d\nu(z_1) \, d\nu(z_2).
    $$
    From \textcite[Proof of Theorem 1]{grazzi2026subcauchysamplingescapingdark}, we know, for any $\ell_o \geq 1$, that $V(\ell_o,0,z,\tilde z)$ is bounded away from 0 uniformly over $z,\tilde z\in\mathcal{C}^d_{\ell_o}$. Furthermore, by dominated convergence, $(\ell_o,\delta',z,\tilde z) \mapsto V(\ell_o,\delta',z,\tilde z)$ is continuous. In particular, for any $\ell_o \geq 1$, $V(\ell_o,0,z,\tilde z)>0$ also holds with $z,\tilde z$ on the dark side boundary. Let 
    $$
    K = \{(\ell_o,z,\tilde z) \in (0,2)\times S^d\times S^d: \ell_z,\ell_{\tilde z} \leq \ell_o, \exists(h_o, \mu, R,L) \text{ s.t. } ((h_o,\ell_o),\mu,R,L)\in\Theta\}.
    $$
    Then, by compactness, $\inf_{(\ell_o,z,\tilde z)\in K} V(\ell_o,0,z,\tilde z)\geq\eta$ for some $\eta>0$. By compactness, we further have that $((\ell_o,z,\tilde z),\delta')\mapsto V(\ell_o,\delta',z,\tilde z)$ is uniformly continuous on $K\times[0,1]$. In particular, we can choose $0<\delta'<1$ such that $\inf_{(\ell_o,z,\tilde z)\in K} V(\ell_o,\delta',z,\tilde z)\geq\eta/2$. 

    \textcite[Proof of Theorem 1]{grazzi2026subcauchysamplingescapingdark} establishes bounds similar to those above with fixed $\theta$ and $h$. With our bounds that hold uniformly over $\theta\in\Theta$ and $h\in[c,C]$, the result follows by repeating the steps used in \textcite[Proof of Theorem 1]{grazzi2026subcauchysamplingescapingdark}. 
\end{proof}

\begin{proof}[Proof of Theorem~\ref{theorem-simultaneous-global-minorization}]
    The second conclusion of the Theorem follows directly from the first. 
    
    From the proof of Lemma~\ref{deterministic-geometry}~\ref{M-bounds}, we have 
    $$
    \frac{1}{M_\theta(x)} \leq \frac{\sqrt{\|\tilde x - h_o\|_2^2 + \ell_o^2}}{1-\|o-e_{d+1} \|_2}
    = \frac{\|(\tilde{x},0)-o\|_2}{1-\|o-e_{d+1} \|_2} \leq 
    \frac{\|\tilde{x}\|_2 + \|o\|_2}{1-\|o-e_{d+1} \|_2}. 
    $$
    By the compactness of $\Theta$, there exists $0<C_\Theta<\infty$ and $0\leq \rho_\Theta<1$ such that, for all $\theta\in\Theta$,
    $$
    \|o-e_{d+1}\|_2\leq \rho_\Theta, \qquad \|\mu\|_2\leq C_\Theta, \qquad R\leq C_\Theta, \qquad \|(RL)^{-1}\|_\mathrm{OP} \leq C_\Theta. 
    $$
    Thus, there exists $0<C_\Theta'<\infty$ such that, for all $\theta\in\Theta$, 
    $$
    M_\theta(x)^{-1} \leq C_\Theta'(\|x\|_2+1).
    $$

    With $x=\mathrm{SCP}_\theta(z)$, using the relation $M_\theta(x)\ell_o=\ell_o-\ell_z$, we can express the Jacobian of the sub-Cauchy projection as 
    $$
        J_\theta(z) = R^d M_\theta(x)^{-(d+1)} \ell_o^{-1} (1-(z-e_{d+1})^\top (o-e_{d+1})). 
    $$
    By compactness and Cauchy-Schwarz, $R^d\ell_o^{-1} (1-(z-e_{d+1})^\top (o-e_{d+1}))$ is bounded uniformly over $\theta\in\Theta$ and $z\in\mathcal{C}^{d}_{\ell_o}$. Hence, by enlarging $C_\Theta'$, 
    $$
    \pi(x) J_\theta(\mathrm{SCP}_\theta^{-1}(x)) \leq C_\Theta' \pi(x) (\|x\|_2+1)^{d+1}. 
    $$
    Finally, since $(\|x\|_2+1)=((\|x\|_2+1)^2)^{1/2}\leq 2^{1/2}(\|x\|_2^2+1^2)^{1/2}$, we see that 
    $$
    \sup_{x\in\RR^d} \pi(x) (\|x\|_2^2+1)^{(d+1)/2}<\infty
    $$
    implies
    $$
    \sup_{x\in\RR^d, \theta\in\Theta} \pi(x) J_\theta(\mathrm{SCP}_\theta^{-1}(x))<\infty
    $$
    which, by Lemma~\ref{lemma-simultaneous-global-minorization}, completes the proof. 
\end{proof}

\section{A CLT for AIR MCMC}
\label{sec:clt}
      
    In this section, we will state and prove a CLT for adaptive MCMC under the AIR framework of \cite{chimisov2018airmarkovchainmonte}. We first describe the AIR Markov chain, referring to \cite{chimisov2018airmarkovchainmonte} for details. In the following, we suppose $0 \in \mathbb{N}$.

    \subsection{The AIR Markov chain}

    Let $\pi$ be a probability measure on a measurable space $(\mathcal{X}, \mathcal{B}(\mathcal{X}))$. 
    Let $\mathcal{P}$ be a collection of transition kernels on $(\mathcal{X}, \mathcal{B}(\mathcal{X}))$, i.e., each $P \in \mathcal{P}$ is a map $P: \mathcal{X} \times \mathcal{B}(\mathcal{X}) \to [0, 1]$, such that for each $x \in \mathcal{X}$, $P(x, \cdot)$ is a probability measure on $(\mathcal{X}, \mathcal{B}(X))$, and for each $A \in \mathcal{B}(\mathcal{X})$, $P(\cdot, A)$ is a measurable function from $\mathcal{X}$ to $[0, 1]$.
    
    Let $\mathcal{M}(P)$ denote the collection of measurable subsets of $\mathcal{P}$. Let $\{T_k\}_{k=1}^{\infty}$ be the sequence of times at which adaptation occurs, and let $T_0 = 0$. Let $\{R_k\}_{k=1}^{\infty}$ be a sequence of adaptation rules such that for each $k \ge 1$, 
    \[
        R_k : \mathcal{X}^{T_k + 1} \times \mathcal{P}^{k} \times \mathcal{M}(\mathcal{P}) \to [0, 1] \text{ is a transition kernel}.
    \]
    This means that for each $h \in \mathcal{X}^{T_k + 1} \times \mathcal{P}^{k}$, $R_k(h, \cdot)$ is a probability measure on $(\mathcal{P}, \mathcal{M}(\mathcal{P}))$, and for each measurable $A \subseteq \mathcal{P}$, the map $h \mapsto R_{k}(\cdot, A)$ is measurable. Let $(x_0, P_0) \in \mathcal{X} \times \mathcal{P}$ be an arbitrary initial condition. Given $\mathcal{P}$, $\{T_k\}_{k=0}^{\infty}$, $\{R_k\}_{k=1}^{\infty}$, $(x_0, P_0)$, the AIR Markov chain is the stochastic process $\{X_t, P_k;\ t \in \mathbb{N}, k \in \mathbb{N}\}$ constructed as follows. 
    
    Set $(X_0, P_0) = (x_0, P_0)$ and suppose for some $k \ge 1$, $\{X_{t}, P_j; \ 0 \le t \le T_{k-1}, 0 \le j \le k -1 \}$ has been defined. Given $(X_{T_{k-1}}, P_{k-1})$, let $\{Y_n\}_{n \in \mathbb{N}}$ be a Markov chain on $\mathcal{X}$ with transition kernel $P_{k-1}$ and initial condition $Y_0 = X_{T_{k-1}}$ independent of $\{X_t, P_j;\ t < T_{k-1}, j < k-1\}$. Set,
    \begin{equation}
    \label{eq:adaptive_x}
        \{X_t\}_{T_{k-1} + 1}^{T_{k}} = \{Y_j\}_{j=1}^{T_k - T_{k-1}}.      
    \end{equation}
    Draw $P_k$ according to the adaptation rule $R_k$, i.e,
    \begin{equation}
    \label{eq:adaptive_y}
         P_{k} \sim R_{k}\left((X_{t})_{t = 0}^{T_k}, (P_j)_{j=0}^{k-1}\right).
    \end{equation}
    Repeat this procedure for $(k+1)$ and so on.

    \subsection{Simultaneous uniform ergodicity and split-chain construction}
    \label{sec:split_chain}

        For an arbitrary transition kernel $P$, we use the functional theoretic notation $Pf(x)$ to denote the function $x \mapsto \int_{\X} f(y)P(x, dy)$. Similarly, we write $\mu P(A)$ to denote the measure $A \mapsto \int_{\X} \mu(dy)P(y, A)$ for any probability measure $\mu$. For a measure $\mu$ and a function $f$ for which the integral exists, we denote $\int_{\X} f(x)\mu(dx)$ by $\mu(f)$. We will suppose that the collection $\mathcal{P}$ of Markov kernels satisfies the following simultaneous minorization condition.

        \begin{assumption}[Simultaneous minorization and ergodicity]
        \label{assum:sim_minor}
            Each $P \in \mathcal{P}$ is a $\pi-$ergodic Markov kernel satisfying, \[
                \pi P = \pi. \numberthis \label{eq:pi_ergodic_P}
            \]
            There exists an integer $m > 0$, an $0 < \epsilon < 1$ and a probability measure $\nu$ on $(\mathcal{X}, \mathcal{B}(X))$ such that for all $x \in \mathcal{X}$, all $A \in \mathcal{B}(\mathcal{X})$, and all $P \in \mathcal{P}$,
            \[
                P^m(x, A) \ge \epsilon \nu(A). \numberthis \label{eq:sim_minor}
            \]
        \end{assumption}

        For any $P \in \mathcal{P}$, the minorization condition \eqref{eq:sim_minor} allows construction of a split chain $\{Y_{k}, \delta_{n}\ ;\ k \ge 0, n \ge 0\}$ on $\X \times \{0, 1\}$ with kernel $\tilde{P}$ such that,
        \begin{align*}
            &\tilde{P}\left(\delta_n = 1, Y_{mn + 1} \in dy_1, \dots, Y_{m(n+1)-1} \in dy_{m-1}, Y_{m(n+1)} \in dy \mid \{Y_k\}_{k=0}^{nm-1}, \{\delta_k\}_{k=0}^{n-1}, Y_{nm} = x\right) \\
            &\quad = \frac{\epsilon \nu(dy)}{P^m(x, dy)}P(x, dy_1), \dots P(y_{m-1}, dy).
        \end{align*}
        \begin{align*}
            &\tilde{P}\left(\delta_n = 0, Y_{mn + 1} \in dy_1, \dots, Y_{m(n+1)-1} \in dy_{m-1}, Y_{m(n+1)} \in dy \mid \{Y_k\}_{k=0}^{nm-1}, \{\delta_k\}_{k=0}^{n-1}, Y_{nm} = x\right) \\
            &\quad = \frac{(1-\epsilon) K_{P}(x, dy)}{P^m(x, dy)}P(x, dy_1), \dots P(y_{m-1}, dy).
        \end{align*}
        where
        \[
            K_P(x, A) = \frac{P^m(x, A) - \epsilon \nu(A)}{1 - \epsilon}, \quad x \in \X, A \in \B(\X). \numberthis \label{eq:residual}
        \]
        The marginal distribution of $\{Y_t\}_{t \in \mathbb{N}}$ in the split-chain is that of a Markov chain with kernel $P$, and the split-chain $m$-skeleton, $\{Y_{mn},\delta_n; n\in \mathbb{N}\}$, possesses an atom $\X \times \{1\}$, see, e.g., \cite{bednorz_regeneration_2008}. For any probability measure $\mu$ on $(\X, \B(\X))$, let $\tilde{\mu}$ denote the product measure on $\X \times \{0, 1\}$ given by $\mu(A \times \{i\}) = \epsilon^i(1 - \epsilon)^{1-i}\mu(A)$ for all $i \in \{0, 1\}$ and $A \in \B(\X)$. Let $\tilde{\mathbb{P}}_{\tilde{\mu}, P}$ denote the law of split-chain corresponding to kernel $P$, initialized at $(Y_0, \delta_0) \sim \tilde{\mu}$ and let $\tilde{\mathbb{E}}_{\tilde{\mu}, P}$ denote the corresponding expectation. With a slight abuse of notation, we will use $\tilde{\mathbb{P}}_{x_0, P}$ and $\tilde{\mathbb{E}}_{x_0, P}$ to denote the law and expectation of the split-chain corresponding to the initial condition $Y_0 = x_0$ and $\delta_0 \sim \text{Bernoulli}(\epsilon)$.

        We can now reconstruct the AIR Markov chain $\{X_t, P_k;\ t \in \mathbb{N}, k \in \mathbb{N}\}$ using split chains as follows. Set $(X_0, P_0) = (x_0, P_0)$ and suppose for some $k \ge 1$, $\{X_{t}, P_j; \ 0 \le t \le T_{k-1}, 0 \le j \le k -1 \}$ has been defined. Given $(X_{T_{k-1}}, P_{k-1})$, let $\{X^k_n, \delta^k_{j};\ n \in \mathbb{N}, j \in \mathbb{N}\}$ be the split-chain corresponding to kernel $P_{k-1}$ with initial condition $X^k_0 = {X_{T_{k-1}}}$ and $\delta^k_0 \sim \text{Bernoulli}(\epsilon)$, independent of $\{X_t, P_j;\ t < T_{k-1}, j < k-1\}$. Set,
        \begin{equation}
        \label{eq:adaptive_x_split}
            \{X_t\}_{T_{k-1} + 1}^{T_{k}} = \{X^{k}_j\}_{j=1}^{T_k - T_{k-1}}.
        \end{equation}
        Draw $P_k$ according to the adaptation rule $R_k$, i.e,
        \begin{equation}
        \label{eq:adaptive_y_split}
             P_{k} \sim R_{k}\left((X_{t})_{t = 0}^{T_k}, (P_j)_{j=0}^{k-1}\right).
        \end{equation}
        Repeat this procedure for $(k+1)$ and so on.

        Let $\mathbb{P}_{(x_0, P_0)}$ denote the probability measure induced on $\mathcal{X}^{\infty} \times \mathcal{P}^{\infty}$ by $\{X_t, P_k;\ t \in \mathbb{N}, k \in \mathbb{N}\}$, and let $\mathbb{E}_{(x_0, P_0)}$ denote the corresponding expectation. Let $\mathcal F_0=\sigma(X_0,P_0)$ and, for each $k\ge1$, define
        \[
            \mathcal F_k
            = \mathcal F_{k-1}\vee
              \sigma\bigl(X_{T_{k-1}+1},\ldots,X_{T_k},P_k\bigr). \numberthis \label{eq:air_filtration}
        \]
        Thus, $\mathcal F_k$ records the history of the AIR chain through
        time $T_k$, including the choice of kernel $P_k$ for the next block.
        Write $\mathcal F_\infty=\sigma(\bigcup_{k\ge0}\mathcal F_k)$.

    \subsection{CLT for AIR MCMC}

         Let $L^2_0(\pi) = \{f: \pi(f^2) < \infty, \pi(f) = 0\}$. Let $f \in L^2_0(\pi)$. We make the following assumptions on $f$ and the sequence of adaptation times. 

        \begin{assumption}[Adaptation lag lengths]
        \label{assum:lags}
            Define $t_k$ by $t_k = T_{k} - T_{k-1}$. For some $\beta > 1$ and $c_1, c_2 \ge 1$,
            \[
                c_1k^{\beta} \le t_k \le c_2 k^{\beta} \quad \forall k \ge 1.
            \]
            Additionally, $t_k > m$ for all $k$ where $m$ be as in Assumption~\ref{assum:sim_minor}.
        \end{assumption}

         For $P \in \mathcal{P}$, let $\sigma^2(f, P)$ denote the asymptotic variance in the corresponding Markov chain CLT, i.e.,
        \[
            \sigma^2(f, P) = \pi(f^2) + 2\pi\left(\sum_{s=1}^{\infty}fP^sf\right), \quad f \in L^2_0(\pi),\ P \in \mathcal{P}. \numberthis \label{eq:asymp_var}
        \]

        \begin{assumption}[Asymptotic variance]
        \label{assum:asymp_variance}
            There exists a random variable $\sigma^2(f)$ such that $\mathbb{P}_{(x_0, P_0)}(\sigma^2(f) \ge 0) = 1$ and,
            \[
                \frac{1}{T_n}\sum_{k=1}^n t_k\sigma^2(f, P_{k-1}) \ \overset{p}{\longrightarrow}\ \sigma^2(f)
            \]
            as $n \to \infty$.
        \end{assumption}

        \begin{assumption}[Initial excursions]
        \label{assum:initial_excursion}
            For each $k \ge 1$, let $S^k_0 = \inf\{j \ge 0: \delta^k_j = 1\}$. For all $(x_0, P_0) \in \X \times \mathcal{P}$,
            \[
                \frac{1}{\sqrt{T_n}}\sum_{k=1}^n\sum_{s=1}^{(S^k_0 + 1)m-1} f(X^k_s) \overset{p}{\longrightarrow} 0
            \]
            as $n \to \infty$.
        \end{assumption}

        We now state the main results of this section.

        \begin{theorem}[CLT at adaptation times]
        \label{thm:clt_adapt}
            Suppose Assumptions~\ref{assum:sim_minor} and \ref{assum:lags} hold. Let $f \in L^2_0(\pi)$ be such that Assumptions~\ref{assum:asymp_variance} and \ref{assum:initial_excursion} also hold. Let $\sigma(f)$ be as in Assumption \ref{assum:asymp_variance}. Then, for all $(X_0, P_0) \in \X \times \mathcal{P}$,
            \[
                \frac{1}{\sqrt{T_n}}\sum_{j=1}^{T_n} f(X_j) {\longrightarrow}\sigma(f)Z \quad \text{ as } n \to \infty,
            \]
            $\mathcal{F}_{\infty}$-stably, where $Z \sim N(0, 1)$ is independent of the AIR Markov chain.
        \end{theorem}

        \begin{theorem}[CLT at arbitrary times]
        \label{thm:clt_arbit}
             Suppose Assumptions~\ref{assum:sim_minor} and \ref{assum:lags} hold. Let $f \in L^2_0(\pi)$ be such that Assumptions~\ref{assum:asymp_variance} and \ref{assum:initial_excursion} also hold. Suppose additionally, $g := |f| - \pi(|f|)$ satisfies Assumption~\ref{assum:initial_excursion}. Let $\sigma(f)$ be as in Assumption \ref{assum:asymp_variance}. Then, for all $(X_0, P_0) \in \X \times \mathcal{P}$,
            \[
                \frac{1}{\sqrt{t}}\sum_{j=1}^{t} f(X_j) {\longrightarrow}\sigma(f)Z \quad \text{ as } t \to \infty,
            \]
            $\mathcal{F}_{\infty}$-stably, where $Z \sim N(0, 1)$ is independent of the AIR Markov chain.
        \end{theorem}

    \subsection{Sufficient conditions for the AIR CLT}
    \label{sec:suff_condn}

        Throughout this section, suppose that Assumptions~\ref{assum:sim_minor} and \ref{assum:lags} hold. We give sufficient conditions for Assumption~\ref{assum:initial_excursion}. The conditions below also imply this assumption for $g:=|f|-\pi(|f|)$, as required by Theorem~\ref{thm:clt_arbit}.

        Let $P \in \mathcal{P}$. Let $\{Y_n, \delta_n;\ n \in \mathbb{N}, j \in \mathbb{N}\}$ be the split-chain corresponding to the kernel $P$ as described in Section~\ref{sec:split_chain}. Let $S_0 = \inf\{j \ge 0: \delta_j =1\}$. Define
        \begin{equation}
        \label{eq:hfpx}
            H_{f,P}(x) := \tilde{\mathbb{E}}_{x, P}\left[\sum_{s=0}^{(S_0 + 1)m-1}\left|f(Y_s)\right|\right], \quad x \in \mathcal{X}.
        \end{equation}

        \begin{proposition}
        \label{propo:envelope}
            Let $f \in L^2_0(\pi)$. Suppose there exists a measurable $G_f:\mathcal X\to[0,\infty]$ with $\pi(G_f)<\infty$ such that $H_{f, P}(x) \le G_f(x)$ for all $x \in \mathcal{X}$ and $P \in \mathcal{P}$. If Assumptions~\ref{assum:sim_minor} and \ref{assum:lags} hold, then both, $f$ and $g = |f| - \pi(|f|)$, satisfy Assumption~\ref{assum:initial_excursion}.
        \end{proposition}
        
        Proposition~\ref{propo:envelope} implies that if the expectation in \eqref{eq:hfpx} remains uniformly bounded in $P$ by a $\pi$-integrable function $G_f$, then Assumption~\ref{assum:initial_excursion} holds. Next, we give three conditions that yield explicit envelopes $G_f$ that satisfy the conditions of Proposition~\ref{propo:envelope}. First, the usual drift condition for functions bounded in $V$-norm.
    
    \begin{proposition}
    \label{propo:drift}
        Suppose there exists a measurable function $V \ge 1$, constants $0 \le \lambda < 1$, $0 <b < \infty$, such that
        \begin{equation}
        \label{eq:drift}
            PV(x) \le \lambda V(x) + b, \quad x \in \mathcal{X}, P \in \mathcal{P}.
        \end{equation}
        Let $f \in L^2_0(\pi)$ be bounded in $V$-norm, i.e., $\sup_x |f(x)|/V(x) < c$ for some $c > 0$. Suppose Assumption~\ref{assum:sim_minor} holds. Then, conditions of Proposition~\ref{propo:envelope} are satisfied by,
        \[
            G_f(x) = \frac{c}{1 - \lambda}\left(V(x) + \frac{mb}{\epsilon}\right).
        \]
    \end{proposition}

    When $f$ is bounded, no drift calculation is needed. Indeed, for bounded $f$, $H_{f,P}(x) \le m\|f\|_{\infty}/\epsilon$ for all $x$ and $P$. For unbounded $f$, finding a common drift function satisfying \eqref{eq:drift} can be restrictive. Below, we provide a different sufficient condition which will be easier to verify in practice for a given $f$.

    \begin{proposition}
    \label{propo:fdrift}
        Suppose Assumption~\ref{assum:sim_minor} holds. Let $f \in L^2_0(\pi)$. Suppose there exist constants $a > 0$ and $b \ge 0$ such that,
        \[
            \sup_{P \in \mathcal{P}} Pf^2 \le a f^2 + b. \numberthis \label{eq:fdrift}
        \]
        Then, 
        \begin{enumerate}[label = (\roman*)]
            \item if $0< a \le 1$, conditions of Proposition~\ref{propo:envelope} are satisfied by,
            \[
                G_f(x) = \frac{m}{1 - \sqrt{1 - \epsilon}}\sqrt{f^2 + \frac{bm}{1 - \sqrt{1 - \epsilon}}}.\numberthis \label{eq:gf1}
            \]
            \item if $1 < a < (1 - \epsilon)^{-1/m}$, conditions of Proposition~\ref{propo:envelope} are satisfied by,
            \[
                G_f(x) = \frac{\sum_{s=0}^{m-1} a^{s/2}}{1 - \sqrt{(1 - \epsilon)a^m}}\sqrt{f^2 + \frac{b}{a - 1}}.\numberthis \label{eq:gf2}
            \]
        \end{enumerate}        
    \end{proposition}

    \begin{remark}
        If $f \in L^2_0(\pi)$ satisfies \eqref{eq:fdrift} with $a < 1$ and some $b \ge 0$, then $V = 1 + f^2$ satisfies \eqref{eq:drift} with $\lambda = a$ and $b' = (b+1-a)>0$. Hence, Proposition~\ref{propo:fdrift} is covered by Proposition~\ref{propo:drift} in this case. The usefulness, thus, of Proposition~\ref{propo:fdrift} is in that it allows $a \ge 1$. Moreover, like Proposition~\ref{propo:drift} if there is a measurable $V: \X \to [1, \infty)$ for which \eqref{eq:fdrift} holds, then for any $f \in L^2_0(\pi)$ satisfying $\sup_{x}|f(x)|/V(x) < c$ for some $c > 0$, $G_f = cG_V$ satisfies the conditions of Proposition~\ref{propo:envelope}.  
    \end{remark}

    Finally, suppose $\mathcal{P}$ is a parameterized Metropolis-Hastings kernel. The following result gives sufficient conditions on $\mathcal{P}$ that ensure that Assumption~\ref{assum:initial_excursion} holds for all $f \in L^2_0(\pi)$. 

    \begin{proposition}
    \label{propo:mh_sufficient}
        Let $\mu$ be a $\sigma$-finite non-atomic reference measure on $(\mathcal{X}, \mathcal{B}(\mathcal{X}))$ and suppose that $\pi(dx) = p(x)\mu(dx)$ with $0 < p(x) < \infty$ for all $x$. Let $\{Q_{\gamma}, \gamma \in \mathcal{Y}\}$ be a family of kernels such that for each $\gamma \in \mathcal{Y}$, $Q_{\gamma}: \mathcal{X} \times \mathcal{B}(\mathcal{X}) \to [0, 1]$ is a transition kernel and there exists a $q_{\gamma}$ such that,
        \[
            Q_{\gamma}(x, dy) = q_{\gamma}(y \mid x)\mu(dy), \quad x, y \in \mathcal{X}.  \numberthis \label{eq:mhproposal}
        \]
        For each $\gamma$, define the Metropolis-Hastings kernel $P_{\gamma}$,
        \[
            P_{\gamma}(x, A) := \int_{A} \alpha(x, y)Q_{\gamma}(x, dy) + \delta_x(A)\left(1 - \int_{\mathcal{X}}\alpha(x, y)Q_{\gamma}(x, dy)\right), \quad x \in \mathcal{X}, A \in \mathcal{B}(\mathcal{X}), \numberthis \label{eq:mhkernel}
        \]
        where
        \[
            \alpha(x, y) = \min\left\{1, \frac{p(y)q_{\gamma}(x \mid y)}{p(x)q_{\gamma}(y \mid x)}\right\}. \numberthis \label{eq:mhprob}
        \]        
        
        Let $\mathcal{P} := \{P_{\gamma}, \gamma \in \mathcal{Y}\}$ and suppose Assumption \ref{assum:sim_minor} holds for $\mathcal{P}$. Suppose there exists an $h: \mathcal{X} \to (0, \infty)$, and $0 < \kappa \le 1$ such that,
        \[
            q_{\gamma}(y \mid x) \le h(y), \quad \int h^{\kappa}(x)p^{1-\kappa}(x)\mu(dx) < \infty, \numberthis \label{eq:mhcondn}
        \]
        uniformly in $x$ and $\gamma$. Additionally suppose Assumption~\ref{assum:lags} holds with $\beta > 2/\kappa - 1$. Then, Assumption~\ref{assum:initial_excursion} holds for all $f \in L^2_0(\pi)$.
    \end{proposition}

\section{Proof of AIR CLT}
\label{sec:clt_proof}

    \subsection{Non-asymptotic bounds for non-adaptive CLT}
    \label{sec:non_asymp}
    We collect some non-asymptotic bounds that will be useful in the later sections. Let $f \in L^2_0(\pi)$ and $P \in \mathcal{P}$ be arbitrary and suppose that Assumption~\ref{assum:sim_minor} holds. Let $\{Y_n, \delta_n;\ n \in \mathbb{N}, j \in \mathbb{N}\}$ be the split-chain corresponding to the kernel $P$ as described in Section~\ref{sec:split_chain}. Define the sequence of entrance times $\{S_n\}_{n \ge 0}$ by 
    \begin{equation}
    \label{eq:stop_times_non}
        S_{0} = \inf\{n \ge 0 : \delta_{n} = 1\}, \quad S_j = \inf\{n > S_{j-1}: \delta_{n} =1\}.
    \end{equation}
    Define $N(t)$ by
    \begin{equation}
    \label{eq:Nk_non}
        N(t) = \inf\{j \ge 0: (S_j + 1)m > t \}.
    \end{equation}
    Let 
    \[
        \xi_j = \sum_{s=(S_{j-1} + 1)m}^{(S_{j} + 1)m - 1} f(Y_s), \quad j \ge 1; \quad \tilde{\Xi}(t) = \sum_{j=1}^{N(t)} \xi_j.
    \]
    Recall that $\tilde{\mathbb{P}}_{\mu, P}$ denotes the law of the split-chain corresponding to the kernel $P$ and the initial distribution $\mu$, and $\tilde{\mathbb{E}}_{\mu, P}$ denotes the corresponding expectation. The following result is immediate from \cite{bednorz_regeneration_2008}.
    \begin{lemma}
    \label{lemma:Xi_moment}
        Let $f \in L^2_0(\pi)$ and $P \in \mathcal{P}$ be arbitrary and suppose that Assumption~\ref{assum:sim_minor} holds. The sequence $\{\xi_j\}_{j \ge 1}$ is $1$-dependent and identically distributed. Also, for any initial distribution $\mu$,
        \[
            \tilde{\mathbb{E}}_{\mu, P}\left(\xi_1\right) = \tilde{\mathbb{E}}_{\tilde{\nu}, P}(\xi_1) = 0; \quad 
            \tilde{\mathbb{E}}_{\mu, P}\left[\left(\xi_1\right)^2\right] = \tilde{\mathbb{E}}_{\tilde{\nu}, P} \left[\left(\xi_1\right)^2\right] \le \frac{m^2 \pi(f^2)}{\epsilon}\left(1 + \frac{2}{1 - \sqrt{1 -\epsilon}}\right).
        \]
        And so, there exists a $C > 0$ such that for all $t > 0$,
        \[
            \tilde{\mathbb{E}}_{\mu, P} \tilde{\Xi}(t) = 0; \quad 
            \tilde{\mathbb{E}}_{\mu, P}\left[\left(\tilde{\Xi}(t)\right)^2\right] \le \frac{8m^2 \pi(f^2)}{\epsilon}\left(1 + \frac{2}{1 - \sqrt{1 -\epsilon}}\right)\left(\left\lfloor\frac{t}{m}\right\rfloor\right).
        \]
    \end{lemma}
    \begin{proof}
        The $1$-dependence and identically distributed follows from combining Lemma~3.1 and Lemma~3.3 of \cite{bednorz_regeneration_2008}. By Corollary 5.4 of \cite{bednorz_regeneration_2008}, $\tilde{\mathbb{E}}_{\tilde{\nu}, P}\left(\xi_1\right) = \epsilon^{-1}m\pi(f) = 0$. Following the calculations after the proof of Corollary 5.4 in \cite{bednorz_regeneration_2008},
        \[
            \tilde{\mathbb{E}}_{\tilde{\nu}, P}\left[\left(\xi_1\right)^2\right] \le \epsilon^{-1}m^2\pi(f^2) + 2\epsilon^{-1}m^2\pi(f^2)\sum_{k=1}^{\infty}(1 - \epsilon)^{(k-1)/2} = \frac{m^2 \pi(f^2)}{\epsilon}\left(1 + \frac{2}{1 - \sqrt{1 -\epsilon}}\right).
        \]
        This proves the first part.
        
        For $\tilde{\Xi}_k$, we will use Wald's identity to show that the expectation is $0$. To that end, consider, for any $j \ge 1$,
        \[
           \tilde{\mathbb{E}}_{\tilde{\nu}, P} \left(\xi_j 1(N(t) \ge j)\right) = \tilde{\mathbb{E}}_{\tilde{\nu}, P} \left(\xi_j1((S_{j-1} + 1)m \le t)\right).
        \]
        But also given $S_{j-1}$, it follows that $Y_{(S_{j-1} +1)m} \sim \nu$ and so,
        \begin{align*}
            \tilde{\mathbb{E}}_{\tilde{\nu}, P} \left(\xi_j1((S_{j-1} + 1)m \le t)\right) &= \tilde{\mathbb{E}}_{\tilde{\nu}, P}\left[\mathbb{E}_{\tilde{\nu}, P} \left(\xi_j1((S_{j-1} + 1)m \le t) \mid S_{j-1}\right) \right] \\
            &= \tilde{\mathbb{E}}_{\tilde{\nu}, P} \left(\mathbb{E}_{\tilde{\nu}, P}(\xi_1)1((S_{j-1} + 1)m \le t) \right) \\
            &= \tilde{\mathbb{E}}_{\tilde{\nu}, P}\left(\xi_1\right)\mathbb{P}_{\tilde{\nu}, P} \left(\{(S_{j-1} + 1)m \le t\}\right).
        \end{align*}
        Wald's identity then gives $\tilde{\mathbb{E}}_{\tilde{\nu}, P}(\tilde{\Xi}(t)) = \tilde{\mathbb{E}}_{\tilde{\nu}, P}(\xi_1) \cdot \tilde{\mathbb{E}}_{\tilde{\nu}, P}(N(t)) = 0$ for all $t > 0$.

        For the second moment of $\tilde{\Xi}(t)$, let $n^*(t) = \lfloor t/m\rfloor$. From \eqref{eq:Nk_non},
        \[
            N(t) = \inf\{j \ge 0: S_j \ge n^*(t)\} = \sum_{j=0}^{n^*(t)-1} 1(\delta_j = 1) \le n^*(t).
        \]
        This means,
        \begin{align*}
            \tilde{\mathbb{E}}_{\tilde{\nu}, P}\left((\tilde{\Xi}(t))^2\right) &\le \tilde{\mathbb{E}}_{\tilde{\nu}, P}\left(\max_{1 \le \ell \le n^*(t)}\left(\sum_{j=1}^{\ell} \xi_j \right)^2\right),
        \end{align*}
        almost surely. Now consider the right-hand side. The sequence $\{\xi_j\}_{j \ge 1}$ is not necessarily a martingale. So, we cannot apply Doob's inequality directly. Since $\{\xi_j\}_{j \ge 1}$ is $1$-dependent, we split the sum into odd and even terms to yield two independent sequences and then apply the maximal inequality.
        
        \begin{align*}
            &\tilde{\mathbb{E}}_{\tilde{\nu}, P}\left(\max_{1 \le \ell \le n^*(t)}\left(\sum_{j=1}^{\ell} \xi_j \right)^2\right) \\
            &\quad \le 2 \tilde{\mathbb{E}}_{\tilde{\nu}, P}\left(\max_{1 \le \ell \le n^*(t)}\left(\sum_{\substack{j=1 \\ j \text{ odd}}}^{\ell} \xi_j \right)^2\right) + 2\tilde{\mathbb{E}}_{\tilde{\nu}, P}\left(\max_{1 \le \ell \le n^*(t)}\left(\sum_{\substack{j=1 \\ j \text{ even}}}^{\ell} \xi_j \right)^2\right) \\
            &\quad \le 8\tilde{\mathbb{E}}_{\tilde{\nu}, P}\left(\left(\sum_{\substack{j=1 \\ j \text{ odd}}}^{n^*(t)} \xi_j \right)^2\right) + 8\tilde{\mathbb{E}}_{\tilde{\nu}, P}\left(\left(\sum_{\substack{j=1\\ j \text{ even}}}^{n^*(t)} \xi_j \right)^2\right) \\
            &\quad = 8 n^*(t) \tilde{\mathbb{E}}_{\tilde{\nu}, P}\left((\xi_1)^2\right).
        \end{align*}
        The result follows using the upper bound on $\tilde{\mathbb{E}}_{\tilde{\nu}, P}(\xi_1)^2$ and sicne $n^*(t) = \lfloor t/m\rfloor$.
    \end{proof}

    Recall that $\sigma^2(f, P)$ denotes the asymptotic variance in the CLT for a fixed kernel $P$ given by \eqref{eq:asymp_var}.

    \begin{lemma}
    \label{lemma:finite_var}
        Let $f \in L^2_0(\pi)$ and $P \in \mathcal{P}$ be arbitrary and suppose that Assumption~\ref{assum:sim_minor} holds. Then, 
        \[
            \sigma^2(f, P) \le 3m \pi(f^2)\left(1 + \frac{2}{1 - \sqrt{1 -\epsilon}}\right).
        \]
        Also, for any $n \ge 1$,
        \[
            \tilde{\mathbb{E}}_{\tilde{\nu}, P}\left[\left(\sum_{j=1}^n \xi_j\right)^2 \right] = \frac{n m}{\epsilon} \sigma^2(f, P) - 2 \tilde{\mathbb{E}}_{\tilde{\nu}, P}\left(\xi_1\xi_2\right).
        \]
        
    \end{lemma}
    \begin{proof}
        From Theorem 4.1 of \cite{bednorz_regeneration_2008}, we have,
         \begin{equation}
         \label{eq:asymp_var_regen}
            \sigma^2(f, P) = \frac{\epsilon}{m} \left(\tilde{\mathbb{E}}_{\tilde{\nu}, P}\left[\left(\xi_1\right)^2\right] + 2\tilde{\mathbb{E}}_{\tilde{\nu}, P}\left[\xi_1\xi_2\right]\right). 
        \end{equation}
        So, the first part follows from Lemma~\ref{lemma:Xi_moment} and the Cauchy--Schwarz inequality. For the second part, consider
        \begin{align*}
            \tilde{\mathbb{E}}_{\tilde{\nu}, P}\left[\left(\sum_{j=1}^n \xi_j\right)^2 \right]
            &= \mathbb{E}\left[\sum_{j=1}^{n} (\xi_j)^2 + 2\sum_{j < j'}^{n} \xi_j\xi_{j'}\right] \\
            &= n\cdot\tilde{\mathbb{E}}_{\tilde{\nu}, P}[(\xi_1)^2] + 2(n - 1)\cdot \tilde{\mathbb{E}}_{\tilde{\nu}, P}\left(\xi_1\xi_2\right), \numberthis \label{eq:variance_1}
        \end{align*}
        because the sequence $\{\xi_j\}_{j \ge 1}$ is $1$-dependent. 
        Using \eqref{eq:asymp_var_regen} in \eqref{eq:variance_1} gives the result.
    \end{proof}

    \subsection{AIR Markov chain at adaptation times}

    Let $n \ge 1$ be arbitrary. From \eqref{eq:adaptive_x_split} and \eqref{eq:adaptive_y_split},
    \begin{align*}
        \sum_{s=1}^{T_n} f(X_s) &= \sum_{k=1}^{n} \sum_{s = 1}^{T_{k} - T_{k-1}} f(X^{k}_s), \numberthis \label{eq:ft_split_1}
    \end{align*}
    where, for $k\ge 1$, recall that $\{X^{k}_n, \delta^{k}_j\ ;\  n \in \mathbb{N}, j \in \mathbb{N}\}$ is the split-chain corresponding to the kernel $P_{k-1}$ and with initial condition $X^k_0 = {X_{T_{k-1}}}$ and $\delta^k_0 \sim \text{Bernoulli}(\epsilon)$.
    We will prove the CLT using the regeneration approach in \cite{chimisov2018airmarkovchainmonte}. Towards that end, for each $k$, define the sequence of entrance times $\{S^k_n\}_{n \ge 0}$ by 
    \begin{equation}
    \label{eq:stop_times}
        S^k_{0} = \inf\{n \ge 0 : \delta^k_{n} = 1\}, \quad S^k_j = \inf\{n > S^k_{j-1}: \delta^k_{n} =1\},
    \end{equation}
    corresponding to the $k$-th split chain $\{X^{k}_n, \delta^{k}_j\ ;\  n \in \mathbb{N}, j \in \mathbb{N}\}$. Define $N_k$ by
    \begin{equation}
    \label{eq:Nk}
        N_k = \inf\{j \ge 0: (S^k_j + 1)m > t_k \}.
    \end{equation}
    We can write,
    \begin{align*}
        \sum_{s=1}^{t_k} f(X^k_s) &= \sum_{s=1}^{(S^k_{0} + 1)m-1} f(X^k_s) + \sum_{j=1}^{N_k} \sum_{s=(S^k_{j-1} + 1)m}^{(S^k_{j} + 1)m - 1} f(X^k_s) -\sum_{s = t_k+1}^{(S^k_{N_k} + 1)m-1} f(X^k_s),
    \end{align*}
    for each $k \ge 1$. Let 
    \[
        \xi^k_j = \sum_{s=(S^k_{j-1} + 1)m}^{(S^k_{j} + 1)m - 1} f(X^k_s), \quad j \ge 1, \ k \ge 1. \numberthis \label{eq:xijk}
    \]
    We can rewrite \eqref{eq:ft_split_1} as,
    \begin{align*}
        \sum_{s=1}^{T_n} f(X_s) &= \sum_{k=1}^n\sum_{s=1}^{(S^k_{0} + 1)m - 1} f(X^k_s) + \sum_{k=1}^n\sum_{j=1}^{N_k} \xi^k_j -\sum_{k=1}^n\sum_{s = t_k + 1}^{(S^k_{N_k} + 1)m-1} f(X^k_s)\numberthis \label{eq:ft_split_2}
    \end{align*}

    For each $k$, let 
    \[
        \underline{\Delta}_k = \sum_{s=1}^{(S^k_{0} + 1)m - 1} f(X^k_s), \quad \bar{\Delta}_k = \sum_{s = t_k + 1}^{(S^k_{N_k} + 1)m-1} f(X^k_s). \numberthis \label{eq:Deltas_clt}
    \]
    Let $n_k = \lfloor t_k/m \rfloor$. Let $N_k^{*} = \lfloor \epsilon n_k \rfloor$ and 
    \begin{equation}
    \label{eq:xij_Xik}
        \Xi_k = \sum_{j=1}^{N^*_k} \xi^k_j, \quad \tilde{\Xi}_k = \sum_{j=1}^{N_k} \xi^k_j,
    \end{equation}
    where $\xi^k_j$ is as defined in \eqref{eq:xijk}.
    Let $\tilde{N}_k = \max\{N_k, N^*_k\}$ and $L_k = \max\{t_k, (S^{k}_{\tilde{N}_k} + 1)m - 1\}$. Define a sequence of $\sigma$-algebras as follows:
    \[
        \mathcal{G}_0 = \mathcal{F}_0; \qquad \mathcal{G}_k = \mathcal{G}_{k-1} \vee \sigma\left(\{X^{k}_n\}_{n=1}^{L_k} \cup \{\delta^{k}_j\}_{j=0}^{S^k_{\tilde{N}_k}} \cup \{P_{k}\}\right), \quad k \ge 1. \numberthis \label{eq:split_filtration}
    \]
    Write $\mathcal{G}_\infty=\sigma(\bigcup_{k\ge0}\mathcal G_k)$. Since $L_k \ge t_k$, it follows that $\mathcal{F}_k \subseteq \mathcal{G}_{k}$ for all $k$ and $\mathcal{F}_{\infty} \subseteq \mathcal{G}_{\infty}$. This means that $\mathcal{G}_k$ contains more information than that generated by the AIR chain. However, by construction the update $R_k$ uses only the observed AIR history. And so, given $\mathcal{G}_{k-1}$, the $k$-th adaptation block has the split-chain law with initial condition $X_{T_{k-1}}$ and kernel $P_{k-1}$. 
    
    Let $\Xi_0 = \tilde{\Xi}_0 = 0$ without loss of generality. Then, both, $(\Xi_k)_{k=0}^{\infty}$ and $(\tilde{\Xi}_k)_{k=0}^{\infty}$ are adapted to the filtration $\{\mathcal{G}_k\}_{k=0}^{\infty}$ by construction. Using \eqref{eq:Deltas_clt} and \eqref{eq:xij_Xik} in \eqref{eq:ft_split_2},
    \begin{align*}
        \sum_{s=1}^{T_n} f(X_s) &= \sum_{k=1}^n \underline{\Delta}_k + \sum_{k=1}^n \Xi_k + \left(\sum_{k=1}^n \tilde{\Xi}_k - \sum_{k=1}^n \Xi_k\right) -\sum_{k=1}^n\bar{\Delta}_k \\
        &= M^{(1)}_n+M^{(2)}_n+M^{(3)}_n+M^{(4)}_n\numberthis \label{eq:ft_split_3}
    \end{align*}    
    
    By Assumption~\ref{assum:initial_excursion}, $M_n^{(1)}/\sqrt{T_n} \to 0$, in probability as $n \to \infty$. We will show that under the assumptions of Theorem~\ref{thm:clt_adapt}, $M^{(3)}_n$, and $M^{(4)}$ vanish to $0$ after appropriate normalization as $n \to \infty$, and that $M^{(2)}_n/\sqrt{T_n}$ converges in distribution to an appropriate Gaussian random variable.

\subsection{Martingale CLT for $M^{(2)}_n$}
    In this section, we will prove the CLT for $M^{(2)}_n$. From \eqref{eq:ft_split_3},
    \[
        \frac{M^{(2)}_n}{\sqrt{T}_n} = \frac{1}{\sqrt{T_n}}\sum_{k=1}^n \Xi_{k}, \quad n = 1, 2, \dots.
    \]
    
    \begin{lemma}
    \label{lemma:Xi_mgale}
        Let $f \in L^2_0(\pi)$ be arbitrary and suppose that Assumption~\ref{assum:sim_minor} holds. The sequence $(\Xi_k)_{k=1}^{\infty}$ is a square-integrable martingale difference sequence with respect to the filtration $\{\mathcal{G}_k\}_{k=0}^{\infty}$.
    \end{lemma}
    \begin{proof}
        By construction, given $\mathcal{G}_{k-1}$, the sequence $\{\xi^k_j\}_{j \ge 1}$ depends only on the $k$-th split chain $\{X^k_n, \delta^k_j; \ n \in \mathbb{N}, j \in \mathbb{N}\}$ corresponding to kernel $P_{k-1}$. Then by Lemma~\ref{lemma:Xi_moment}, and since $N^*_k$ is deterministic for each $k$, 
        \[
            \mathbb{E}(\Xi_k \mid \mathcal{G}_{k-1}) = N^*_k\mathbb{E}(\xi^k_1 \mid  \mathcal{G}_{k-1}) = N^*_k\tilde{\mathbb{E}}_{\tilde{\nu}, P_{k-1}}(\xi^k_1) = 0
        \]
        Thus, $(\Xi_k)_{k=1}^{\infty}$ is a martingale difference sequence with respect to the filtration $\{\mathcal{G}_k\}_{k=0}^{\infty}$. The square-integrability also follows from the upper bound in Lemma~\ref{lemma:Xi_moment}.
    \end{proof}
        
    To establish the CLT for $M^{(2)}_n/\sqrt{T_n}$, we will verify the conditions of \textcite[][Theorem 6.2.3]{hausler_stable_2015}, i.e., we will show that the asymptotic variance is finite and verify Lindeberg's condition. 

        \begin{lemma}
        \label{lemma:asymp_variance}
            Suppose Assumptions~\ref{assum:sim_minor}, \ref{assum:lags}, and \ref{assum:asymp_variance} all hold and let $\sigma^2(f)$ be as in Assumption~\ref{assum:asymp_variance}. Then,
            \[
                \frac{1}{T_{n}}\sum_{k=1}^n \mathbb{E}\left[\left(\Xi_k\right)^2 \mid \mathcal{G}_{k-1}\right] \overset{p}\longrightarrow \sigma^2(f),
            \]
            as $n \to \infty$.
        \end{lemma}
        \begin{proof}
        Let $k$ be arbitrary and large enough such that $N^*_k > 1$. By Lemma~\ref{lemma:finite_var},
        \begin{align*}
            \mathbb{E}\left[\left(\Xi_k\right)^2 \mid \mathcal{G}_{k-1}\right] = \frac{N^*_k m}{\epsilon} \sigma^2(f, P_{k-1}) - 2 \tilde{\mathbb{E}}_{\tilde{\nu}, P_{k-1}}\left(\xi_1\xi_2\right)\numberthis \label{eq:condn_variance}
        \end{align*}
        For any $k$, $|mN^*_k/\epsilon - t_k| = O(1)$. Moreover by Lemma~\ref{lemma:finite_var}, $\sigma^2(f, P_{k-1})$ is uniformly bounded in $k$. Thus,
        \[
            \left|\frac{1}{T_n}\sum_{k=1}^n \frac{N^*_km}{\epsilon}\sigma^2(f, P_{k-1}) - \frac{1}{T_n}\sum_{k=1}^n t_k\sigma^2(f, P_{k-1})\right| = O(n/T_n) \numberthis \label{eq:condn_variance2}
        \]
        as $n \to \infty$. Also, the Cauchy-Schwartz inequality and Lemma \ref{lemma:Xi_moment} gives,
        \[
            \left|\tilde{\mathbb{E}}_{\tilde{\nu}, P_{k-1}}\left(\xi_1\xi_2\right)\right| \le \sqrt{\tilde{\mathbb{E}}_{\tilde{\nu}, P_{k-1}}\left(\left(\xi_1\right)^2\right) \tilde{\mathbb{E}}_{\tilde{\nu}, P_{k-1}}\left(\left(\xi_1\right)^2\right)}\le \frac{m^2 \pi(f^2)}{\epsilon}\left(1 + \frac{2}{1 - \sqrt{1 -\epsilon}}\right), 
        \]
        So,
        \begin{align*}
            \frac{2}{T_{n}}\left|\sum_{k=1}^n \tilde{\mathbb{E}}_{\tilde{\nu}, P_{k-1}}\left(\xi_1\xi_2\right)\right| &\le \frac{2m^2 \pi(f^2)}{\epsilon}\left(1 + \frac{2}{1 - \sqrt{1 -\epsilon}}\right)\frac{n}{T_{n}} = O(n/T_n) \numberthis \label{eq:condn_variance3}
        \end{align*}
        as $n \to \infty$. 

        From \eqref{eq:condn_variance}, \eqref{eq:condn_variance2}, and \eqref{eq:condn_variance3}, and using triangle inequality, we get,
        \[
            \left|\frac{1}{T_n}\sum_{k=1}^n \mathbb{E}\left[\left(\Xi_k\right)^2 \mid \mathcal{G}_{k-1}\right] - \frac{1}{T_n}\sum_{k=1}^n t_k\sigma^2(f, P_{k-1})\right| = O(n/T_n)
        \]     
        By Assumption~\ref{assum:lags}, $n/T_n = \Theta(n^{-\beta})$ for some $\beta > 0$ and so the above quantity goes to $0$ as $n \to \infty$. The result then follows by Assumption \ref{assum:asymp_variance}.  
        \end{proof}

    It remains to verify the Lindeberg condition, which we do in the following lemma.

    \begin{lemma}
    \label{lemma:lindeberg}
        Suppose Assumptions~\ref{assum:sim_minor} and \ref{assum:lags} hold. For any $\delta > 0$,
        \[
            \frac{1}{T_n}\sum_{k=1}^n \mathbb{E}\left[\Xi_k^2\cdot1(|\Xi_k| > \delta\sqrt{T_n}) \mid \mathcal{G}_{k-1}\right] \overset{p}{\longrightarrow} 0
        \]
        as $n \to \infty$.
    \end{lemma}
    \begin{proof}
        For any $n$ let $A_n > 0$ be arbitrary and define
        \[
            g = f1(|f| \le A_n ) - \pi\left(f1(|f| \le A_n)\right); \quad h = f - g.
        \]
        Then, $|g| \le 2A_n$ and $\pi(h^2) < \infty$ and $\pi(h^2) \to 0$ as $A_n \to \infty$. Let $\xi^k_j(f)$ denote the sum over $j$-th regeneration excursion in the $k$-th adaptation step for function $f$, i.e., $\xi^k_j(f) = \sum_{s=(S^k_{j-1}+1)m}^{(S^k_j + 1)m-1} f(X^k_s)$. Then, $\xi^k_j(f) = \xi^k_j(g) + \xi^k_j(h)$ for all $j, k$. Similarly, denote by $\Xi_k(f)$, $\Xi_k(g)$, and $\Xi_k(h)$, the corresponding sum over regeneration blocks, i.e., 
        \[
            \Xi_k(f) = \sum_{j=1}^{N^{*}_k} \xi^k_j(f) = \sum_{j=1}^{N^{*}_k} \xi^k_j(g) + \sum_{j=1}^{N^{*}_k} \xi^k_j(h) = \Xi_k(g) + \Xi_k(h).
        \]
    Now, we use the following identity for any $x = y + z$
        \[
            x^21(|x| > a) \le 2y^21(|y| > a/2) + 4z^2.
        \]
        Putting $y = \Xi_k(g)$, $z = \Xi_k(h)$, and $a = \delta\sqrt{T_n}$ gives,
        \begin{align*}
            &\mathbb{E}\left[\Xi_k^2\cdot1(|\Xi_k| > \delta\sqrt{T_n}) \mid \mathcal{G}_{k-1}\right] \\
            &\quad \le 2\mathbb{E}\left[\Xi^2_k(g)\cdot1(|\Xi_k(g)| > \delta\sqrt{T_n}/2) \mid \mathcal{G}_{k-1}\right] + 4\mathbb{E}\left[\Xi_k^2(h)\mid \mathcal{G}_{k-1}\right] \numberthis \label{eq:decompose_lindeberg}
        \end{align*}

        Consider the first term. By the Cauchy--Schwarz inequality,
        \begin{equation}
        \label{eq:cs_g}
            \mathbb{E}\left[\Xi^2_k(g)\cdot1(|\Xi_k(g)| > \delta\sqrt{T_n}/2) \mid \mathcal{G}_{k-1}\right] \le \frac{4\mathbb{E}\left[\Xi^4_k(g)\mid \mathcal{G}_{k-1}\right]}{\delta^2T_{n}}.
        \end{equation}
        Now,
        \[
            \Xi^4_k(g) = \left(\sum_{j=1}^{N^{*}_k} \xi^k_j(g)\right)^4 \le \max_{1\le m \le N^{*}_k} \left(\sum_{j=1}^{m} \xi^k_j(g)\right)^4.
        \]
        Once again, splitting the sum into odd and even terms and applying Doob's maximal inequality, we get
        \[
            \mathbb{E}\left[\Xi^4_k(g)\mid \mathcal{G}_{k-1}\right] \le \frac{2048}{81}\left(\mathbb{E}\left[\left(\sum_{\substack{j=1 \\ j \text{ odd}}}^{N^{*}_k} \xi^k_j(g)\right)^4 \mid \mathcal{G}_{k-1}\right] + \mathbb{E}\left[\left(\sum_{\substack{j=1 \\ j \text{ even}}}^{N^{*}_k} \xi^k_j(g)\right)^4 \mid \mathcal{G}_{k-1}\right]\right)
        \]
        Since $\pi(g) = 0$, Lemma~\ref{lemma:Xi_moment} applied to $g$ implies $\mathbb{E}(\xi^k_{j}(g) \mid \mathcal{G}_{k-1}) = 0$ for all $j$ and $k$. Moreover, since $\{\xi^k_j\}$ are identically distributed and independent within the odd and even sequences, we get that after expanding the fourth power,
        \begin{equation}
        \label{eq:ek4g_split}
            \mathbb{E}\left[\Xi^4_k(g)\mid \mathcal{G}_{k-1}\right] \le \frac{2048}{81}\left(N^{*}_k \cdot \mathbb{E}\left[\left(\xi^k_1(g)\right)^4 \mid \mathcal{G}_{k-1}\right] + 6(N^*_{k})^2 \cdot \left(\mathbb{E}\left[\left(\xi^k_1(g)\right)^2 \mid \mathcal{G}_{k-1}\right]\right)^2\right).
        \end{equation}
        Now, observe that for all $k = 1, \dots, n$, and $j \ge 1$
        \[
            |\xi^k_j(g)| \le \sum_{s=(S^k_{j-1}+1)m}^{(S^k_{j}+1)m-1} |g(X^k_s)| \le 2mA_n(S^k_j - S^k_{j-1}) =: 2mA_nG^k_j
        \]
        where by construction $G^k_j = S^k_j - S^k_{j-1}$ are Geometric$(\epsilon)$ random variables. In particular, this implies
        \[
            \mathbb{E}\left[\left(\xi^k_1(g)\right)^2 \mid \mathcal{G}_{k-1}\right] \le 8m^2A^2_n\epsilon^{-2}; \quad \mathbb{E}\left[\left(\xi^k_1(g)\right)^4 \mid \mathcal{G}_{k-1}\right] \le 384m^4A^4_n\epsilon^{-4}.
        \]
        Using these bounds in \eqref{eq:ek4g_split}, and simplifying the expressions yields,
        \begin{equation*}
            \mathbb{E}\left[\Xi^4_k(g)\mid \mathcal{G}_{k-1}\right] \le \frac{2^{18}}{3^3}\cdot\frac{m^4}{\epsilon^4}\cdot A^4_n\left(N^{*}_k + (N^*_{k})^2\right) \le \frac{2^{18}}{3^3}\cdot\frac{m^2}{\epsilon^4}\cdot A^4_nt_k^2,
        \end{equation*}
        because, recall that $N^{*}_k \le n_k \le t_k/m$. 
        Also, since, $c^{-1}k^{\beta} \le t_k \le ck^{\beta}$, \eqref{eq:cs_g} gives,
        \begin{align*}
            \frac{1}{T_n} \sum_{k=1}^n \mathbb{E}\left[\Xi^2_k(g)\cdot1(|\Xi_k(g)| > \delta\sqrt{T_n}/2) \mid \mathcal{G}_{k-1}\right] &\le \frac{2^{20}}{3^3}\cdot\frac{m^2}{\epsilon^4}\cdot \frac{1}{\delta^2 T^2_n} \sum_{k=1}^n A^4_nt^2_k \\
            &\le \frac{2^{20}}{3^3}\cdot\frac{m^2}{\delta^2\epsilon^4}\cdot \frac{c^4A^4_nn^{2\beta + 1}}{n^{2(\beta + 1)}}.
        \end{align*}
        Let $A_n = n^{\alpha}$ for any $0 < \alpha < 1/4$, then the right hand side goes to $0$ as $n \to \infty$.        

        And so,
        \begin{equation}
        \label{eq:ek2g_converge}
            \frac{1}{T_n} \sum_{k=1}^n \mathbb{E}\left[\Xi^2_k(g)\cdot1(|\Xi_k(g)| > \delta\sqrt{T_n}/2) \mid \mathcal{G}_{k-1}\right] \longrightarrow 0
        \end{equation}
        as $n \to \infty$.

        For the second term, we can do a similar decomposition into odd-even sequences and apply Doob's inequality to obtain
        \begin{align*}
            \mathbb{E}(\Xi^2_k(h)\mid \mathcal{G}_{k-1}) &\le 2\left(\mathbb{E}\left[\left(\sum_{\substack{j=1 \\ j \text{ odd}}}^{N^{*}_k} \xi^k_j(h)\right)^2 \mid \mathcal{G}_{k-1}\right] + \mathbb{E}\left[\left(\sum_{\substack{j=1 \\ j \text{ even}}}^{N^{*}_k} \xi^k_j(h)\right)^2 \mid \mathcal{G}_{k-1}\right]\right) \\
            &\le 8N^{*}_k\mathbb{E}((\xi^k_1(h))^2 \mid \mathcal{G}_{k-1}) \\
            &\le \frac{8t_km\pi(h^2)}{\epsilon} \left(1 + \frac{2}{1 - \sqrt{1-\epsilon}}\right).
        \end{align*}
        The last inequality follows from Lemma~\ref{lemma:Xi_moment}. Then, from the above, we get
        \[
            \frac{1}{T_n} \sum_{k=1}^n \mathbb{E}(\Xi^2_k(h)\mid \mathcal{G}_{k-1}) \le \frac{8m\pi(h^2)}{\epsilon} \left(1 + \frac{2}{1 - \sqrt{1-\epsilon}}\right).
        \]
        But $h = f1(|f| > A_n) - \pi(f1(|f| > A_n))$ and $A_n = n^{\alpha}$ with $\alpha > 0$. Since $\pi(f^2) < \infty$, it follows that $\pi(h^2) \to 0$ as $n \to \infty$.
    \end{proof}

    \begin{theorem}
    \label{thm:m2}
        Suppose Assumptions~\ref{assum:sim_minor}, \ref{assum:lags}, and \ref{assum:asymp_variance} all hold. Let $\sigma(f)$ be as in Assumption \ref{assum:asymp_variance}. Then, 
        \[
            \frac{1}{\sqrt{T_n}}M^{(2)}_n {\longrightarrow}\ \sigma(f)Z \quad \text{ as } n \to \infty,
        \]
        $\mathcal{F}_{\infty}$-stably, where $\mathcal{F}_{\infty}$ is the $\sigma$-field generated by the the AIR Markov chain and $Z \sim N(0, 1)$ is independent of $\mathcal{F}_{\infty}$.
    \end{theorem}

    \begin{proof}
        By Lemma~\ref{lemma:Xi_mgale}, $(E_k)_{k\ge 1}$ is a square-integrable martingale difference sequence with respect to the filtration $\{\mathcal{G}_k\}_{k = 0}^{\infty}$. Since $\sqrt{T_n} \to \infty$ as $n \to \infty$, combining Lemmas~\ref{lemma:asymp_variance} and~\ref{lemma:lindeberg} with \textcite[][Theorem 6.23]{hausler_stable_2015} gives,
        \[
          \frac{1}{\sqrt{T_n}} M_n^{(2)} = \frac{1}{\sqrt{T_n}}\sum_{k=1}^n \Xi_k \longrightarrow\ \sigma(f)Z \quad \text{ as } n \to \infty,
        \]
        $\mathcal{G}_{\infty}$-stably where $Z \sim N(0, 1)$ is independent of $\mathcal{G}_{\infty}$. Since $\mathcal{F}_{\infty} \subseteq \mathcal{G}_{\infty}$, the asserted $\mathcal{F}_{\infty}$-stable convergence follows.
    \end{proof}   

\subsection{Controlling other terms}

    In this section, we show that under the assumptions of Theorem~\ref{thm:clt_adapt}, the terms $M^{(3)}$ and $M^{(4)}$ in \eqref{eq:ft_split_3} go to $0$ as $n \to \infty$ after appropriate normalization.
       
    \begin{lemma}
    \label{lemma:random_replace}
        Suppose Assumptions~\ref{assum:sim_minor} and \ref{assum:lags} hold. Then,
        \begin{equation}
        \label{eq:random_replace}
            \frac{1}{\sqrt{T_n}}M^{(3)}_{n} = \frac{1}{\sqrt{T_n}}\left(\sum_{k=1}^n \tilde{\Xi}_k - \sum_{k=1}^n \Xi_k\right) \overset{p}{\longrightarrow} 0
        \end{equation}
    as $n \to \infty$.
    \end{lemma}
    \begin{proof}
        Write $D_k = \tilde{\Xi}_k - \Xi_k$ and define the event $A_k := \{|N_k - N^{*}_k| \le n_k^{3/4}\}$. For $k$ big enough, $N^{*}_k = \lfloor \epsilon n_{k}\rfloor > n_k^{3/4}$. In fact, $n_{k}^{3/4}/N^{*}_k \to 0$ as $k \to \infty$. Then,
        \begin{equation}
        \label{eq:dk_split}
            \frac{1}{\sqrt{T_n}}M^{(3)}_n = \frac{1}{\sqrt{T_n}}\sum_{k=1}^n D_k = \frac{1}{\sqrt{T_n}}\sum_{k=1}^n D_k1_{A_k} + \frac{1}{\sqrt{T_n}}\sum_{k=1}^n D_k1_{A_k^c}.            
        \end{equation}
        Consider the second term first. From \eqref{eq:Nk},
        \[
            N_k = \inf\{j \ge 0: S^k_j \ge n_k \} = \sum_{j=0}^{n_k-1} 1(\delta_j = 1).
        \]
        So, $N_k \sim \text{Bin}(n_k, \epsilon)$ and for sufficiently large $k$, 
        \begin{equation}
        \label{eq:prob_akc}
            \mathbb{P}(A^c_k \mid \mathcal{G}_{k-1}) = \mathbb{P}\left(|N_k - N^{*}_k| > n^{3/4}_k \mid \mathcal{G}_{k-1}\right) \le 2\exp\left(-cn^{1/2}_k\right).
        \end{equation}
        for some universal constant $c > 0$. Since $n_k = \Theta(t_k) = \Theta(k^{\beta})$ with $\beta > 1$, it follows that $\sum_{k=1}^{\infty} \mathbb{E}(\mathbb{P}(A^c_k \mid \mathcal{G}_{k-1})) < \infty$. By the Borel--Cantelli Lemma, $1_{A^c_k} = 0$ eventually. This implies that
        \begin{equation}
        \label{eq:dk_1}
            \frac{1}{\sqrt{T_n}}\sum_{k=1}^n D_k1_{A_k^c} \overset{p}{\longrightarrow} 0, \quad \text{as }  n \to \infty.
        \end{equation}
    
        Now consider the first term. Observe that $\mathbb{E}(D_k \mid \mathcal{G}_{k-1}) = 0$. However, it is not necessarily true that $\mathbb{E}(D_k1_{A_k} \mid \mathcal{G}_{k-1}) = 0$ even though $D_k$ is just a sum over a random number of regeneration cycles. This is because the random number depends on the future information and affects the distribution of regeneration cycles to be summed. Let $\mu_k = \mathbb{E}(D_k1_{A_k} \mid \mathcal{G}_{k-1})$. We will first show that
        \begin{equation}
        \label{eq:dka-uk}
            \frac{1}{\sqrt{T_n}} \sum_{k=1}^n (D_k1_{A_k} - \mu_k) \overset{p}{\longrightarrow} 0, \quad \text{as }  n \to \infty.
        \end{equation}
        Let $\delta > 0$ be arbitrary. Then, by Markov's inequality,
        \begin{align*}
        \label{eq:dk_markov}
            \mathbb{P}\left(\left|\sum_{k=1}^n (D_k1_{A_k} - \mu_k)\right|> \delta \sqrt{T_n}\right) &\le  \frac{\sum_{k=1}^n\mathbb{E}\left[\mathbb{E}\left[\left(D_k1_{A_k} - \mu_k\right)^2\mid \mathcal{G}_{k-1}\right]\right]}{\delta^2 T_n} \\
            &\le \frac{\sum_{k=1}^n\mathbb{E}\left[\mathbb{E}\left[\left(D_k1_{A_k}\right)^2\mid \mathcal{G}_{k-1}\right]\right]}{\delta^2 T_n}. \numberthis
        \end{align*}
        For any $k$, define,
        \[
            \bar{A}_k = \{N^{*}_k - n^{3/4}_k \le N_k < N^{*}_k\}, \quad \underline{A}_k = \{N^{*}_k \le N_k \le N^{*}_k + n^{3/4}_k\} 
        \]
        Then, $A_k = \bar{A}_k \sqcup \underline{A}_k$, and,
        \begin{align*}
            \mathbb{E}\left(D^2_k1_{A_k} \mid \mathcal{G}_{k-1}\right) &= \mathbb{E}\left(D^2_k1_{\bar{A}_k} \mid \mathcal{G}_{k-1}\right) + \mathbb{E}\left(D^2_k1_{\underline{A}_k} \mid \mathcal{G}_{k-1}\right)
        \end{align*}
        Consider $\mathbb{E}\left(D^2_k1_{\bar{A}_k} \mid \mathcal{G}_{k-1}\right)$. Then,
        \[
            \mathbb{E}\left(D^2_k1_{\bar{A}_k} \mid \mathcal{G}_{k-1}\right) = \mathbb{E}\left(\left(\sum_{j=N_k + 1}^{N^*_k} \xi^k_j \right)^2  1_{\bar{A}_k} \mid \mathcal{G}_{k-1}\right) \le \mathbb{E}\left(\max_{N^*_{k} - n^{3/4}_k \le \ell \le N^*_k}\left(\sum_{j=\ell}^{N^*_k} \xi^k_j \right)^2\mid \mathcal{G}_{k-1}\right).
        \]
        Splitting into odd-even sums and applying the maximal inequality as in the proof of Lemma \ref{lemma:Xi_moment} gives,
        \begin{align*}
            &\mathbb{E}\left(\max_{N^*_{k} - n^{3/4}_k \le \ell \le N^*_k}\left(\sum_{j=\ell}^{N^*_k} \xi^k_j \right)^2\mid \mathcal{G}_{k-1}\right)  \le 8 n_k^{3/4} \mathbb{E}\left((\xi^k_1)^2 \mid \mathcal{G}_{k-1}\right).
        \end{align*}

        Similarly, we can bound $\mathbb{E}\left(D^2_k1_{\underline{A}_k} \mid \mathcal{G}_{k-1}\right) \le 8 n_k^{3/4} \mathbb{E}\left((\xi^k_1)^2 \mid \mathcal{G}_{k-1}\right)$. Together, this gives
        \begin{align*}
            \mathbb{E}\left(D^2_k1_{A_k} \mid \mathcal{G}_{k-1}\right) \le 16 n_k^{3/4} \mathbb{E}\left((\xi^k_1)^2 \mid \mathcal{G}_{k-1}\right) = 16 n_k^{3/4} \tilde{\mathbb{E}}_{\tilde{\nu}, P_{k-1}}\left((\xi^k_1)^2\right).
        \end{align*}
        Putting this in \eqref{eq:dk_markov},
        \begin{align*}
            \mathbb{P}\left(\left|\sum_{k=1}^n (D_k1_{A_k} - \mu_k)\right|> \delta \sqrt{T_n}\right) \le \frac{16}{\delta^2 T_n}\sum_{k=1}^n n_k^{3/4} \mathbb{E}\left[\tilde{\mathbb{E}}_{\tilde{\nu}, P_{k-1}}\left((\xi^k_1)^2\right)\right].
        \end{align*}
        Finally, by the fact that $n_k = \Theta(t_k) = \Theta(k^{\beta})$, and from Lemma~\ref{lemma:Xi_moment}, there exists some constant $C_1$ such that,
        \begin{equation*}
            \mathbb{P}\left(\left|\sum_{k=1}^n (D_k1_{A_k} - \mu_k)\right|> \delta \sqrt{T_n}\right) \le C_1n^{-\beta/4}.
        \end{equation*}
        The right-hand side goes to $0$ as $n \to \infty$ and thus \eqref{eq:dka-uk} holds. 
        
        It now remains to show that $\sum_{k} \mu_k/\sqrt{T_n} \to 0$ in probability as $n \to \infty$. Consider $\mu_k$. Since $D_k$ is centered, $\mu_k = -\mathbb{E}(D_k1_{A_k^c} \mid \mathcal{G}_{k-1})$. Using Cauchy--Schwarz inequality,
        \[
            |\mu_k| \le \left(\mathbb{E}(D^2_k \mid \mathcal{G}_{k-1})\right)^{1/2}\cdot \left(\mathbb{P}(A^c_k \mid \mathcal{G}_{k-1})\right)^{1/2}.
        \]
        Also, from Lemma \ref{lemma:Xi_moment}, 
        \[
            \mathbb{E}(D^2_k \mid \mathcal{G}_{k-1}) \le 2\left(\mathbb{E}(\Xi^2_k \mid \mathcal{G}_{k-1}) + \mathbb{E}(\tilde{\Xi}^2_k \mid \mathcal{G}_{k-1})\right) \le 4Cn_k.
        \]
        Then \eqref{eq:prob_akc} gives,
        \[
            |\mu_k| \le \left(\mathbb{E}(D^2_k \mid \mathcal{G}_{k-1})\right)^{1/2}\cdot \left(\mathbb{P}(A^c_k \mid \mathcal{G}_{k-1})\right)^{1/2} \le 4C^{1/2}n^{1/2}_k\exp\left(-cn^{1/2}_k\right).
        \]
        Finally, since $n_k = \Theta(k^{\beta})$ with $\beta > 1$, we have that $\sum_{k=1}^{\infty} n^{1/2}_k\exp(-cn_k^{1/2}) < \infty$. This means $\sum_{k} |\mu_k|/\sqrt{T_n} \to 0$ as $n \to \infty$ and, hence,
        \[
            \frac{1}{\sqrt{T_n}}\sum_{k=1}^n \mu_k \overset{p}{\longrightarrow} 0, \quad \text{as }  n \to \infty.
        \]
        Finally, we get \eqref{eq:random_replace} by combining the above with \eqref{eq:dk_split}, \eqref{eq:dk_1}, and \eqref{eq:dka-uk}.
        \end{proof}

    \begin{proposition}
        \label{propo:domination}
        Suppose Assumption \ref{assum:sim_minor} holds. Then, for any finite collection $\{(\tau_1, P_1)$, $(\tau_2, P_2)$, $\dots$, $(\tau_n, P_n)\} \subset \mathbb{N} \times \mathcal{P}$, 
        \[
            \nu P^{\tau_1}_{1}\dots P^{\tau_n}_{n} \le \frac{1}{\epsilon} \pi.
        \]    
    \end{proposition}
    \begin{proof}
        Assumption \ref{assum:sim_minor} gives $P^m(x, dy) \ge \epsilon\nu(dy)$ for all $x, y$ and all $P \in \mathcal{P}$. Multiplying by $\pi(dx)$ on both sides and integrating out $x$ gives, $\pi(dx) \ge \epsilon\nu(dx)$ for all $x$. The rest follows due to the stationarity of $\pi$ with respect to each $P_j$.
    \end{proof}

    \begin{lemma}
    \label{lemma:m4}
        Suppose Assumptions~\ref{assum:sim_minor} and \ref{assum:lags} hold. Then,
        \[
            \frac{1}{\sqrt{T_n}}M_n^{(4)} \overset{p}{\longrightarrow} 0, \quad \text{ as } n \to \infty.
        \]
        
    \end{lemma}

    \begin{proof}
        For each $k \ge 1$, define,
        \[
            \bar{\Delta}_k := \sum_{s = t_k+1}^{(S^k_{N_k} + 1)m -1} f(X^k_s) = \bar{\Delta}_k 1_{\{N_k = 0\}} + \bar{\Delta}_k1_{\{N_k > 0\}},
        \]
        where $N_k$ is defined in \eqref{eq:Nk}.
        Since $\mathbb{P}(N_k = 0 \mid \mathcal{G}_{k-1}) = (1 - \epsilon)^{n_k}$ and $n_k = \Theta(k^{\beta})$ for some $\beta > 0$, it follows that,
    \begin{equation}
    \label{eq:prob_regen}
        \sum_{k=1}^{\infty} \mathbb{E}\left(\mathbb{P}(N_k = 0 \mid \mathcal{G}_{k-1})\right) = \sum_{k=1}^{\infty} (1 - \epsilon)^{n_k} < \infty.
    \end{equation}
    Thus, Borel-Cantelli lemma implies that $1_{\{N_k = 0\}} = 0$ eventually and, hence,
    \[
        \frac{1}{\sqrt{T_n}}\sum_{k=1}^n \bar{\Delta}_k1_{\{N_k = 0\}} \overset{p}{\longrightarrow} 0, \quad \text{ as } n \to \infty.
    \]

        It remains to work on $\{N_k > 0\}$. First, since $n_km \le t_{k}$,
        \[
            |\bar{\Delta}_k| \le \sum_{s = t_{k} + 1}^{(S^k_{N_k} + 1)m - 1}\left|f(X^k_s)\right| \le \sum_{s = n_km}^{(S^k_{N_k} + 1)m - 1}\left|f(X^k_s)\right|.
        \]
        The idea here is that on the event $\{N_k > 0\}$ there is at least one regeneration event before time $t_k + 1$ i.e. $(S^k_0 + 1)m \le t_{k}$. And so, conditioned on the event $\{S^k_0 = j\}$, it follows that $X^k_{n_km} \sim \nu P^{(n_k -j - 1)m}_{{k-1}}$. This is the same approach as used in \cite{latuszynski_nonasymptotic_2013}. We get,
        \begin{align*}
            &\mathbb{E}\left[\left(\sum_{s = n_km}^{(S^k_{N_k} + 1)m - 1}\left|f(X^k_s)\right|\right)1_{\{N_k > 0\}} \mid \mathcal{G}_{k-1}\right] \\
            &\quad = \sum_{j= 0}^{n_k-1} \mathbb{E}\left[\left(\sum_{s = n_km}^{(S^k_{N_k} + 1)m - 1}\left|f(X^k_s)\right|\right)1_{\{N_k > 0\}} \mid S^k_0 = j, \mathcal{G}_{k-1}\right]\mathbb{P}(S^k_0 = j) \\
            &\quad = \sum_{j= 0}^{n_k-1} \mathbb{E}_{\nu  P_{k-1}^{(n_k-j-1)m}}\left[\left(\sum_{s = 0}^{(S^k_{0} + 1)m - 1}\left|f(X^k_s)\right|\right)\mid P_{k-1}\right]\mathbb{P}(S^k_0 = j).
        \end{align*}
        But by Proposition \ref{propo:domination},
        \begin{align*}
            &\mathbb{E}_{\nu  P_{k-1}^{(n_k-j-1)m}}\left[\left(\sum_{s = 0}^{(S^k_{0} + 1)m - 1}\left|f(X^k_s)\right|\right)\mid P_{k-1}\right] \\
            &\quad = \nu  P_{k-1}^{(n_k-j-1)m}\left(\mathbb{E}_{x}\left[\sum_{s = 0}^{(S^k_{0} + 1)m - 1}\left|f(X^k_s)\right|\mid P_{k-1}\right]\right)\\
            &\quad \le \frac{1}{\epsilon} \pi\left(\mathbb{E}_{x}\left[\sum_{s = 0}^{(S^k_{0} + 1)m - 1}\left|f(X^k_s)\right|\mid P_{k-1}\right]\right),
        \end{align*}
        which is independent of $j$. And so,
        \[
            \mathbb{E}\left[\left(\sum_{s = n_km}^{(S^k_{N_k} + 1)m - 1}\left|f(X^k_s)\right|\right)1_{\{N_k > 0\}} \mid \mathcal{G}_{k-1}\right] \le \frac{1}{\epsilon} \pi\left(\mathbb{E}_{x}\left[\sum_{s = 0}^{(S^k_{0} + 1)m - 1}\left|f(X^k_s)\right|\mid P_{k-1}\right]\right).
        \]
        Now, consider the final term.
        \begin{align*}
            &\pi\left(\mathbb{E}_{x}\left[\sum_{s = 0}^{(S^k_{0} + 1)m - 1}\left|f(X^k_s)\right|\mid P_{k-1}\right]\right)\\
            &\quad = \sum_{j=0}^{\infty} \sum_{r = 0}^{m-1} \mathbb{E}_{\pi}\left[\left|f(X^k_{jm + r})\right|1(S^k_0 \ge j)\mid \mathcal{G}_{k-1}\right] \\
            &\quad \le \sum_{j=0}^{\infty}\sum_{r = 0}^{m-1} \left(\mathbb{E}_{\pi}\left[f^2(X^k_{jm + r})\mid P_{k-1}\right]\right)^{1/2}\left(\mathbb{P}\left(S^k_0 \ge j\mid \mathcal{G}_{k-1}\right)\right)^{1/2}\\
            &\quad = \frac{m(\pi(f^2))^{1/2}}{1 - \sqrt{1-\epsilon}},
        \end{align*}
        since $\mathbb{P}\left(S^k_0 = j\mid \mathcal{G}_{k-1}\right) = \epsilon(1 - \epsilon)^{j}$ for $j = 0, 1,2, \dots$.
        This implies that,
         \[
            \mathbb{E}\left(\left|\bar{\Delta}_k\right|1_{\{N_k > 0\}} \mid \mathcal{G}_{k-1}\right) \le \frac{m(\pi(f^2))^{1/2}}{\epsilon(1 - \sqrt{1-\epsilon})}.
        \]
        Furthermore,
        \[
            \mathbb{E}\left[\left|\frac{1}{\sqrt{T_n}}\sum_{k=1}^n \bar{\Delta}_k1_{\{N_k > 0\}}\right|\right] \le \frac{1}{\sqrt{T_n}}\sum_{k=1}^n \mathbb{E}\left[\mathbb{E}\left(\left|\bar{\Delta}_k\right|1_{\{N_k > 0\}} \mid \mathcal{G}_{k-1}\right)\right] \le \frac{m(\pi(f^2))^{1/2}}{\epsilon(1 - \sqrt{1-\epsilon})}\cdot\frac{n}{\sqrt{T_n}}.
        \]
        The right-hand side goes to $0$ since $T_n = \Theta(n^{\beta + 1})$ and $\beta > 1$. The result then follows.
    \end{proof}

    \subsection{Proof of Theorem~\ref{thm:clt_adapt} and Theorem~\ref{thm:clt_arbit}}
        We are now ready to prove the AIR CLT.

    \begin{proof}[Proof of Theorem~\ref{thm:clt_adapt}]
        From~\eqref{eq:ft_split_3},
        \[
            \frac{1}{\sqrt{T_n}}\sum_{s=1}^{T_n} f(X_s) = \frac{1}{\sqrt{T_n}} M^{(2)}_n + \frac{1}{\sqrt{T_n}}\left(M^{(1)}_n + M^{(3)}_n+ M^{(4)}_n\right).
        \]
        The result follows by combining Assumption~\ref{assum:initial_excursion}, Lemma~\ref{lemma:random_replace}, Lemma~\ref{lemma:m4}, and Theorem~\ref{thm:m2}. 
    \end{proof}

    \begin{proof}[Proof of Theorem~\ref{thm:clt_arbit}]
        For $t > 0$ arbitrary, let $n = n(t)$ be such that $T_{n} \le t < T_{n + 1}$. Then,
        \[
            \sum_{j=1}^{t} f(X_j) = \sum_{s=1}^{T_n}f(X_s) + \sum_{T_n + 1}^{t} f(X_s).
        \]
        Observe that $n(t) \to \infty$ as $t \to \infty$ and $T_{n}/t \to 1$ as $t \to \infty$. 
        In view of Theorem \ref{thm:clt_adapt}, it is enough to show that
        \begin{equation}
        \label{eq:last_block}
            \frac{1}{\sqrt{t}} \left|\sum_{T_n + 1}^{t} f(X_s)\right| \le \frac{1}{\sqrt{T_{n}}} \left|\sum_{T_n + 1}^{t} f(X_s)\right| \overset{p}{\longrightarrow} 0, \quad \text{ as } n(t) \to \infty.
        \end{equation}

        Let $r(t) = t - T_n$. Let $\{S^{n+1}_j\}_{j \in \mathbb{N}}$ be the sequence of arrival times in the $(n+1)$-th split chain. Once again, this last block can be broken down into the sum of initial excursion and complete regeneration cycles minus the last overshot excursion. Let, 
        \[
            L(n) = \inf\{j \ge 0: (S^{n+1}_j + 1)m > r(t)\}
        \]
        and define,
        \begin{equation}
            \begin{gathered}
                \underline{\Delta}_{n + 1} = \sum_{s=1}^{\min\{r(t), (S^{n + 1}_0 + 1)m - 1\}}f(X^{n + 1}_s); \quad \quad \tilde{\Xi}_{n + 1} = \sum_{s = (S^{(n + 1)}_0 + 1)m}^{(S^{n+1}_{L(n)} + 1)m-1} f(X^{n+1}_s); \\
            \bar{\Delta}_{n + 1} = 1_{\{L(n) > 0\}}\sum_{s = r(t) + 1}^{(S^{n+1}_{L(n)} + 1)m-1} f(X^{n+1}_s). \quad \quad 
            \end{gathered}
        \end{equation}
        When there is no regeneration, i.e., $(S^{n+1}_0 +1)m > r(t)$, only the first term remains truncated at $r(t)$ and all the other terms vanish. So for all $r$,
        \[
            \sum_{T_n + 1}^{t} f(X_s) = \sum_{s=1}^{r(t)} f(X^{n+1}_s) = \underline{\Delta}_{n+1} + \tilde{\Xi}_{n+1} - \bar{\Delta}_{n+1}. \numberthis \label{eq:residual_breakup1}
        \]
        Consider $\tilde{\Xi}_{n+1}$. Observe that $L(n) \le \lceil t_{n+1}/m\rceil$. Let $\{\xi^{n+1}_j\}_{j=1}^{\infty}$ be as defined in \ref{eq:xij_Xik}. Then, splitting into odd-even terms as in the proof of Lemma \ref{lemma:random_replace},
        \begin{align*}
            \mathbb{E}\left(\left(\tilde{\Xi}_{n+1}\right)^2 \mid \mathcal{G}_n\right) = \mathbb{E}\left(\left(\sum_{j=1}^{L(n)} \xi^{n+1}_{j}\right)^2 \mid \mathcal{G}_n\right) \le 8 \left(\lceil t_{n+1}/m\rceil\right)\mathbb{E}_{\nu}\left((\xi^{n+1}_1)^2 \mid \mathcal{G}_{k-1}\right).
        \end{align*}
        Lemma~\ref{lemma:Xi_moment} further implies that,
        \[
             \mathbb{E}\left(\left(\tilde{\Xi}_{n+1}\right)^2 \mid \mathcal{G}_n\right) \le C't_{n+1}
        \]
        for some $C'$ that does not depend on $n$. Hence, for any $\delta > 0$,
        \[
            \mathbb{P}\left(|\tilde{\Xi}_{n+1}| > \delta\sqrt{T_n} \mid \mathcal{G}_{n}\right) \le \frac{\mathbb{E}\left(\left(\tilde{\Xi}_{n+1}\right)^2 \mid \mathcal{G}_n\right)}{\delta^2T_n} \le C'\frac{t_{n+1}}{\delta^2T_n} \to 0
        \]
        as $n(t) \to \infty$ since $t_{n+1} = \Theta(n^{\beta})$ and $T_n = \Theta(n^{\beta +1})$. Thus, $\tilde{\Xi}_{n+1}/\sqrt{T_n} \to 0$ as $n \to \infty$. Moreover, following identical arguments in the proofs of Lemma~\ref{lemma:m4}, $\bar{\Delta}_{n+1} = O_{p}(1)$ as $n \to \infty$. Thus, $\bar{\Delta}_{n+1}/\sqrt{T_n} \to 0$ as $n \to \infty$. It remains to control $\underline{\Delta}_{n+1}$. Observe that 
        \begin{align*}
            \frac{|\underline{\Delta}_{n+1}|}{\sqrt{T_n}}
            &\le
            \frac{1}{\sqrt{T_n}}
            \sum_{s=1}^{\min\{r(t), (S^{n + 1}_0 + 1)m - 1\}}|f(X_s^{n+1})| \\
            &\le
            \frac{1}{\sqrt{T_n}}
            \sum_{k=1}^{n+1}\sum_{s=1}^{(S^k_0 +1)m-1}|f(X_s^k)| \\
            &= \frac{1}{\sqrt{T_n}}
        \sum_{k=1}^{n+1}\sum_{s=1}^{(S^k_0 + 1)m-1}g(X_s^k)
        +
        \frac{\pi(|f|)}{\sqrt{T_n}}\sum_{k=1}^{n+1}\left((S^k_0 + 1)m-1\right), \numberthis \label{eq:Delta_nplus1}
        \end{align*}
        where $g = |f| - \pi(|f|)$. From the hypothesis, $g$ satisfies Assumption~\ref{assum:initial_excursion}. Then, since  $T_{n+1}/T_n\to1$,
        \[
            \frac{1}{\sqrt{T_n}}
            \sum_{k=1}^{n+1}\sum_{s=1}^{(S^k_0 +1)m-1}g(X_s^k)
            \overset{p}{\longrightarrow}0,
            \qquad \text{as }n\to\infty.
        \]
        by Assumption~\ref{assum:initial_excursion}. Moreover, since $S_0^k$ has a geometric distribution on $\{0,1,\ldots\}$ with success probability $\epsilon$,
\[
    \mathbb E\left[
        \frac{1}{\sqrt{T_n}}\sum_{k=1}^{n+1}(S^k_0 + 1)m-1
    \right]
    =
    \left(\frac{m}{\epsilon}-1\right)
    \frac{n+1}{\sqrt{T_n}}
    \longrightarrow0,
\]
where we used $T_n=\Theta(n^{\beta+1})$ and $\beta>1$.
Consequently, $\underline{\Delta}_{n+1}/\sqrt{T_n} \overset{p}{\rightarrow} 0$ as $n \to \infty$ by \eqref{eq:Delta_nplus1}.
This completes the proof. 
    \end{proof}

    \subsection{Proofs for sufficient conditions for AIR CLT}
        In this section, we prove the sufficient conditions for AIR CLT presented in Appendix~\ref{sec:suff_condn}.

    \begin{proof}[Proof of Proposition~\ref{propo:envelope}]
        The proof is similar, in essence, to the proof of Lemma~\ref{lemma:m4}, but we will now use regeneration from the previous block. Since $S^k_0 \sim \text{Geometric}(\epsilon)$, each $\underline{\Delta}_k$ is finite almost surely. And so, $\underline{\Delta}_1/\sqrt{T_n} \to 0$ as $n \to \infty$ almost surely. For $k \ge 2$, define
        \[
            \underline{\Delta}_k := \sum_{s = 1}^{(S^k_{0} + 1)m -1} f(X^k_s) = \underline{\Delta}_k 1_{\{N_{k-1} = 0\}} + \underline{\Delta}_k1_{\{N_{k-1} > 0\}}, \numberthis \label{eq:Delta_k_init}
        \]
        where $N_k$ is defined in \eqref{eq:Nk}. Then, by the same arguments as in the proof of Lemma~\ref{lemma:m4}, we get that
        \begin{equation}
        \label{eq:m1_1}
            \frac{1}{\sqrt{T_n}}\sum_{k=2}^n \underline{\Delta}_k1_{\{N_{k-1} = 0\}} \overset{p}{\longrightarrow} 0, \quad \text{ as } n \to \infty.
        \end{equation}

        We now focus on $\{N_{k-1} > 0\}$. 
        The tower property of expectations gives,
        \begin{align*}
            \mathbb{E}\left(\left|\underline{\Delta}_k\right|1_{\{N_{k-1} > 0\}}\right) &= \mathbb{E}\left(\mathbb{E}\left(\left|\underline{\Delta}_k\right|1_{\{N_{k-1} > 0\}} \mid \mathcal{G}_{k-2}\right)\right) \\
            &= \mathbb{E}\left(\mathbb{E}\left(\mathbb{E}\left(\left|\underline{\Delta}_k\right|1_{\{N_{k-1} > 0\}} \mid \mathcal{G}_{k-1}\right) \mid \mathcal{G}_{k-2}\right)\right), \numberthis \label{eq:underdelta}
        \end{align*}
        since $\mathcal{G}_{k-2} \subseteq \mathcal{G}_{k-1}$. Note that $1_{\{N_{k-1} > 0\}}$ is $\mathcal{G}_{k-1}$-measurable. So, conditional on $\mathcal{G}_{k-1}$,
        \begin{align*}
            \mathbb{E}\left(\left|\underline{\Delta}_k\right|1_{\{N_{k-1} > 0\}} \mid \mathcal{G}_{k-1}\right) &=  1_{\{N_{k-1} > 0\}}\cdot  \mathbb{E}\left(\left|\sum_{s=1}^{(S^k_0 + 1)m -1} f(X^k_s)\right| \mid \mathcal{G}_{k-1}\right) \\
            &\le 1_{\{N_{k-1} > 0\}}\cdot H_{f, P_{k-1}}(X^{k-1}_{t_{k-1}}) \\
            &\le 1_{\{N_{k-1} > 0\}}\cdot G_f(X^{k-1}_{t_{k-1}}),
        \end{align*}
        This gives,
        \begin{align*}
            \mathbb{E}\left(\left|\underline{\Delta}_k\right|1_{\{N_{k-1} > 0\}} \mid \mathcal{G}_{k-2}\right)
            &\le \mathbb{E}\left(G_f(X^{k-1}_{t_{k-1}})\cdot 1_{\{N_{k-1} > 0\}} \mid \mathcal{G}_{k-2}\right)\\
            &= \mathbb{P}\left(S^{k-1}_{0} < n_{k-1} \mid \mathcal{G}_{k-2}\right)\cdot\mathbb{E}\left(G_f(X^{k-1}_{t_{k-1}})\mid \mathcal{G}_{k-2}, S^{k-1}_{0} < n_{k-1}\right)\\
            &\le \mathbb{E}\left(G_f(X^{k-1}_{t_{k-1}})\mid \mathcal{G}_{k-2}, S^{k-1}_{0} < n_{k-1}\right).\numberthis \label{eq:underdelta_k-2}
        \end{align*}
        Conditional on $\{S^{k-1}_0 = j\}$ and $\mathcal{G}_{k-2}$, it follows that $X^{k-1}_{(j+1)m} \sim \nu$ and the terminal state satisfies, $X^{k-1}_{t_{k-1}} \sim \nu P_{k-2}^{t_{k-1} - (j+1)m}$. By Proposition \ref{propo:domination}, this means,
        \[
            \mathbb{P}\left(X^{k-1}_{t_{k-1}} \in \cdot \mid \mathcal{G}_{k-2}, S^{k-1}_{0} = j\right) = \nu P_{k-2}^{t_{k-1} - (j+1)m}(\cdot) \le \frac{1}{\epsilon}\pi(\cdot), \quad j < n_{k-1}.
        \]
        Applying the Tower property again and summing over $j < n_{k-1}$, this gives,
        \[
            \mathbb{E}\left(\left|\underline{\Delta}_k\right|1_{\{N_{k-1} > 0\}} \mid \mathcal{G}_{k-2}\right)
           \le \mathbb{E}\left(G_f(X^{k-1}_{t_{k-1}})\mid \mathcal{G}_{k-2}, S^{k-1}_{0} < n_{k-1})\right) \le \frac{1}{\epsilon} \pi(G_f). 
        \]
        From \eqref{eq:underdelta}, $\mathbb{E}\left(\left|\underline{\Delta}_k\right|1_{\{N_{k-1} > 0\}}\right) \le \epsilon^{-1}\pi(G_f)$ and, hence,
        \[
            \frac{1}{\sqrt{T}_n}\sum_{k=2}^n\mathbb{E}\left(\left|\underline{\Delta}_k\right|1_{\{N_{k-1} > 0\}}\right) \le \frac{\pi(G_f)}{\epsilon} \cdot \frac{n}{\sqrt{T_n}} \to 0
        \]
        as $n \to \infty$ since $T_n = \Theta(n^{\beta + 1})$ and $\beta > 1$ due to Assumption \ref{assum:lags}. Combining this with \eqref{eq:m1_1} implies that $f$ satisfies Assumption~\ref{assum:initial_excursion}.  

        Now consider $g = |f| - \pi(|f|)$. We have,
        \begin{align*}
            H_{g, P}(x) = \tilde{\mathbb{E}}_{x, P}\left[\sum_{s=0}^{(S_0 + 1)m-1}|g(Y_s)|\right] &\le H_{f,P}(x) + \pi(|f|)\tilde{\mathbb{E}}_{x, P}\left[(S_0 + 1)m\right]\\
            &\le G_f(x) + \frac{m\pi(|f|)}{\epsilon}.
        \end{align*}
        By assumption on $G_f$, the right-hand side is integrable. Then, the same arguments as above establish Assumption~\ref{assum:initial_excursion} for $g$.
    \end{proof}

    \begin{proof}[Proof of Proposition~\ref{propo:drift}]
        From \eqref{eq:drift}, $\pi(V) \le b/(1 - \lambda)$, and so $G_f$ is integrable. 
        We follow similar steps as in \textcite[Proof of Lemma 7.3]{latuszynski_nonasymptotic_2013}. Consider
        \begin{align*}
            \tilde{\mathbb{E}}_{x, P}\left[\sum_{s=0}^{(S_0 + 1)m-1}V(Y_s)\right] &= \tilde{\mathbb{E}}_{x, P}\sum_{j=0}^{\infty} \sum_{r = 0}^{m-1} V(Y_{jm + r}) 1(S_0 \ge j) \\
            &= \sum_{j=0}^{\infty} \tilde{\mathbb{E}}_{x, P}\left(\sum_{r = 0}^{m-1} V(Y_{jm + r}) \mid  S_0 \ge j \right)\tilde{\mathbb{P}}_{x, P}(S_0 \ge j) \\
            &= \sum_{j=0}^{\infty} K^j_P\left(\sum_{r = 0}^{m-1} P^rV\right)(x) \cdot (1 - \epsilon)^{j}, \numberthis \label{eq:residual_breakup}
        \end{align*}
        where $K_P$ is as defined in \eqref{eq:residual}. Let $a_n = \sum_{r=0}^{n-1}\lambda^r$. Consider $\sum_{r=0}^{m-1}P^rV$. Reiterating \eqref{eq:drift}, gives,
        \[
            P^nV(x) \le \lambda^nV(x) + b(1 + \lambda + \dots + \lambda^{n-1}) = \lambda^nV(x) + ba_n.
        \]
        Thus,
        \begin{equation}
        \label{eq:mstep_bound}
            \sum_{r = 0}^{m-1}P^rV(x) \le \sum_{r=0}^{m-1} \lambda^rV(x) + ba_r = a_mV(x) + \frac{b}{1 - \lambda}(m - a_m).
        \end{equation}
        From \eqref{eq:residual},
        \[
            (1 - \epsilon)K_PV(x) = P^mV(x) - \epsilon\nu(V) \le \lambda^mV(x) + ba_m,
        \]
        which implies,
        \[
            (1 - \epsilon)^jK^j_PV(x) \le \lambda^{jm}V(x) + ba_m\sum_{r=0}^{j-1}(1-\epsilon)^{j-1-r}\lambda^{rm}, \quad j \ge 1. \numberthis \label{eq:residual_bound}
        \]
        Using \eqref{eq:residual_bound} and \eqref{eq:mstep_bound} in \eqref{eq:residual_breakup}, 
        \begin{align*}
            &\tilde{\mathbb{E}}_{x, P}\left[\sum_{s=0}^{(S_0 + 1)m-1}V(Y_s)\right] \\
            &\quad \le a_mV(x) + \frac{b(m - a_m)}{1 - \lambda} + \sum_{j=1}^{\infty} K^j_P\left(\sum_{r = 0}^{m-1} P^rV\right)(x) \cdot (1 - \epsilon)^{j} \\
            &\quad \le  a_mV(x) + a_m\sum_{j=1}^{\infty} (1 - \epsilon)^jK^j_PV(x) + \frac{b(m-a_m)}{1 - \lambda} \sum_{j=0}^{\infty}(1 - \epsilon)^j\\
            &\quad \le \sum_{j=0}^{\infty} a_m\lambda^{jm}V(x) + ba^2_m\sum_{j=1}^{\infty}\sum_{r=0}^{j-1}(1-\epsilon)^{j-1-r}\lambda^{rm} + \frac{b(m - a_m)}{\epsilon(1 - \lambda)} \\
            &\quad = \frac{a_m}{1 - \lambda^m}V(x) + \frac{ba^2_m}{\epsilon(1 - \lambda^m)} + \frac{b}{\epsilon(1 - \lambda)}(m - a_m).
        \end{align*}
        Finally, since $a_m = (1 - \lambda^m)/(1 - \lambda)$,
        \begin{align*}
            \tilde{\mathbb{E}}_{x, P}\left[\sum_{s=0}^{(S_0 + 1)m-1}V(Y_s)\right] &\le \frac{a_m}{1 - \lambda^m}V(x) + \frac{ba^2_m}{\epsilon(1 - \lambda^m)} + \frac{b}{\epsilon(1 - \lambda)}(m - a_m)\\
            &= \frac{1}{1 - \lambda}\left(V(x) + \frac{mb}{\epsilon}\right).
        \end{align*}
        Since $|f(x)| \le cV(x)$ for all $x$, the result follows.
    \end{proof}

        \begin{proof}[Proof of Proposition~\ref{propo:fdrift}]
        Let $P \in \mathcal{P}$ be arbitrary. Using Cauchy--Schwartz inequality, 
        \begin{align*}
            H_{f, P}(x) = \tilde{\mathbb{E}}_{x, P}\left[\sum_{s=0}^{(S_0 + 1)m-1}\left|f(Y_s)\right|\right] &\le \sum_{j=0}^{\infty}\sum_{r = 0}^{m-1} \left(\tilde{\mathbb{E}}_{x, P}\left[f^2(Y_{jm + r})\right]\right)^{1/2}\left(\mathbb{P}\left(S_0 \ge j\right)\right)^{1/2} \\
            &= \sum_{j=0}^{\infty}\sum_{r = 0}^{m-1}\left(1 - \epsilon\right)^{j/2} \sqrt{P^{jm+r}f^2(x)}. \numberthis \label{eq:cs_hfr}
        \end{align*}
        Reiterating \eqref{eq:fdrift} gives,
        \[
            P^sf^2 \le a^sf^2 + b(1 + a + \dots a^{s-1}) \le \begin{cases}
                f^2 + bs, & 0 < a \le 1, \\
                a^sf^2 + \dfrac{a^sb}{a - 1}, & 1 < a < (1- \epsilon)^{-1/m}.
            \end{cases} \numberthis \label{eq:psf2}
        \]
        
        For $0 < a \le 1$, $\sqrt{P^{jm+r}f^2(x)} \le \sqrt{f^2(x) + bm(j + 1)}$ for all $j \ge 0$, and $r \le m-1$. Thus,
        \begin{align*}
            H_{f, P}(x) &\le m\sum_{j=0}^{\infty}\left(1 - \epsilon\right)^{j/2} \sqrt{f^2(x) + bm(j + 1)} \\
            &\le \frac{m}{(1 - \sqrt{1 - \epsilon})} \sqrt{(1 - \sqrt{1 - \epsilon})\sum_{j=0}^{\infty}\left(1 - \epsilon\right)^{j/2}(f^2(x) + bm(j + 1))} \\
            &= \frac{m}{(1 - \sqrt{1 - \epsilon})} \sqrt{f^2 + \frac{bm}{1-\sqrt{1 - \epsilon}}}. 
        \end{align*}
        This gives \eqref{eq:gf1}.

        For $1 < a < (1- \epsilon)^{-1/m}$, using \eqref{eq:psf2} in \eqref{eq:cs_hfr},
        \begin{align*}
            H_{f, P}(x) &\le \sqrt{f^2(x) + \frac{b}{a - 1}}\cdot\sum_{j=0}^{\infty}\sum_{r = 0}^{m-1}\left(1 - \epsilon\right)^{j/2} a^{(jm + r)/2} \\
            &= \sqrt{f^2(x) + \frac{b}{a - 1}}\cdot\sum_{j=0}^{\infty}\left(1 - \epsilon\right)^{j/2} \frac{a^{jm/2}(a^{m/2} - 1)}{a^{1/2} - 1} \\
            &= \frac{(a^{m/2} - 1)}{(a^{1/2} - 1)(1 - \sqrt{(1 - \epsilon)a^m})}\sqrt{f^2(x) + \frac{b}{a - 1}}.
        \end{align*}
        This gives \eqref{eq:gf2}.
        
        Finally, since $\pi(f^2) < \infty$, both \eqref{eq:gf1} and \eqref{eq:gf2} define an integrable envelope. 
    \end{proof}

    Next, we will prove Proposition~\ref{propo:mh_sufficient}. First we will state and prove a generalization of Proposition~\ref{propo:envelope}.

    \begin{proposition}
    \label{propo:trunc_envelope}
        Suppose Assumptions~\ref{assum:sim_minor} and \ref{assum:lags} hold. Let $f \in L^2_0(\pi)$. Suppose for some $p \in (0, 1]$, and all $a > 0$, there exists a measurable $G_{f,a}:\mathcal X\to[0,\infty)$ such that,
        \[
            \tilde{\mathbb{E}}_{x,P}\left[\left(\left(\sum_{s=0}^{(S_0 + 1)m- 1}|f(Y_s)| \right) \wedge a \right)^p\right] \le G_{f,a}(x), \numberthis \label{eq:prop_trunc_1}
        \]
        for all $x \in \mathcal{X}$, $a > 0$, and $P \in \mathcal{P}$. Additionally, suppose 
        \[
            \frac{n}{T_n^{p/2}}\pi(G_{f, \sqrt{T_n}}) \longrightarrow 0  \numberthis \label{eq:prop_trunc_2}
        \]
        as $n \to \infty$. Then both, $f$ and $g = |f| - \pi(|f|)$, satisfy Assumption~\ref{assum:initial_excursion}.
    \end{proposition}
    \begin{proof}
        Let $N_k$ be as defined in \eqref{eq:Nk} and define $D_k := \sum_{s=1}^{(S^k_0 + 1)m-1}|f(X^k_s)|$. Then, as in the proof of Proposition~\ref{propo:envelope},
        \[
            \frac{1}{\sqrt{T_n}}\sum_{k=2}^n D_k1_{\{N_{k-1} =0\}} \overset{p}{\longrightarrow} 0
        \]
        as $n \to \infty$, and $D_1/\sqrt{T_n} \to 0$ as $n \to \infty$. This is because each $D_k$ is finite almost surely and $\sum_{k=1}^\infty \mathbb{P}_{(x_0, P_0)}(N_k = 0) < \infty$ for all initial conditions. As in the proof of Proposition~\ref{propo:envelope}, the tower property of expectation and Proposition~\ref{propo:domination} gives,
        \begin{align*}
            \mathbb{E}\left(\left(D_k \wedge a\right)^p1_{\{N_{k-1} > 0\}}\right) &=  \mathbb{E}\left(\mathbb{E}\left(\mathbb{E}\left(\left(D_k \wedge a\right)^p1_{\{N_{k-1} > 0\}} \mid \mathcal{G}_{k-1}\right) \mid \mathcal{G}_{k-2}\right)\right) \\
            &= \mathbb{E}\left(\mathbb{E}\left(1_{\{N_{k-1} > 0\}} \mathbb{E}\left(\left(D_k \wedge a\right)^p\mid \mathcal{G}_{k-1}\right) \mid \mathcal{G}_{k-2}\right)\right) \\
            &\le \mathbb{E}\left(\mathbb{E}\left(1_{\{N_{k-1} > 0\}} G_{f,a}(X^{k-1}_{t_{k-1}}) \mid \mathcal{G}_{k-2}\right)\right) \\
            &\le \frac{1}{\epsilon}\pi(G_{f, a})
        \end{align*}
        for all $k \ge 2$. For non-negative $\{z_i\}_{i=1}^n$ and non-negative $a$,
        \[
            \left(\left(\sum_{i=1}^n z_i\right)\wedge a\right)^p \le \left(\sum_{i=1}^n \left(z_i\wedge a\right)\right)^p \le \sum_{i=1}^n \left(z_i\wedge a\right)^p.
        \]
        Since $D_k$ is non-negative almost surely we get,
        \begin{align*}
            \mathbb{E}\left[\left(\left(\sum_{k=2}^n D_k1_{\{N_{k-1} > 0\}}\right)\wedge a\right)^p\right] &\le \mathbb{E}\left[\sum_{k=2}^n \left(D_k1_{\{N_{k-1} > 0\}}\wedge a\right)^p\right] \\
            &= \mathbb{E}\left[\sum_{k=2}^n \left(D_k\wedge a\right)^p 1_{\{N_{k-1} > 0\}}\right] \\
            &\le \frac{n-1}{\epsilon} \pi(G_{f,a})
        \end{align*}

        Let $0 < \delta < 1$ be arbitrary. By Markov's inequality
        \begin{align*}
            \mathbb{P}\left(\sum_{k=2}^n D_k1_{\{N_{k-1} > 0\}} \ge \delta\sqrt{T_n}\right) &\le \mathbb{P}\left(\left(\sum_{k=2}^n D_k1_{\{N_{k-1} > 0\}}\right)\wedge \sqrt{T_n} \ge \delta\sqrt{T_n}\right) \\
            &\le \frac{1}{\delta^p T_n^{p/2}} \mathbb{E}\left[\left(\left(\sum_{k=2}^n D_k1_{\{N_{k-1} > 0\}}\right)\wedge \sqrt{T_n}\right)^p\right]\\
            &\le \frac{(n-1)\pi(G_{f, \sqrt{T_n}})}{\epsilon\delta^p T_n^{p/2}}.
        \end{align*}
        The right-hand side goes to $0$ by hypothesis. It follows that $(\sum_{k=1}^n D_k)/\sqrt{T_n} \to 0$ in probability as $n \to \infty$. Finally, by triangle inequality
        \begin{align*}
            \left|\frac{1}{\sqrt{T_n}}\sum_{k=1}^n\sum_{s=1}^{(S^k_0 + 1)m-1} f(X^k_s)\right| \le \frac{1}{\sqrt{T_n}}\sum_{k=1}^n\sum_{s=1}^{(S^k_0 + 1)m-1} \left|f(X^k_s)\right| \le \frac{1}{\sqrt{T_n}} \sum_{k=1}^n D_k.
        \end{align*}
        Thus, Assumption~\ref{assum:initial_excursion} holds for $f$.
        
        For $g = |f| - \pi(|f|)$, observe that
        \[
             \left|\frac{1}{\sqrt{T_n}}\sum_{k=1}^n\sum_{s=1}^{(S^k_0 + 1)m-1} g(X^k_s)\right| \le \frac{1}{\sqrt{T_n}} \sum_{k=1}^n D_k + \pi(|f|)\frac{1}{\sqrt{T_n}}\sum_{k=1}^n(S^k_0 + 1)m.
        \]
        The first term goes to $0$ in probability as shown above. Moreover, $\{S^k_0\}_{k\ge 1}$ is an iid sequence of Geometric$(\epsilon)$ random variables with $\mathbb{E}(S^k_0 + 1) = \epsilon^{-1}$. Since $n/\sqrt{T_n} \to 0$ as $n \to \infty$, the second term also goes to $0$ in probability as $n \to \infty$. Thus, $g$ satisfies Assumption~\ref{assum:initial_excursion}.
    \end{proof}

    \begin{remark}
        For $f \in L^2_0(\pi)$, let $G_f$ satisfy the conditions of Proposition~\ref{propo:envelope}. For $a > 0$, define $G_{f,a} = G_f \wedge a$. Then, $G_{f, a}$ satisfies \eqref{eq:prop_trunc_1} and \eqref{eq:prop_trunc_2} with $p = 1$. Thus, Proposition~\ref{propo:trunc_envelope} is a generalization of Proposition~\ref{propo:envelope}.  
    \end{remark}

    Now, we state an abstract sufficient condition on the class of kernels $\mathcal{P}$ so that Proposition~\ref{propo:trunc_envelope} can be applied to all $L^2_0(\pi)$.

    \begin{lemma}
    \label{lemma:abstract_condn}
        Suppose Assumptions~\ref{assum:sim_minor} and \ref{assum:lags} hold. Suppose there exists $\kappa\in(0,1]$, $\eta\in[0,1)$, $C<\infty$, and a nonnegative measurable $W$ with $\pi(W)<\infty$ such that, for every bounded nonnegative measurable $v$,
        \begin{equation}
        \label{eq:transition-bound}
         P v(x)
         \le\eta v(x)+CW(x)\|v\|_\infty^{1-\kappa}\{\pi(v)\}^{\kappa},
         \quad P\in \mathcal{P}, x\in\X.
        \end{equation}

        Then, for every $f \in L^2_0(\pi)$, and all $a > 0$, there exist a constant $K > 0$ and $G_{f, a}$ such that $G_{f, a}$ satisfies \eqref{eq:prop_trunc_1} with $p = 1$ and $\pi(G_{f,a}) = K(1 + O(a^{(1-\kappa)}))$ as $a \to \infty$. Consequently, if $\beta > (2/\kappa - 1)$, then 
        \[
            \frac{n}{\sqrt{T_n}}\pi(G_{f, \sqrt{T_n}}) \to 0
    \]
        as $n \to \infty$. And so, Assumption~\ref{assum:initial_excursion} holds for all $f \in L^2_0(\pi)$.
    \end{lemma}
    \begin{proof}
        Let $f \in L^2_0(\pi)$ and $a > 0$ be fixed. Define $f_{a} := |f| \wedge a$. Then, $f_a$ is bounded. Let $P \in \mathcal{P}$ be arbitrary and $0 < p \le 1$. 
         We will construct an integrable envelope following similar steps as in the proof of Proposition~\ref{propo:fdrift}. For $p < r \le 2$, H\"{o}lder's inequality gives,
         \begin{align*}
             \tilde{\mathbb{E}}_{x, P}\left[\left(\sum_{s=0}^{(S_0 + 1)m-1}f_a(Y_s)\right)^p\right] &\le \sum_{j=0}^{\infty}\sum_{s = 0}^{m-1} (\mathbb{E}[f^r_a(Y_{jm+s})])^{p/r} (\mathbb{P}(S_0 \ge j))^{1 - p/r} \\
             &= \sum_{j=0}^{\infty}\sum_{s = 0}^{m-1} (1 - \epsilon)^{j(1 - p/r)}(P^{jm+s}f_a^r(x))^{p/r} \numberthis \label{eq:holder_hfr}.
         \end{align*}
         For bounded non-negative $v$, \eqref{eq:transition-bound} gives for $s \ge 1$
         \begin{align*}
            P^sv(x) &\le \eta P^{s-1}v(x) + CW(x)\|P^{s-1}v\|^{1-\kappa}_{\infty}(\pi(P^{s-1}v))^{\kappa}\\
            &\le \eta P^{s-1}v(x) + CW(x)\|v\|^{1-\kappa}_{\infty}(\pi(v))^{\kappa} .
         \end{align*}
         Reiterating this at $x$, we get,
         \begin{align*}
            P^sv(x) &\le \eta^s v(x) + CW(x)\|v\|^{1-\kappa}_{\infty}(\pi(v))^{\kappa} \sum_{j=0}^{s-1}\eta^j \le v(x) + \frac{CW(x)\|v\|_{\infty}^{1-\kappa}(\pi(v))^{\kappa}}{1 - \eta}.
         \end{align*}
         Note the right-hand side is independent of $s$. Putting $v = f^r_a$ and using it in \eqref{eq:holder_hfr},
         \begin{align*}
             \tilde{\mathbb{E}}_{x, P}\left[\left(\sum_{s=0}^{(S_0 + 1)m-1}f_a(Y_s)\right)^p\right] &\le \left(f^r_a + \frac{CW(x)\|f^r_a\|_{\infty}^{1-\kappa}(\pi(f^r_a))^{\kappa}}{1 - \eta}\right)^{p/r}\sum_{j=0}^{\infty}\sum_{s = 0}^{m-1} (1 - \epsilon)^{j(1 - p/r)}\\
             &= \frac{m}{1 - (1 - \epsilon)^{1 - p/r}}\left(f^r_a + \frac{CW(x)\|f^r_a\|_{\infty}^{1-\kappa}(\pi(f^r_a))^{\kappa}}{1 - \eta}\right)^{p/r} \\
             &\le \frac{m}{1 - (1 - \epsilon)^{1 - p/r}}\left(f^p_a + \frac{C^{p/r}W^{p/r}(x)a^{p(1-\kappa)}(\pi(f^r_a))^{p\kappa/r}}{(1 - \eta)^{p/r}}\right) \numberthis \label{eq:holder_hfr_1}
         \end{align*}
         Define
         \[
            G_{f,a}(x) = \frac{m}{1 - (1 - \epsilon)^{1 - p/r}}\left(f^p_a + \frac{C^{p/r}W^{p/r}(x)a^{p(1-\kappa)}(\pi(f^r_a))^{p\kappa/r}}{(1 - \eta)^{p/r}}\right) \numberthis \label{eq:holder_hfr_2}, \quad x \in \mathcal{X}. 
         \]
         Since $p/r < 1$, $\pi(W^{p/r}) \le (\pi(W))^{p/r} < \infty$ by Jensen's inequality since $W$ is non-negative and $x \mapsto x^{p/r}$ is concave on the positive $x$-axis. Moreover, since $f_a$ is bounded $G_{f,a}$ is integrable for all $a$. Thus, from \eqref{eq:holder_hfr_1}, $G_{f,a}$ defines an integrable envelope satisfying \eqref{eq:prop_trunc_1}. 
         
        Let $p = 1$. From \eqref{eq:holder_hfr_2},
         \begin{align*}
            \pi\left(G_{f, a}\right) &= \frac{m}{1 - (1 - \epsilon)^{1 - 1/r}}\left(\pi(f_a) + \frac{C^{1/r}\pi(W^{1/r})a^{(1-\kappa)}(\pi(f^r_a))^{\kappa/r}}{(1 - \eta)^{1/r}}\right)  \\
            &\le\frac{m}{1 - (1 - \epsilon)^{1 - 1/r}}\left(\pi(|f|) + \frac{C^{1/r}\pi(W^{1/r})a^{(1-\kappa)}(\pi(|f|^r))^{\kappa/r}}{(1 - \eta)^{1/r}}\right).
         \end{align*}
         Since $0 < r \le 2$, and $f \in L^2_0(\pi)$, we have $\pi(|f|^r) < \infty$. Also, $\pi(W^{1/r})< \infty$. Hence, there exists a constant $K$ such that $\pi(G_{f,a}) = K(1 + O(a^{(1-\kappa)}))$ as $a \to \infty$.

         Finally, $T_n = \Theta(n^{\beta + 1})$ as $n \to \infty$ by Assumption~\ref{assum:lags}. Then,
         \[
            \frac{n}{\sqrt{T_n}}\pi(G_{f, \sqrt{T_n}}) = O(nT_n^{-\kappa/2}) = O(n^{1 - (\beta + 1)\kappa/2})
         \]
         as $n \to \infty$. The above goes to $0$ as $n \to \infty$ if $\beta > 2/\kappa - 1$. Thus, the conditions of Proposition~\ref{propo:trunc_envelope} are met and $f$ satisfies Assumption~\ref{assum:initial_excursion}. Since $f \in L^2_0(\pi)$ was arbitrary, the result follows.
    \end{proof}

    We are now ready to prove Proposition~\ref{propo:mh_sufficient}. In particular, we will show that under the conditions of Proposition~\ref{propo:mh_sufficient}, the family of kernels satisfy \eqref{eq:transition-bound}.

    \begin{proof}[Proof of Proposition~\ref{propo:mh_sufficient}]
        Let $\gamma \in \mathcal{Y}$ be arbitrary. 
        From minorization condition (Assumption \ref{assum:sim_minor}), there is an $\epsilon$ and $\nu$ such that,
        \[
            P^m_{\gamma}(x, A) \ge \epsilon\nu(A), \quad x \in \mathcal{X}, A \in \mathcal{B}(\mathcal{X}).
        \]
        In particular, $P^m_{\gamma}(x, \mathcal{X}\setminus\{x\}) \ge \epsilon\nu(\mathcal{X}\setminus\{x\})$. Let $r_{\gamma}(x) := 1 - \int \alpha(x, y)Q_{\gamma}(x, dy)$. Then, from \eqref{eq:mhkernel}, 
        \[
            r^m_{\gamma}(x) = P^m_{\gamma}(x, \{x\}) \le 1 - \epsilon\nu(\mathcal{X}\setminus \{x\}).
        \]
        From \eqref{eq:sim_minor}, also note that $\pi \ge \epsilon \nu$. Since $\pi$ is non-atomic, so is $\nu$, and we get, $r^m_{\gamma}(x) = P^m_{\gamma}(x, \{x\}) \le 1 - \epsilon$. This gives,
        \[
            r_{\gamma}(x) \le (1 - \epsilon)^{1/m}. \numberthis \label{eq:rxbound}
        \]
        Let $\eta = (1 - \epsilon)^{1/m}$. Then, $\eta \in (0, 1)$.
        
        Let $v$ be a bounded non-negative function on $\mathcal{X}$. From \eqref{eq:mhkernel} and \eqref{eq:rxbound}
        \[
            P_{\gamma}v(x) \le \eta v(x) + \int_{\mathcal{X}}v(y)\alpha(x, y)Q_{\gamma}(x, dy). \numberthis \label{eq:kernel_bound}
        \]
        Let $h$ and $\kappa$ be as in \eqref{eq:mhcondn} and define $W(x) = (h(x)/p(x))^{\kappa}$. Then, $\pi(W) < \infty$ by \eqref{eq:mhcondn}. For any positive $u, v$, we have $\min\{u, v\} \le u^{1 - \kappa}v^{\kappa}$. Using this,
        \begin{align*}
            \alpha(x,y)Q_{\gamma}(x, dy) &= \min\left\{q_{\gamma}(y \mid x), \frac{p(y)}{p(x)}q_{\gamma}(x \mid y)\right\}\mu(dy) \\
            &\le (q_{\gamma}(y \mid x))^{1 - \kappa} \left(\frac{p(y)}{p(x)}q_{\gamma}(x \mid y)\right)^{\kappa} \mu(dy) \\
            &\le \left(\frac{h(x)}{p(x)}\right)^{\kappa}(q_{\gamma}(y \mid x))^{1 - \kappa} \left(p(y)\right)^{\kappa} \mu(dy)\numberthis \label{eq:ax1bound}
        \end{align*}
        since $q_{\gamma}(x \mid y) \le h(x)$ for all $y$ by \eqref{eq:mhcondn}. From \eqref{eq:ax1bound},
        \begin{align*}
            \int_{\mathcal{X}}v(y)\alpha(x, y)Q_{\gamma}(x, dy) \le W(x) \int_{\mathcal{X}}(v(y)q_{\gamma}(y \mid x))^{1 - \kappa} \left(v(y)p(y)\right)^{\kappa} \mu(dy). \numberthis \label{eq:axbound1}
        \end{align*}
        Since $\kappa \le 1$, applying H\"{o}lder's inequality with $1/(1 -\kappa)$ to the integral on the right-hand side of \eqref{eq:axbound1} gives,
        \begin{align*}
            \int_{\mathcal{X}}v(y)\alpha(x, y)Q_{\gamma}(x, dy) &\le W(x)\left(\int_{\mathcal{X}}v(y)q_{\gamma}(y \mid x)\mu(dy)\right)^{1-\kappa}\left(\int_{\mathcal{X}}v(y)p(y)\mu(dy)\right)^{\kappa} \\
            &\le W(x)\|v\|^{1-\kappa}_{\infty}(\pi(v))^{\kappa}. \numberthis \label{eq:axbound2}
        \end{align*}
        Combining this with \eqref{eq:kernel_bound} gives for all bounded non-negative $v$,
        \[
           P_{\gamma}v(x) \le \eta v(x) + W(x)\|v\|^{1-\kappa}_{\infty}(\pi(v))^{\kappa}.\numberthis \label{eq:kernel_bound1}
        \]
        Since $\gamma$ was arbitrary, \eqref{eq:kernel_bound1} holds for all $P_{\gamma} \in \mathcal{P}$. Thus, if $\beta > (2/\kappa - 1)$, then Assumption~\ref{assum:initial_excursion} holds for all $L^2_0(\pi)$ by Lemma~\ref{lemma:abstract_condn}.
    \end{proof}

    Finally, we will now verify the sufficient condition for the family of sub-Cauchy projection samplers (Algorithm~\ref{algorithm-scs-on-sphere}). 
    Each dark-side rule in Algorithm~\ref{algo:escape_dark_side} maps the raw dark-side proposal to a point on the bright-side. In particular, the direct-rejection branch of each rule maps the dark-side proposal back to the current state which is then accepted with probability $1$. This causes the proposal kernel to have an atom at the current state. In the following, we will suppose that in each direct-rejection branch of Algorithm~\ref{algo:escape_dark_side}, the raw dark-side proposal remains unmodified. The dark-side proposal is then rejected during the accept-reject step due to target density being $0$ on the dark side. This procedure is equivalent to Algorithm~\ref{algorithm-scs-on-sphere}, with advantage being that the proposal kernel has an absolutely continuous density on the sphere with respect to the surface measure.

    \begin{lemma}
    \label{lemma:bounded_proposal_density}
        Suppose the assumptions of Theorem~\ref{theorem-simultaneous-global-minorization} hold. For each $h \in [c, C]$, and $\theta \in \Theta$, let $q_{\theta, h}$ be the proposal density on $S^d$ corresponding to Algorithm~\ref{algorithm-scs-on-sphere}. For any $z, \tilde{z} \in S^d$, write $t(z, \tilde{z})=\langle z-e_{d+1},\tilde z-e_{d+1}\rangle$. There exists a constant $A < \infty$ depending only on
        $d,c,C$, such that
        \begin{enumerate}[label=\roman*.]
            \item Direct rejection:
            \[
                \sup_{\theta \in \Theta}\sup_{h \in [c, C]}\sup_{z \in C^d_{\ell_o}}\sup_{\hat{z} \in S^d}q_{\theta, h}(z, \hat{z}) \le A. \numberthis \label{eq:direct_bound_1}
            \]
            \item Stepping out:
            \[
                \sup_{\theta \in \Theta}\sup_{h \in [c, C]}q_{\theta,h}(z,\hat z) \le A(1 - (t(z, \hat{z}))^2)^{-(d-1)/2}, \quad z \in C^d_{\ell_o}, \ \hat{z} \in S^d.  \numberthis \label{eq:step_bound_1}
            \]
            \item Teleportation:
            \[
                \sup_{\theta \in \Theta}\sup_{h \in [c, C]}q_{\theta,h}(z,\hat z) \le A(1 - (t(z, \hat{z}))^2)^{-(d-1)/2},  \quad z \in C^d_{\ell_o}, \ \hat{z} \in S^d. \numberthis \label{eq:port_bound_1}
            \]
            \item Reflection:
            \[
                \sup_{\theta \in \Theta}\sup_{h \in [c, C]}\sup_{z \in C^d_{\ell_o}}\sup_{\hat{z} \in S^d}q_{\theta, h}(z, \hat{z}) \le A. \numberthis \label{eq:reflect_bound_1}
            \]
        \end{enumerate}
    \end{lemma}
    \begin{proof}
        Let $q_h^0$ denote the density, with respect to surface-area measure on $S^d$, of the raw proposal before applying the dark-side rule. By \textcite[Lemma~A.14]{milinanni2026rapidmixingstereographicmcmc},  
        \[
            q_h^0(z,\tilde z)
            = \begin{cases}
                \dfrac{(t(z, \tilde{z}))^{-d-1}}
            {(2\pi h^2)^{d/2}}\exp\left(-\dfrac{(t(z, \tilde{z}))^{-2}-1}{2h^2}\right), & t(z, \tilde{z}) > 0, \\
            0, & t(z, \tilde{z}) \le 0.
            \end{cases} \numberthis \label{eq:raw_proposal} 
        \]
        Let $h \in [c, C]$ be arbitrary and let $M_h = (2\pi h^2)^{-d/2}\exp\left(1/{2h^2}\right)$. For $0 < r \le 1$,
        \[
            \dfrac{r^{-d-1}}
            {(2\pi h^2)^{d/2}}\exp\left(-\dfrac{r^{-2}-1}{2h^2}\right) \le 
                M_h\left(r^{-d-1}\exp\left(-r^{-2}/2C^2\right)\right)
        \]
        The left-hand side above thus goes to $0$ as $r \to 0$ and extends continuously to $0$. Moreover, $M_h$ is continuous in $h$. Thus, there exists an $M$ such that 
        \[
            \sup_{h \in [c, C]}\sup_{z, \tilde{z} \in S^d} q_h^0(z,\tilde z) \le M. \numberthis \label{eq:raw_bound}
        \]

        Now, let $z \in C^d_{\ell_o}$ be fixed. For arbitrary $\hat{z} \in S^d\setminus \{z, 2e_{d+1} - z\}$, $-1<t(z,\hat{z})<1$. Define 
        \begin{gather}
         \beta=\arccos t(z, \hat{z}),\quad u = \frac{(\hat{z} - e_{d+1}) - \cos(\beta)(z - e_{d+1})}{\sin(\beta)}.\label{eq:angle}
        \end{gather}
        We have $0 < \beta < \pi$. Let $\hat{u} = u$ if $u_{d+1} \ge 0$ and $\hat{u} = -u$ if $u_{d+1} < 0$. Define
        \[
                \hat{g}(s)= e_{d+1}+\cos(s)(z-e_{d+1}) +\sin(s)\hat{u}, \quad \quad s \in [0, 2\pi). \numberthis \label{eq:great_circle}
        \]
        The curve $\{\hat{g}(s): s \in [0, 2\pi)\}$ represents the unique great circle connecting $z$ and $\hat{z}$ oriented such that $\hat{u}_{d+1} \ge 0$. Let $\tau \in [0, 2\pi)$ be the unique angle such that $\hat{z} = \hat{g}(\tau)$, i.e., $\tau = \beta$ if $u_{d+1} \ge 0$ and $\tau = 2\pi - \beta$ if $u_{d+1} < 0$. Let $\rho=\sqrt{(\ell_z-1)^2+(u_{d+1})^2}$. When $\rho < \ell_o -1$, the great circle $\hat{g}$ does not intersect with the boundary of the dark side. When $\rho = \ell_o - 1$, the great circle is tangential to the dark side and touches the boundary at a single point. 

        When $\rho > \ell_o - 1$, define
        \begin{gather}
        \Delta_1=
            \arccos\frac{\ell_z-1}{\rho}
            -\arccos\frac{\ell_o-1}{\rho}, \quad 
        \Delta_2=
            \arccos\frac{\ell_z-1}{\rho}
            +\arccos\frac{\ell_o-1}{\rho}. \label{eq:Deltas}
        \end{gather}
        Then $0<\Delta_1<\Delta_2<2\pi$, and
            $\hat g(s)$ lies in the dark side precisely when
            $s\in[\Delta_1,\Delta_2]$. Moreover, the dark-arc length
            satisfies
            \[
                D:=\Delta_2-\Delta_1
                =2\arccos\frac{\ell_o-1}{\rho}\le\pi.
            \]
        We will consider the proposal density for each dark-side rule in Algorithm~\ref{algo:escape_dark_side} case by case. 

        \begin{enumerate}[label=\roman*.]
            \item{\it Direct Rejection:} Under then convention that a rejection branch retains the raw proposal, for any $\theta$ and $h \in [c, C]$,
            \[
                q_{\theta, h}(z, \hat{z}) = q^0_h(z, \hat{z}) \le M. \numberthis \label{eq:direct_bound_2}
            \]

            \item{\it Stepping out:} Let $\hat{z} \in S^d$ be arbitrary but fixed. From Algorithm~\ref{algo:escape_dark_side}(ii), observe that the stepping-out procedure only returns bright-side proposals, i.e., $q_{\theta, h}(z, \hat{z}) = 0$ for all $\hat{z} \notin C^d_{\ell_o}$. Fix $\hat{z} \in C^{d}_{\ell_o} \setminus \{z, 2e_{d+1} - z\}$. 
            Then, $\hat{z}$ can be proposed either as a raw proposal or as an output of the stepping-out procedure. 
            
            Let $\hat{g}$ be as defined in \eqref{eq:great_circle}. Observe that $\hat{z}$ is an output of the stepping-out procedure if and only if the raw proposal, say $\tilde{z}$, is such that $\tilde{z} = \hat{g}(\omega)$ for some $\Delta_1 \le \omega \le \Delta_2$ and $\tau = (1+\left\lfloor\Delta_2/\omega\right\rfloor)\omega$. Moreover, from \eqref{eq:raw_proposal}, the only possible $\omega$ for which the density is positive are $0 < \omega < \pi/2$.
            Define
            \[
                \mathcal K(z,\hat z)
                =
                \left\{
                    k\in\mathbb N:\ k\ge2,\quad
                    \Delta_1\le\frac{\tau}{k}<\frac{\pi}{2},\quad
                    \frac{(k-1)\tau}{k}\le\Delta_2<\tau
                \right\}.
            \]
            Thus, the possible raw proposals that produce $\hat z$ by
            stepping out are precisely
            $\tilde{z}=\hat{g}(\tau/k)$, for $k\in\mathcal K(z,\hat z)$.
            We set $\mathcal K(z,\hat z)=\emptyset$ when
            $\rho\le\ell_o-1$; tangential proposals can be disregarded when
            computing the density. 
            
            For a fixed $k$, the stepping-out map preserves the oriented
            great circle and sends the raw angle $\omega$ to $k\omega$.
            In these polar coordinates, the surface-area elements at the
            raw and final proposals are, respectively,
            \[
                \sin^{d-1}(\omega)\,d\omega\,d\sigma_{d-1}
                \quad\text{and}\quad
                |\sin(\tau)|^{d-1}\,d\tau\,d\sigma_{d-1},
            \]
            where $\sigma_{d-1}$ denotes surface-area measure on the unit
            sphere in the tangent space at $z$.
            Since $d\tau=k\,d\omega$, the surface-area Jacobian is
            \[
                J_k(\omega)
                =
                k\left(
                    \frac{|\sin(k\omega)|}{\sin(\omega)}
                \right)^{d-1}.
            \]
            Consequently, for all
            $\hat z\in C^d_{\ell_o} \setminus \{z, 2e_{d+1} - z\}$,
            \begin{equation}
                q_{\theta,h}(z,\hat z)
                =
                q_h^0(z,\hat z)
                +
                \sum_{k\in\mathcal K(z,\hat z)}
                \frac{1}{k}
                \left(
                    \frac{\sin(\tau/k)}{|\sin\tau|}
                \right)^{d-1}
                q_h^0\bigl(z,\hat g(\tau/k)\bigr).
                \label{eq:stepping_out_density}
            \end{equation}

            Using \eqref{eq:raw_bound} and $\sin(x) \le x$ and the fact that $\cos{\tau} = t(z, \hat{z})$, 
            \begin{align*}
                q_{\theta, h}(z, \hat{z}) &\le M + \frac{M\tau^{d-1}}{|\sin \tau|^{d-1}}\sum_{k\in\mathcal K(z,\hat z)} k^{-d} \\
                &\le \frac{M(2\pi)^{d-1}}{(1 - (t(z, \hat{z}))^2)^{(d-1)/2}}\sum_{k=1}^{\infty} k^{-d}. 
            \end{align*}
            Since $d \ge 2$, the series on the right-hand side is finite. Let $M_1 = M(2\pi)^{d-1}\sum_{k=1}^{\infty}k^{-d}$. For all $\theta \in \Theta$, $h \in [c, C]$, and $\hat{z} \in S^d \setminus \{z, 2e_{d+1} - z\}$ such that,
            \[
                q_{\theta,h}(z,\hat z) \le M_1(1 - (t(z, \hat{z}))^2)^{-(d-1)/2}. \numberthis \label{eq:step_bound_2}
            \]
            The bound extends to the two excluded points by interpreting the right-hand side as $+\infty$.

        \item{\it Teleportation: } Let $\hat{z} \in S^d$ be arbitrary but fixed. First, suppose $\hat{z} \notin C^d_{\ell_o}$. Then $q_{\theta, h}(z, \hat{z}) > 0$ if and only if $\hat{z}$ is proposed through the direct-rejection branch of Algorithm~\ref{algo:escape_dark_side}(iii).
        With the convention that a rejected teleportation retains the
        raw proposal, the proposal density on the dark side satisfies
        \[
            0\le q_{\theta,h}(z,\hat z)
            \le q_h^0(z,\hat z)\le M,
            \qquad \hat z\notin C^d_{\ell_o}.
        \]

        Now fix $\hat z\in C^d_{\ell_o}\setminus\{z,2e_{d+1}-z\}$.  When $\rho>\ell_o-1$, the angle $D=\Delta_2-\Delta_1$
        satisfies $0<D\le\pi$, and therefore
        \[
            D=
            \arccos\left\langle
                \hat g(\Delta_1)-e_{d+1},
                \hat g(\Delta_2)-e_{d+1}
            \right\rangle.
        \]
        Thus, $D$ agrees with the teleportation angle in
        Algorithm~\ref{algo:escape_dark_side}(iii). 
        From Algorithm~\ref{algo:escape_dark_side}(iii), a dark-side raw proposal $\hat g(\omega)$ is successfully teleported to
        $\hat{g}(\tau)$ if $\Delta_1 \le D \le \Delta_2$ and $\tau = \omega + D$. 
        Define
        \[
            \mathcal T(z,\hat z)
            =
            \left\{
                \omega\in(0,\pi/2):
                \Delta_1\le\omega\le\Delta_2,\quad
                \Delta_1\le D\le\Delta_2,\quad
                \tau=\omega+D
            \right\},
        \]
        and set $\mathcal T(z,\hat z)=\emptyset$ when
        $\rho\le\ell_o-1$. This set contains at most one element,
        namely $\omega=\tau-D$. 
        
        For a fixed initial point $z$, the teleportation map preserves
        the oriented great circle and sends
        \[
            (\omega,\hat u)\longmapsto
            \bigl(\omega+D(\hat u),\hat u\bigr).
        \]
        Although $D$ depends on the direction, this coordinate map has
        Jacobian determinant one: its derivative is block triangular,
        with diagonal blocks $1$ and the identity. Its surface-area
        Jacobian is therefore
        \[
            J_{\mathrm{tel}}(\omega,\hat u)
            =
            \left(
                \frac{|\sin(\omega+D)|}{\sin\omega}
            \right)^{d-1}.
        \]
        It follows that a version of the proposal density is
        \begin{equation}
            q_{\theta,h}(z,\hat z)
            =
            q_h^0(z,\hat z)
            +
            \sum_{\omega\in\mathcal T(z,\hat z)}
            \left(
                \frac{\sin\omega}{|\sin\tau|}
            \right)^{d-1}
            q_h^0\bigl(z,\hat g(\omega)\bigr).
            \label{eq:teleportation_density}
        \end{equation}
        Using \eqref{eq:raw_bound}, the fact that
        $|\mathcal T(z,\hat z)|\le1$, and $\sin\omega\le1$, we obtain
        \[
            q_{\theta,h}(z,\hat z)
            \le M+\frac{M}{|\sin\tau|^{d-1}}
            \le\frac{2M}{|\sin\tau|^{d-1}}.
        \]
        Consequently,
        \begin{equation}
            q_{\theta,h}(z,\hat z)
            \le
            2M\bigl(1-t(z,\hat z)^2\bigr)^{-(d-1)/2},
            \label{eq:teleportation_bound}
        \end{equation}
        uniformly in $\theta\in\Theta$, $h\in[c,C]$, and
        $z,\hat z\in C^d_{\ell_o}$ with
        $\hat z\notin\{z,2e_{d+1}-z\}$. Once again, the bound extends to the two excluded points by interpreting the right-hand side as $+\infty$.

    \item{\it Reflection:}
        As for teleportation, an unsuccessful reflection retains the
        dark raw proposal. Thus, choosing density values on boundary
        sets appropriately,
        \[
            0\le q_{\theta,h}(z,\hat z)
            \le q_h^0(z,\hat z)\le M,
            \qquad \hat z\notin C^d_{\ell_o}. \numberthis \label{eq:reflection_0}
        \]
        We show that the reflected contribution on the bright side is
        also bounded by $M$. 
        
        For an arbitrary dark-side proposal $\tilde{z} \in S^d \setminus C^d_{\ell_o}$, write it as
        \[
            \tilde z-e_{d+1}
            =\cos(\omega)(z - e_{d+1})+\sin(\omega)\,u,
            \qquad
            0<\omega<\frac{\pi}{2}, \numberthis \label{eq:reflected_proposal}     
        \]
        where $\|u\|=1$ and $\langle z - e_{d+1},u\rangle=0$. Let $\{g_u(t): t \in [0, 2\pi)\}$ denote the great-circle corresponding to $u$ given by
        \[
            g_u(t) = e_{d+1} + \cos(t)(z - e_{d+1}) + \sin(t)u, \quad t \in [0, 2\pi). \numberthis \label{eq:reflection_great_circle}
        \]
        Then $g_u(0) = z$ and $g_u(\omega) = \tilde{z}$.
        Let $s(u)$ be the first angle at which $g_u$ intersects with the dark-side. Let $w(\tilde{z}) = g_u(s(u)) - e_{d+1}$. From \eqref{eq:reflection_great_circle},
        \[
            w(\tilde{z}) = g_u(s(u)) - e_{d+1} = \frac{\sin(\omega - s(u))}{\sin(\omega)} (z - e_{d+1}) + \frac{\sin(s(u))}{\sin(\omega)}(\tilde{z} - e_{d+1}). \numberthis \label{eq:reflection_intersection}
        \]
        Define
        \[
            n(\tilde{z}) = \frac{e_{d+1} - (\ell_o - 1)w(\tilde{z})}{\sqrt{1 - (\ell_o - 1)^2}}, \quad \mathsf{R}(\tilde{z}) = I - 2n(\tilde{z})n(\tilde{z})^T. \numberthis \label{eq:reflection_matrix}     
        \]
        For any $\tilde{z}$, $\|w(\tilde{z})\| = 1$ and, by construction, $\langle w, n\rangle = 0$. Thus, the reflected end-point satisfies
        \[
            \tilde{z} - 2\langle \tilde{z} - (e_{d+1} + w(\tilde{z})), n(\tilde{z})\rangle n(\tilde{z}) = e_{d+1} + \mathsf{R}(\tilde{z})(\tilde{z} - e_{d+1}).   \numberthis \label{eq:reflected_point}     
        \]

        First, we calculate the surface-area Jacobian of the reflection map. Unlike the three cases before, the reflection map does not preserve the oriented great circle for fixed starting point $z$. Given $z$, for any $y$ such that $y + e_{d+1} \in S^d \setminus C^d_{\ell_o}$, consider the map
        \[
            y \mapsto \mathsf{R}(y)y, \quad \text{ where } \mathsf{R}(y) = I -2n(y)n(y)^T, \quad n(y) = \frac{e_{d+1} - (\ell_o - 1)w(y)}{\sqrt{1 - (\ell_o - 1)^2}}, \numberthis \label{eq:reflection_6}
        \]
        where $w(y) + e_{d+1} \in S^d$ is the first intersection point between the dark-side boundary and the smaller arc of the unique great circle connecting $z$ and $y + e_{d+1}$. For any direction vector $\xi \perp y$, the product-rule gives
        \begin{align*}
            (D\mathsf{R}(y)y)[\xi] &= \mathsf{R}(y)\xi + (D\mathsf{R}(y))[\xi]y \\
            &= \mathsf{R}(y)\xi - 2((Dn(y)\xi)(n(y))^T + n(y)(Dn(y)\xi)^T)y.
        \end{align*}
        Let $c_o = -(\ell_o - 1)/\sqrt{1 - (\ell_o - 1)^2}$. From \eqref{eq:reflection_6}, $Dn(y) = c_oDw(y)$. This gives,
        \[
            D(\mathsf{R}(y)y)[\xi] = \mathsf{R}(y)\xi - 2c_{o}((n(y)^Ty)Dw(y)\xi +  ((Dw(y)\xi)^Ty)n(y)).
        \]
        
        We will show that $\|D(\mathsf{R}(y)y)[\xi]\| \ge \|\xi\|$ for any $\xi \perp y$. Now, $w(y)^T w(y) = 1$ and $w(y)^Te_{d+1} = \ell_o - 1$. Hence, $w(y)^Tn(y) = 0$. Consequently, $(Dw(y)\xi)^Tw(y) = (Dw(y)\xi)^Tn(y) = 0$. And so, for any $\xi$, $\mathsf{R}(y)(Dw(y))\xi = Dw(y)\xi$. Applying $\mathsf{R}(y)$ throughout gives,
        \[
            \mathsf{R}(y)(D\mathsf{R}(y)y)[\xi] = \xi - 2c_{o}((n(y)^Ty)Dw(y)\xi -  ((Dw(y)\xi)^Ty)n(y)). \numberthis \label{eq:reflection_7}
        \]
        Since reflection preserves lengths we get from \eqref{eq:reflection_7},
        \[
            \|D(\mathsf{R}(y)y)[\xi]\|^2 \ge \|\xi\|^2 - 4c_o(((n(y)^Ty)Dw(y)\xi -  ((Dw(y)\xi)^Ty)n(y)))^T\xi. \numberthis \label{eq:reflection_8}
        \]
        Since $c_o \le 0$, it is enough to show that $(((n(y)^Ty)Dw(y)\xi -  ((Dw(y)\xi)^Ty)n(y)))^T\xi \ge 0$ for all $\xi \perp y$. 
        
        Since $w(y) + e_{d+1}$ lies on the arc connecting $z$ and $y + e_{d+1}$, from there exist $0 < s < \omega$ such that \eqref{eq:reflection_intersection} holds, i.e.,
        \[
            w(y) = \frac{\sin(\omega - s)}{\sin(\omega)} (z - e_{d+1}) + \frac{\sin(s)}{\sin(\omega)}y = A(y)(z - e_{d+1}) + B(y)y \text{ (say)}. \numberthis \label{eq:reflection_intersection_2}
        \]
        Further suppose $\omega < \pi/2$, then $A, B > 0$. From \eqref{eq:reflection_intersection_2},
        \[
            Dw(y)\xi = \frac{DA(y)\xi}{A(y)}w(y) + \left(DB(y)\xi - B(y)\frac{DA(y)\xi}{A(y)}\right)y + B(y)\xi. \numberthis \label{eq:reflection_9}
        \]
        Now let $H_{\xi} = ((n(y)^Ty)Dw(y)\xi -  ((Dw(y)\xi)^Ty)n(y))$. Since $(Dw(y)\xi)^Tw(y) = 0$ and $n(y)^Tw(y) = 0$, we get $H_{\xi}^Tw(y) = 0$. Also, $H_{\xi}^Ty = 0$ by cancellation of terms. Hence, from \eqref{eq:reflection_9} and since $Dw(y)\xi)^Tn(y) = 0$,
        \[
            B(y)H_{\xi}^T\xi = H_{\xi}^T(Dw(y)\xi) = (n(y)^Ty)\|Dw(y)\xi\|^2
        \]
        Finally from \eqref{eq:reflection_6},
        \[
            n(y)^Ty = \frac{e_{d+1}^Ty - (\ell_o - 1)(w(y))^Ty}{\sqrt{1-(\ell_o - 1)^2}}.
        \]
        Since $y+e_{d+1}$ lies on the dark-side, $e_{d+1}^Ty \ge \ell_o - 1$. Also, from \eqref{eq:reflection_intersection_2}, $w(y)^Ty = \cos(\omega - s) \le 1$. Combining these observations, $n(y)^Ty \ge 0$. Since $B(y) \ge 0$, this implies $H_{\xi}^T\xi \ge 0$. Then, from \eqref{eq:reflection_8}, $\|D(R(y)y)[\xi]\| \ge \|\xi\|$ for all $\xi \perp y$. This implies that the surface-area Jacobian of the reflection map,
        \[
            J_{\text{ref}}(\tilde{z}, \hat{z}) \ge 1. \numberthis \label{eq:reflection_jacobian}
        \]
        
        For $\hat z\in C^d_{\ell_o}$, let $\mathcal R(z,\hat z)$ denote the set of dark-side raw proposals that are reflected to $\hat z$. Then, as in the previous cases,
        \begin{equation*}
            q_{\theta,h}(z,\hat z)
            =
            q_h^0(z,\hat z)
            +
            \sum_{\tilde z\in\mathcal R(z,\hat z)}
            \frac{q_h^0(z,\tilde z)}
                 {J_{\text{ref}}(\tilde{z},\hat{z})} \le M\left(1 + \sum_{\tilde z\in\mathcal R(z,\hat z)}
            \frac{1}
                 {J_{\text{ref}}(\tilde{z},\hat{z})}\right),
        \end{equation*}
        where the last inequality follows from \eqref{eq:raw_bound}. Using \eqref{eq:reflection_jacobian},
        \[
            q_{\theta,h}(z,\hat z)
            \le M\left(1 + |\mathcal{R}(z, \tilde{z})|\right),
            \numberthis \label{eq:reflection_density}
        \]
        We will now show that $|\mathcal{R}(z, \hat{z})| \le 1$ for all $\hat{z} \in C^d_{\ell_o}$.
        
        Let $\hat{z} \in C^d_{\ell_o}$ be fixed arbitrarily. Let $\tilde{z}_1, \tilde{z}_2 \in \mathcal{R}(z, \hat{z})$ be arbitrary dark-side raw proposals that produce $\hat{z}$ upon reflection. For $i = 1, 2$, let $u_i$ and $\omega_i$ be as in \eqref{eq:reflected_proposal} and let $g_i$ be the corresponding great circle defined by \eqref{eq:reflection_great_circle}. Let $n_i$ and $\mathsf{R}_i$ be as defined in \eqref{eq:reflection_matrix}. From \eqref{eq:reflected_point}, $\tilde{z}$ must satisfy the relation $\hat{z} - e_{d+1} = \mathsf{R}_i(\tilde{z}_i - e_{d+1})$ for $i= 1, 2$. Since $\mathsf{R}_i$ is a reflection matrix this gives,
        \[
            \tilde{z}_i  = \hat{z} - 2\langle \hat{z} - e_{d+1}, n_i\rangle n_i, \quad i = 1, 2. \numberthis \label{eq:reflection_3}
        \]

        Suppose $\ell_o = 1$. By \eqref{eq:reflection_matrix}, $n_i = e_{d+1}$ for $i = 1, 2$. By \eqref{eq:reflection_3} and \eqref{eq:reflection_great_circle},
        \begin{align*}
            \hat{z} - 2(\ell_{\hat{z}} - 1)e_{d+1} - e_{d+1} = \cos(\omega_1)(z - e_{d+1}) + \sin(\omega_1)u_1, \numberthis \label{eq:reflection_4}\\
            \hat{z} - 2(\ell_{\hat{z}} - 1)e_{d+1} - e_{d+1} = \cos(\omega_2)(z - e_{d+1}) + \sin(\omega_2)u_2, \numberthis \label{eq:reflection_5}
        \end{align*}
        for some $0 < \omega_1, \omega_2 < \pi/2$. Since $\langle u_{i}, z - e_{d+1}\rangle = 0$ for $i = 1, 2$, taking dot-product in both \eqref{eq:reflection_4} and \eqref{eq:reflection_5} gives $\cos(\omega_1) = \cos(\omega_2)$, i.e, $\omega_1 = \omega_2 =:\omega$. Subtracting \eqref{eq:reflection_4} from \eqref{eq:reflection_5} then gives
        \[
            \sin(\omega)(u_2 - u_1) = 0.
        \]
        Since $\sin(\omega) > 0$, we get $u_1 = u_2$. Hence, $\tilde{z}_1 = \tilde{z}_2$ implying that $| \mathcal{R}(z, \hat{z})| \le 1$.

        Suppose $\ell_o > 1$. Without loss of generality, suppose $\omega_1 \ge \omega_2$. For $i=1,2$, let $s_i$ be the first angle at which $g_i$ intersects with the dark-side and let $w_i$ be as defined in \eqref{eq:reflection_intersection}. Consider,
        \[
            \langle w_2, n_1\rangle = \frac{\ell_o - 1}{\sqrt{1 - (\ell_o - 1)^2}}\left(1 - \langle w_2, w_1\rangle\right) \ge 0
        \]
        by Cauchy-Schwartz inequality since $w_i$ lie on the unit sphere for $i = 1, 2$. From  \eqref{eq:reflection_matrix}, $\langle n_i, e_{d+1}\rangle = \sqrt{1 - (\ell_o - 1)^2} > 0$.
        Since $\tilde{z}_i$ lie in the dark side, it follows from \eqref{eq:reflection_3} that $-2\langle \hat{z} - e_{d+1}, n_i\rangle \ge 0$ for $i = 1, 2$. Combining these observations gives,
        \begin{align*}
            \langle w_2, \tilde{z}_1 - e_{d+1} \rangle 
            &= \langle w_2, \hat{z} - e_{d+1} \rangle -2\langle \hat{z} - e_{d+1}, n_1 \rangle\langle w_2, n_1\rangle \\
            &\ge \langle w_2, \hat{z} - e_{d+1} \rangle \\
            &= \langle w_2, \tilde{z}_2 - e_{d+1} \rangle \\
            &= \cos(\omega_2 - s_2), \numberthis \label{eq:reflection_inequality_1}
        \end{align*}
        where the third equality follows since reflection does not change the lengths.

        Expanding $w_2 = g_2(s_2) - e_{d+1}$ and $\tilde{z}_1 = g_1(\omega_1)$ using \eqref{eq:reflection_great_circle}, and using it in \eqref{eq:reflection_inequality_1} with the fact that $\langle u_i, z- e_{d+1} \rangle = 0$ for $i =1, 2$,
        \begin{align*}
            \cos(\omega_2 - s_2) &\le \langle w_2, \tilde{z}_1 - e_{d+1} \rangle \\
            &= \langle \cos(s_2)(z - e_{d+1}) + \sin(s_2)u_2, \cos(\omega_2)(z - e_{d+1}) + \sin(\omega_2)u_1 \rangle \\
            &= \cos(s_2)\cos(\omega_1) + \sin(s_2)\sin(\omega_1)\langle u_2, u_1 \rangle \\
            &\le \cos(\omega_1 - s_2) \\
            &\le \cos(\omega_2 - s_2). \numberthis \label{eq:reflection_inequality_2}    
        \end{align*}
        The last inequality holds since $0 \le \omega_2 - s_2 \le \omega_1 - s_2 < \pi/2$ and $t \mapsto \cos(t)$ is decreasing in $[0, \pi/2)$. Hence, all the inequalities in \eqref{eq:reflection_inequality_2} are equality. In particular, since $\sin(s_2)\sin(\omega_1) > 0$, equality in the fourth line forces $\langle u_1, u_2 \rangle = 1$. Since both $u_1$ and $u_2$ are unit vectors, this implies that $u_1 = u_2$. The last line also gives $\omega_1 = \omega_2$. It follows that $\tilde{z}_1 = g_{1}(\omega_1) = g_{2}(\omega_2) = \tilde{z}_2$. This proves at $| \mathcal{R}(z, \hat{z})| \le 1$.

        Since $\hat{z} \in C^d_{\ell_o}$ was fixed arbitrarily, we have just shown that for all $z \in C^d_{\ell_o}$, $|\mathcal{R}(z, \hat{z})| \le 1$. Using this in \eqref{eq:reflection_density} and combining with \eqref{eq:reflection_0} we get,
        \[
            \sup_{z \in C^d_{\ell_o}}\sup_{z \in S^d} q_{\theta, h}(z, \hat{z}) \le 2M, \numberthis \label{eq:reflection_bound}
        \]
         for all $\theta \in \Theta$, $h \in [c, C]$. 

        \end{enumerate}

        Let $A = \max\{2M, M_1\}$ where $M$ is as in \eqref{eq:raw_proposal} and $M_1$ is as in \eqref{eq:step_bound_2}. The result then follows from \eqref{eq:direct_bound_2}, \eqref{eq:step_bound_2}, \eqref{eq:teleportation_bound}, and \eqref{eq:reflection_bound}.     
    \end{proof}

\begin{proposition}
\label{propo:bounded_proposal_density}
    Suppose the assumptions of Theorem~\ref{theorem-simultaneous-global-minorization} hold. For each $h \in [c, C]$, and $\theta \in \Theta$, let $q_{\theta, h}$ be the proposal density on $S^d$ corresponding to Algorithm~\ref{algorithm-scs-on-sphere}. For the teleportation rule in Algorithm~\ref{algo:escape_dark_side}, suppose that $\ell_o\in\{1\}\cup[1 + 1/\sqrt2,2)$ for all $\theta\in\Theta$. For the stepping-out rule, suppose that $\inf_{\theta \in \Theta}\ell_o >1 + \sqrt{3}/2$. There exists a constant $A_1 < \infty$ such that
    \[
        \sup_{\theta\in\Theta}\sup_{h\in[c,C]}
        \sup_{z\in C^d_{\ell_o}}\sup_{\hat z\in S^d}
        q_{\theta,h}(z,\hat z)\le A_1.
    \]
\end{proposition}

\begin{proof}
    For direct rejection and reflection in Algorithm~\ref{algo:escape_dark_side}, the boundedness follows from Lemma~\ref{lemma:bounded_proposal_density}. Moreover for both, stepping-out and teleportation,
    \[
        \sup_{\theta\in\Theta}\sup_{h\in[c,C]}
        \sup_{z\in C^d_{\ell_o}}\sup_{\hat z\in S^d \setminus C^{d}_{\ell_o}}
        q_{\theta,h}(z,\hat z)\le M, \numberthis \label{eq:dark_side_bound}
    \]
    since dark-side proposals are only obtained through raw proposals. 
    
    Define the raw surface-area density as a function of its angular displacement by
    \[
        F_h(\omega)
        =
        \frac{(\cos\omega)^{-d-1}}{(2\pi h^2)^{d/2}}
        \exp\left(-\frac{\tan^2\omega}{2h^2}\right),
        \qquad 0<\omega<\frac{\pi}{2}.
    \]
    Thus $q_h^0(z,g(\omega))=F_h(\omega)$ for any unit-speed
    great circle $g$ starting at $z$. We first strengthen the raw-density bound slightly.
    For $h\in[c,C]$,
    \[
        \frac{F_h(\omega)}{(\cos\omega)^{d-1}}
        \le
        \frac{(\cos\omega)^{-2d}}{(2\pi c^2)^{d/2}}
        \exp\left(-\frac{\tan^2\omega}{2C^2}\right).
    \]
    The right-hand side is bounded on $(0,\pi/2)$ and tends
    to zero as $\omega\uparrow\pi/2$. Consequently,
    \[
        B:=
        \max\left\{
            M,\,
            \sup_{h\in[c,C]}
            \sup_{0<\omega<\pi/2}
            \frac{F_h(\omega)}{(\cos\omega)^{d-1}}
        \right\}
        <\infty.
    \]

    First consider teleportation and suppose that $\ell_o=1$, we have $D=\pi$ and thus $\sin(\tau) = \sin(\omega + \pi) = -\sin(\omega)$. Then \eqref{eq:teleportation_density} gives $q_{\theta,h}(z, \hat{z}) \le 2M$ since there is at most one teleported preimage. Combining it with \eqref{eq:dark_side_bound}, we get $q_{\theta, h}(z, \hat{z}) \le 2M \le M + B$ for all $z \in C^d_{\ell_o}$ and $\hat{z} \in S^d$ when $\ell_o = 1$. Now suppose that
    $\ell_o\ge1 + 1/\sqrt2$.
    Since $\rho\le1$, the teleportation angle satisfies
    \[
        0<D=2\arccos\frac{\ell_o - 1}{\rho}
        \le2\arccos (\ell_o -1)\le\frac{\pi}{2}
    \]
    whenever the great circle crosses the dark side.
    For a successful teleportation, $\tau=\omega+D$, where
    $0<\omega<\pi/2$. Therefore, $\sin\tau=\sin(\omega+D)
        \ge\min\{\sin\omega,\cos\omega\}$. 
    In particular,
    \[
        \frac{\sin\omega}{\sin\tau}
        \le\max\{1,\tan\omega\}
        \le\frac{1}{\cos\omega}.
    \]
    There is at most one teleported preimage, so
    \eqref{eq:teleportation_density} gives
    \[
        q_{\theta,h}(z,\hat z)
        \le
        M+
        F_h(\omega)
        \left(\frac{\sin\omega}{\sin\tau}\right)^{d-1} \le M + \frac{F_h(\omega)}{(\cos\omega)^{d-1}}
        \le M+B
    \]
    whenever such a preimage exists. If there is no
    teleported preimage, the density is at most $M$.
    Thus, the result follows by setting $A_1 = M + B$.

    Now consider stepping out and suppose $\inf_{\theta \in \Theta}\ell_o > 1 + \sqrt{3}/2$. Let $D_{*} = 2\arccos(\inf_{\theta \in \Theta}\ell_o - 1)$. Then $D_{*} < \pi/3$.
    Since $\rho \le 1$, every intersecting great circle has dark-arc length
    \[
        D=\Delta_2-\Delta_1
        =2\arccos\frac{\ell_o - 1}{\rho}
        \le D_{*} < \frac{\pi}{3}.
    \]
    We bound separately the contributions with $k=2$
    and $k\ge3$ in \eqref{eq:stepping_out_density}.

    If $k=2$ is admissible, write $\omega=\tau/2$.
    Since $\sin(2\omega)=2\sin\omega\cos\omega$, its
    contribution is
    \[
        \frac12
        \left(\frac{\sin\omega}{\sin(2\omega)}\right)^{d-1}
        F_h(\omega)
        =
        \frac{F_h(\omega)}
             {2^d(\cos\omega)^{d-1}}
        \le2^{-d}B.
    \]

    For an admissible $k\ge3$, let $\omega=\tau/k$.
    From the definition of $\mathcal K(z,\hat z)$ we get $(k-2)\omega\le\Delta_2-\Delta_1 \le D_{*}$. Since $k \ge 3$, this implies, $0 < \tau = k\omega \le 3D_{*} < \pi$.
    Define $m_*=\min_{0\le s\le3D_*}(\sin(s)/s)$,
    with the ratio interpreted as $1$ at $s=0$. Then $m_{*} > 0$.
    Using $\sin\omega\le\omega$ and
    $\sin\tau\ge m_*\tau$, the contribution of this
    preimage is bounded by
    \[
        \frac1k
        \left(\frac{\sin\omega}{\sin\tau}\right)^{d-1}
        F_h(\omega)
        \le
        \frac{M}{m_*^{d-1}k^d}.
    \]
    Summing over the admissible integers gives
    \[
        q_{\theta,h}(z,\hat z)
        \le
        M+2^{-d}B+
        \frac{M}{m_*^{d-1}}
        \sum_{k=3}^{\infty}k^{-d}.
    \]
    Since $d\ge2$, the series on the right-hand side is finite and there exists $A_1$ such that result holds. 
\end{proof}

    Recall that $\pi_\theta$ (defined by \eqref{eq:sphere_target}) denote the transformed target on the sphere. For any projection parameter $\theta$ and step-size $h$, let $P_{\theta, h}$ be the Euclidean SCS transition kernel corresponding to Algorithm~\ref{algorithm-scs-on-sphere}. Then, $P_{\theta, h}$ is a Metropolis-Hastings kernel corresponding to some symmetric proposal kernel $Q_{\theta, h}$, i.e., for any non-negative bounded function $v$ on $\mathbb{R}^d$,
    \[
        P_{\theta, h}v(x) = r(x)v(x) + \int_{\mathbb{R}^d}v(\tilde{x})\alpha(x, \tilde{x})Q_{\theta, h}(x, d\tilde{x}), \qquad x \in \mathbb{R}^d; \numberthis \label{eq:scs_kernel}
    \]
    where
    \[
        \alpha(x,\tilde{x}) = \min\left\{1, \frac{\pi_\theta(\text{SCP}_{\theta}^{-1}(\tilde{x}))}{\pi_\theta(\text{SCP}_{\theta}^{-1}(x))}\right\}, \quad \quad r(x) = 1-\int_{\mathbb{R}^d}\alpha(x,\tilde{x})Q_{\theta, h}(x, d\tilde{x}).
    \]
    We will now establish the abstract condition \eqref{eq:transition-bound} for the family $\{P_{\theta, h}\}$ using the results obtained in Lemma~\ref{lemma:bounded_proposal_density} and Proposition~\ref{propo:bounded_proposal_density}.

    \begin{lemma}
    \label{lemma:jacobian}
        Let $\Theta$ be a compact restriction of the parameter space for the sub-Cauchy projection such that $\ell_o\geq 1$ for all $\theta=(o,\mu,R,L) \in \Theta$. There exists a constant $C_{d,\Theta} < \infty$ such that
        \[
            \sup_{\theta \in \Theta}\sup_{x \in \mathbb{R}^d} \frac{(1 + \|x\|^2_2)^{(d+1)/2}}{J_{\theta}(\mathrm{SCP}_{\theta}^{-1}(x))} \le C_{d, \Theta},
        \]
        where $J_{\theta}$ is as defined in \eqref{eq:jacobian}.
    \end{lemma}
    \begin{proof}
        Let $x \in \mathbb{R}^d$ be arbitrarily fixed and let $M(x)$ be as defined in \eqref{equation-M}.
        Let $\delta_o$ and $\tilde{x}$ be as in Definition~\ref{def-scp}. From \eqref{equation-M},
        \begin{align*}
            \frac{1}{M(x)} &= 1 + \frac{\sqrt{(\ell_o - \tilde{x}^\top h_o)^2 + \delta_o\|\tilde{x}\|^2_2} - (\ell_o - \tilde{x}^\top h_o)}{\delta_o} \\
            &= 1 + \frac{\|\tilde{x}\|^2_2}{\sqrt{(\ell_o - \tilde{x}^\top h_o)^2 + \delta_o\|\tilde{x}\|^2_2} + (\ell_o - \tilde{x}^\top h_o)} \\
            &\ge 1 +  \frac{\|\tilde{x}\|^2_2}{2|\ell_o - \tilde{x}^\top h_o| + \sqrt{\delta_o}\|\tilde{x}\|_2} \\
            &\ge 1 +  \frac{\|\tilde{x}\|^2_2}{2|\ell_o| + 2|\tilde{x}^\top h_o| + \sqrt{\delta_o}\|\tilde{x}\|_2}. 
        \end{align*}
        by triangle inequality and since $\sqrt{a^2 + b^2} \le |a| + |b|$. Since $\ell_o < 2$, $\|h_o\|_2 \le 1$, $\delta_o \le 1$, and $\|x\|_2 \ge 0$ we get from above,
        \[
            \frac{1}{M(x)} \ge 1 + \frac{\|\tilde{x}\|^2_2}{4(1 + \|\tilde{x}\|_2)} = \frac{(2 + \|\tilde{x}\|_2)^2}{4(1 + \|\tilde{x}\|_2)} \ge \frac{1 + \|\tilde{x}\|_2}{4}. \numberthis \label{eq:M_bound}
        \]
        But also $\tilde{x} = L^{-1}(x - \mu)/R$. Then, triangle inequality implies 
        \[
           \sqrt{1 + \|x\|^2_2} \le 1 + \|x\|_2 \le  1 + \|\mu\|_2 + R\|L\|_{\mathrm{op}}\|\tilde{x}\|_2 \le K_{\Theta}(1 + \|\tilde{x}\|_2), \numberthis \label{eq:modx_bound}
        \]
        where $K_{\Theta}= \sup_{\theta \in \Theta}\max\{1 + \|\mu\|_2, R\|L\|_{\mathrm{op}}\} < \infty$ by compactness of $\Theta$. Combining \eqref{eq:M_bound} and \eqref{eq:modx_bound},
        \[
            M(x)\sqrt{1 + \|x\|^2_2} \le 4K_{\Theta}. \numberthis \label{eq:Mx_bound}
        \]

        Let $z = \mathrm{SCP}_{\theta}^{-1}(x)$. Since $z \in S^d$, $\|z - e_{d+1}\|_2 = 1$. Cauchy-Schwartz inequality implies $(z - e_{d+1})^T(o - e_{d+1}) \le \|o - e_{d+1}\|_2$. Putting this in \eqref{eq:jacobian}, and combining with \eqref{eq:Mx_bound},
        \begin{align*}
            \frac{(1 + \|x\|^2_2)^{(d+1)/2}}{J_{\theta}(\mathrm{SCP}_{\theta}^{-1}(x))} &= \left(M(x)\sqrt{1 + \|x\|^2_2}\right)^{(d+1)}\frac{\ell_o}{R^d\left(1-(z-e_{d+1})^\top (o-e_{d+1})\right)} \\
            &\le \frac{2(4K_{\Theta})^{d+1}}{R^d\left(1-\|o-e_{d+1}\|_2\right)}.
        \end{align*}
        for all $x \in \mathbb{R}^d$. Finally, since $R > 0$ for all $\theta \in \Theta$ and $o \in B^{d+1}$ for all $\theta \in \Theta$, we have $\inf_{\theta \in \Theta}R > 0$ and $\sup_{\theta \in \Theta} \|o - e_{d+1}\| < 1$ since $\Theta$ is compact. This implies that the denominator is bounded away from $0$ on $\Theta$ and so,
        \[
            \sup_{\theta \in \Theta}\sup_{x \in \mathbb{R}^d} \frac{(1 + \|x\|^2_2)^{(d+1)/2}}{J_{\theta}(\mathrm{SCP}_{\theta}^{-1}(x))} \le \frac{2(4K_{\Theta})^{d+1}}{\inf_{\theta \in \Theta} (R^d\left(1-\|o-e_{d+1}\|_2\right))} < \infty.
        \]
        Setting $C_{d, \Theta}$ equal to the right-hand side yields the result. 
    \end{proof}

    \begin{lemma}
    \label{lemma:scs_abstract}
        Suppose the assumptions of Theorem~\ref{theorem-simultaneous-global-minorization} hold.  Let $\eta = (1 - \epsilon)^{1/3}$ where $0 < \epsilon < 1$ is as in the statement of Theorem~\ref{lemma-simultaneous-global-minorization}. Let $W'(x) = \pi(x)(1 + \|x\|^2_2)^{(d+1)/2}$. Then, for any non-negative bounded measurable $v$,
        \begin{enumerate}[label=\roman*.]
            \item{Direct rejection:} for all $(\theta, h) \in \Theta \times [c, C]$, $P_{\theta, h}$ satisfies \eqref{eq:transition-bound} with $\kappa = 1$ and $W(x) = 1/W'(x)$.
            \item{Stepping-out:} for all $(\theta, h) \in \Theta \times [c, C]$, $P_{\theta, h}$ satisfies \eqref{eq:transition-bound} with $\kappa = 1/d$ and $W(x) = (W'(x))^{-1/d}$. If, in addition, $\inf_{\theta \in \Theta}\ell_o >1 + \sqrt{3}/2$, $P_{\theta, h}$ satisfies \eqref{eq:transition-bound} with $\kappa = 1$ and $W(x) = 1/W'(x)$.
            \item{Teleportation:} for all $(\theta, h) \in \Theta \times [c, C]$, $P_{\theta, h}$ satisfies \eqref{eq:transition-bound} with $\kappa = 1/d$ and $W(x) = (W'(x))^{-1/d}$. If, in addition, $\ell_o\in\{1\}\cup[1 + 1/\sqrt2,2)$ for all $\theta\in\Theta$, $P_{\theta, h}$ satisfies \eqref{eq:transition-bound} with $\kappa = 1$ and $W(x) = 1/W'(x)$.
            \item{Reflection:} for all $(\theta, h) \in \Theta \times [c, C]$, $P_{\theta, h}$ satisfies \eqref{eq:transition-bound} with $\kappa = 1$ and $W(x) = 1/W'(x)$.
        \end{enumerate}

    \end{lemma}
    \begin{proof}
        Let $h \in [c, C]$ and $\theta \in \Theta$ be arbitrary. 
        By Theorem~\ref{theorem-simultaneous-global-minorization}, there exists an $\epsilon> 0$ such that $P_{\theta, h}$ satisfies \eqref{eq:sim_minor} with $m = 3$ and $\nu = \pi$. This implies that $r(x) \le \eta = (1 - \epsilon)^{1/3}  < 1$ for all $x$. This is checked by following the steps in the proof of Proposition~\ref{propo:mh_sufficient}. Let $v$ be an arbitrary non-negative bounded function on $\mathbb{R}^d$. Then \eqref{eq:scs_kernel} gives
        \[
            P_{\theta, h}v(x) \le \eta v(x) + \int_{\mathbb{R}^d}v(\tilde{x})\alpha(x, \tilde{x})Q_{\theta, h}(x, d\tilde{x}), \qquad x \in \mathbb{R}^d. \numberthis \label{eq:scs_kernel1}
        \]
        Also, for any $0 < \kappa \le 1$, by H\"{o}lder's inequality,
        \begin{align*}
            \pi\left((W'(x))^{-\kappa}\right) &= \int \pi^{1 - \kappa}(x)\left((1 + \|x\|^2_2)^{-(d+1)/2}\right)^{\kappa} dx \\
            &\le \left(\int \pi(x)dx\right)^{1 - \kappa}\left(\int(1 + \|x\|^2_2)^{-(d+1)/2}dx\right)^{\kappa} < \infty.
        \end{align*}
        To establish~\eqref{eq:transition-bound} from \eqref{eq:scs_kernel1}, it remains to bound the acceptance part of the kernel.

        Let $q_{\theta, h}$ denote the proposal density on the sphere corresponding to Algorithm~\ref{algorithm-scs-on-sphere}. We use the convention that the raw dark-side proposal remains unmodified on direct rejection and that the target density $\pi_{\theta}$ on the sphere is extended to the dark side by $0$. Then,
        \[
            \int_{\mathbb{R}^d}v(\tilde{x})\alpha(x, \tilde{x})Q_{\theta, h}(x, d\tilde{x}) = \int_{S^d}v\left(\text{SCP}_{\theta}(\tilde{z})\right)\min\left\{1, \frac{\pi_\theta(\tilde{z})}{\pi_\theta(z)}\right\}q_{\theta, h}(z, \tilde{z})\sigma(d\tilde{z}), \numberthis \label{eq:acceptance_kernel}
        \]
        where $\sigma$ denotes the surface-measure on a unit sphere. 
        \begin{enumerate}[label=\roman*.]
            \item{\it Direct rejection:} Let $A$ be as in Lemma~\ref{lemma:bounded_proposal_density} which is independent of $\theta$ and $h$. Bounding the sphere-proposal density by $A$ in \eqref{eq:acceptance_kernel} gives 
            \begin{align*}
                \int_{S^d}v\left(\text{SCP}_{\theta}(\tilde{z})\right)\min\left\{1, \frac{\pi_\theta(\tilde{z})}{\pi_\theta(z)}\right\}q_{\theta, h}(z, \tilde{z})\sigma(d\tilde{z}) &\le A\int_{S^d}v\left(\text{SCP}_{\theta}(\tilde{z})\right)\frac{\pi_\theta(\tilde{z})}{\pi_\theta(z)}\sigma(d\tilde{z}) \\
                &= A \frac{\pi(v)}{\pi_\theta(z)} \\
                &= A \frac{(1 + \|x\|^2_2)^{(d+1)/2}}{J_{\theta}(\text{SCP}_{\theta}^{-1}(x))} \frac{1}{W'(x)}\pi(v) \\
                &\le AC_{d,\Theta}\left(\frac{1}{W'(x)}\right)\pi(v),
            \end{align*}
            by Lemma~\ref{lemma:jacobian}. Observe that the right-hand side does not depend on $\theta$ and $h$. Together with \eqref{eq:scs_kernel1} this gives \eqref{eq:transition-bound} with $\kappa = 1$ and $W(x) = 1/W'(x)$, i.e., 
            \[
                P_{\theta, h}v(x) \le \eta v(x) + AC_{d,\Theta}\left(\frac{1}{W'(x)}\right)\pi(v), \qquad  (\theta, h) \in \Theta \times [c, C], \ x \in \mathbb{R}^d.
            \]
            Finally, since $v$ was arbitrary, the result follows. 

            \item{\it Stepping-out:} If $\pi(v) = 0$, then $v = 0$ almost surely and the bound holds trivially. If $\pi(v)\ge \pi_{\theta}(z)\|v\|_{\infty}$, then $\|v\|_{\infty} \le (\pi_{\theta}(z))^{-1/d}\|v\|_{\infty}^{1-1/d}\{\pi(v)\}^{1/d}$ for all $d \ge 2$. Since the entire acceptance kernel is bounded by $\|v\|_{\infty}$, we get using Lemma~\ref{lemma:jacobian},
            \begin{align*}
                &\int_{S^d}v\left(\text{SCP}_{\theta}(\tilde{z})\right)\min\left\{1, \frac{\pi_\theta(\tilde{z})}{\pi_\theta(z)}\right\}q_{\theta, h}(z, \tilde{z})\sigma(d\tilde{z}) \\
                &\qquad \le \|v\|_{\infty} \\
                &\qquad \le (\pi_{\theta}(z))^{-1/d}\|v\|_{\infty}^{1-1/d}\{\pi(v)\}^{1/d} \\
                &\qquad \le (C_{d,\Theta})^{1/d}(W'(x))^{-1/d}\|v\|_{\infty}^{1-1/d}\{\pi(v)\}^{1/d}. \numberthis \label{eq:stepout_bound_0}
            \end{align*}
            
            Now suppose $0 < \pi(v) < \pi_{\theta}(z)\|v\|_{\infty}$. Let $r = (\pi(v)/(\pi_{\theta}(z)\|v\|_{\infty}))^{1/d}$. Then $0 < r < 1$ and 
            \[
                r\|v\|_{\infty} = r^{-(d-1)}\frac{\pi(v)}{\pi_{\theta}(z)} \le (C_{d,\Theta})^{1/d}(W'(x))^{-1/d}\|v\|_{\infty}^{1-1/d}\{\pi(v)\}^{1/d}. \numberthis \label{eq:stepout_bound_0.5}
            \]
            From Lemma~\ref{lemma:bounded_proposal_density}, $q_{\theta,h}(z, \tilde{z}) \le A(1 - t(z,\tilde{z})^2)^{-(d-1)/2}$ where $t(z, \tilde{z}) = \langle z - e_{d+1}, \tilde{z} - e_{d+1}\rangle$. Observe that $\sqrt{1 - t(z, \tilde{z})^2} \in [0, 1]$. Define $A_{z,r} = \{\tilde{z} \in S^d: \sqrt{1 - t(z, \tilde{z})^2} \le r\}$. Consider the integral in \eqref{eq:acceptance_kernel} over the set $A_{z,r}$. Using Lemma~\ref{lemma:bounded_proposal_density}, the fact that $v$ is bounded and, that acceptance probability is at most $1$, we get,
            \begin{align*}
                \int_{A_{z,r}}v\left(\text{SCP}_{\theta}(\tilde{z})\right)\min\left\{1, \frac{\pi_\theta(\tilde{z})}{\pi_\theta(z)}\right\}q_{\theta, h}(z, \tilde{z})\sigma(d\tilde{z}) &\le A\|v\|_{\infty}\int_{A_{z,r}} (1 - t(z, \tilde{z})^2)^{-(d-1)/2}\sigma(d\tilde{z}).
            \end{align*}
            In spherical polar coordinates centered at $z$, let $\beta$ be the polar angle, so $t(z, \tilde{z}) = \cos(\beta)$. The set $A_{z,r}$ becomes $\{\sin(\beta) \le r\}$. We get,
            \begin{align*}
                &\int_{A_{z,r}}v\left(\text{SCP}_{\theta}(\tilde{z})\right)\min\left\{1, \frac{\pi_\theta(\tilde{z})}{\pi_\theta(z)}\right\}q_{\theta, h}(z, \tilde{z})\sigma(d\tilde{z}) \\
                &\qquad \le 2A\|v\|_{\infty}|S^{d-1}|\arcsin(r)\\
                &\qquad \le A\pi|S^{d-1}|(C_{d,\Theta})^{1/d}(W'(x))^{-1/d}\|v\|_{\infty}^{1-1/d}\{\pi(v)\}^{1/d}, \numberthis \label{eq:stepout_bound_1}
            \end{align*}
            where the last inequality follows from \eqref{eq:stepout_bound_0.5} and from $2\arcsin(r) \le \pi r$. Here, $|S^{d-1}|$ denotes the surface area of $S^{d-1}$, the unit sphere of tangent directions at $z$.

            Next, consider the set $S^d \setminus A_{z,r}$. On this set, we have $\sqrt{1 - t(z,\tilde{z})^2} > r$. So by Lemma~\ref{lemma:bounded_proposal_density}, $q_{\theta,h}(z,\tilde{z}) \le Ar^{-(d-1)}$ for $\tilde{z} \in S^d \setminus A_{z,r}$. Using $\min\{1, a\} \le a$ for all $a \ge 0$ and \eqref{eq:stepout_bound_0.5},
            \begin{align*}
                &\int_{S^d\setminus A_{z,r}}v\left(\text{SCP}_{\theta}(\tilde{z})\right)\min\left\{1, \frac{\pi_\theta(\tilde{z})}{\pi_\theta(z)}\right\}q_{\theta, h}(z, \tilde{z})\sigma(d\tilde{z}) \\
                &\qquad \le \frac{Ar^{-(d-1)}}{\pi_{\theta}(z)}\int_{S^d\setminus A_{z,r}}v\left(\text{SCP}_{\theta}(\tilde{z})\right)\pi_\theta(\tilde{z})\sigma(d\tilde{z}) \\
                &\qquad \le \frac{A\pi(v)}{r^{(d-1)}\pi_{\theta}(z)} \\
                &\qquad \le A(C_{d,\Theta})^{1/d}(W'(x))^{-1/d}\|v\|_{\infty}^{1-1/d}\{\pi(v)\}^{1/d}. \numberthis \label{eq:stepout_bound_2}
            \end{align*}

            Adding \eqref{eq:stepout_bound_1} and \eqref{eq:stepout_bound_2},
            \begin{align*}
                &\int_{S^d}v\left(\text{SCP}_{\theta}(\tilde{z})\right)\min\left\{1, \frac{\pi_\theta(\tilde{z})}{\pi_\theta(z)}\right\}q_{\theta, h}(z, \tilde{z})\sigma(d\tilde{z}) \\
                &\qquad \le A(\pi|S^{d-1}| + 1)(C_{d,\Theta})^{1/d}(W'(x))^{-1/d}\|v\|_{\infty}^{1-1/d}\{\pi(v)\}^{1/d}. \numberthis \label{eq:stepout_bound_3}
            \end{align*}

            Let $C^1_{d,\Theta} =  (C_{d,\Theta})^{1/d}\max\{1,A(\pi\left|S^{d-1}\right| +1)\}$. Combining \eqref{eq:stepout_bound_0} and \eqref{eq:stepout_bound_3}, 
            \[
            \int_{S^d}v\left(\text{SCP}_{\theta}(\tilde{z})\right)\min\left\{1, \frac{\pi_\theta(\tilde{z})}{\pi_\theta(z)}\right\}q_{\theta, h}(z, \tilde{z})\sigma(d\tilde{z}) \le C^1_{d,\Theta}\left(W'(x)\right)^{-1/d}\|v\|^{1-1/d}_{\infty}\{\pi(v)\}^{1/d}.
            \]
            Once again, the the right-hand side does not depend on $\theta$ and $h$. 
            Together with \eqref{eq:scs_kernel1} this gives \eqref{eq:transition-bound} with $\kappa = 1/d$ and $W(x) = (1/W'(x))^{1/d}$, i.e., 
            \[
                P_{\theta, h}v(x) \le \eta v(x) + C^1_{d,\Theta}\left(\frac{1}{W'(x)}\right)^{1/d}\|v\|^{1-1/d}_{\infty}\{\pi(v)\}^{1/d}, \qquad  (\theta, h) \in \Theta \times [c, C], \ x \in \mathbb{R}^d.
            \]
        
            If $\inf_{\theta \in \Theta}\ell_o >1 + \sqrt{3}/2$, then Proposition~\ref{propo:bounded_proposal_density} implies that the proposal density on the sphere is uniformly bounded. Then, the proof follows similarly as in the case of direct rejection and $P_{\theta, h}$ satisfies \eqref{eq:transition-bound} with $\kappa = 1$.

            \item{\it Teleportation:} This is shown by following the same argument as in the stepping-out case.

            \item{\it Reflection:} This is shown by following the same argument as in the direct rejection case.
        \end{enumerate}
    \end{proof}

        Lemma~\ref{lemma:scs_abstract} establshes the abstract condition of Lemma~\ref{lemma:abstract_condn} for the family of SCS transition kernels $\{P_{\theta,h}\}$. This, together with Theorem~\ref{theorem-simultaneous-global-minorization}, and Assumptions~\ref{assum:block_lengths} and \ref{assum:variance_convergence} give the desired CLT.

    \begin{proof}[Proof of Theorem~\ref{thm:clt_bounded_density}]
        Let $\mathcal{P} = \{P_{\theta, h}: \theta \in \Theta, h \in [c, C]\}$. By Theorem~\ref{theorem-simultaneous-global-minorization}, the family of transition kernels $\mathcal{P}$ satisfies Assumption~\ref{assum:sim_minor} with $m = 3$. Moreover, Assumption~\ref{assum:block_lengths} implies that Assumption~\ref{assum:lags} holds. Suppose $f \in L^2_0(\pi)$ is such that Assumption~\ref{assum:variance_convergence} holds. 

        \begin{enumerate}[label=\roman*.]
            \item{\it Direct rejection:} Lemma~\ref{lemma:scs_abstract} gives that the family of transition kernels $\mathcal{P}$ satisfies \eqref{eq:transition-bound} with $\kappa = 1$. Combining Lemma~\ref{lemma:scs_abstract} and Lemma~\ref{lemma:abstract_condn}, if $\beta > 1$, then Assumption~\ref{assum:initial_excursion} holds for all $h \in L^2_0(\pi)$. In particular, it holds for both $h = g - \pi(g)$ and $h = |g| - \pi(|g|)$. Let $\hat{g}_t$ be as defined in \eqref{eq:estimator}. Theorem~\ref{thm:clt_arbit} then implies that a CLT holds for $\hat{g}_t$, i.e.,
            \[
                \sqrt{t}\left(\hat{g}_t - \pi(g)\right) \overset{d}{\longrightarrow} \sigma(g)Z \qquad \text{stably},
            \]
            as $t \to \infty$, where $Z \sim N(0, 1)$ is independent of the AIR SCS chain, and $\sigma^2(g)$ is as in the Assumption~\ref{assum:variance_convergence}.

            \item{\it Stepping-out:} Lemma~\ref{lemma:scs_abstract} gives that the family of transition kernels $\mathcal{P}$ satisfies \eqref{eq:transition-bound} with $\kappa = 1/d$. Combining Lemma~\ref{lemma:scs_abstract} and Lemma~\ref{lemma:abstract_condn}, if $\beta > 2d - 1$, then Assumption~\ref{assum:initial_excursion} holds for all $h \in L^2_0(\pi)$. In particular, it holds for both $h = g - \pi(g)$ and $h = |g| - \pi(|g|)$. Let $\hat{g}_t$ be as defined in \eqref{eq:estimator}. Theorem~\ref{thm:clt_arbit} then implies that a CLT holds for $\hat{g}_t$, i.e.,
            \[
                \sqrt{t}\left(\hat{g}_t - \pi(g)\right) \overset{d}{\longrightarrow} \sigma(g)Z \qquad \text{stably},
            \]
            as $t \to \infty$, where $Z \sim N(0, 1)$ is independent of the AIR SCS chain, and $\sigma^2(g)$ is as in the Assumption~\ref{assum:variance_convergence}.

            If $\inf_{\theta \in \Theta}\ell_o >1 + \sqrt{3}/2$, then Lemma~\ref{lemma:scs_abstract} gives that the family of transition kernels $\mathcal{P}$ satisfies \eqref{eq:transition-bound} with $\kappa = 1$. Rest of the argument follows similarly as in the direct rejection case.

            \item{\it Teleportation:} This follows the same argument as in the stepping-out case.

            \item{\it Reflection:} This follows the same argument as in the direct rejection case.
        \end{enumerate}
    \end{proof}

\end{document}